\documentclass{article}
\usepackage{iclr2026_conference,times}

\usepackage{amsmath,amsfonts,bm}

\newcommand{\x}{\mathbf{x}}

\newcommand{\bhat}{\hat{\beta}}
\newcommand{\bstar}{{\beta^{\star}}}
\newcommand{\bprime}{{\beta^{\prime}}}
\newcommand{\uvec}{{\mathbf{u}}}

\def\eqref#1{equation~\ref{#1}}
\def\1{\bm{1}}

\DeclareMathAlphabet{\mathsfit}{\encodingdefault}{\sfdefault}{m}{sl}
\SetMathAlphabet{\mathsfit}{bold}{\encodingdefault}{\sfdefault}{bx}{n}

\newcommand{\E}{\mathbb{E}}

\newcommand{\R}{\mathbb{R}}

\newcommand{\Var}{\mathrm{Var}}

\newcommand{\Cov}{\mathrm{Cov}}
\newif\ifgramsymbol \gramsymboltrue
\newcommand{\Gram}{\ifgramsymbol G\else FF^{\top}\fi}
\newcommand{\Gramsub}[1]{\ifgramsymbol G_{#1}\else F_{#1}F_{#1}^{\top}\fi}
\newcommand{\Gramt}{\ifgramsymbol G(t)\else F(t)F(t)^{\top}\fi}
\newcommand{\GramDef}{\ifgramsymbol G:=FF^{\top}\else FF^{\top}\fi}

\usepackage{xcolor}
\newcommand{\red}[1]{\textcolor{red}{#1}}
\newcommand{\todo}[1]{\textcolor{magenta}{\textbf{[TODO: #1]}}}
\usepackage[T1]{fontenc}
\usepackage{amsmath,amssymb,amsthm}
\usepackage{booktabs}
\usepackage{graphicx}
\usepackage{wrapfig}
\usepackage{tikz}
\usetikzlibrary{arrows.meta,positioning,calc,fit,backgrounds}
\definecolor{inputgray}{RGB}{76,84,92}
\definecolor{predblue}{RGB}{42,104,145}
\definecolor{predgreen}{RGB}{42,124,91}
\definecolor{controlred}{RGB}{181,74,58}
\definecolor{controlorange}{RGB}{196,116,42}
\definecolor{fitpurple}{RGB}{102,75,145}

\usepackage{adjustbox}
\usepackage{algorithm}
\usepackage{cancel}
\usepackage{url}
\usepackage{hyperref}
\definecolor{sakurapink}{RGB}{214,86,128}
\hypersetup{colorlinks=true,linkcolor=sakurapink,citecolor=sakurapink,urlcolor=sakurapink}

\title{When Good Brain Predictors Make Bad Brain Controllers: A Regression Theory of \\Prediction–Control Dissociation}

\author{\textbf{Binxu Wang}$^{1,2}$\thanks{Present address:
HHMI, Janelia Research Campus, Ashburn, VA, USA. Correspondence to 
\texttt{wangb6@janelia.hhmi.org}.},
\textbf{Jacob S. Prince}$^{2}$,
\textbf{Margaret S. Livingstone}$^{3}$, \\
\textbf{Talia Konkle}$^{1,2}$,
\textbf{Cengiz Pehlevan}$^{1,4,5}$ \\
[4pt]
$^{1}$Kempner Institute for the Study of Natural and Artificial Intelligence,
Harvard University \\
$^{2}$Department of Psychology, Harvard University \\
$^{3}$Department of Neurobiology, Harvard Medical School \\
$^{4}$John A. Paulson School of Engineering and Applied Sciences,
Harvard University \\
$^{5}$Center for Brain Science, Harvard University
}

\providecommand{\theoremname}{Theorem}
\providecommand{\propositionname}{Proposition}
\providecommand{\lemmaname}{Lemma}
\providecommand{\corollaryname}{Corollary}
\providecommand{\examplename}{Example}
\providecommand{\remarkname}{Remark}

\theoremstyle{plain}
\newtheorem{thm}{\theoremname}

\newtheorem{prop}[thm]{\propositionname}

\newtheorem{lem}[thm]{\lemmaname}

\newtheorem{cor}[thm]{\corollaryname}
\theoremstyle{definition}
\newtheorem{example}[thm]{\examplename}
\theoremstyle{remark}
\newtheorem{remark}{\remarkname}

\defcitealias{prince2026parametric}{Prince, Wang, et~al., 2026}
\usepackage{xspace}
\newcommand{\citetPW}{Prince, Wang, et~al.\ \citeyearpar{prince2026parametric}\xspace}
\newcommand{\citepPW}{\citepalias{prince2026parametric}}

\iclrfinalcopy
\AtBeginDocument{\lhead{Published as a conference paper at ICLR 2027}}
\begin{document}
\maketitle
% \input{main_body_compact_draft.tex}
% ---------------------------------------------------------------------------
% Compact narrative draft of the main text (Sections 1-6).
% Companion: theory_appendix_main_results.tex holds every statement in full,
% in derivation order.  Here propositions are stated only where they carry the
% story; everything else is a pointer.
%
% Figure plan (3 figures):
%   Fig 1  neuronal results (top row) + linear recapitulation (bottom row)
%   Fig 2  pixel ridge: landscape + CV path
%   Fig 3  feature ridge: dependency graph + null rotation + biological validation
%   wrapfig  iso-error geometry + ridge path (Sec 3)
% ---------------------------------------------------------------------------

\begin{abstract}
Deep neural networks are increasingly used both as encoding models of visual cortex and as controllers that synthesize images to drive neural responses toward desired states. Recent \textit{in vivo} experiments reveal a striking dissociation: models with nearly identical held-out accuracy can generate qualitatively different stimuli and differ sharply in control; across models, control performance is more closely associated with input-gradient structure than with predictive accuracy. We develop a geometric and analytical account of this phenomenon in a linear teacher–student model. The key is that control creates a self-generated distribution shift. Natural-image generalization, self-accentuation, and peer review evaluate the same fitted predictor under three different input distributions; correspondingly, their equal-error sets in weight space are ellipsoids, spheres, and hyperplanes.
% Generalization weights estimation error by the data covariance, whereas self-accentuation exposes it along the model’s own fitted direction in Euclidean geometry.
Using deterministic equivalents for ridge regression, we show that prediction-optimal and control-optimal regularization satisfy different spectral conditions, so cross-validation can leave large control error when responses are noisy and inputs are anisotropic. Extending the analysis to fixed linear feature maps, we construct a prediction-preserving gauge family with identical generalization and cross-validated regularization but arbitrarily different control. Control is most fragile when feature directions that survive regularization backpropagate into low-variance, high-spatial-frequency image directions. The resulting gradient-geometry factor extends to nonlinear networks as a Jacobian-based diagnostic and predicts across-model variation in \textit{in vivo} control better than held-out prediction error. Thus predictive accuracy alone cannot certify control; the model’s gradient geometry or generated stimuli must also be evaluated.
\end{abstract}

\section{Introduction}
A good predictive model of a neuron can, in principle, be used as a \textit{model-based} controller: if $f(\x)$ predicts the response of a neuron to an image $\x$, one can synthesize images that drive $f$ to a target level and present them to the subject to modulate neuronal state.
Aside from model-free generative search \citep{ponce2019evolvingImages,xiao2020xdream}, model-based control of visual neurons has been successfully pursued across species \citep{bashivan2019neuralPopulationControl,walker2019inceptionLoops}. Recently, \citetPW scaled this paradigm into a benchmark of many deep-network encoding models and uncovered three puzzles: encoding models that are nearly indistinguishable on predicting held-out natural images generate visibly different stimuli and differ several-fold in how well those stimuli modulate the neuron \textit{in vivo}; models that fail to control can still recognize the successful stimuli of other models; and the best predictor of control success is not accuracy but the spectral structure of the model's input gradient.

% We argue that none of this requires nonlinearity, depth or biology.
We argue that these phenomena arise already in linear models, from a single fact: \emph{control evaluates a model on a distribution the model generates itself}. Held-out prediction measures weight error in the metric of the data covariance $\Sigma$, which suppresses low-variance directions; accentuation moves along the fitted weight itself and therefore measures the same error in Euclidean geometry, where nothing is suppressed. For natural images, whose covariance spectrum decays over many orders of magnitude, this is the difference between not seeing an error and being dominated by it.

Our contributions are:
\textbf{(i)} a formulation of generalization, self-accentuation and peer review as evaluations of one predictor under three input distributions, with their equal-error sets (ellipsoid, sphere, hyperplane) exposing the dissociation geometrically (Sec.~\ref{sec:setup});
\textbf{(ii)} deterministic equivalents for pixel-space ridge regression showing that prediction-optimal and control-optimal penalties satisfy different spectral conditions, so cross-validation under anisotropic data and a structured teacher leaves a computable residual control error (Sec.~\ref{sec:pixel});
\textbf{(iii)} for ridge regression on a fixed linear feature map, a separation of the summary statistics that determine prediction from those that determine control, and a gauge family of feature maps with identical generalization but arbitrarily different control (Sec.~\ref{sec:feature});
\textbf{(iv)} a response-independent gradient-geometry factor $T_F$ that identifies fragile feature maps, extends to nonlinear networks as a diagnostic, and recovers model ordering in the neuronal control data (Secs.~\ref{sec:feature},~\ref{sec:nonlinear}).
All statements are proved in the appendix, where we also restate every result in derivation order (App.~\ref{sec:app-main-results}); numerical validation against Monte Carlo accompanies each section. %and natural-image regression

% \paragraph{Related work.}
% High-dimensional ridge regression under anisotropic covariance is classical \citep{dobriban2018high,hastie2022surprises}, and deterministic equivalents for its risk are standard \citep{bai2010spectral,couillet2011random}; we use this toolkit but change the evaluation distribution from the training law to a model-generated path. Optimizing inputs against a fitted model is the setting of feature visualization and accentuation \citep{olah2017feature,hamblin2024feature}, adversarial examples and performative prediction; our contribution is a solvable model in which the resulting distribution shift is computed rather than assumed. %Model-based closed-loop neuroscience \citepPW\ supplies the phenomena.
\paragraph{Related work.}
Encoding models built on deep networks now predict cortical responses so similarly that benchmarks no longer rank them \citep{yamins2014performanceOptimized,guclu2015deepGradientComplexity,cadena2019deepConvolutionalV1,schrimpf2018brainscore,conwell2024inductiveBiases}. Read one way this is representational convergence \citep{huh2024platonicRepresentationHypothesis,kapoor2026convergentLearning}; read another it is a weak test, addressed by constraining the mapping \citep{prince2024sparsePositiveAlignment,khosla2026privilegedAxes} or by seeking stimuli that split models apart \citep{golan2020controversialStimuli,feather2023modelMetamers,rajalingham2018large,geirhos2019imagenetTextureBias}. Closed-loop control is one limit of that strategy: the model writes the stimulus and the neuron grades it (\citealp{ponce2019evolvingImages,xiao2020xdream,bashivan2019neuralPopulationControl,walker2019inceptionLoops}; \citetalias{prince2026parametric}). Optimizing an input against a fitted model likewise underlies feature visualization \citep{olah2017feature,hamblin2024feature,fel2023magnitudeConstrainedOptimization} and adversarial attack \citep{nguyen2015deepNeuralFooled,goodfellow2015explainingAdversarial,madry2018towardsResistant}, where robustness has been tied to alignment \citep{guo2022adversariallyTrainedNeuralRepresentations,dapello2020simulatingV1,taori2020measuring}.
In each case, the test distribution is created by the model under test, which we make analytical.
Classic theory characterizes ridge risk under anisotropic covariance and signal--spectrum alignment \citep{dobriban2018high,hastie2022surprises,mei2022generalization,mel2021highDimensionalRegression}, as well as generalization and optimal regularization under an externally specified train--test distribution shift \citep{canatar2021outOfDistribution,tripuraneni2021covariateShift,patil2024optimalOODRidge}. We instead study a self-generated shift: the test distribution is supported on an optimization path created by the fitted predictor itself.
%  carrying theory of ridge risk under anisotropic covariance \citep{dobriban2018high,hastie2022surprises,mei2022generalization,bai2010spectral,couillet2011random} off the training law  and onto the model's own path.

\section{Prediction and control dissociate in neurons and in linear regression}
\label{sec:phenomena}

\begin{figure}[t]
    \centering
    \vspace{-16pt}
    % \includegraphics[width=\linewidth]{figures/Figure_NeuroCtrl_results.png}\\[2pt]
    % \vspace{-5pt}
    % \includegraphics[width=\linewidth]{figures/Figure_LinearToyModel-04.png}
    % \includegraphics[width=\linewidth]{figures/Figure_NeuroCtrl_results_Neuro-linear-compose.png}
\includegraphics[width=\linewidth]{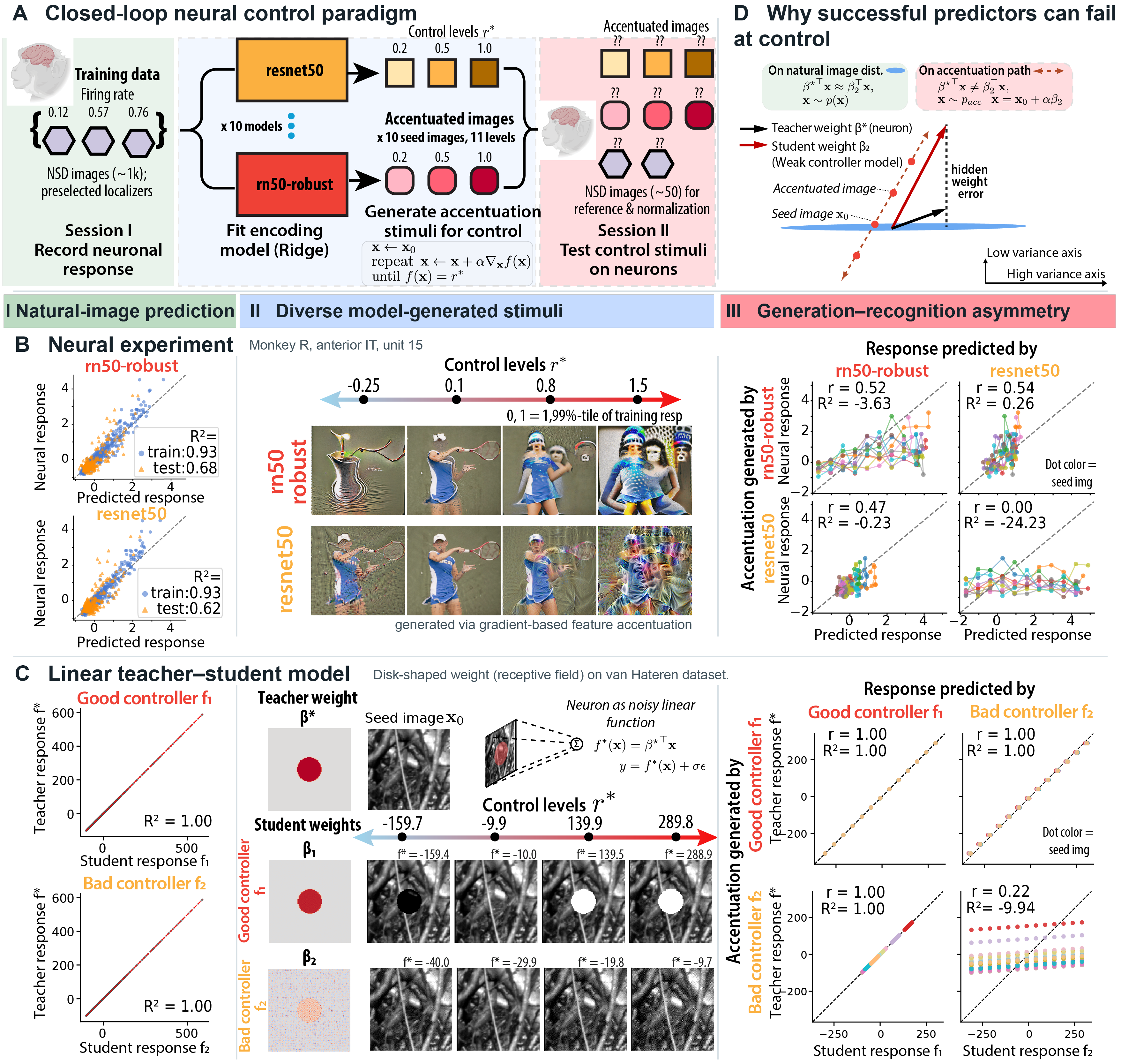}
    \vspace{-14pt}
    \caption{\textbf{The dissociation of prediction and control in neurons and in a linear teacher--student model.}
    % [Polish] Previous caption body:
    % \textbf{A}.~Closed-loop experiment paradigm of \citetPW. Encoding models are fit to responses to natural images, generate accentuated images for graded target responses, and are tested in a second session.
    % \textbf{B}.
    % \textbf{I}.~Two models predict held-out natural-image responses equally well.
    % \textbf{II}.~Their accentuations from the same seed differ visibly.
    % \textbf{III}.~When each model is evaluated on the other's images (\textit{peer review}), the weak controller (RN50) tracks neuronal responses on the strong controller's (RN50-robust) images but its own images barely modulate the neuron. % Only RN50-robust modulates the neuron.
    % \textbf{C}.~Two linear students of a linear teacher (a disk-shaped weight on van~Hateren images), weight differing along low-variance image directions, reproduce I--III qualitatively.
    % \textbf{D}.~Prediction on natural data hides weight error in low-variance dimensions; the accentuation path exposes the hidden Euclidean difference.
    \textbf{A}.~Closed-loop paradigm of \citetPW: encoding models are fit to responses to natural images, generate accentuated images for graded control levels $r^*$, and are tested in a second session.
    \textbf{B}.~Neural experimental result (one anterior-IT site, two models).
    \textbf{I}.~Both models predict held-out natural-image responses similarly well.
    \textbf{II}.~Their accentuations from the same seed differ visibly.
    \textbf{III}.~Peer review: the weak controller (resnet50) tracks neuronal responses to the strong controller's (rn50-robust) images, but its own images barely modulate the neuron.
    \textbf{C}.~Linear teacher--student model (disk-shaped teacher weight on van~Hateren images): two students whose weights differ along low-variance image directions reproduce I--III.
    \textbf{D}.~Schematic of the bad controller in \textbf{C}: natural-image prediction hides weight error along low-variance dimensions; the accentuation path exposes it.
    Methods: Apps.~\ref{sec:app-methods-neural-data},~\ref{sec:app-methods-toy}.}
    %Details: App.~\ref{sec:app-methods-neural-data} (neurons), App.~\ref{sec:app-methods-toy} (linear model).}
    \label{fig:phenomena}
    \vspace{-17pt}
\end{figure}

\citetPW   used the following closed-loop paradigm (Fig.~\ref{fig:phenomena}\textbf{A,\ B}): responses of visual cortical sites (V3/V4--IT, 25 sites in 5 macaques) to $\sim$1000 naturalistic images were recorded; for each site, ten encoding models were fit by ridge regression on the top 750 PCs of features from ten deep network backbones, with penalty and layer chosen by cross-validation per site; using \emph{feature accentuation} \citep{hamblin2024feature}, each model synthesized, by a variant of gradient ascent, images that drive its own prediction to eleven target levels from ten seed images (Fig.~\ref{fig:phenomena}\textbf{A}); and the images were presented to the same sites in the \textit{control session}. The control is successful if the proposed images evoke neural activations as predicted (data and models: Apps.~\ref{sec:app-methods-neural-data},~\ref{sec:app-methods-models}). Three observations motivate this paper.

\paragraph{Similar prediction, divergent control.}
The trained models were tightly matched on held-out natural images (Fig.~\ref{fig:phenomena}\textbf{B.I}), yet the slope and correlation between predicted and measured responses to their own accentuated images varied widely across models, with far larger spread than on natural images. Many models reached their target \emph{predicted} response by adding texture and high-spatial-frequency structure that left the neuron largely unmoved (Fig.~\ref{fig:phenomena}\textbf{B.II}).

\paragraph{Recognition without generation.}
Presenting model A's images to model B (``peer review'', Fig.~\ref{fig:phenomena}\textbf{B.III}) shows an asymmetry: a model whose own images fail to modulate the neuron still predicts the neuronal responses to a successful model's images with good correlation and better $R^2$ than the generator itself. Models can recognize good control stimuli that they cannot produce.

\paragraph{Control tracks input-gradient structure.}
Across the 250 site--model pairs, control success is predicted by the spectral profile of the model's input gradient $\nabla_\x f$: models whose gradients concentrate power at low spatial frequencies, like natural images, control better. The two adversarially trained models are the strongest controllers, but the association persists without them \citepPW. Recent work shows consistent evidence in perception: robustified networks steer human category percepts with small perturbations where standard networks cannot \citep{gaziv2023strongPreciseModulation}.

These phenomena are puzzling at first glance, but linear models on natural images reproduce all three observations (Fig.~\ref{fig:phenomena}\textbf{C}). We construct the bad controller to deviate from the teacher along the lowest-variance, high-spatial-frequency directions of the image covariance (Fig.~\ref{fig:phenomena}\textbf{D}), the good controller to deviate mildly along mid-band PCs; then matched prediction, diverse accentuations, unequal control and good peer review all follow. Dissecting this idealized setup, the rest of the paper explains why \textit{finite-sample} regression on \textit{noisy responses} produces such errors, why \textit{cross-validation does not remove them}, and how \textit{feature maps} can amplify the dissociation.

% These phenomena are puzzling at first glance, though we show, linear models on natural images can reproduce all three observations (\red{
% bottom, Fig.~\ref{fig:phenomena}}).
% We constructed the bad controller to have weight error along low-variance directions of the image covariance (high spatial frequency), while the good controller has weight error more along the high eigenspace. Then matched prediction on natural data; diverse generated images; unequal control outcomes and relatively good peer reviews all emerge from it.
% This shows the same symptom can emerge without deep network, nonlinearity or neurons.
% Dissecting this idealistic set up, the remainder of the paper explains why \textit{finite-sample} regression on \textit{noisy responses} produces this failure, why \textit{cross-validation does not eliminate it}, and how \textit{feature maps} introduce additional degrees of freedom that can greatly amplify the prediction--control dissociation.

\vspace{-8pt}
\section{Three evaluations, three geometries of one predictor}
\label{sec:setup}
\begin{wrapfigure}[25]{r}{0.5\linewidth}
    \vspace{-8pt}
    \centering
    \vspace{-5pt}
    \includegraphics[width=\linewidth]{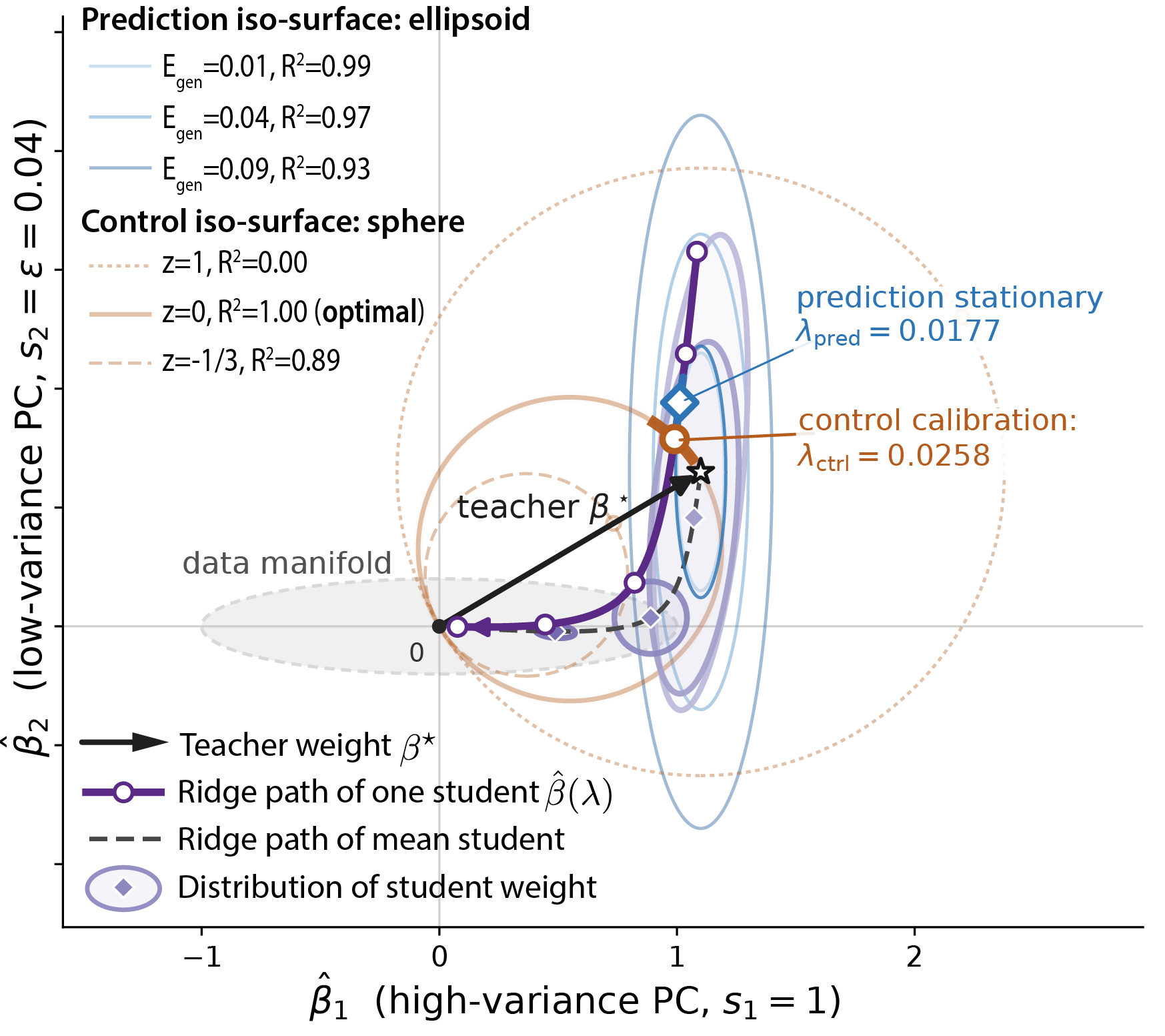}
    \vspace{-20pt}
    \caption{\textbf{Equal-error sets and the ridge path.} Plane of a high- and a low-variance PC. Prediction levels are ellipsoids around $\bstar$ (blue), control levels are spheres with diameter joining $0$ and $(1+z)\bstar$ (orange). The fitted weight traverses this plane as a function of $\lambda$ (purple), scattering around the mean path (dashed black). The prediction-optimal penalty is the tangency of the path with an ellipsoid; perfect control is its crossing with the $z=0$ sphere. Exact construction: App.~\ref{sec:app-ext-geometry}.}
    \label{fig:geometry}
\end{wrapfigure}
\paragraph{Teacher and student.}
We idealize a visual neuron as a noisy linear teacher, our encoding model as a linear student, and natural image inputs as $\x\in\R^d,\x\sim\mathcal N(0,\Sigma)$, a centered Gaussian distribution with structured covariance $\Sigma=\sum_ks_k\uvec_k\uvec_k^\top$.
A linear teacher with weight $\bstar=\sum_kb_k\uvec_k$ produces noisy responses $y=\x^\top\bstar+\sigma\epsilon$, $\epsilon\sim\mathcal{N}(0,1)$, and $S:={\bstar}^\top\Sigma\bstar$ is the noiseless natural response variance.
The student is $f(\x)=\x^\top\bhat$, fitted from $n$ pairs $(X,\mathbf y)$; for linear feature-space students (Sec.~\ref{sec:feature}) $\bhat$ is the effective pixel weight $F^\top\hat w$, which is also the gradient $\nabla_\x f$.

\paragraph{Three distributions.}
Generalization evaluates $f$ on fresh natural inputs, $\x\sim\mathcal N(0,\Sigma)$. Accentuation evaluates $f$ on inputs it generates itself: gradient ascent from a seed $\x_0$ moves along $\nabla_\x f=\bhat$, so the idealized path is $\x=\x_0+\alpha\bhat$ with $\alpha$ set by the target level\footnote{In practice, accentuation can alter the optimization path via reparametrization, preconditioning and augmentation \citep{hamblin2024feature,fel2023magnitudeConstrainedOptimization}, or through image priors and regularization \citep{bashivan2019neuralPopulationControl}. These could be incorporated into our framework: for example, with a preconditioner $P$ and an image penalty $R(\x)$, the ascent direction in the linear model becomes $P[\bhat-\lambda\nabla_\x R(\x)]$.}. %In the main text,
We study $\x_0=0$ with a variance-matched target range, $\Var[\alpha]({\bhat}^\top\bhat)^2=S$, so the student's \emph{prediction} has natural dynamic range along its path. Peer review evaluates $f$ on the path $\x_0+\alpha\bprime$ generated by another student $\bprime$. Writing $\Delta=\bhat-\bstar$ and applying the standard formulas for MSE, $R^2$ and the true-on-predicted slope to each distribution (Lem.~\ref{lem:mr-metrics}) gives Table~\ref{tab:evaluation-metrics}.
% [Layout] footnote moved to the introduction (it collided with the Figure 2 wrapfigure):
% \footnotetext{In practice, accentuation for DNN adds gradient preconditioning and augmentation \citep{hamblin2024feature,fel2023magnitudeConstrainedOptimization}, and some add image priors \citep{bashivan2019neuralPopulationControl}.} %App.~\ref{sec:app-evaluation-distributions} treats nonzero and multiple seeds.}

\begin{table}[t]
\vspace{-14pt}
\centering\footnotesize\setlength{\tabcolsep}{3.5pt}
\caption{\textbf{Evaluation metrics on three distributions, and their geometries.} $\Delta:=\bhat-\bstar$; on the student's own path the true and predicted gains are $N:={\bhat}^\top\bstar$, $D:={\bhat}^\top\bhat$, and on a peer's path $N_{peer}:={\bstar}^\top\bprime$, $D_{peer}:={\bhat}^\top\bprime$; $z:=D/N-1$ in each row. Last column: level sets of each row's metrics in the space of student weights $\bhat$ (Prop.~\ref{prop:mr-iso-geometry}).}
\label{tab:evaluation-metrics}
\resizebox{\ifdim\width>\linewidth\linewidth\else\width\fi}{!}{%
\begin{tabular}{@{}llcccl@{}}
\toprule
Evaluation & Covariance & MSE $E$ & $R^2$ & Slope & Equal-error set \\
\midrule
Generalization & $\Sigma$ & $\Delta^\top\Sigma\Delta$ & $1-\Delta^\top\Sigma\Delta/S$ & ${\bhat}^\top\Sigma\bstar/{\bhat}^\top\Sigma\bhat$ & ellipsoid \\
Accentuation & $\Var[\alpha]\,\bhat{\bhat}^\top$ & $S\,(1-N/D)^2$ & $1-(D/N-1)^2$ & $N/D$ & sphere \\
Peer review & $\Var[\alpha']\,\bprime{\bprime}^\top$ & $S\,(D_{peer}-N_{peer})^2/\|\bprime\|^4$ & $1-(D_{peer}/N_{peer}-1)^2$ & $N_{peer}/D_{peer}$ & hyperplane \\
\bottomrule
\end{tabular}}
% \caption{One fitted weight, three evaluation distributions, three geometries. $\Delta:=\bhat-\bstar$; on the student's own path the true and predicted gains are $N:={\bhat}^\top\bstar$, $D:={\bhat}^\top\bhat$, and on a peer's path $N_{peer}:={\bstar}^\top\bprime$, $D_{peer}:={\bhat}^\top\bprime$; $z:=D/N-1$ in each row. The last column is the level set of each row's metrics in the space of student weights $\bhat$: an ellipsoid about $\bstar$, a sphere on the diameter $[0,(1+z)\bstar]$, a hyperplane normal to $\bprime$ (Prop.~\ref{prop:mr-iso-geometry}). Pearson correlation is degenerate on a noiseless rank-one path and is omitted.}
\vspace{-10pt}
\end{table}

\paragraph{Prediction is covariance-weighted, control is not.}
Generalization error is $E_{gen}=\Delta^\top\Sigma\Delta$: the error in weight $\Delta$ along $\uvec_k$ costs $s_k$ times its squared length, so errors in low-variance directions can be nearly invisible. % [Polish] N, D introduced first through the slope; z introduced afterwards as the deviation from calibration.
% Previous version:
% For accentuation, weight error is evaluated on a single path $\bhat$, and every metric is a function of the scalar $z$, or equivalently the ratio between quadratic forms $D/N$,
% \begin{equation}\small
% z_{acc}:=\frac DN-1=\frac{{\bhat}^\top(\bhat-\bstar)}{{\bhat}^\top\bstar},
% \qquad
% \frac{E_{acc}}{S}=\Big(\frac{z}{1+z}\Big)^2,\quad R^2_{acc}=1-z^2,\quad \mathrm{slope}_{acc}=\frac{1}{1+z},
% \end{equation}
Accentuation instead probes the weight along a single direction: at the point $\x=\alpha\bhat$ of its own path, the student predicts $\alpha\,{\bhat}^\top\bhat$ while the noiseless teacher responds with $\alpha\,{\bhat}^\top\bstar$, so the slope of true on predicted response is a ratio of two inner products,
\begin{equation}\small
\mathrm{slope}_{acc}
=\frac{\textcolor{predgreen}{N}}{\textcolor{fitpurple}{D}},
\qquad
\begin{array}{@{}l@{\quad}l@{}}
\textcolor{predgreen}{N:={\bhat}^\top\bstar} & \textcolor{predgreen}{\text{true gain}}\\[2pt]
\textcolor{fitpurple}{D:={\bhat}^\top\bhat} & \textcolor{fitpurple}{\text{predicted gain}}
\end{array}
\label{eq:acc_metric_ND_depen}
\end{equation}
The alignment \textcolor{predgreen}{$N$} is the gain the neuron actually delivers along the path, and the squared norm \textcolor{fitpurple}{$D$} is the gain the model claims. For $N>0$, $D<N$ means under-prediction ($\mathrm{slope}_{acc}>1$), $D=N$ perfect calibration, and $D>N$ over-prediction ($\mathrm{slope}_{acc}<1$). The relative overshoot of the predicted gain, $z_{acc}:=D/N-1$, measures the deviation from calibration; the other metrics are solely determined by $z$, $E_{acc}/S=(z/(1+z))^2$ and $R^2_{acc}=1-z^2$, so that $R^2_{acc}$ turns negative once $D>2N$, e.g. when the model's accentuated images leave the neuron largely unmoved.

\paragraph{Weight-space iso-error geometry.}
The three evaluation distributions induce diverse iso-error geometries in the space of student weights (Table~\ref{tab:evaluation-metrics}; Prop.~\ref{prop:mr-iso-geometry}; Fig.~\ref{fig:geometry}).
\textbf{Prediction: ellipsoids.} The equal-$E_{gen}$ sets are ellipsoids centered on $\bstar$ with semi-axis $\sqrt{E_{gen}/s_k}$ along $\uvec_k$, hence elongated along low-variance axes, where large weight errors are cheap.
\textbf{Control: spheres.} The equal-$z_{acc}$ sets are Euclidean spheres whose diameter joins $0$ and $(1+z)\bstar$; the diameter encodes the error directly, and zero-error students live on the sphere through $\bstar$ at $z=0$, not only at $\bstar$ itself.
\textbf{Peer review: hyperplanes.} The equal-$z_{peer}$ sets are hyperplanes normal to the generator $\bprime$, so a peer reviewer is judged only on its component along the peer's path.
A student can sit deep inside a small prediction ellipsoid, lie on a huge control sphere, and still lie on the zero-error hyperplane of a good generator: this is exactly the configuration of Fig.~\ref{fig:phenomena}\textbf{C,\ D}, and it can be made arbitrarily extreme by adding weight along a direction with $s_k\to0$ (Ex.~\ref{ex:mr-dissociation}).

The remaining question is therefore not whether the dissociation is possible but when \emph{learning} produces it. We study three ingredients: finite-sample regression on noisy responses, the choice of regularization, and the feature map through which the gradient reaches the pixels. % We take them in turn.

\vspace{-10pt}
\section{Pixel-space ridge: noise, spectrum and regularization}
\label{sec:pixel}

Ridge regression in pixel space, $\bhat=\arg\min_\beta\frac1n\|X\beta-\mathbf y\|^2+\lambda\|\beta\|^2$, yields
\begin{equation}
\bhat=\underbrace{(\hat\Sigma+\lambda I)^{-1}\hat\Sigma\bstar}_{\text{mean: signal shrinkage}}
+\underbrace{\sigma(\hat\Sigma+\lambda I)^{-1}\tfrac1nX^\top\eta}_{\text{noise}},
\qquad \hat\Sigma=X^\top X/n,
\quad
\mathbf y=X\bstar+\sigma \eta
\label{eq:ridge}
\end{equation}
% Since ridge penalizes weight in low-variance directions, one might expect it to remove these control-vulnerable weight components. We ask whether such risk survives the regularization, even with cross-validated penalty.
Since ridge penalizes weight in low-variance directions, one might expect it to remove these control-vulnerable components. We ask whether such control risk survives a cross-validated penalty.

\paragraph{The ridge path through the two landscapes.}
The question has a geometric answer (Fig.~\ref{fig:geometry}). For a given training set, varying $\lambda$ in Eq.~\ref{eq:ridge} traces a path $\bhat(\lambda)$ in weight space from the least-squares or minimum-norm solution at $\lambda\to0$ to the origin at $\lambda\to\infty$. Response noise and the random design scatter the fitted weight in a cloud around its mean. Ideally, cross-validation selects the point where the path is tangent to the smallest reachable prediction ellipsoid, whereas minimal control error asks where the path crosses the $z=0$ sphere $D=N$. In general these two points do not coincide. The analysis below makes this geometric picture quantitative.
%\red{the two coincide only if the noise cloud has not pushed the path off the sphere in the directions the ellipsoid does not see. The deterministic equivalents below compute where the center of this cloud sits, how much Euclidean spread it carries, and hence the distance between the two points.}, and the cloud is elongated along the low-variance directions of $\Sigma$, because those are the directions the data constrain least

\paragraph{Toolkit.}
We use deterministic equivalents (DEs) in the proportional limit $d/n\to\gamma$ \citep{dobriban2018high,hastie2022surprises}. They replace functions of the empirical covariance $\hat\Sigma$ by deterministic functions of the population covariance $\Sigma$, e.g. $\hat\Sigma(\hat\Sigma+\lambda I)^{-1}\asymp\Sigma(\Sigma+\kappa I)^{-1}$, where the finite-sample randomness is absorbed into an effective penalty $\kappa(\lambda)\ge\lambda$, the unique positive root of $\kappa-\lambda=\frac{\kappa}{n}\operatorname{Tr}[\Sigma(\Sigma+\kappa I)^{-1}]$, one-to-one in $\lambda$ (App.~\ref{sec:app-de-toolkit}).
%Applied to Eq.~\ref{eq:ridge}, the DE says that the signal term concentrates around a \emph{mean fitted weight}, i.e. the teacher $\bstar$ shrunk mode by mode,
Applied to the ridge fit in Eq.~\ref{eq:ridge}, one finds that the mean fitted weight $\E_{X,\eta}[\bhat]$ is equivalent to the teacher $\bstar$ shrunken mode by mode,
\begin{equation}
\bar\beta_\kappa:=\Sigma(\Sigma+\kappa I)^{-1}\bstar=\sum_k\frac{s_k}{s_k+\kappa}\,b_k\uvec_k ,
\label{eq:pixel-mean-weight}
\end{equation}
Finite sampling of the training inputs and response noise cause the
fitted weight to fluctuate across training sets. These fluctuations
increase the expected squared norm of weights by the \emph{norm inflation} %above the squared norm of the mean
$V := \operatorname{Tr}[\operatorname{Cov}(\bhat)]$, so that
$\E[D] = \|\E[\bhat]\|^2 + V$. As we will show, this inflation drives accentuation error. 
% where the expectation is over the training design and response noise. 
% % while the noise term has zero mean but carries Euclidean energy,
% The fluctuation of fitted weights due to limited data and noise induce the \emph{norm inflation} 
% $V := \operatorname{Tr}\!\big[\operatorname{Cov}(\bhat)\big]$ to the expected weight norm $\E[D] = \|\E[\bhat]\|^2 + V$
% = \E\|\bhat\|^2 - \|\E[\bhat]\|^2 \ge 0$
% $V:=\E\|\bhat\|^2-\|\bar\beta\|^2\ge0$
The mean weight $\bar\beta$ and inflation $V$ also organize the feature-space case and the nonlinear diagnostic (Secs.~\ref{sec:feature},~\ref{sec:nonlinear}). Results use the teacher-weighted and unweighted spectral sums
\begin{equation}\small
B_{p,q}(\kappa)=\sum_k\frac{s_k^p}{(s_k+\kappa)^q}b_k^2,\qquad
\mathrm{df}_{p,q}(\kappa)=\sum_k\frac{s_k^p}{(s_k+\kappa)^q},\qquad \mathrm{df}_2:=\mathrm{df}_{2,2},
\end{equation}
so that, for instance, $\bstar^\top\bar\beta_\kappa=B_{1,1}$ and $\|\bar\beta_\kappa\|^2=B_{2,2}$.
For the ratio $N/D$ we use the leading approximation $\mu_N/\mu_D$ from the DEs of $N$ and $D$; second-order and distributional refinements matter only where the leading calibration error is already small (App.~\ref{sec:app-ratio-corrections}).

\begin{figure}[t]
    \centering
    \vspace{-19pt}
    \includegraphics[width=\linewidth]{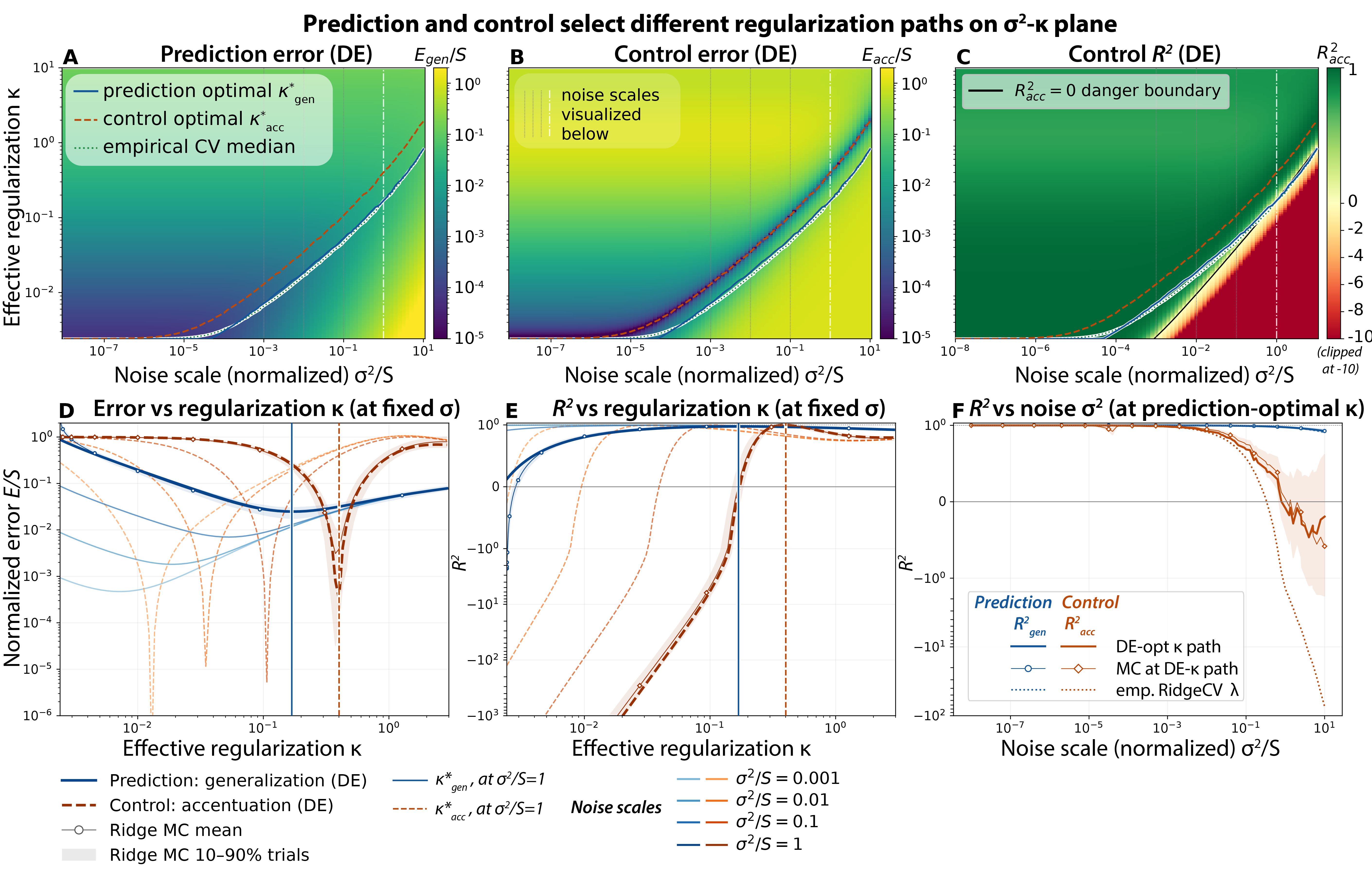}
    \vspace{-15pt}
    \caption{\textbf{Pixel-space ridge separates prediction- and control-optimal regularization on natural images.}
    Disk teacher on van~Hateren images ($d=10^4$, $n=10^3$).
    % \textbf{A--C}~The landscapes of prediction error $E_{gen}$, accentuation error $E_{acc}$, and accentuation $R^2$ over normalized noise scale $\sigma^2/S$ and effective regularization $\kappa$, calculated by DE (Eq.\ref{eq:pixel-de}). The prediction-optimal and median empirical RidgeCV paths track each other but differ from the control-optimal path; the black contour marks $R^2_{acc}=0$.
    % This picture is validated by the numerical MC estimated landscapes in \red{Fig.~\ref{fig:supp-pixel-de-mc}}.
    \textbf{A--C}.~DE landscapes (Eq.~\ref{eq:pixel-de}) of $E_{gen}$, $E_{acc}$ and $R^2_{acc}$ over noise $\sigma^2/S$ and effective penalty $\kappa$ (Monte Carlo: Fig.~\ref{fig:supp-pixel-de-mc}). The prediction-optimal and median empirical RidgeCV paths track each other but not the control-optimal path; black contour: $R^2_{acc}=0$.
    \textbf{D,\ E}.~Slices at four noise levels expose displaced prediction and control valleys (or peaks for $R^2$); markers and bands show the mean and 10--90\% range over 100 natural-image trials at the highlighted noise $\sigma^2/S=1$.
    \textbf{F}.~Along the prediction-optimal path, $R^2_{gen}$ remains high while $R^2_{acc}$ becomes strongly negative; empirical RidgeCV exhibits the same dissociation. Methods: Apps.~\ref{sec:app-vanhateren-landscape-methods},~\ref{sec:app-ext-pixel}.}
    \vspace{-15pt}
    \label{fig:pixel}
\end{figure}

\begin{prop}[Pixel ridge: prediction and control; proofs: App.~\ref{sec:app-pixel-ridge}]\label{prop:pixel-de}
With $\kappa$, $B$ and $\mathrm{df}$ built from $\Sigma$,
\begin{equation}
\begin{aligned}
E_{gen}&\asymp E_{gen,DE}=\frac{n(\kappa^2B_{1,2}+\sigma^2)}{n-\mathrm{df}_2}-\sigma^2,\qquad
N\asymp \mu_N=\bstar^\top\bar\beta_\kappa=B_{1,1},\\
D&\asymp \mu_D=\|\bar\beta_\kappa\|^2+V_{\rm pix}(\kappa),
\qquad
V_{\rm pix}(\kappa)=\frac{\mathrm{df}_{1,2}(\kappa)}{n}\big(E_{gen,DE}+\sigma^2\big).
\end{aligned}
\label{eq:pixel-de}
\end{equation}
\end{prop}
$E_{gen}$ recovers the classical in-distribution generalization error \citep{dobriban2018high,hastie2022surprises}. The two control statistics $N,D$ have a plain meaning. $N$ is the alignment of the teacher with the mean fitted weight, and the first term of $D$ is the squared norm of the mean weight $\bar\beta_\kappa$; both are set by the teacher and the shrinkage alone, and since each factor $s_k/(s_k+\kappa)$ lies in $[0,1]$ they are ordered $\|\bstar\|^2\ge B_{1,1}\ge B_{2,2}$ (Eq.~\ref{eq:app-spectral-inequalities}), so the mean weight \emph{under}-predicts on its own path ($D<N$, $\mathrm{slope}_{acc}>1$). The second term of $D$ is the key issue. $V_{\rm pix}$ summarizes how limited data $n$, response noise $\sigma^2$ and prediction error $E_{gen}$ jointly inflate the student norm, amplified by the spectral susceptibility $\mathrm{df}_{1,2}=\sum_ks_k/(s_k+\kappa)^2$, which counts the number of modes near the regularization threshold $\kappa$.
Inflation enlarges $D$ without changing $N$, so the student can \emph{over}-predict: $\mathrm{slope}_{acc}=N/D$ drops below one, and $z=D/N-1$ can grow until $R^2_{acc}=1-z^2$ turns negative.
Note, $V$ is not necessarily bad for control: at the $\kappa$ where $B_{1,1}=B_{2,2}+V_{\rm pix}$, i.e. the inflation replenishes the norm lost to shrinkage, $\mu_N=\mu_D$ and control is perfect at leading order (the valley in Fig.~\ref{fig:pixel}\textbf{B}).
This is generally not where cross-validation lands, as the next proposition shows.
%that, for a natural-image spectrum, accumulates over thousands of weakly constrained high-frequency modes

\begin{prop}[Prediction-optimal and control-optimal penalties differ; proofs: App.~\ref{sec:app-optimal-regularization}]\label{prop:pixel-tuning}
Among admissible values of $\kappa$, let $\kappa_{gen}^{\star}$ be an
interior differentiable minimizer of $E_{gen,DE}$, and let
$\kappa_{acc}^{\star}$ be a zero of the leading control error,
equivalently satisfying $\mu_D=\mu_N$. They satisfy
\begin{align}\small
E_{gen,DE}+\sigma^2
&=n\kappa\frac{B_{2,3}}{\mathrm{df}_{2,3}},
&&(\kappa=\kappa_{gen}^{\star};\ \text{prediction stationarity}),
\label{eq:gen_optim_reg_cond}\\
E_{gen,DE}+\sigma^2
&=n\kappa\frac{B_{1,2}}{\mathrm{df}_{1,2}},
&&(\kappa=\kappa_{acc}^{\star};\ \text{zero leading control error}).
\label{eq:acc_optim_reg_cond1}
\end{align}
% An interior minimizer of $E_{gen,DE}$ and a zero of the leading control error satisfy, respectively,
% \begin{equation}
% E_{gen,DE}+\sigma^2=n\kappa\frac{B_{2,3}}{\mathrm{df}_{2,3}}
% \quad\text{(prediction)},\qquad
% E_{gen,DE}+\sigma^2=n\kappa\frac{B_{1,2}}{\mathrm{df}_{1,2}}
% \quad\text{(control)},
% \label{eq:acc_optim_reg_cond1}
% \end{equation}
Further, at the prediction optimum $\kappa_{gen}^{\star}$ the control error is
\begin{equation}\small
z^{(0)}_{acc,CV}=\frac{\kappa\,\mathrm{df}_{1,2}}{B_{1,1}}
\left(\frac{B_{2,3}}{\mathrm{df}_{2,3}}-\frac{B_{1,2}}{\mathrm{df}_{1,2}}\right)_{\kappa=\kappa^\star_{gen}} .
\label{eq:pixel-zacc-cv}
\end{equation}
\end{prop}
Geometrically, along the ridge path (Fig.~\ref{fig:geometry}), $\kappa_{gen}^{\star}$ lands at the tangency with the prediction ellipsoid and $\kappa_{acc}^{\star}$ at its crossing of the control sphere.
Both conditions equate the noisy prediction risk to $n\kappa$ times a spectral-band average of the teacher's per-mode power $b_k^2$, but the two bands sit at different places (Fig.~\ref{fig:app-tuning-kernels}). The control kernel $s_k/(s_k+\kappa)^2$ is a bump centered at $s_k=\kappa$, symmetric on a log axis; the prediction kernel $s_k^2/(s_k+\kappa)^3$ is the same bump multiplied by the shrinkage factor $s_k/(s_k+\kappa)$, which shifts it up to $s_k\approx2\kappa$ and suppresses its low-variance side.
% \red{Each kernel is a $\kappa$-sensitivity: the control condition asks which modes' shrinkage $s_k/(s_k+\kappa)$ changes as $\kappa$ moves, since that sets the mean weight $\bar\beta_\kappa$ and $N$, whereas prediction stationarity asks which modes' \emph{squared} shrinkage changes, since that sets $E_{gen}$.}
Consequently $z^{(0)}_{acc,CV}$ compares the teacher power around $2\kappa$ with that around $\kappa$.
It vanishes for isotropic data, or for a teacher whose per-mode power $b_k^2$ is constant across modes. % (\todo{Rem.~\ref{rem:app-tuning-remarks}}).
For \textit{an anisotropic spectrum and a structured teacher} the averages differ, and their difference is the control error left at the cross-validated penalty. For a teacher aligned with high-variance image modes, i.e. the power $b_k^2$ decreases for low-variance modes, $z^{(0)}_{acc,CV}>0$ and the cross-validated student over-predicts ($\mathrm{slope}_{acc}<1$). %For \textit{an anisotropic spectrum and a structured teacher} the two averages differ generally, and their difference is the control error left at the cross-validated penalty. Notably, when $b_k^2$ decreases toward the low-variance tail, as for a teacher aligned with the high variance image modes, $z^{(0)}_{acc,CV}>0$ is positive, and the cross-validated student over-predicts ($\mathrm{slope}_{acc}=1/(1+z)<1$).

% ; and it is negative in the opposite case.
 %teacher-weighted spectral average $B_{,}$, but they average with different powers of $s_k/(s_k+\kappa)$.
% Eq.~\ref{eq:pixel-zacc-cv} is the distance along the path between its tangency with the prediction ellipsoid and its crossing of the control sphere.
%The gap is multiplied by $\kappa\,\mathrm{df}_{1,2}$, i.e. by the number of modes near the regularization edge.

Over the noise--regularization plane for natural images (Fig.~\ref{fig:pixel}\textbf{A--C}), the DE results track Monte Carlo except at very low noise or regularization (Fig.~\ref{fig:supp-pixel-de-mc}). Prediction error forms a broad valley around \(\kappa_{gen}^{\star}\); the leading-order control error drops to zero at \(\kappa_{acc}^{\star}\), producing a sharp cusp on the log-error scale (Fig.~\ref{fig:pixel}\textbf{D,\ E}). %Prediction- and control-optimal penalties form two distinct valleys, the $E_{acc}$ valley a sharp cusp. 
At low noise, $\kappa^\star_{gen}$ is also benign to control; as noise grows it approaches and crosses the $R^2_{acc}=0$ cliff, and control fails catastrophically (Fig.~\ref{fig:pixel}\textbf{F}). % tightened
% We visualize the landscape of prediction and control error over the noise-regularization plane ($\sigma^2,\kappa$), for regression on natural images (Fig.~\ref{fig:pixel}A-C).
% Our DE formula generally well tracks the Monte Carlo estimate of the error (Fig.~\ref{fig:supp-pixel-de-mc}), where deviation from leading DE occurs only at very low noise or low regularization cases.
% The prediction-optimal and control-optimal penalties form two distinct valleys, where the $E_{acc}$ valley is a cusp and much sharper than $E_{gen}$.
% At lower noise, prediction-optimal $\kappa^\star_{\rm gen}$ is also benign to control; however, at higher noise, $\kappa^\star_{\rm gen}$ gradually approaches and crosses the cliff of $R^2_{acc}=0$ , and control error fails catastrophically.

% Figure~\ref{fig:pixel} confirms the picture on real natural-image regression. The DE surfaces track Monte Carlo over eight decades of noise; the prediction-optimal and control-calibrated penalties form two distinct ridges; and along the cross-validated path the student remains an excellent predictor while its accentuation $R^2$ becomes negative at moderate noise.

% \red{In Fig.~\ref{fig:geometry}, Eq.~\ref{eq:pixel-zacc-cv} is the distance along the path between its tangency with the prediction ellipsoid and its crossing of the control sphere.}
This answers the question in the title for pixel regression: \emph{control is bad, despite prediction-optimal regularization, when the response is noisy, the spectrum is anisotropic, and many modes sit near $\kappa$}, which is exactly the regime of noisy neurons and natural images.

\paragraph{Peer review: recognition without generation.}
Peer review evaluates $\bhat$ on the path of a peer $\bprime$, so the roles of $N$ and $D$ are played by the true and predicted gains along the peer's path, $N_{peer}={\bstar}^\top\bprime$ and $D_{peer}={\bhat}^\top\bprime$ of Table~\ref{tab:evaluation-metrics}. Take the peer to be a ridge fit at the same $\kappa$ on independent data. Both fits then concentrate around the same mean weight $\bar\beta_\kappa$ while their noise parts are uncorrelated, so the norm inflation drops out of the cross product: $D_{peer}\asymp\|\bar\beta_\kappa\|^2=B_{2,2}$ and $N_{peer}\asymp\bstar^\top\bar\beta_\kappa=B_{1,1}$ (Prop.~\ref{prop:mr-peer}). The peer slope and score are therefore
\begin{equation}
\mathrm{slope}_{peer}=\frac{N_{peer}}{D_{peer}}\asymp\frac{B_{1,1}}{B_{2,2}}\in[1,\infty),
\qquad
R^{2,(0)}_{peer}=1-\Big(1-\frac{B_{2,2}}{B_{1,1}}\Big)^2\in(0,1],
\label{eq:peer-de}
\end{equation}
using $B_{1,1}\ge B_{2,2}$ (Eq.~\ref{eq:app-spectral-inequalities}). Note, at leading order, the peer slope is never below one, i.e. the \textit{student under-predicts the teacher on its peer's path}, and the peer $R^2$ is non-negative and degrades gracefully with noise through the selected $\kappa$. In contrast, on the self-generated path the norm inflation $V_{\rm pix}$ of Eq.~\ref{eq:pixel-de} adds to $D$ but not to $N$,
%in terms of $z=D/N-1$, $z_{acc}\asymp z_{peer}+V_{\rm pix}/B_{1,1}$ with $z_{peer}=B_{2,2}/B_{1,1}-1\le0$,
so the student over-predicts the teacher ($\mathrm{slope}_{acc}=N/D<1$), and $z_{acc}$ can grow without bound, driving $R^2_{acc}$ negative.
The sign differences in neural data are consistent with this leading-order picture: in \citetPW, peer-review scores between pairs of models have $R^2=0.04,[-0.06,0.10]$, $\mathrm{slope}=1.35,[1.14,1.59]$ (median, [IQR], $n=90$), whereas self-evaluation scores have $R^2=-4.17,[-4.59,-3.51]$, $\mathrm{slope}=0.38,[0.33,0.42]$ ($n=10$; {Figs.~\ref{fig:supp-neural-peer-matrix},~\ref{fig:supp-neural-self-vs-peer}}, analysis in App.~\ref{sec:app-methods-peer}). % stats test between the two \todo
Note that in this simplified pixel-space peer review, the slope and $R^2$ are symmetric between models ($A\leftarrow B$ or $B\leftarrow A$). In practice the students are fitted to the same recordings through different feature maps; the review score then becomes asymmetric, and the evaluator can recognize its own noise in the generator's path only to the extent that the two maps route noise into the same pixel directions (Sec.~\ref{sec:feature}; App.~\ref{sec:app-peer-shared}).
% Peer review measures only the shared shrinkage bias: at leading order it is never negative, degrades gracefully with noise, and is symmetric between the two fits. Self-evaluation instead carries the estimator's own Euclidean noise energy through Eq.~\ref{eq:pixel-de}, so $z_{acc}$ grows without bound with $\sigma^2/n$ and $R^2_{acc}$ becomes arbitrarily negative. A student can therefore track a peer's path while failing on its own, which is the linear form of Fig.~\ref{fig:phenomena}C.
% The asymmetry between a strong and a weak generator in the data arises when the two differ in their feature maps (Sec.~\ref{sec:feature}); %and measured responses along a barely modulated path add trial noise that no evaluator can explain, which is why even the peer scores of a weak generator's images are poor.

\begin{figure}[tp]
    \centering
    \vspace{-19pt}
    \includegraphics[width=\linewidth]{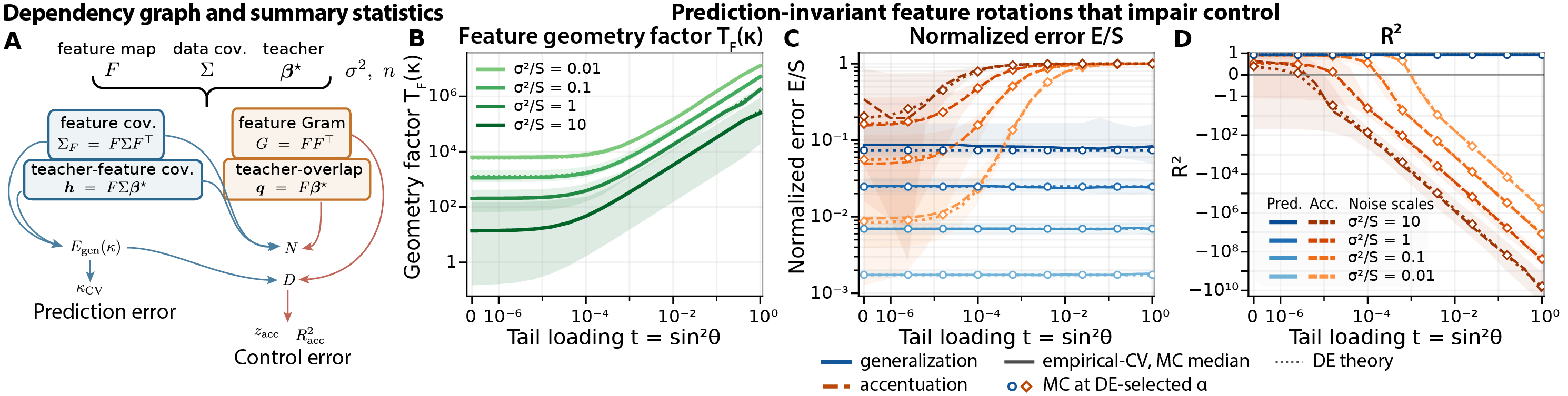}
    \vspace{-19pt}
    \caption{\textbf{Feature geometry decides control.}
    \textbf{A}.~Dependency graph: $(\Sigma_F,F\Sigma\bstar,S,\sigma^2,n)$ fix generalization and the cross-validated penalty; control additionally needs $\GramDef$ and $F\bstar$ (full graph: Fig.~\ref{fig:summary_stats_dep_graph}).
    \textbf{B--D}.~For van Hateren images, rotating the top-500-PC projector feature into the spectral tail: $E_{gen}$ and $R^2_{gen}$ are invariant while $R^2_{acc}$ and the slope collapse; DE (dotted lines) matches Gaussian-design Monte Carlo (markers and lines; solid: generalization, dashed: accentuation). Construction: App.~\ref{sec:app-methods-feature}; further rotations: App.~\ref{sec:app-ext-gauge}. }
    %\textbf{C}~Neuronal data: site-demeaned association of each candidate predictor with biological control slope (left) and control error (right) across nine trained (filled) and seven conventionally trained (open) models. Held-out error carries no model-order information; the exact trace, $V_\phi$ and its neighborhood versions do. (Draft: keep 5 rows.)}
    \label{fig:feature}%\label{fig:nonlinear-biological-validation}
\vspace{-8pt}
\end{figure}
\vspace{-8pt}
\section{Linear feature ridge: effect of gradient geometry} %the map decides what reaches the gradient
\label{sec:feature}

Pixel regression explains why one student fails; it cannot explain why ten equally predictive backbones fail differently. We idealize a backbone as a fixed linear map $F\in\R^{p\times d}$, fit $\hat w$ by ridge on features $F\x$, and accentuate along the pixel gradient $\bhat=F^\top\hat w$. Let $\Sigma_F:=F\Sigma F^\top$ be the feature covariance and $\GramDef$ the Euclidean feature Gram. The best realizable feature weight and its irreducible error are $w^\star=\Sigma_F^\dagger F\Sigma\bstar$ and $S_\perp=S-{w^\star}^\top \Sigma_F w^\star$ (Lem.~\ref{lem:mr-feature-weights}).

% \begin{prop}[Feature ridge: prediction and control]\label{prop:feature-de}\label{prop:linfeat_acc_ND}\label{prop:linfeat_gen_err}
% With $\kappa$, $B^F$ and $\mathrm{df}^F$ built from $(\Sigma_F,w^\star)$ and aspect ratio $p/n$, the mean fitted pixel weight is the realizable weight shrunk in feature space and back-projected, and the norm inflation carries a map-dependent \emph{gradient-geometry factor} $T_F$:
% \begin{equation}
% \bar\beta_{F,\kappa}:=F^\top(\Sigma_F+\kappa I)^{-1}F\Sigma\bstar,
% \quad
% % V_F(\kappa):=\frac{E_{gen,DE}+\sigma^2}{n}\,T_F(\kappa),
% % \,
% % T_F(\kappa):=\operatorname{Tr}\big[\Gram(\Sigma_F+\kappa I)^{-2}\Sigma_F\big].
% V_F(\kappa):=\frac1n(E_{gen,DE}+\sigma^2)\,\underbrace{\operatorname{Tr}\big[\Gram(\Sigma_F+\kappa I)^{-2}\Sigma_F\big]}_{T_F(\kappa):=},
% \label{eq:feature-mean-variance}
% \end{equation}
% Then
% \begin{equation}
% E_{gen,DE}=\frac{n(\kappa^2B^F_{1,2}+S_\perp+\sigma^2)}{n-\mathrm{df}^F_2}-\sigma^2,
% \qquad
% N_{DE}={\bstar}^\top\bar\beta_{F,\kappa},
% \qquad
% D_{DE}=\|\bar\beta_{F,\kappa}\|^2+V_F(\kappa).
% \label{eq:feature-de}
% \end{equation}
% Setting $F=I$ gives $\bar\beta_{F,\kappa}=\bar\beta_\kappa$ and $T_F=\mathrm{df}_{1,2}$, recovering Prop.~\ref{prop:pixel-de}. (Proofs: App.~\ref{sec:app-feature-regression}.)
% \end{prop}
\begin{prop}[Feature ridge: prediction and control; proofs: App.~\ref{sec:app-feature-regression}]\label{prop:feature-de}\label{prop:linfeat_acc_ND}\label{prop:linfeat_gen_err}
With $\kappa$, $B^F$ and $\mathrm{df}^F$ built from $(\Sigma_F,w^\star)$ and aspect ratio $p/n$,
\begin{equation}\small
E_{gen,DE}=\frac{n(\kappa^2B^F_{1,2}+S_\perp+\sigma^2)}{n-\mathrm{df}^F_2}-\sigma^2,
\qquad
N_{DE}={\bstar}^\top\bar\beta_{F,\kappa},
\qquad
D_{DE}=\|\bar\beta_{F,\kappa}\|^2+V_F(\kappa),
\label{eq:feature-de}
\end{equation}
where
the mean fitted pixel weight $\bar\beta_{F,\kappa}$ is the realizable weight shrunk in feature space and back-projected, and the norm inflation carries a map-dependent \emph{gradient-geometry factor} $T_F$:
\begin{equation}\small
\bar\beta_{F,\kappa}:=F^\top(\Sigma_F+\kappa I)^{-1}F\Sigma\bstar,
\quad
% V_F(\kappa):=\frac{E_{gen,DE}+\sigma^2}{n}\,T_F(\kappa),
% \,
% T_F(\kappa):=\operatorname{Tr}\big[\Gram(\Sigma_F+\kappa I)^{-2}\Sigma_F\big].
V_F(\kappa):=\frac1n(E_{gen,DE}+\sigma^2)\,\underbrace{\operatorname{Tr}\big[\Gram(\Sigma_F+\kappa I)^{-2}\Sigma_F\big]}_{T_F(\kappa):=}.
\label{eq:feature-mean-variance}
\end{equation}
Setting $F=I$ gives $\bar\beta_{F,\kappa}=\bar\beta_\kappa$ and $T_F=\mathrm{df}_{1,2}$, recovering Prop.~\ref{prop:pixel-de}.
\end{prop}
The structure is the same as in pixel ridge, so the interpretation carries over: $N$ is the teacher's alignment with the mean weight, $D$ is that weight's norm plus an inflation, and the unrealizable signal $S_\perp$ simply acts as extra response noise. What changes is what determines the two objects. Prediction sees the feature map only through $\Sigma_F$ and $F\Sigma\bstar$: the whole curve $E_{gen,DE}(\kappa)$, hence the cross-validated $\kappa$ and $R^2_{gen}$, is a function of $(\Sigma_F,F\Sigma\bstar,S,\sigma^2,n)$. Control additionally depends on the Gram $\Gram$ and on the teacher overlap $F\bstar$ (Fig.~\ref{fig:feature}\textbf{A}; Cor.~\ref{cor:mr-summary-statistics}). Thus the statistics governing control generically exceed those governing prediction. They coincide only in special cases, for instance white data $\Sigma=I$, where $\Gram=\Sigma_F$ and $F\bstar=F\Sigma\bstar$ (App.~\ref{sec:app-gauge-fragility}).
This extra degree of freedom can be seen through the group that transforms the feature map without affecting prediction.
\begin{prop}[Prediction-preserving gauge; proofs: App.~\ref{sec:app-gauge-fragility}]\label{prop:gauge}
For $\Sigma\succ0$ and any orthogonal $Q$ with $Q\Sigma^{1/2}\bstar=\Sigma^{1/2}\bstar$, the map $F\mapsto F\Sigma^{1/2}Q\Sigma^{-1/2}$ preserves $\Sigma_F$ and $F\Sigma\bstar$, hence the joint feature--response covariance, $E_{gen,DE}(\kappa)$ and the DE-based prediction-optimal penalty $\kappa^\star_{gen}$, while changing $\Gram$ and $F\bstar$ and therefore control (Prop.~\ref{prop:mr-gauge}).
\end{prop}
Note, the gauge acts nontrivially on control only when the input is anisotropic: in white data, control error is also invariant to this group.
Variation of accentuation error grows with anisotropy. Rotating within this family moves feature energy from high-variance to low-variance pixel directions at no cost to prediction (Fig.~\ref{fig:feature}\textbf{B--D}): along a continuous path, $E_{gen}$, $R^2_{gen}$ and the selected penalty are exactly constant, while $\operatorname{Tr}(FF^\top)$ grows by four orders of magnitude and $R^2_{acc}$ falls from near one to $-10^{8}$.
%\red{Random draws from the \textit{rotation group} span a huge range (Fig.~\ref{fig:supp-null-random}), so a population of equally predictive backbones with widely different control is the generic situation, not a construction.}

% For white data, the accentuation error is also invariant across this gauge group, leading to no dissociation.

\paragraph{What makes a map fragile.}
The response-independent part of $V_F$ is the geometric factor $T_F$, which has the spectral form
\begin{equation}
T_F(\kappa)=\sum_{k:s_k>0}\Big(\frac{s_k}{s_k+\kappa}\Big)^2\frac{\|g_k\|^2}{g_k^\top\Sigma g_k},
\qquad g_k:=F^\top v_k,
\label{eq:TF}
\end{equation}
with $(s_k,v_k)$ the eigenpairs of $\Sigma_F$, and $g_k$ the backpropagated gradient from PC $k$ (Prop.~\ref{prop:mr-fragility}). It averages, over the feature PCs that survive ridge shrinkage ($s_k^2/(s_k+\kappa)^2\sim1$), the ratio between the Euclidean gradient energy $\|g_k\|^2$ and its energy under the natural-image covariance $g_k^\top\Sigma g_k$. Thus, a map is fragile when its \textit{well-resolved feature directions backpropagate into low-variance, high-spatial-frequency pixel directions}. This is the linear counterpart of the third observation of Sec.~\ref{sec:phenomena}, and it can be computed from the feature map and the image statistics alone.

% \paragraph{Summary: When is control fragile although prediction is fine?}
% Holding the prediction error fixed, the leading control error (Eqs.~\ref{eq:pixel-de}, \ref{eq:pixel-zacc-cv}, \ref{eq:feature-de}) grows with three separable factors:
% \textbf{(i) noise} $(E_{gen}+\sigma^2)/n$, the estimation-noise level, which is the only factor visible from held-out accuracy;
% \textbf{(ii) spectrum} the mismatch between prediction-optimal and control-optimal penalties, Eq.~\ref{eq:pixel-zacc-cv}, which is zero for white data and grows with anisotropy and with teacher energy in low-variance modes;
% \textbf{(iii) map} $T_F$, the ridge-weighted ratio of Euclidean to natural-covariance gradient energy, a property of the feature map alone.
% Visual neuronal responses are known to be highly noisy \citep{goris2014partitioning,churchland2010stimulus}, meeting (i);
% Natural images make (ii) large for every model; the feature map decides (iii), and equally predictive maps can differ in it without bound.
\paragraph{Summary: When is control fragile although prediction is fine?}
Control fails when the norm inflation $V_F$ overshoots the shrinkage deficit (Eqs.~\ref{eq:pixel-de},~\ref{eq:feature-de}). 
% [Polish] Previous version:
% The inflation $V_F=(E_{gen}+\sigma^2)\,T_F(\kappa)/n$ is a product of three factors, 
% \textbf{(i) classic generalization error and response noise} $E_{gen}+\sigma^2$;
% \textbf{(ii) limited data} $1/n$;
% \textbf{(iii) gradient geometry} $T_F$, the ratio of Euclidean to covariance-weighted gradient energy, a property of the feature map.
% Further, \textbf{(iv) mismatched regularization}: on anisotropic data, the cross-validated penalty is designed for prediction, but not control-optimal and can leave a large control error  (Eq.~\ref{eq:pixel-zacc-cv}).
% Held-out accuracy reflects only (i); (iii) and (iv) are invisible to it. Neuronal recordings are noisy and short \citep{goris2014partitioning,churchland2010stimulus}, supplying (i)--(ii); natural images make (iv) large for every model; and the feature map decides (iii), which can differ by orders of magnitude between equally predictive maps (Cor.~\ref{cor:mr-rotation}).
Two things decide this. First, the size of the inflation, $V_F=(E_{gen}+\sigma^2)\,T_F(\kappa)/n$, grows with
\textbf{(i) generalization error} $E_{gen}$ and
\textbf{(ii) response noise} $\sigma^2$, which enter through their sum, the held-out error;
\textbf{(iii) limited data} $1/n$; and
\textbf{(iv) gradient geometry} $T_F$, the ratio of Euclidean to covariance-weighted gradient energy, a property of the feature map.
Second, \textbf{(v) the choice of penalty}: $\kappa$ sets both the inflation and the deficit, and on anisotropic data the cross-validated $\kappa$ that minimizes prediction error is not the one that calibrates control (Eq.~\ref{eq:pixel-zacc-cv}).
Held-out accuracy measures only the sum of (i) and (ii), and is blind to (iv) and (v). Neuronal recordings are noisy and short \citep{goris2014partitioning,churchland2010stimulus}, supplying (ii)--(iii); the anisotropic natural-image spectrum opens the gap in (v) for every model; and the feature map decides (iv), which can differ by orders of magnitude between equally predictive maps (Cor.~\ref{cor:mr-rotation}).
% [Reviewer fix] Previous red draft: in which equally predictive maps can differ by the variance ratio of the image modes their features load on (Cor.~\ref{cor:mr-rotation}), which spans orders of magnitude for natural images.
% [Reviewer fix] Previous ending: "...and the feature map decides (iii), in which equally predictive maps differ without bound."

\begin{figure}[t]
    \centering
    \vspace{-15pt}
    \includegraphics[width=\linewidth]{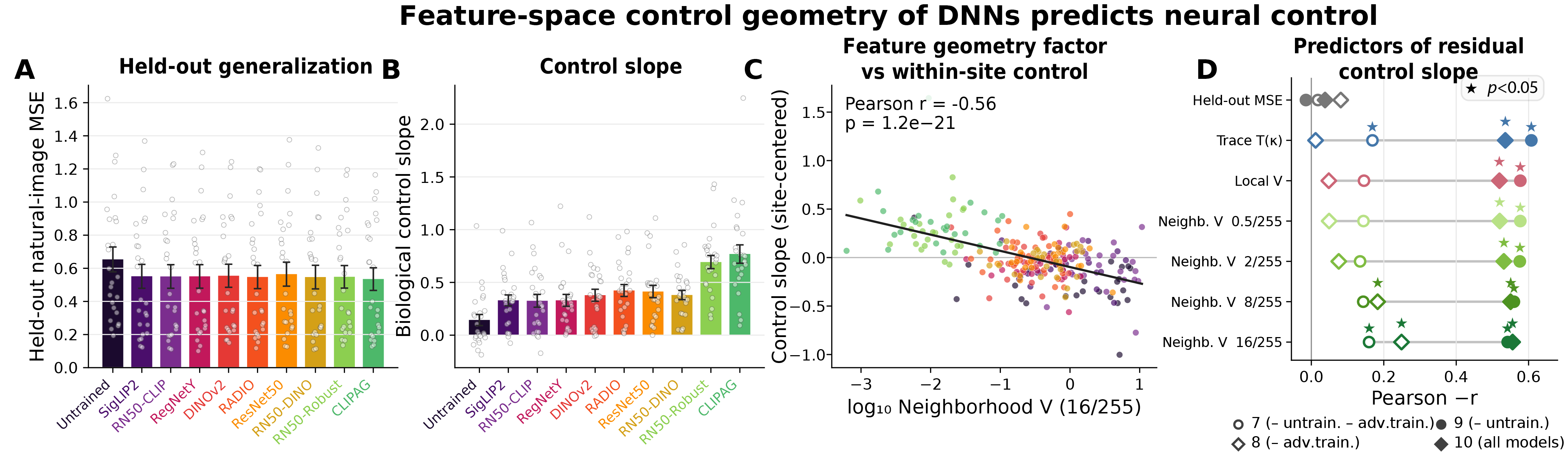}
    \vspace{-18pt}
    \caption{\textbf{Gradient geometry of nonlinear models predicts biological control across encoding models.}
% We evaluated ten encoding models at 25 neural recording sites from five subjects. Control-session responses were aligned to the encoding-session scale using a site-specific affine map fitted only on repeated natural-image anchors and shared across models.
% We reproduced the results using published preprocessed data from \citetPW.
% \textbf{A}~MSE on held-out natural-image in the control session, analogous to $E_{\mathrm{val}}\approx E_{\mathrm{gen}}+\sigma^2$.
% \textbf{B}~Control slope between \textit{in vivo} measured and model-predicted neural responses to accentuated stimuli. In \textbf{A,B}, bars show the mean across 25 sites, dots show individual sites, and error bars denote $\pm1$ SE across sites.
% \textbf{C}~Raw $\log_{10}V_\phi$ computed from Jacobian energy averaged over a $16/255$ neighborhood is anticorrelated with control slope after removing each site's ten-model mean (Pearson $r=-0.56$ across 250 site--model pairs).
% \textbf{D}~Pearson correlation ($-r$) between site-centered control slope and seven raw $\log_{10}$ predictors: held-out MSE, the gradient-geometry trace $T_\phi(\kappa)$, exact-local $V_\phi$, and neighborhood $V_\phi$ at four scales.
% Control slope was mean-subtracted within site using all ten models; predictors remained raw. Markers denote 10/9/8/7-model subsets (all / no untrained AlexNet / no robust models (CLIPAG,RN50-robust) / neither), and stars indicate raw two-sided Pearson $p<0.05$. All estimators and scales: App.~\ref{sec:app-ext-nonlinear}.
Published preprocessed data of \citetPW.
\textbf{A}.~Held-out natural-image MSE in the control session ($E_{val}\approx E_{gen}+\sigma^2$).
\textbf{B}.~Slope of observed-over-predicted responses to accentuated stimuli. \textbf{A,\ B}: mean over 25 sites (bars), sites (dots), $\pm1$ SE.
\textbf{C}.~Raw $\log_{10}V_\phi$ ($16/255$ neighborhood) against control slope with each site's ten-model mean removed (Pearson $r=-0.56$, 250 site--model pairs).
\textbf{D}.~Pearson $-r$ between site-centered control slope and seven raw $\log_{10}$ predictors (held-out MSE, $T_\phi(\kappa)$, exact-local and neighborhood $V_\phi$ at four scales) for 10/9/8/7-model subsets (all / no untrained AlexNet / no robust models / neither); stars: raw two-sided $p<0.05$. All estimators: {Fig.~\ref{fig:supp-nonlinear-benchmark}}.} %without multiple-comparison correction
    \label{fig:nonlinear-biological-validation}
    \vspace{-8pt}
\end{figure}

\vspace{-7pt}
\section{Nonlinear feature ridge: a generalized diagnostic for DNNs}
\label{sec:nonlinear}
% Prop.~\ref{prop:feature-de} shows
For linear features, $V_F$ is the main culprit of accentuation error. For nonlinear features $\phi$, is there an analogous quantity that predicts control failure?
Viewing a nonlinear feature map $\phi$ as locally linear, we use its Jacobian $J_\phi(\x)$ to replace $F$ in Eq.~\ref{eq:TF},
% For a nonlinear feature map $\phi$ with Jacobian $J_\phi(x)$ and natural-image feature covariance eigenpairs $(s_k,v_k)$, replacing $F$ by the local Jacobian gives
\begin{equation}\small
T_\phi(\x,\kappa)=\sum_k\frac{s_k}{(s_k+\kappa)^2}\,\|J_\phi(\x)^\top v_k\|^2,
\qquad
V_\phi:=\frac{E_{val}}{n}\,\E_\x\big[T_\phi(\x,\kappa)\big],
\label{eq:Tphi}
\end{equation}
where $(s_k,v_k)$ are the eigenpairs of the feature covariance on natural images, and $J_\phi(\x)^\top v_k=\nabla_\x[v_k^\top\phi(\x)]$ is the pixel gradient of feature PC $k$, obtainable by one backward pass per PC, and $V_\phi$ mirrors the norm inflation $V_F$ of Eq.~\ref{eq:feature-mean-variance} with $E_{val}\approx E_{gen}+\sigma^2$.
Since an accentuation path travels far from the seed, we also evaluate smoothed versions in which the Jacobian is averaged, or the squared gradient is averaged, over a Gaussian neighborhood of the seed at pixel-noise scales from $0.5/255$ to $16/255$ (App.~\ref{sec:app-nonlinear-diagnostic}).
% This is exact for linear $\phi$ and a theory-motivated diagnostic for nonlinear networks. %, where $s_k=g_k^\top\Sigma g_k$ no longer holds.
%For linear $\phi$ this is exact; for a network it is a diagnostic motivated by the theory, because the identity $s_k=g_k^\top\Sigma g_k$ that made $T_F$ a ratio of gradient energies no longer holds.

We computed these quantities for all 250 site--model pairs (App.~\ref{sec:app-methods-nonlinear}), with $\kappa$ set by each model's cross-validated penalty and feature spectrum, averaged over the ten seed images, and $E_{val}$ the held-out error of the control session. Because sites differ greatly in controllability, {we subtract each site's mean from the control outcome and correlate this residual with the predictors in $\log_{10}$ (Pearson $r$; Fig.~\ref{fig:nonlinear-biological-validation}\textbf{C,\ D})}. Held-out error carries essentially no ordering information (Fig.~\ref{fig:nonlinear-biological-validation}\textbf{A,\ B}; {$r=0.02$} with control slope, {$-0.04$} with control error, across the nine trained models, excluding the untrained AlexNet), whereas exact-local $V_\phi$ reaches {$r=-0.58$ and $+0.40$}; the trace $T_\phi$ alone does {as well ($-0.61$, $+0.43$)}, so the ordering mainly comes from gradient geometry. Among the seven conventionally trained models the slope association is weaker but same-signed ({$r\approx-0.15$ to $-0.17$}): the two adversarially trained models are the strongest controllers and have by far the smallest $T_\phi$ {(Figs.~\ref{fig:supp-model-energy},~\ref{fig:supp-model-spectra})}, which offers a mechanism for why robustified networks also steer human percepts \citep{gaziv2023strongPreciseModulation}. {Neighborhood smoothing ($16/255$) keeps more of the ordering without the robust models ($r=-0.25$ vs.\ $-0.05$ for exact-local $V_\phi$ over eight models).} Thus, the gradient-geometry factor of linear feature maps extends to deep networks, ranking equally predictive models by \textit{in vivo} control where held-out accuracy cannot. %; the rankings are descriptive, not predictions of absolute control error.% (models repeated within sites)  .

\vspace{-7pt}
\section{Discussion}
\label{sec:discussion}
\vspace{-9pt}
% [Reviewer fix] Previous version:
% A single mechanism could account for the three neuronal phenomena: prediction measures weight error in the covariance metric, control measures it along the model's own gradient. In the linear theory the control error at fixed prediction error is governed by the three factors: noise, spectrum, and map, of which only the first is visible from held-out accuracy.
% The practical implication is that selecting encoding models or penalties by held-out prediction cannot certify gradient-based control; validation must constrain the gradient, for instance through $T_\phi$, or test generated stimuli directly. The high-frequency artifacts of failed accentuations are not a cosmetic defect but the expected signature of low-variance directions that natural images never constrained.
% [Polish] Previous wording: held-out accuracy reflects only the first, while the other factors are invisible to it.
{In a linear teacher--student model, the three neuronal phenomena follow from a single fact: control evaluates a predictor on a distribution it generates itself. Prediction measures weight error in the covariance metric, which hides errors along low-variance directions; accentuation measures the same error along the model's own gradient, where nothing is hidden. The theory decomposes the resulting control error into generalization error, response noise, limited data, the gradient geometry of the feature map, and the mismatch between prediction- and control-optimal regularization; held-out accuracy reflects only the sum of the first two, while the gradient geometry and the regularization mismatch are invisible to it. Held-out prediction is therefore necessary and helpful but not sufficient for control, and selecting models or penalties by it alone cannot certify a controller; validation should also constrain the gradient or test the generated stimuli directly. In this view, the high-frequency patterns of failed accentuations are not a cosmetic defect but the expected signature of image directions that natural images never constrained.

\paragraph{Towards better controllers.} The same decomposition suggests where to intervene. On the data side, more training images and repeated presentations shrink the observation noise and the norm inflation. On the model side, one can shape the gradient geometry itself: adversarial training yields perceptually aligned, low-frequency input gradients \citep{madry2018towardsResistant,santurkar2019imageSynthesisRobust}, and the two adversarially trained models, one trained from scratch and one fine-tuned from CLIP \citep{ganz2024clipag}, were the strongest controllers here; regularizing the input gradient or its spatial spectrum directly \citep{ross2018inputGradientRegularization} is an alternative worth testing. On the generation side, control failure is an out-of-distribution failure along the model's own path, so image priors from generative models \citep{bashivan2019neuralPopulationControl,pierzchlewicz2023energyGuidedDiffusion,wang2026neuronalTuningManifolds} should keep the path closer to natural images, where the model's predictions stay calibrated. }
% [Polish] Previous version:
% Thus, depending on the objective of the study, a stronger image prior during feature visualization can make many models better controller, by reducing out of distribution-ness; a weaker prior can expose the "mis-alignment" of the student weights with the neuron, thus better differentiate between the models, as in \citetPW.
{Thus, the choice of prior depends on the goal: a stronger image prior can make many models better controllers, whereas a weaker prior exposes the misalignment between the model's gradient and the neuron and thus better discriminates among models, as in \citetPW.}
% Robustness is not a universal remedy, however: it does not by itself yield human-aligned shape processing or categorization \citep{doshi2025visualAnagrams,reznik2026adversarialRobustnessCategorization}.}

\paragraph{Limitations.}
The theory assumes Gaussian inputs, a linear teacher, a fixed linear feature map and a linear accentuation path from a centered seed, while some phenomena (e.g. non-trivial Pearson $r$) require multiple non-centered seeds.
The details of the accentuation procedure (e.g. preconditioning and image prior) could be built in as natural extensions.
The leading DEs predict typical fits and the location of the control optimum but not the fluctuation-dominated error at that optimum (App.~\ref{sec:app-ratio-corrections}).
Our theory does not prove the relation between the diagnostic and control error for nonlinear features; its biological validation is descriptive. %Extending the deterministic equivalents to learned nonlinear features and to curved accentuation trajectories is the natural next step.

\clearpage
\subsubsection*{Acknowledgments}

This work was made possible in part by a gift from the Chan Zuckerberg
Initiative Foundation to establish the Kempner Institute for the Study
of Natural and Artificial Intelligence, and by the generous computing
resources provided by the Kempner Institute and Harvard Research Computing.

B.W. acknowledges support from the Kempner Institute at Harvard University
through the Kempner Research Fellowship. 
J.S.P. was supported by a National Defense Science and Engineering Graduate (NDSEG) Fellowship from the U.S. Department of Defense. 
% T.K. was supported by NSF CAREER Award \#1942438, and 
M.S.L. was supported by NIH grants P30 EY012196, R01 EY025670, and R01 NS123778. 
C.P. acknowledges support from NSF CAREER Award IIS-2239780, DARPA grants DIAL-FP-038 and AIQ-HR00112520041, and the Simons Collaboration on the Physics of Learning and Neural Computation. %, and the William F. Milton Fund at Harvard University.

We thank Jacob Zavatone-Veth for insightful technical discussions on
the concentration of ratios of random variables, and Surya Ganguli
for pointing out that the optimal regularization penalty for
out-of-distribution prediction can differ from that for in-distribution
prediction. We also thank Thomas Fel, Richard Hakim, George Alvarez, members of the
Harvard Vision Lab, Andreas Tolias, Sandro Romani, Ann Hermundstad,
Thomas Serre, Nikolaus Kriegeskorte, and the audience at VSS 2026
for their valuable feedback on earlier versions of this work.

% This work was also made possible in part by a gift from the Chan Zuckerberg Initiative Foundation to establish the Kempner Institute for the Study of Natural and Artificial Intelligence, and by the generous computing resources provided by the Kempner Institute and Harvard Research Computing. 
% B.W. acknowledges support from the Kempner Institute for the Study
% of Natural and Artificial Intelligence at Harvard University through
% the Kempner Research Fellowship. This work also was supported by an NDSEG Fellowship from the US Department of Defense (JSP), NSF CAREER Award \#1942438 (TK), and NIH grants P30 EY012196, R01 EY025670, and R01 NS123778 (MSL). 
% C.P. is supported by an NSF CAREER Award (IIS-2239780), DARPA grants DIAL-FP-038 and AIQ-HR00112520041, the Simons Collaboration on the Physics of Learning and Neural Computation, and the William F. Milton Fund from Harvard University.

% We appreciate technical suggestions on concentration of ratio of random variables from Jacob Zavatone-Veth (Rockfeller). 
% We appreciate the comments and suggestions on early version of this work from Thomas Fel (Goodfire), George Alverez, all members of Harvard Vision lab, Surya Ganguli, Andreas Tolias (Stanford), Sandro Romani, Ann Hermundstad (Janelia), Thomas Serre (Brown), Nikolas Kriegeskortes (Columbia), and audience of VSS2026. 

\section*{Reproducibility Statement}
The theory assumptions, derivations, and deterministic equivalents are stated in the main text, with full derivations in the appendix. The code repository (\url{https://github.com/Animadversio/prediction-control-dissociation-rmt}) contains the core RMT library, CPU and GPU Monte Carlo scripts, notebooks recreating the figures, and saved outputs for the experiments shown here.

\section*{Ethics Statement}
This work is theoretical and uses synthetic simulations, natural-image covariance spectra, and previously published neuronal recordings for validation. It does not introduce a deployed model, collect human-subject data, or release a dataset with personal information.

\section*{AI Use Statement}
{OpenAI ChatGPT, Codex and Anthropic Claude, including Claude Code, were used as general-purpose research, coding, and writing assistants throughout this work. 
The theory was developed iteratively between the authors and these systems. In some instances, the authors first derived a result and used an AI system to check the algebra, simplify the equations, or identify alternative interpretations; in others, an AI system proposed a derivation, simplification, or reading that the authors subsequently checked, corrected, and refined. The final conceptual synthesis emerged through this iterative process, while the authors determined the research questions, selected the scientific directions, and made all final decisions about the claims. The systems also assisted with designing, generating, debugging, profiling, executing, and documenting computational experiments and figure-generation code, as well as organizing, drafting, editing, and typesetting the manuscript. The authors reviewed all retained derivations and prose, inspected the code, validated numerical results against theory and direct computation, and checked the supporting references. The authors take full responsibility for the accuracy and integrity of the paper. No AI system is listed as an author.}
\bibliography{iclr2026/accentuation_rmt_iclr2026}
\bibliographystyle{iclr2026/iclr2026_conference}

\clearpage
\appendix
\tableofcontents{}
% \input{theory_appendix.tex}
% ---------------------------------------------------------------------------
% Appendix A: Extended results (supplementary figures).
% Order of the appendix: A extended results -> B detailed methods
% (extended_methods.tex) -> theory (theory_appendix_polished.tex).
% Plan and figure sources: notes/appendix_outline_plan.md.
% Figures copied from the code repository are in figures/supp/; each figure
% environment names its source path (CR = ~/Github/AccentuationPredRMT).
% Figures still to be made are \suppfigplaceholder boxes.
% ---------------------------------------------------------------------------

\providecommand{\suppfigplaceholder}[2][0.22\textheight]{%
  \fbox{\parbox[c][#1][c]{0.95\linewidth}{\centering\small
  \textcolor{magenta}{\textbf{[figure to insert]}}\\[2pt]
  \texttt{\detokenize{#2}}}}}

\section{Extended results}
\label{sec:app-extended-results}

The appendix has three parts.  This section collects supplementary figures
that extend the main-text figures.  Section~\ref{sec:app-methods} describes
the numerical experiments and the neuronal analyses in detail.  The theory
follows from Section~\ref{sec:app-theory-roadmap} on: every result stated in
derivation order, then proofs grouped by topic.

% ---------------------------------------------------------------------------
\subsection{Geometry of the ridge path}
\label{sec:app-ext-geometry}
% Supports Fig.~\ref{fig:geometry} (Sec.~\ref{sec:setup}) and the ridge-path
% paragraph of Sec.~\ref{sec:pixel}.  Theory: Prop.~\ref{prop:mr-iso-geometry},
% Exp.~\ref{ex:mr-dissociation}.  Methods: App.~\ref{sec:app-methods-geometry}.
% \todo{One paragraph: exact conditional Gaussian of $\bhat\mid X$ in the plane of
% a high- and a low-variance PC; (a) varying $\sigma^2$ at fixed $\lambda$,
% (b) varying $\lambda$ at fixed $\sigma^2$; prediction-stationary point vs.\
% $z=0$ crossing.}

\begin{figure}[ht]
\centering
% Source: CR/figures/geometry/ridge_paths_iso_error_geometry.pdf
% Replotted by notes/replot_ridge_path_geometry.py (same numbers; larger text,
% in-panel notes dropped, labels no longer overlapping).
\includegraphics[width=\linewidth]{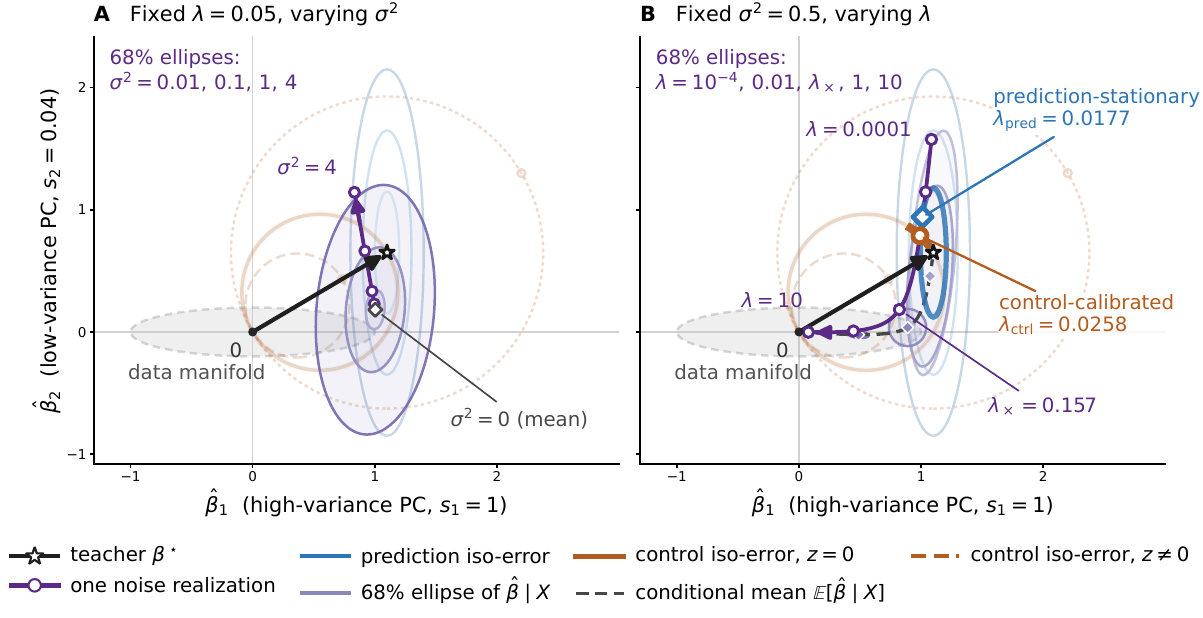}
\caption{\textbf{Exact conditional geometry of ridge estimators in two
dimensions}, in the plane of a high-variance ($s_1=1$) and a low-variance
($s_2=0.04$) PC for a fixed design $X$.
\textbf{A}.~Fixed $\lambda=0.05$ ($\kappa=0.0518$), varying $\sigma^2\in\{0.01,0.1,1,4\}$:
the conditional distribution of $\bhat\mid X$ keeps its mean, its 68\% ellipses grow
with $\sigma$; with a fixed noise realization (solid purple arrow line), $\bhat$ moves affinely in
$\sigma$.
\textbf{B}.~Fixed $\sigma^2=0.5$, varying $\lambda$ on a log grid: as the penalty increases ($\lambda\to\infty$), the conditional
mean $\mathbb E_\epsilon[\bhat | X]$ ({black dashed}) shrinks toward the origin while the covariance contracts and reshapes, its major axis swapping at $\lambda_\times=0.157$; with a fixed noise realization, the regularization path $\bhat (\lambda)$ deviates from the conditional mean and traces a similar shrinkage path.
Blue: prediction iso-error ellipses around $\bstar$; orange: control
iso-error spheres (solid: $z=0$), with diameter joining $0$ and $(1+z)\bstar$.  The prediction-stationary penalty
($\lambda_{\rm pred}=0.0177$) and the control-calibrated penalty
($\lambda_{\rm ctrl}=0.0258$) are distinct points on the path of $\bhat(\lambda)$: determined by tangency with the prediction iso-error ellipse and intersection with the control zero-error sphere, respectively.
Methods: App.~\ref{sec:app-methods-geometry}.}
\label{fig:supp-ridge-path-geometry}
\end{figure}

% Flush this subsection's figures before the next one.
\clearpage

% ---------------------------------------------------------------------------
\subsection{Pixel-space ridge on natural images}
\label{sec:app-ext-pixel}
% Supports Fig.~\ref{fig:pixel} (Sec.~\ref{sec:pixel}).
% Methods: App.~\ref{sec:app-vanhateren-landscape-methods}.
% Theory: App.~\ref{sec:app-pixel-ridge}, \ref{sec:app-optimal-regularization},
% \ref{sec:app-ratio-corrections}.
% \todo{Short text: (i) DE vs.\ natural-image Monte Carlo over the full
% noise--regularization plane (error, $R^2$, slope; $\kappa$ and $\lambda$
% views); (ii) fixed penalty vs.\ CV-selected vs.\ control-oracle penalty along
% the noise axis, including where the leading DE fails (near the control
% optimum) and the Gaussian surrogate of App.~\ref{sec:app-ratio-gaussian}
% takes over.}
% Figs. supp-pixel-de-mc / -r2 / -slope / -lambda share one layout: rows =
% leading DE / natural-image MC mean (100 trials), columns = prediction /
% control; paths are the DE optima and the median LOOCV choice, drawn
% identically in both rows.  Script: CR/scripts/plot_vanhateren_supp_landscapes.py

\begin{figure}[ht]
\centering
% Source: CR/figures/vanhateren_landscape/supp/supp_landscape_error_kappa.pdf
\includegraphics[width=\linewidth]{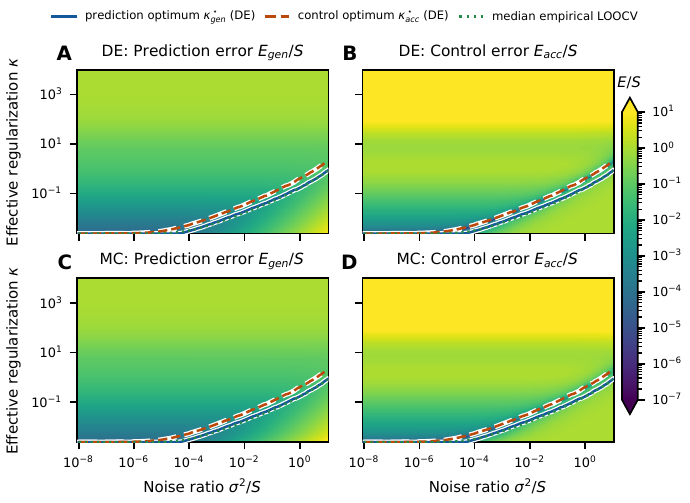}
\caption{\textbf{Error landscapes: deterministic equivalent versus
natural-image Monte Carlo} over the full grid of Fig.~\ref{fig:pixel}
(114 noise levels $\times$ 478 penalties, $\kappa$ up to $10^4$).
\textbf{A,\ B}.~Leading DE of the normalized prediction error $E_{gen}/S$ and
control error $E_{acc}/S$ (Eq.~\ref{eq:pixel-de}).
\textbf{C,\ D}.~Mean over 100 natural-image Monte Carlo trials on the same
grid.  Lines (same in all panels): prediction optimum $\kappa^\star_{gen}$
(blue), control optimum $\kappa^\star_{acc}$ (orange dashed), both from the
DE, and median empirical LOOCV penalty (green dotted).  For
$\kappa\ge10^{-2}$ the Monte Carlo mean and the DE differ by a median of 2\%
for $E_{gen}$ (90\% of grid points within 8\%) and 9\% for $E_{acc}$ (90\%
within 15\%).  $E_{acc}/S=(1-N/D)^2$ is not itself a deterministic
equivalent but the plug-in of the equivalents of $N$ and $D$; its gap mostly
reflects few-percent errors in the means of $N$ and $D$, roughly doubled by
the square, while the nonlinearity of the ratio contributes under 1\%.
Larger deviations are concentrated at the near-ridgeless floor
$\kappa\approx2.4\times10^{-3}$ and in the narrow $E_{acc}$ valley, where the
leading DE vanishes.
% [Reviewer fix] Previous wording:
% For
% $\kappa\ge10^{-2}$ the Monte Carlo mean and the DE differ by a median of 2\%
% for $E_{gen}$ and 10\% for $E_{acc}$; larger deviations are confined to the
% near-ridgeless floor $\kappa\approx2.4\times10^{-3}$ and to the narrow
% $E_{acc}$ valley, where the leading DE vanishes.
Methods: App.~\ref{sec:app-vanhateren-landscape-methods}.}
\label{fig:supp-pixel-de-mc}
\end{figure}

\begin{figure}[tbp]
\centering
% Source: CR/figures/vanhateren_landscape/supp/supp_landscape_r2_kappa.pdf
\includegraphics[width=\linewidth]{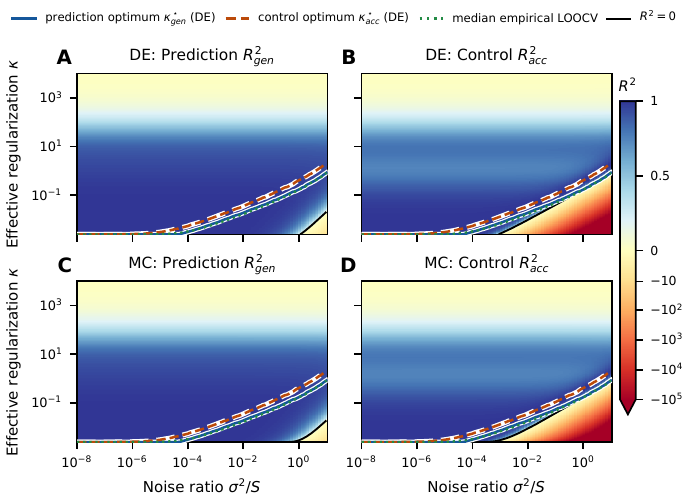}
\caption{\textbf{$R^2$ landscapes}, layout as in
Fig.~\ref{fig:supp-pixel-de-mc}: prediction $R^2_{gen}=1-E_{gen}/S$ (left)
and control $R^2_{acc}=1-z^2$ (right).  Color is linear on $[0,1]$ and
logarithmic in $|R^2|$ below $0$; black contour: $R^2=0$.  Prediction stays
above zero except at the highest noise with the weakest penalty, while
control falls below zero in a wedge under the prediction-optimal path, reaching
$R^2_{acc}<-10^{4}$ at weak regularization; the prediction-optimal path meets
the wedge at $\sigma^2/S\approx1$ (Fig.~\ref{fig:pixel}).}
\label{fig:supp-pixel-r2}
\end{figure}

\begin{figure}[tbp]
\centering
% Source: CR/figures/vanhateren_landscape/supp/supp_landscape_slope_kappa.pdf
\includegraphics[width=\linewidth]{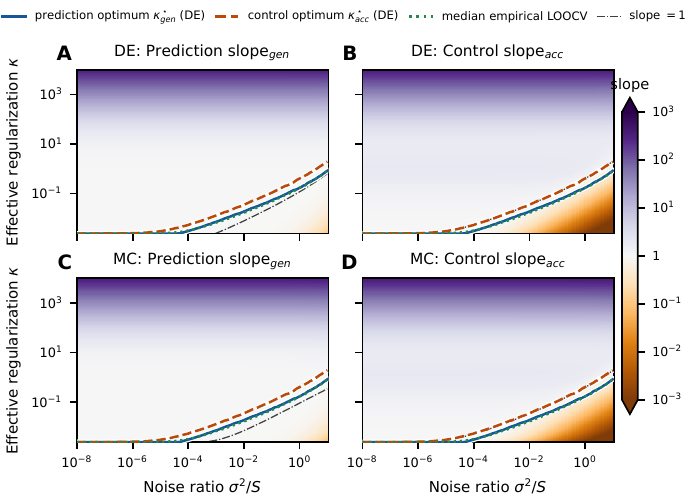}
\caption{\textbf{Slope landscapes}, layout as in
Fig.~\ref{fig:supp-pixel-de-mc}: true-on-fitted slope for generalization
(left) and $\mathrm{slope}_{acc}=N/D$ for accentuation (right); color is
logarithmic and centered on the calibrated value $1$ (dash-dotted contour).
Strong shrinkage makes both slopes exceed one.  Below the prediction-optimal
path the generalization slope falls by at most about one order of magnitude,
whereas the accentuation slope falls by up to four: the accentuated images move
the teacher far less than the student predicts.}
\label{fig:supp-pixel-slope}
\end{figure}

\begin{figure}[tbp]
\centering
% Source: CR/figures/vanhateren_landscape/supp/supp_landscape_error_lam.pdf
\includegraphics[width=\linewidth]{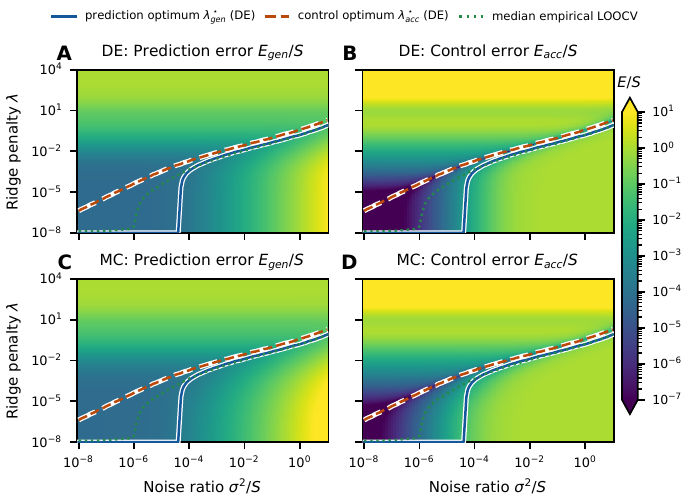}
\caption{\textbf{Error landscapes against the ridge penalty $\lambda$}
($\alpha=n\lambda$) instead of the effective penalty $\kappa$; data, panels
and lines as in Fig.~\ref{fig:supp-pixel-de-mc}.  Because $d>n$, all
$\lambda\lesssim10^{-4}$ map onto the near-ridgeless floor of $\kappa$, so
this view resolves the low-noise corner that the $\kappa$ view compresses.
There the prediction optimum is ridgeless ($\lambda^\star_{gen}$ at the grid
floor for $\sigma^2/S\lesssim5\times10^{-5}$), whereas the control optimum
$\lambda^\star_{acc}$ shrinks in proportion to the noise along a deep valley of
$E_{acc}$: at $\sigma^2/S=10^{-6}$ the two optima differ 4000-fold in
$\lambda$ but only by 3\% in $\kappa$.  For $\sigma^2/S\ge10^{-3}$,
$\lambda^\star_{acc}\approx2$--$2.5\,\lambda^\star_{gen}$.}
\label{fig:supp-pixel-lambda}
\end{figure}

\begin{figure}[ht]
\centering
% Source: CR/notebooks/outputs/pixel_ridge/vanhateren_selection_estimation/selection_vs_estimation_extended_with_sklearn_cv.pdf
% Replotted at print size by notes/replot_selection_vs_estimation.py from figures/supp/sources/selection_*.csv
% (in-figure title and footnotes moved to the caption).
\includegraphics[width=\linewidth]{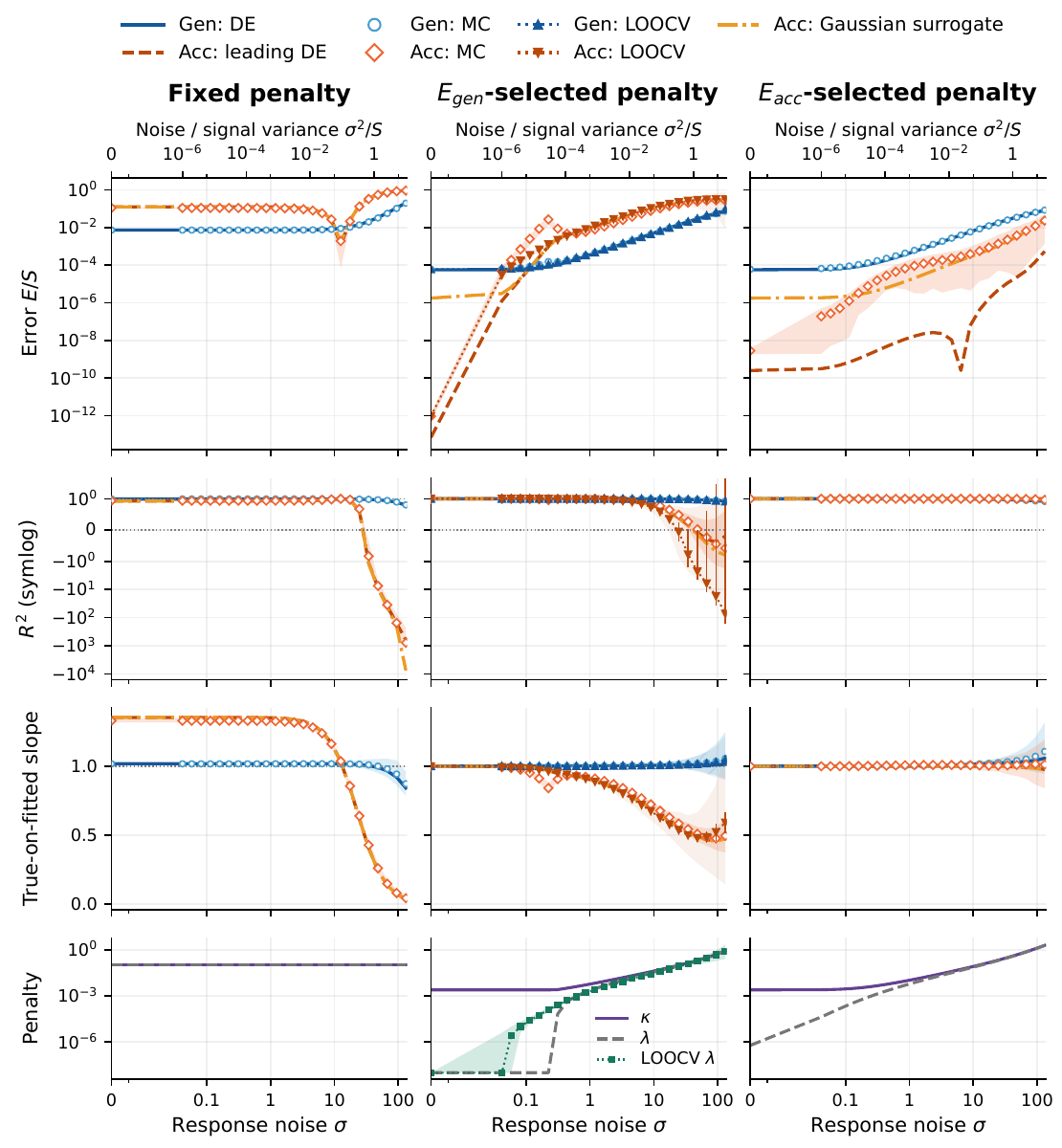}
\caption{\textbf{Fixed, prediction-selected and control-selected penalties
along the noise axis} (disk teacher on the van~Hateren dataset, $d=10^4$, $n=10^3$).
Columns: fixed regularization; penalty minimizing the DE of $E_{gen}$ (with
empirical LOOCV in triangles); penalty minimizing $E_{acc}$ (Gaussian
oracle).  Rows: normalized error, $R^2$ (symlog), true-on-fitted slope, and
the selected $\kappa$ and $\lambda$.  Blue: generalization; orange:
accentuation, leading DE (dashed), Gaussian surrogate
(App.~\ref{sec:app-ratio-gaussian}; dash-dot) and Monte Carlo (markers: mean
of 100 trials; bands: 10--90\% of trials).
Error bars: $\pm2$ SE.  The Gaussian surrogate uses 8{,}192 draws,
with $R^2_{acc}$ computed from per-draw inverse slopes.  Triangles with dotted
lines (middle column only): empirical leave-one-out CV (scikit-learn), with
hatched bands for its 10--90\% range over trials and its selected $\lambda$ in
green.  At the prediction-selected penalty
the accentuation $R^2$ turns negative at high noise. At the control-selected
penalty the leading DE underestimates the accentuation error by orders of
magnitude, and the Gaussian surrogate is needed.}
\label{fig:supp-pixel-selection}
\end{figure}

% Q6 (decide later): synthetic isotropic / power-law validation of the
% generalization, accentuation and peer DEs (figures/peer_validation/
% r2_peer_validation.png; figures/model_selection/cv_selected_r2.png).
% \label{fig:supp-synthetic-validation}

% Flush this subsection's figures before the next one.
\clearpage

% ---------------------------------------------------------------------------
\subsection{Linear feature ridge: the prediction-null family}
\label{sec:app-ext-gauge}
% Supports Fig.~\ref{fig:feature} (Sec.~\ref{sec:feature}).
% Theory: App.~\ref{sec:app-gauge-fragility} (Prop.~\ref{prop:app-feature-gauge},
% Cor.~\ref{cor:mr-rotation}); full dependency graph stays in theory as
% Fig.~\ref{fig:summary_stats_dep_graph}.  Methods: App.~\ref{sec:app-methods-feature}.
% \todo{Short text: continuous rotation from top-$p$ PC projectors
% (Fig.~\ref{fig:app-null-rotation}); random draws from the family
% (Fig.~\ref{fig:supp-null-random}); a single-row rotation at small $p$
% (Fig.~\ref{fig:supp-null-givens}).}

\begin{figure}[ht]
\centering
% [Polish] Previous images (two stacked PNGs):
% \includegraphics[width=1\linewidth]{figures/VanHateren_Top500PC_prediction_null_feature_rotation}\\
% \includegraphics[width=1\linewidth]{figures/VanHateren_Top100PC_prediction_null_feature_rotation}
% Replotted at print size by notes/replot_null_rotation_figures.py from
% figures/supp/sources/vanhateren_top_pc_tail_rotation_summary.csv (in-figure title and footnote moved to the caption).
\includegraphics[width=\linewidth]{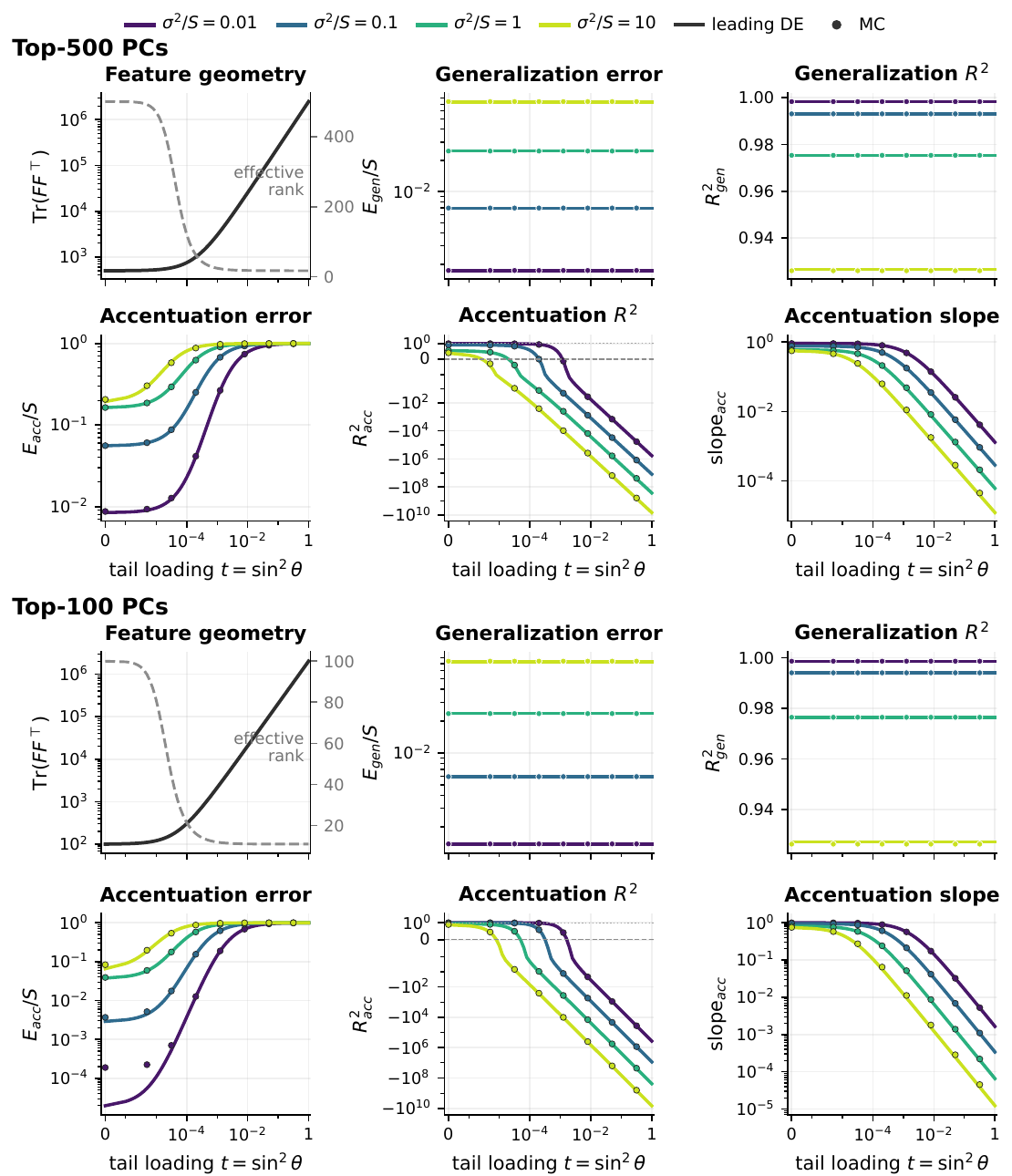}
\caption{\textbf{Continuous prediction-null rotation on van Hateren images}
{(similar to the construction of Corollary~\ref{cor:mr-rotation}, extended to a generic teacher)}, starting from the top-500 (top) and
top-100 (bottom) PC projectors and rotating their null part {(the component orthogonal to $\Sigma^{1/2}\bstar$ and $\Sigma^{-1/2}\bstar$)} into the
spectral tail.  Generalization error, $R^2_{gen}$ and the selected penalty are
exactly constant in the tail loading $t$, while $\operatorname{Tr}(FF^\top)$,
accentuation error, $R^2_{acc}$ and slope change by orders of magnitude.
Lines: leading DE; markers: finite-$n$ Monte Carlo.
{Colors: noise level $\sigma^2/S$; dashed gray in the first panel:
effective rank of $FF^\top$.  At $t=0$, $F$ is the unwhitened top-$p$ PC
projector, which carries $99.998\%$ ($p=500$) and $99.96\%$ ($p=100$) of the
signal variance; $F\Sigma F^\top$, $F\Sigma\bstar$ and $F\bstar$ stay fixed
along the rotation.}}
\label{fig:app-null-rotation}
\end{figure}

\begin{figure}[tbp]
\centering
% Source: CR/figures/null_rotations/vanhateren_null_givens_full_metrics_paper.pdf
% Script: CR/scripts/plot_vanhateren_null_givens_paper.py (data:
% tables/vanhateren_null_rotation_gap_summary.csv)
% Replotted in the style of Figs. app-null-rotation / supp-null-random by notes/replot_null_rotation_figures.py
% from figures/supp/sources/vanhateren_null_rotation_gap_summary.csv (same data, panels and letters).
\includegraphics[width=\linewidth]{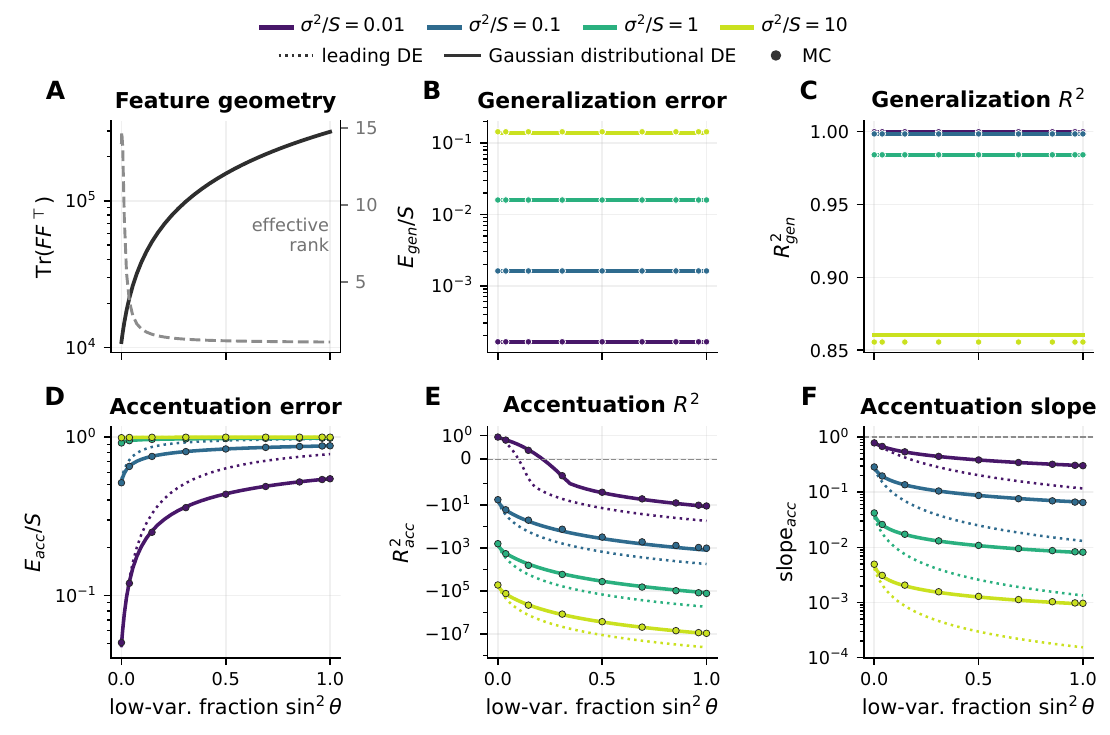}
\caption{\textbf{Rotating a single prediction-null row ($p=16$).}  One
feature row turns from a high-variance direction (PC rank 21) to a
low-variance one (PC rank 9500; input-variance ratio $3\times10^4$), all other
rows fixed, so that $\Sigma_F$, $F\Sigma\bstar$ and $F\bstar$ stay constant.
Colors: $\sigma^2/S=0.01,0.1,1,10$.
\textbf{A}.~$\operatorname{Tr}(FF^\top)$ grows 27-fold while the effective
rank of $FF^\top$ falls from 14 to 1.
\textbf{B,\ C}.~$E_{gen}/S$ and $R^2_{gen}$ are exactly invariant.
\textbf{D--F}.~$E_{acc}/S$, $R^2_{acc}$ and slope$_{acc}$ degrade
monotonically; at $\sigma^2/S=0.01$, $R^2_{acc}$ falls from $0.93$ to $-11$.
Because $FF^\top$ is dominated by one row, the control ratio does not
concentrate: the leading DE (dotted) overstates the loss, whereas the
Gaussian distributional DE (solid; App.~\ref{sec:app-ratio-gaussian}) tracks
Monte Carlo (markers: 500 trials; mean, median for $R^2_{acc}$).  Penalty
fixed at the DE-selected prediction optimum.}
\label{fig:supp-null-givens}
\end{figure}

\begin{figure}[tbp]
\centering
% Data: notes/run_vanhateren_p500_haar_null_frames.py (run in the code repo; summary in
% figures/supp/sources/vanhateren_p500_haar_null_frame_summary.csv).
% Plot: notes/replot_null_rotation_figures.py: haar_maps.
\includegraphics[width=\linewidth]{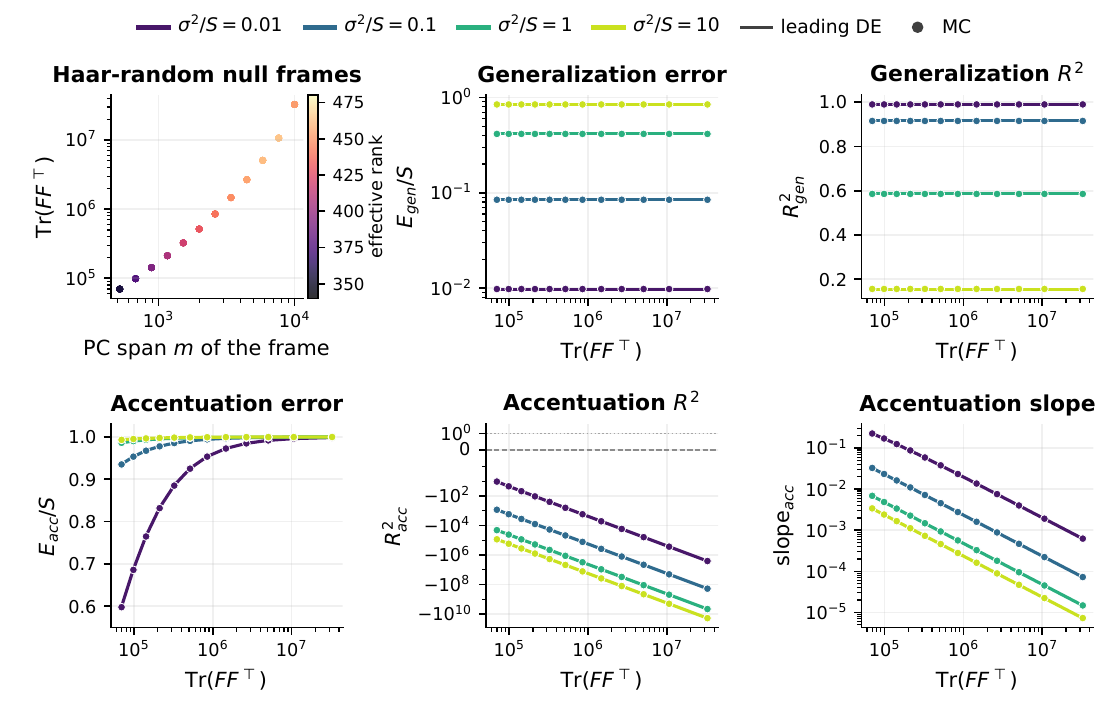}
\caption{\textbf{Random members of the prediction-null family ($p=500$,
$n=1000$).}
% [Polish] Previous version:
% {\color{red}In whitened coordinates $A=F\Sigma^{1/2}$, the first feature row is
% the teacher direction and the other 499 rows are a single Haar-random
% orthonormal frame of the span of the leading $m$ PCs, constrained to be
% orthogonal to $\Sigma^{1/2}\bstar$ and $\Sigma^{-1/2}\bstar$, so that
% $\Sigma_F$, $F\Sigma\bstar$ and the teacher overlap $F\bstar$ are fixed
% ($m=520$ to $10^4$ in 12 log-spaced steps, 25 draws each; $m=d=10^4$ is a
% Haar-random element of the whole family).  Colors: $\sigma^2/S=0.01,0.1,1,10$.
% Top: $\operatorname{Tr}(FF^\top)$ against $m$ (color: effective rank of
% $FF^\top$), and $E_{gen}/S$ and $R^2_{gen}$, identical for all 300 maps.
% Bottom: $E_{acc}/S$, $R^2_{acc}$ and slope$_{acc}$ are set by
% $\operatorname{Tr}(FF^\top)$, with negligible spread among draws at the same
% $m$, and degrade as the frame reaches into lower-variance PCs.  For the
% unrestricted frame ($m=d$) at $\sigma^2/S=0.01$, $R^2_{gen}=0.99$ while
% $R^2_{acc}\approx-2.6\times10^{6}$ and slope$_{acc}\approx6\times10^{-4}$.}
All 300 feature maps $F$ share the same $\Sigma_F=I$,
$F\Sigma\bstar$ and teacher overlap $F\bstar$, and hence the same prediction;
they differ only in $FF^\top$.
\emph{Sampling.}  One feature (row in $F$) is the teacher readout.  The other 499 are a
random set of unit-variance, mutually uncorrelated features that are built
from the leading $m$ image PCs only, are uncorrelated with the target and
orthogonal to $\bstar$; the set is drawn uniformly among all such sets (a
Haar-random orthonormal frame in the whitened coordinates $F\Sigma^{1/2}$).
A larger $m$ lets the features use lower-variance PCs: $m$ takes 12
log-spaced values from 520 to $d=10^4$, with 25 draws each, and at $m=d$ the
draw is uniform over the whole prediction-null family.
Colors: $\sigma^2/S=0.01,0.1,1,10$.
\emph{Top.}  $\operatorname{Tr}(FF^\top)$ grows with $m$ (color: effective
rank of $FF^\top$), while $E_{gen}/S$ and $R^2_{gen}$ are identical for all
maps.
\emph{Bottom.}  $E_{acc}/S$, $R^2_{acc}$ and slope$_{acc}$ depend on the map
only through $\operatorname{Tr}(FF^\top)$ (the 25 draws at each $m$
coincide) and worsen as $m$ grows.  A typical member of the family ($m=d$)
at $\sigma^2/S=0.01$ predicts with $R^2_{gen}=0.99$ but controls with
$R^2_{acc}\approx-2.6\times10^{6}$ and slope$_{acc}\approx6\times10^{-4}$.
\emph{Summary.}  Mixing features among the leading PCs is comparatively
benign (at $m=520$, slope$_{acc}\approx0.23$), whereas rotating them into
low-variance PCs is what destroys control: from $m=520$ to $m=d$,
$\operatorname{Tr}(FF^\top)$ grows about 470-fold and slope$_{acc}$ falls
about 360-fold, at unchanged prediction.
{Lines: leading DE; markers: exact finite-$n$ Monte Carlo
(2{,}000 fits; median over the 25 draws at each $m$).}}
\label{fig:supp-null-random}
\end{figure}

% Flush this subsection's figures before the next one.
\clearpage

% ---------------------------------------------------------------------------
\subsection{Peer review in the neuronal experiment}
\label{sec:app-ext-peer}
% Supports Sec.~\ref{sec:phenomena} (recognition without generation) and the
% peer-review paragraph of Sec.~\ref{sec:pixel}.  Theory:
% App.~\ref{sec:app-peer-review}, \ref{sec:app-peer-shared}.
% Methods: App.~\ref{sec:app-methods-peer}.
% \todo{Short text: generator $\times$ reviewer matrices; self (diagonal) vs.\
% peer (off-diagonal) distributions and tests.}

\begin{figure}[ht]
\centering
% Source: CR/figures/nonlinear_control/neural_peer_review/peer_review_four_metrics_jacob_order_2x2.pdf
% Script: CR/explorations/nonlinear_control/plot_neural_peer_review.py --jacob-order --grid
\includegraphics[width=\linewidth]{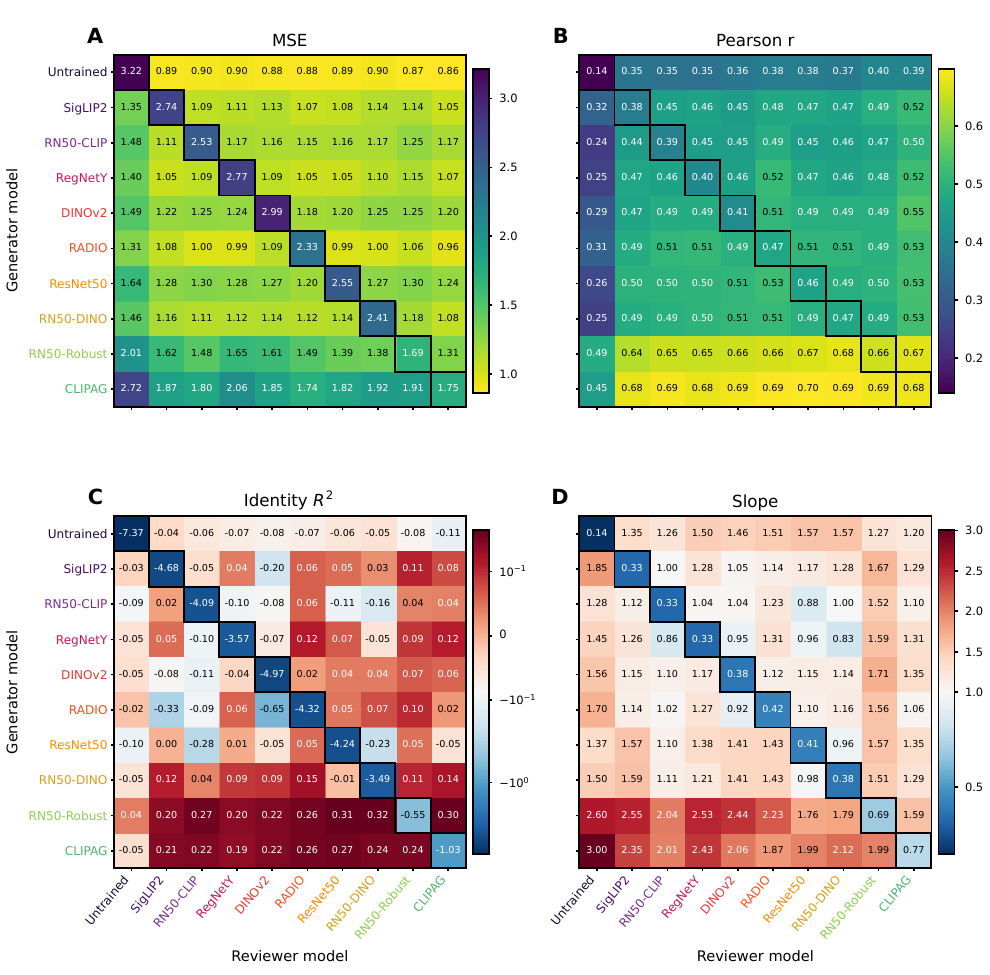}
\caption{\textbf{Neuronal peer review.}  Rows: model that generated the
accentuated images; columns: model whose predictions are compared with the
measured responses; boxed diagonal: self-evaluation.  Each cell is the
equal-weight mean over 25 sites, with predictions mapped to the control
session by the frozen site affine map.
\textbf{A}.~MSE.
\textbf{B}.~Pearson $r$.
\textbf{C}.~Identity $R^2$ (symlog color scale).
\textbf{D}.~OLS slope of measured on predicted response (color centered at
one).
Self-evaluation has slope below one and strongly negative $R^2$ for every
model, whereas peer slopes are mostly above one (Sec.~\ref{sec:pixel}).
Methods: App.~\ref{sec:app-methods-peer}.}
\label{fig:supp-neural-peer-matrix}
\end{figure}

\begin{figure}[ht]
\centering
% Source: CR/figures/nonlinear_control/neural_peer_review/peer_review_self_vs_peer_vertical.pdf
% Script: CR/explorations/nonlinear_control/plot_peer_review_self_vs_peer.py --vertical
% Statistics: CR/tables/nonlinear_control/biological_validation/PEER_REVIEW_SELF_VS_PEER_RESULTS.md
\includegraphics[width=\linewidth]{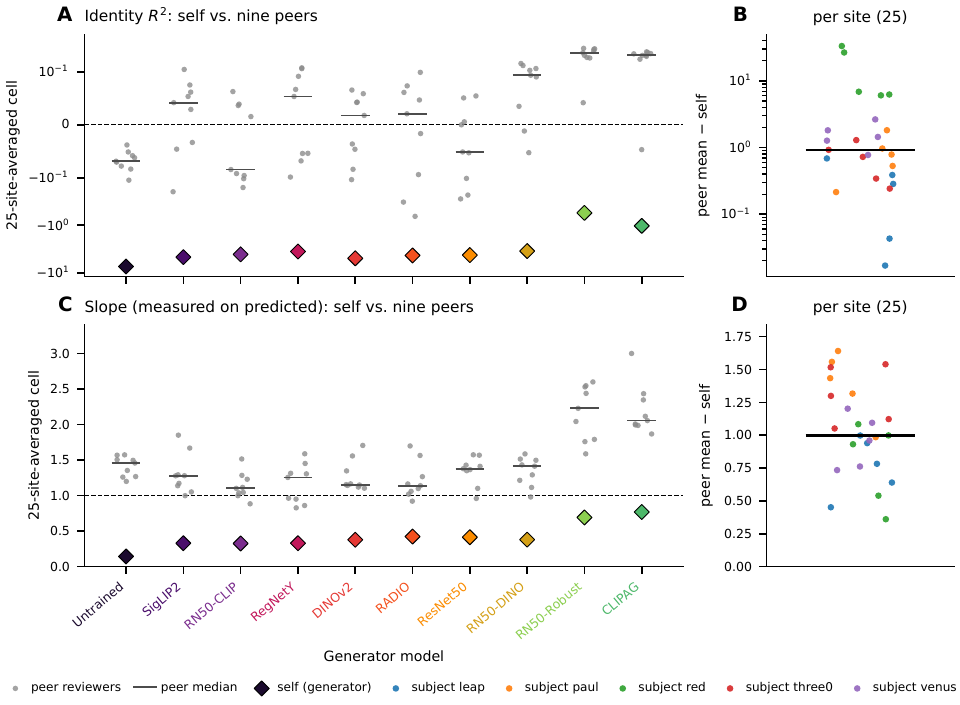}
\caption{\textbf{Self-evaluation versus peer review.}  Top row: identity
$R^2$; bottom row: slope.
\textbf{A,\ C}.~For each generator model, the self cell (diamond) and the nine
peer reviewers (gray dots; bar: median), from the 25-site-averaged matrices of
Fig.~\ref{fig:supp-neural-peer-matrix}C,\ D ($R^2$ on a symlog axis).  Every self slope is below one and
every self $R^2$ is negative; 80 of 90 peer slopes exceed one.  Over matrix
cells, peer versus self: $R^2$ $0.04$ $[-0.06,0.10]$ versus $-4.17$
$[-4.59,-3.51]$, slope $1.35$ $[1.14,1.59]$ versus $0.38$ $[0.33,0.42]$
(median [IQR]).
\textbf{B,\ D}.~Paired site contrasts for the same metric (mean over peer
cells minus mean over self cells; log axis in B, linear from zero in D; bar:
median), colored by subject: all 25 sites favor peer review on both metrics.
Reviewer-label permutation $p<5\times10^{-6}$; with five subjects the exact
sign-flip test attains its minimum $p=0.0625$.
Methods: App.~\ref{sec:app-methods-peer}.}
\label{fig:supp-neural-self-vs-peer}
\end{figure}

% Flush this subsection's figures before the next one.
\clearpage

% ---------------------------------------------------------------------------
\subsection{Nonlinear gradient diagnostic: full comparison}
\label{sec:app-ext-nonlinear}
% Supports Fig.~\ref{fig:nonlinear-biological-validation} (Sec.~\ref{sec:nonlinear}).
% Theory: App.~\ref{sec:app-nonlinear-diagnostic}.
% Methods: App.~\ref{sec:app-methods-models}, \ref{sec:app-methods-nonlinear},
% \ref{sec:app-methods-stats}.
% \todo{Short text: per-model gradient geometry; all estimators and
% neighborhood scales; dependence on smoothing scale; robustness to
% residualization, predictor transform and session endpoint.}

\begin{figure}[ht]
\centering
% Source: CR/figures/nonlinear_control/scale_energy/model_exact_energy_bars.pdf
% Replotted by notes/replot_model_geometry_figures.py with the model order, names and palette of main Fig. 5
% (data: figures/supp/sources/model_exact_energy_summary.csv, subject_exact_energy.csv).
\includegraphics[width=\linewidth]{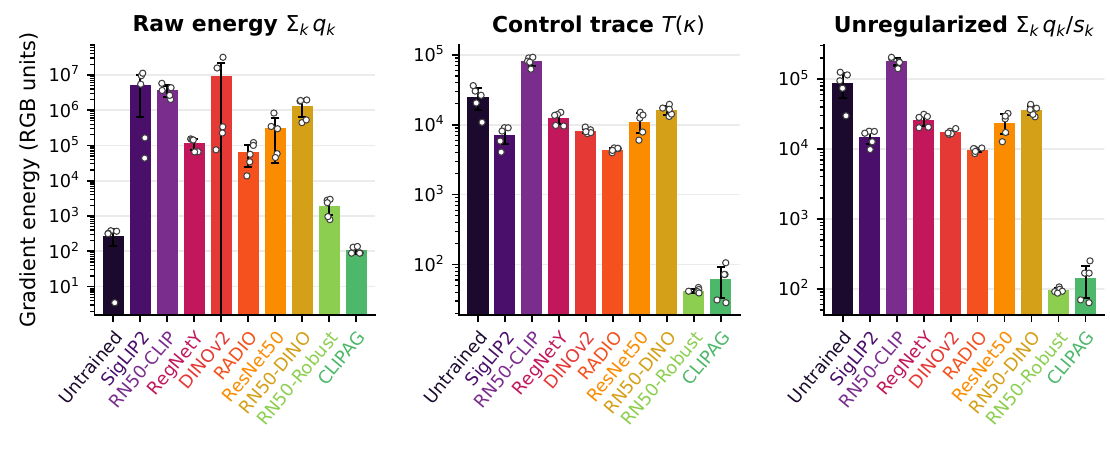}
\caption{\textbf{Exact local gradient energy of the ten encoding models}:
raw energy $\sum_kq_k$, control trace $T(\kappa)$ at matched
$\mathrm{df}_2=375$, and unregularized trace $\sum_kq_k/s_k$, with
$q_k=\|J_\phi^\top v_k\|^2$ in RGB $[0,1]$ coordinates.  Bars: mean of five
subject means (each over 5 sites $\times$ 10 seed images); dots: subjects;
error bars: $\pm2$ subject-level SE.  The two adversarially trained models
(RN50-Robust, CLIPAG) have a control trace two to three orders of magnitude
below the others.}
\label{fig:supp-model-energy}
\end{figure}

\begin{figure}[ht]
\centering
% Source: CR/figures/nonlinear_control/model_pc_spectra/pc_spectra_overview.pdf
% Per-model versions (one line per layer geometry, for later selection):
%   CR/figures/nonlinear_control/model_pc_spectra/pc_spectra_<model>.pdf
% Script: CR/explorations/nonlinear_control/plot_model_pc_spectra.py (--df2 375)
% Data: $STORE_DIR/Projects/AccentuationPredRMT/nonlinear_control/mass_v1/geometry/*/summary.npz
% Table: CR/tables/nonlinear_control/model_pc_spectra_summary.csv
% Replotted by notes/replot_model_geometry_figures.py with the model order, names and palette of main Fig. 5.
% Curves exported from the raw summary.npz archives by notes/export_pc_spectra_curves.py
% (figures/supp/sources/pc_spectra_overview_curves.csv); they reproduce model_pc_spectra_summary.csv exactly.
\includegraphics[width=\linewidth]{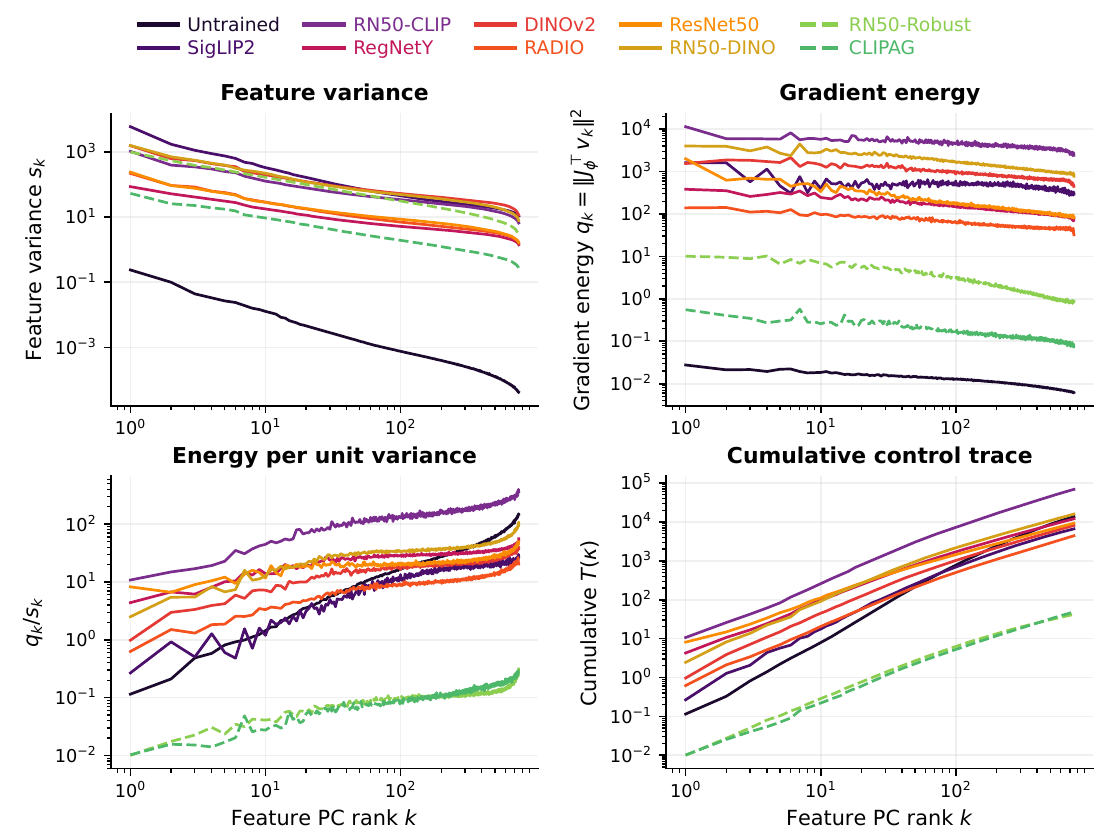}
\caption{\textbf{PC-resolved gradient geometry of the ten encoding models.}
Row-wise from top left: training feature variance $s_k$, exact local gradient energy
$q_k=\|J_\phi^\top v_k\|^2$ (mean over the ten seed images), their ratio
$q_k/s_k$, and the cumulative control trace
$\sum_{j\le k}s_jq_j/(s_j+\kappa)^2$ at the penalty giving
$\mathrm{df}_2=375$, against feature PC rank.  Each curve is the site-weighted
log-mean over the layer geometries a model uses across the 25 sites (84
geometries in total).  The adversarially trained models (dashed) have
$q_k/s_k$ one to three orders of magnitude below the others at every rank,
so feature-space estimation noise back-propagates to little pixel-gradient
energy; for the other models the ratio grows toward the tail and the trace
accumulates over hundreds of PCs.}
\label{fig:supp-model-spectra}
\end{figure}

\begin{figure}[ht]
\centering
\includegraphics[width=\linewidth]{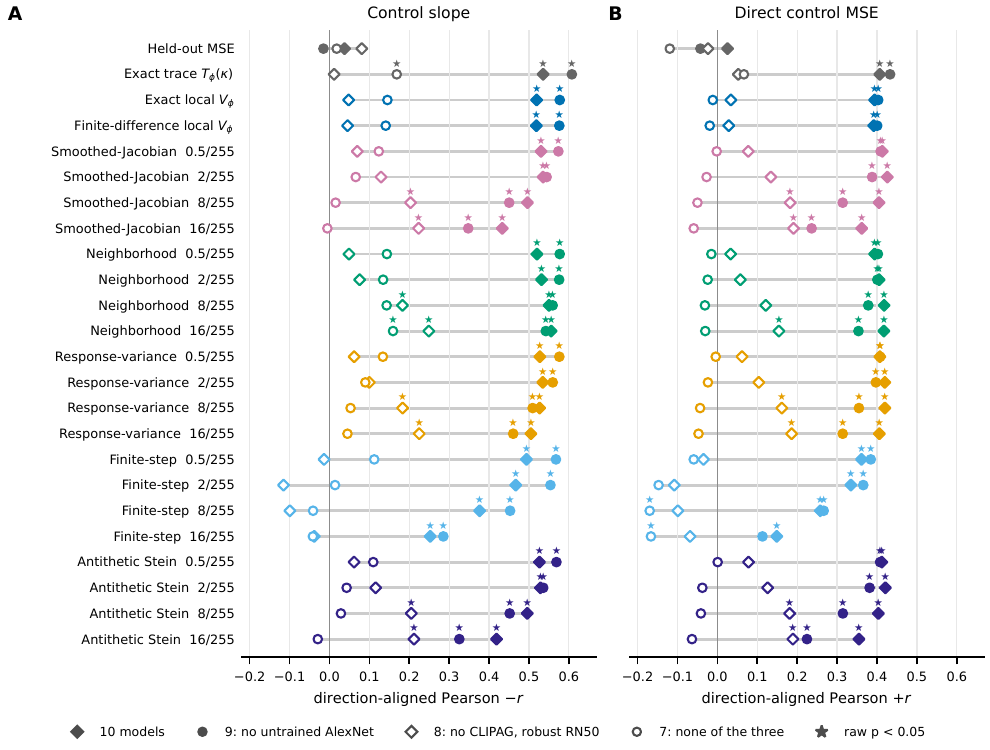}
\caption{\textbf{All candidate predictors of biological control.}
Same convention and markers as
Fig.~\ref{fig:nonlinear-biological-validation}D, whose seven predictors are
a subset of panel A: raw $\log_{10}$ predictor against the control outcome
minus its fixed all-10-model site mean, direction-aligned Pearson correlation
(sign flipped for control slope, so positive is the predicted direction),
with predictions passed through the cross-session affine map
(Eq.~\ref{eq:app-cross-session-affine}).
\textbf{A}.~Control slope.
\textbf{B}.~Direct control MSE.
Estimators (App.~\ref{sec:app-nonlinear-diagnostic}): held-out MSE, exact
trace $T_\phi(\kappa)$, exact and finite-difference local $V_\phi$, and
smoothed-Jacobian, neighborhood, response-variance, finite-step
(Eq.~\ref{eq:nonlinear-neighborhood-estimators}) and antithetic Stein
(Eq.~\ref{eq:nonlinear-stein-estimator}) versions of
$V_\phi$ at neighborhood scales $0.5$--$16/255$.
Markers: all 10 models (filled diamond, $n=250$ site--model pairs), without
the untrained AlexNet (filled circle), without CLIPAG and robust RN50 (open
diamond), without all three (open circle); stars: raw two-sided $p<0.05$.
The one-sided Stein estimator is not shown: it is numerically unstable, with
Monte Carlo noise so large that the estimated trace is negative for 60--217
of the 250 pairs depending on the scale, at $R=64$ probe directions
(App.~\ref{sec:app-methods-nonlinear}).
Statistics: App.~\ref{sec:app-methods-stats}.}
\label{fig:supp-nonlinear-benchmark}
\end{figure}

\begin{figure}[ht]
\centering
% [Polish] Top panel (site_centered_neighborhood_correlations.png) removed; caption rewritten.
% Previous version:
% % Source: CR/figures/nonlinear_control/biological_validation/site_centered_neighborhood_correlations.png
% \includegraphics[width=0.85\linewidth]{figures/supp/site_centered_neighborhood_correlations.png}\\[4pt]
% % Source: CR/figures/nonlinear_control/forward_noise/noise_geometry.pdf
% \includegraphics[width=0.85\linewidth]{figures/supp/noise_geometry.pdf}
% \caption{\textbf{Dependence on the neighborhood scale $\tau$.}
% Top: site-centered Spearman correlation of neighborhood $V_\phi$ with control
% slope and with direct control MSE against $\tau$, for three endpoint
% definitions (control session with matched images; encoding session with
% matched or all 195 held-out images), with all models (dashed) and without the
% robust models (solid).  Bottom: neighborhood estimators of the trace relative
% to the exact local trace for four models at matched $\mathrm{df}_2=375$ (10
% seeds; error bars $\pm2$ MC SE).  For standard networks smoothing removes
% most of the local gradient energy, whereas for the robust networks it barely
% changes it.}
% Replotted by notes/replot_noise_geometry.py from figures/supp/sources/noise_geometry_trace_summary.csv
% (names and colors as in Fig. supp-nonlinear-benchmark).
\includegraphics[width=\linewidth]{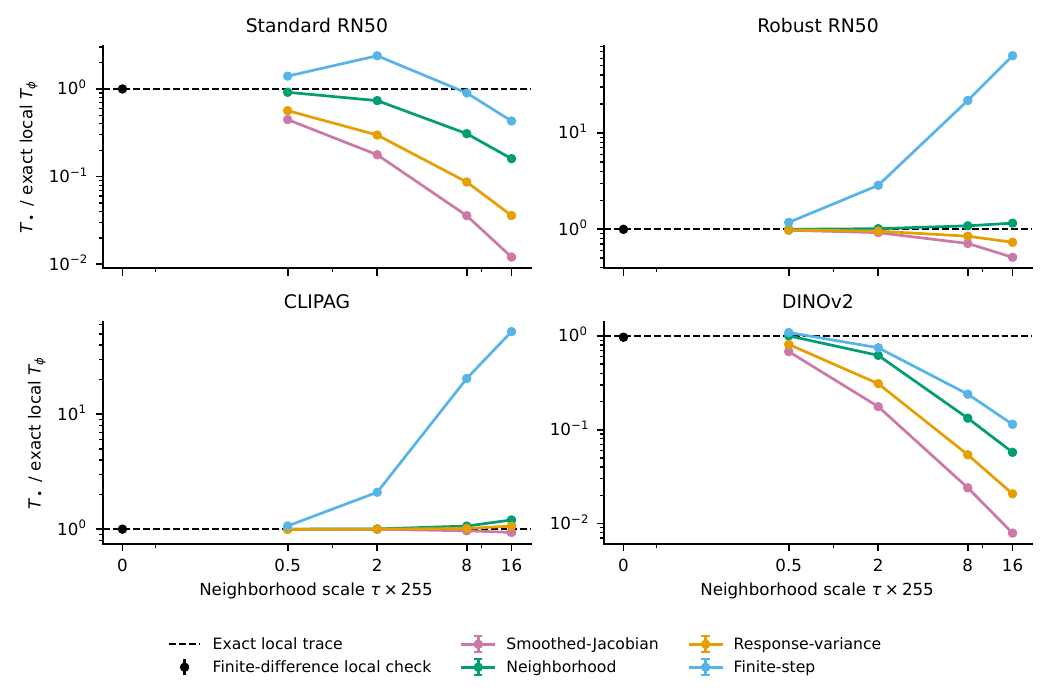}
\caption{\textbf{Dependence of the gradient trace on the neighborhood scale $\tau$.}
The finite-neighborhood traces
$T_{\bullet}=\sum_k\frac{s_k}{(s_k+\kappa)^2}M_{\bullet,k}$
(Eq.~\ref{eq:nonlinear-neighborhood-estimators}), divided by the exact local
trace $T_\phi(x_0,\kappa)$ (Eq.~\ref{eq:nonlinear-local-fragility}; dashed
line), against the noise SD $\tau$ (in units of $1/255$) for four models at
matched $\mathrm{df}_2=375$; mean over 10 seed images $x_0$; every point
carries a $\pm2$ Monte Carlo SE error bar, which is $0.2$--$4\%$ of its value
and hidden by the marker.  Curves, named as in Fig.~\ref{fig:supp-nonlinear-benchmark}, with
$z\sim\mathcal N(0,I)$:
smoothed-Jacobian (pink),
$M_{smooth,k}=\|\E_z[J_\phi(x_0+\tau z)^\top v_k]\|^2$;
neighborhood (green),
$M_{neighbor,k}=\E_z\|J_\phi(x_0+\tau z)^\top v_k\|^2$;
response-variance (orange),
$M_{var,k}=\tau^{-2}\Var_z[v_k^\top\phi(x_0+\tau z)]$;
finite-step (blue),
$M_{step,k}=\tau^{-2}\E_z[(v_k^\top\phi(x_0+\tau z)-v_k^\top\phi(x_0))^2]$.
Black dot at $\tau=0$: finite-difference check of the exact local trace.
For the standard RN50 and DINOv2, gradients vary in direction across the
neighborhood and largely cancel on averaging, so the smoothed-Jacobian trace
falls to about $1\%$ of the local trace at $16/255$; for the robust RN50 and
CLIPAG it retains $51\%$ and $94\%$.  The finite-step version also contains
the mean drift of the response, which dominates at large $\tau$ for the two
robust models.}
\label{fig:supp-smoothing-scale}
\end{figure}

\begin{figure}[tbp]
\centering
% Source: CR/figures/nonlinear_control/biological_validation/robustness_benchmark_main.pdf
% Script: CR/explorations/nonlinear_control/plot_robustness_benchmarks.py
% (tables/nonlinear_control/biological_validation/robustness_benchmark_main.csv)
% Not included (superseded): site_centered_predictor_benchmark_encoding_session.png;
% session_endpoint_image_bootstrap.png (sign conflict, issue F4).
\includegraphics[width=\linewidth]{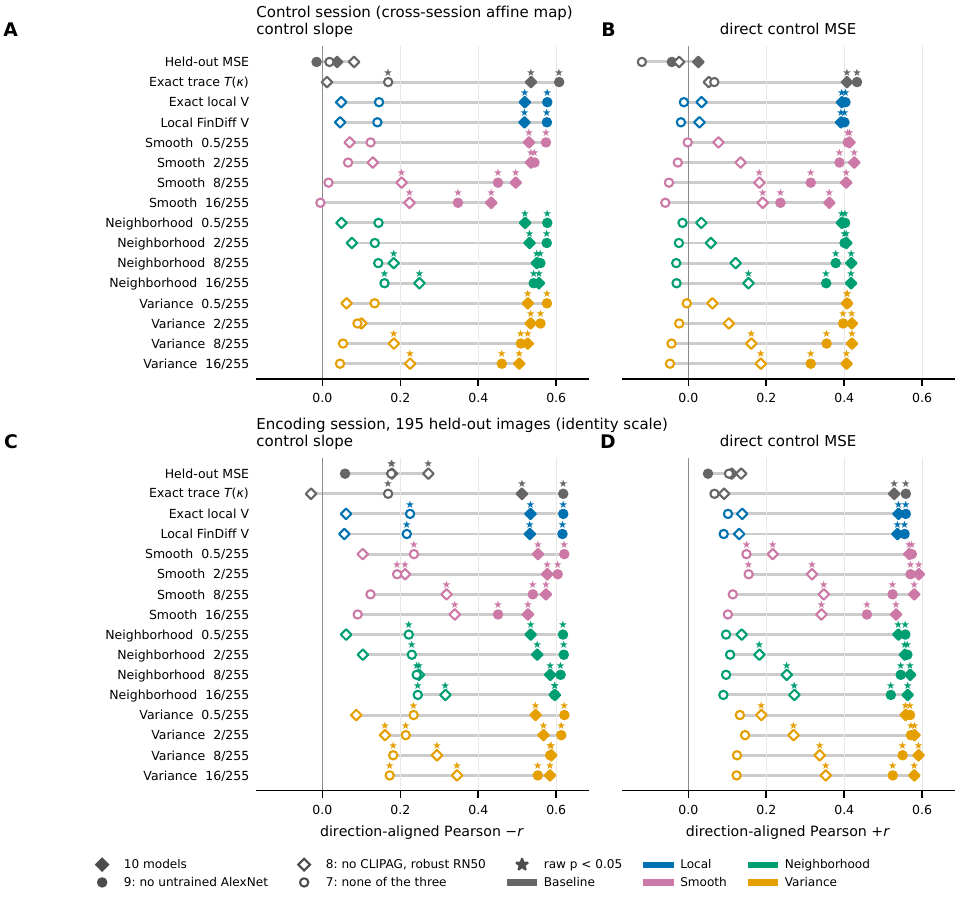}
% [Polish] Previous caption:
% \caption{\textbf{Robustness of the model ranking to the endpoint.}  Same
% convention as Fig.~\ref{fig:nonlinear-biological-validation}D: raw
% $\log_{10}$ predictor against the outcome minus its fixed all-10-model site
% mean; direction-aligned Pearson correlation (sign flipped for control slope,
% so positive is the predicted direction).
% \textbf{A,\,B}~Control session with the cross-session affine map
% (Eq.~\ref{eq:app-cross-session-affine}); A extends
% Fig.~\ref{fig:nonlinear-biological-validation}D to more estimators, B uses the
% direct control MSE.
% \textbf{C,\,D}~Encoding-session endpoint: held-out MSE and $V_\phi$ evaluated
% on the 195 held-out encoding-session images, outcomes on the upstream
% (identity) scale without the affine map.  Markers: all 10 models (filled
% diamond), without the untrained AlexNet (filled circle), without CLIPAG and
% robust RN50 (open diamond), without all three (open circle); stars: raw
% $p<0.05$.  For 9--10 models, the exact trace, exact local $V_\phi$ and
% neighborhood $V_\phi$ ($16/255$) reach $r=0.35$--$0.62$ at both endpoints and
% for both outcomes, while held-out MSE stays at or below $0.18$.
% Spearman and predictor-residualized versions:
% Figs.~\ref{fig:supp-nonlinear-robustness-spearman}
% and~\ref{fig:supp-nonlinear-robustness-resid}.}
\caption{\textbf{Robustness of the model ranking to the session of the
held-out error and to the affine map.}  Same convention as
Fig.~\ref{fig:nonlinear-biological-validation}D: raw $\log_{10}$ predictor
against the outcome minus its fixed all-10-model site mean; direction-aligned
Pearson correlation (sign flipped for control slope, so positive is the
predicted direction).
{Columns: control slope (A,\ C) and direct control MSE (B,\ D),
both measured on the accentuated images.  Rows differ in two things only:
which session supplies the held-out natural-image error $E_{val}$, which is
the ``Held-out MSE'' predictor and the prefactor of $V_\phi=E_{val}T/n$, and
whether model predictions pass through the cross-session affine map
(Eq.~\ref{eq:app-cross-session-affine}); the traces $T$ are identical.
\textbf{A,\ B}.~$E_{val}$ is computed against control-session responses to the
held-out natural images repeated in that session (22--50 per monkey), and
predictions are affine-mapped for both $E_{val}$ and the control outcomes; A
extends Fig.~\ref{fig:nonlinear-biological-validation}D to more estimators.
\textbf{C,\ D}.~$E_{val}$ is computed against encoding-session responses to
all 195 held-out natural images, and predictions are used unmapped (identity
scale) for both $E_{val}$ and the control outcomes.}
Markers: all 10 models (filled
diamond), without the untrained AlexNet (filled circle), without CLIPAG and
robust RN50 (open diamond), without all three (open circle); stars: raw
$p<0.05$.  {Row labels abbreviate the estimators of
Fig.~\ref{fig:supp-nonlinear-benchmark}: ``Exact local $V$'' and ``Local
FinDiff $V$'' are the exact and finite-difference local $V_\phi$; ``Smooth'',
``Neighborhood'' and ``Variance'' are the smoothed-Jacobian, neighborhood and
response-variance $V_\phi$ at the stated scale $\tau$.}  For 9--10 models, the exact trace, exact local $V_\phi$ and
neighborhood $V_\phi$ ($16/255$) reach $r=0.35$--$0.62$ in both rows and
for both outcomes, while held-out MSE stays at or below $0.18$.
Spearman and predictor-residualized versions:
Figs.~\ref{fig:supp-nonlinear-robustness-spearman}
and~\ref{fig:supp-nonlinear-robustness-resid}.}
\label{fig:supp-nonlinear-robustness}
\end{figure}

\begin{figure}[tbp]
\centering
% Source: CR/figures/nonlinear_control/biological_validation/robustness_benchmark_spearman.pdf
\includegraphics[width=\linewidth]{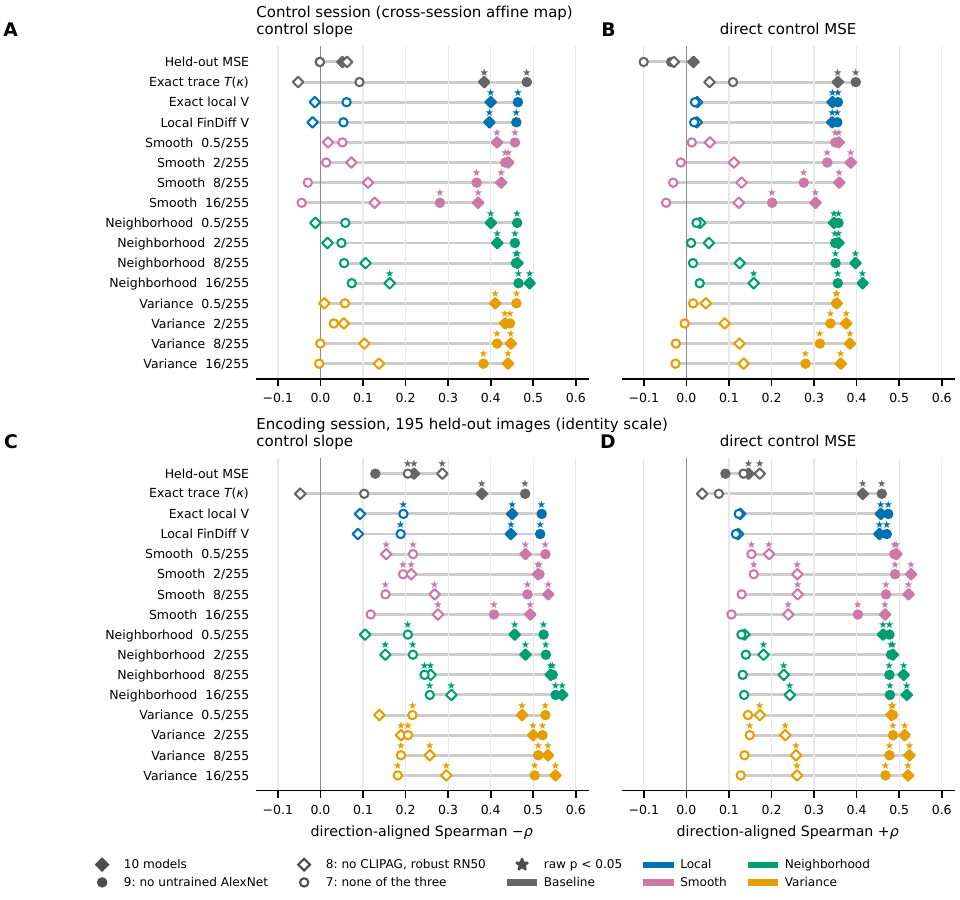}
\caption{\textbf{Rank-based version} of
Fig.~\ref{fig:supp-nonlinear-robustness}: identical, but with Spearman
$\rho$ instead of Pearson $r$ (stars: raw Spearman $p<0.05$).  The
geometry--control association is not driven by a few extreme values: for
9--10 models the same three predictors reach $\rho=0.34$--$0.57$, while
held-out MSE stays at or below $0.22$.}
\label{fig:supp-nonlinear-robustness-spearman}
\end{figure}

\begin{figure}[tbp]
\centering
% Source: CR/figures/nonlinear_control/biological_validation/robustness_benchmark_resid.pdf
\includegraphics[width=\linewidth]{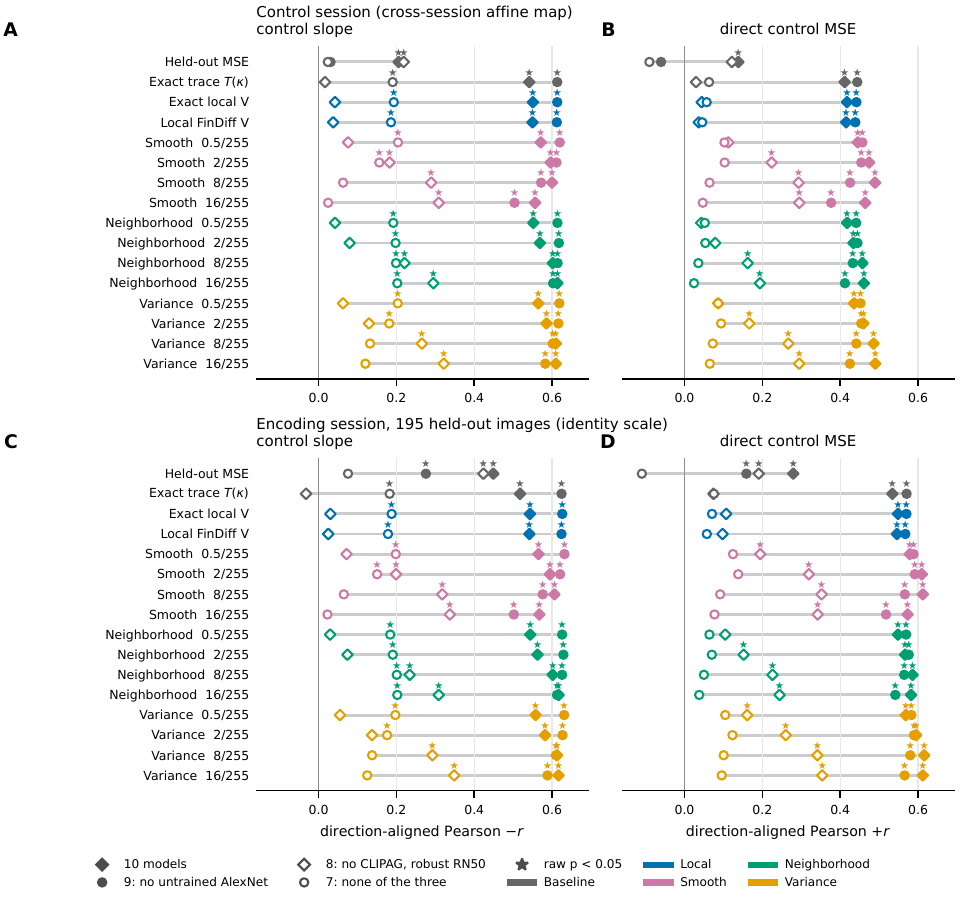}
\caption{\textbf{Predictor-residualized version} of
Fig.~\ref{fig:supp-nonlinear-robustness}: identical, but the $\log_{10}$
predictor is also centered on its fixed all-10-model site mean, so only
within-site differences between models enter on both axes.  The geometry
predictors change little ($r=0.41$--$0.63$ for 9--10 models).
% [Polish] Previous version:
% Held-out MSE
% gains a positive association here, up to $r=0.21$ in the control session and
% $0.45$ at the encoding endpoint, largest with the untrained AlexNet included;
% it vanishes for the seven conventional models ($r\le0.08$).
{Held-out MSE gains a positive association here, up to $r=0.21$
in A,\ B and $0.45$ in C,\ D, largest with the untrained AlexNet
included; it vanishes for the seven conventional models ($r\le0.08$).}}
\label{fig:supp-nonlinear-robustness-resid}
\end{figure}

\clearpage

% ---------------------------------------------------------------------------
% Appendix B: Detailed methods (empirical).
% Math lives in the theory appendix; this part gives data, settings and
% numerics.  Plan and sources: notes/appendix_outline_plan.md.
% ---------------------------------------------------------------------------

\section{Detailed methods}
\label{sec:app-methods}

% ---------------------------------------------------------------------------
\subsection{Natural-image data and covariance}
\label{sec:app-methods-images}
% Used by: Fig.~\ref{fig:phenomena} (bottom), Fig.~\ref{fig:pixel},
% Fig.~\ref{fig:feature}, App.~\ref{sec:app-ext-pixel}, \ref{sec:app-ext-gauge}.
% Source: CR/scripts/validate_vanhateren_disk_teacher.py (load_vanhateren_image,
% stage_vanhateren_uint8, compute_population_spectrum; staged 2026-08-18, log
% CR/logs/vanhateren_*); spectrum cache CR/tables/vanhateren_disk_teacher_spectrum.npz;
% disk teacher CR/scripts/validate_ffhq_disk_teacher.py:create_disk_teacher.
% Numbers below recomputed from the spectrum cache.
All pixel-space and linear-feature experiments on natural images (Figs.~\ref{fig:pixel}
and~\ref{fig:feature}; Apps.~\ref{sec:app-ext-pixel}, \ref{sec:app-ext-gauge})
share one image set, covariance and teacher.  The toy example of
Fig.~\ref{fig:phenomena} uses a separate, simpler pipeline
(App.~\ref{sec:app-methods-toy}).

\paragraph{Images and patches.}
We used the uncalibrated van Hateren natural-image database (\texttt{.iml}
files, $1024\times1536$ pixels, 16-bit big-endian luminance $L$).  Each image
was mapped to $\operatorname{round}\!\big(255\log(1+L)/\log 65536\big)/255\in[0,1]$,
i.e.\ log luminance quantized to eight bits.  From 4,000 randomly chosen
source images we drew $100\times100$ patches at uniformly random positions: a
\emph{training pool} of 2,000 patches (one from each of 2,000 images) and a
\emph{population pool} of 20,000 patches (ten from each of the other 2,000
images).  The two pools share no source image, so fitted models are always
evaluated on images from different photographs.  One crop per training image
keeps training samples independent: with 25 crops per image, correlated
sibling crops leaked through leave-one-out cross-validation, which then chose
the interpolating boundary of the penalty grid in 26 of 100 trials already
at $\sigma^2/S=0.03$.  Patches are vectorized in $\R^{d}$, $d=10^4$.

\paragraph{Population covariance.}
The population pool was centered once, and its empirical covariance
$\Sigma=\frac1{20{,}000}P^\top P$ ($P$: centered patch matrix) was
diagonalized on a GPU in single precision, $\Sigma=\sum_ks_k\uvec_k\uvec_k^\top$.
% NB (issue #26): covariance and eigh are computed in float32 in
% compute_population_spectrum; tail eigenvalues (~2e-6) are near float32
% resolution (eps*s_1 ~ 3.7e-6).  Recompute in float64 before final.
With 20,000 samples in $d=10^4$ dimensions all eigenvalues are positive; they span
7.2 decades ($s_1=30.7$, $s_d=2.0\times10^{-6}$, $\operatorname{Tr}\Sigma=46.9$).
The leading PC, essentially mean luminance, carries 65\% of the total
variance, the top 100 PCs 89\%.  This $\Sigma$ serves both as the covariance
entering every deterministic equivalent and as the evaluation distribution for
$E_{gen}$.

\paragraph{Disk teacher.}
The teacher $\bstar$ is the indicator of a centered disk of radius $0.3$ on
the $[-1,1]^2$ patch grid (radius $\approx15$ pixels; 692 pixels, so
$\|\bstar\|^2=692$), and $b_k=\uvec_k^\top\bstar$.  Its natural response
variance is $S=\sum_ks_kb_k^2=1736.34$.  The teacher is strongly structured
relative to the spectrum: the first PC carries 90.7\% of $S$ but only 7.4\% of
$\|\bstar\|^2$, and PCs beyond the 100th carry 13.8\% of $\|\bstar\|^2$ while
contributing $0.04\%$ of $S$.  It is this Euclidean teacher energy in
low-variance directions that prediction barely weights and accentuation
exposes.

% ---------------------------------------------------------------------------
\subsection{Toy teacher--student example}
\label{sec:app-methods-toy}
The linear example is a construction rather than a fit: it isolates the
geometry of Sec.~\ref{sec:setup} with two students that differ from the
teacher only along low-variance directions.

\paragraph{Images and covariance.}
We drew 12,000 random $100\times100$ patches from 500 van Hateren images
(image and patch positions fixed by seed 42).  Each source image was min--max
normalized to $[0,1]$ and a constant $0.15$ was subtracted; unlike
App.~\ref{sec:app-methods-images}, no log transform was applied.  The
eigenvectors $\uvec_k$ (ordered by decreasing variance) were obtained from
the SVD of the centered patch matrix.

\paragraph{Teacher and students.}
The teacher $\bstar$ is the same radius-$0.3$ disk as in
App.~\ref{sec:app-methods-images}.  For an index slice $K$ of eigenvectors let
$u_K\propto\sum_{k\in K}(\uvec_k^\top\bstar)\uvec_k$ be the unit-norm projection
of the teacher onto their span.  The two students are
\[
w_1=\bstar+\alpha_1u_{K_1},\qquad w_2=\bstar+\alpha_2u_{K_2},
\]
with $K_1$ the 400 eigenvectors ranked $d-499$ to $d-100$ (moderately low
variance; $d=10^4$), $\alpha_1=1$, and $K_2$ the 100 lowest-variance eigenvectors,
$\alpha_2=100$.  Since $\|\bstar\|\approx26$, $w_1$ is visually
indistinguishable from the teacher while $w_2$ carries a large
high-spatial-frequency component (Fig.~\ref{fig:phenomena}C.II).  Both
perturbations are nearly invisible to prediction: on the natural patches
$1-\Var(f_i-f^\star)/\Var(f^\star)$ equals $1.00000$ to five decimals for both
students (Fig.~\ref{fig:phenomena}C.I), although $\|w_2\|\approx104$ is four
times $\|\bstar\|$.

\paragraph{Accentuation.}
For a linear model $f(\x)=w^\top\x$, gradient ascent to a target $t$ from a
seed $\x_0$ has the closed-form endpoint $\x=\x_0+\lambda w$ with
$\lambda=(t-w^\top\x_0)/\|w\|^2$, so each student reaches every target
exactly on its own path.  Targets were 13 evenly spaced levels between
$\mu\pm3\sigma$ of the teacher response on natural patches
($-309.6$ to $289.8$), and seeds were 20 natural patches (seed 7); unlike
the analysis of Sec.~\ref{sec:setup}, seeds are natural images rather than
the null seed.  Figure~\ref{fig:phenomena}C.II shows every third target for
one seed ($f^\star(\x_0)=-31.4$).

\paragraph{Peer review.}
Each student's accentuated images were evaluated by the teacher and by both
students, giving the $2\times2$ generator--evaluator panels of
Fig.~\ref{fig:phenomena}C.III (all 20 seeds $\times$ 13 targets; colors mark
seeds).  Throughout Fig.~\ref{fig:phenomena}C we report
$R^2=1-\Var(f^\star-f_e)/\Var(f^\star)$, where $f^\star$ is the teacher and $f_e$
the evaluating model on the same images, i.e.\ the paper's convention of
normalizing by the variance of the true response
(Table~\ref{tab:evaluation-metrics}), together with the squared Pearson
correlation $r^2$.  Each student predicts the teacher's response to the other's accentuated
images almost perfectly ($R^2=1.0000$ and $0.9966$), and $w_1$ also controls
through its own images ($R^2=1.0000$), whereas $w_2$'s own images barely move the teacher
($R^2=-9.94$, $r^2=0.05$).  These values come from a deterministic
reproduction of the original run.

% ---------------------------------------------------------------------------
\subsection{Two-dimensional geometry illustration}
\label{sec:app-methods-geometry}
% Used by: Fig.~\ref{fig:geometry}, Fig.~\ref{fig:supp-ridge-path-geometry}.
% Source: CR/scripts/plot_ridge_paths_in_geometry.py (defaults; commits
% 0fe8c5b, 44dd89f), iso-set helpers CR/scripts/plot_iso_error_geometry.py;
% caches CR/tables/ridge_paths_iso_error_geometry.csv, ridge_gaussian_ellipses.csv.
% Main Fig. 2 = panel (b) of the script figure, restyled.
\paragraph{Setting.}
Figures~\ref{fig:geometry} and~\ref{fig:supp-ridge-path-geometry} use $d=2$
with $\Sigma=\operatorname{diag}(1,\varepsilon)$, $\varepsilon=0.04$, so the
second coordinate is a low-variance direction, and teacher
$\bstar=(1.1,0.65)^\top$, giving $S={\bstar}^\top\Sigma\bstar=1.2269$.  One
Gaussian design $X\in\R^{40\times2}$ with rows $\mathcal N(0,\Sigma)$ is drawn
once (seed 20260918) and held fixed.  With $n=40\gg d$ the effective penalty
is close to the nominal one ($\kappa=0.0518$ at $\lambda=0.05$); the figures
therefore label paths by $\lambda$ in the convention of Eq.~\ref{eq:ridge}.

\paragraph{Exact conditional law.}
For fixed $X$ and $\mathbf y=X\bstar+\sigma\eta$, the ridge estimator is exactly
Gaussian,
\[
\bhat\mid X\sim\mathcal N\big(A_\lambda X\bstar,\ \sigma^2A_\lambda A_\lambda^\top\big),
\qquad A_\lambda=(X^\top X+n\lambda I)^{-1}X^\top .
\]
Ellipses are its 68\% probability regions (Mahalanobis radius
$\sqrt{-2\log0.32}$); the dashed path is the conditional mean $A_\lambda X\bstar$
over $\lambda$, i.e.\ the noise average for this design, not the
deterministic equivalent $\bar\beta_\kappa$ of Eq.~\ref{eq:pixel-mean-weight}.
The purple path is one noise realization $\eta$, kept fixed along both sweeps
so that the path is continuous; it was chosen among four draws for visible
motion along the low-variance axis.  250 further draws verify the ellipses.
Panel A fixes $\lambda=0.05$ and varies $\sigma^2$ on 81 log-spaced values in
$[10^{-4},4]$ (ellipses at $\sigma^2=0.01,0.1,1,4$); panel B fixes
$\sigma^2=0.5$ and varies $\lambda$ on 101 log-spaced values in
$[10^{-4},10]$ (ellipses at $\lambda=10^{-4},10^{-2},1,10$ and at the value
$\lambda_\times=\sqrt{\det X^\top X}/n$ where the covariance ellipse swaps its
major axis).

\paragraph{Equal-error sets and marked penalties.}
Prediction contours are the ellipses $\Delta^\top\Sigma\Delta=E$ for
$E=0.01,0.04,0.09$ ($R^2_{gen}=0.99,0.97,0.93$); control contours are the circles
${\bhat}^\top\bhat-(1+z){\bhat}^\top\bstar=0$ through the origin and
$(1+z)\bstar$ for $z=-1/3,0,1$ ($R^2_{acc}=1-z^2=0.89,1,0$)
(Prop.~\ref{prop:mr-iso-geometry}).  For the plotted realization, the
prediction-stationary penalty $\lambda_{\rm pred}=0.0177$ minimizes
$E_{gen}(\bhat(\lambda))$ (golden-section search in $\log\lambda$), and the
control-calibrated penalty $\lambda_{\rm ctrl}=0.0258$ is the root of
${\bhat}^\top(\bhat-\bstar)=0$ ($z=0$) closest to $\lambda_{\rm pred}$
(bisection in $\log\lambda$).  Both are oracle quantities for this draw,
illustrating what cross-validation targets on average rather than a
cross-validated selection.

% ---------------------------------------------------------------------------
% Pixel-ridge landscape (Fig.~\ref{fig:pixel}); subsection with its own label
% sec:app-vanhateren-landscape-methods.
\subsection{Natural-image pixel-ridge landscape experiment}
\label{sec:app-vanhateren-landscape-methods}

This subsection describes the experiment underlying Fig.~\ref{fig:pixel} and
Figs.~\ref{fig:supp-pixel-de-mc}--\ref{fig:supp-pixel-selection}.  Its
Monte Carlo component uses actual natural-image patches, rather than Gaussian
designs having the same covariance.

\paragraph{Images, teacher, and population reference.}
Images, pools, covariance and disk teacher are those of
App.~\ref{sec:app-methods-images}: a 2,000-patch training pool, a disjoint
20,000-patch population pool that defines $\Sigma$ and is used to evaluate
every fitted model, and a disk teacher with
$S=\bstar^\top\Sigma\bstar=1736.34$.

\paragraph{Noise--regularization grid and deterministic equivalents.}
We evaluated 114 response-noise levels, comprising zero and a logarithmic grid
of $\sigma^2/S\in[10^{-8},10]$, and 478 ridge penalties.  We use the
scikit-learn convention
\begin{equation}
 \widehat\beta_{\alpha,\sigma}
 =X^\top(XX^\top+\alpha I_n)^{-1}\bm y_\sigma,
 \qquad \alpha=n\lambda,
\end{equation}
with $\alpha\in[10^{-5},10^7]$ ($\lambda\in[10^{-8},10^4]$).  The effective
penalty $\kappa$ shown in Fig.~\ref{fig:pixel} is the positive solution of
$n\lambda=\kappa\{n-\mathrm{df}_1(\kappa)\}$; Fig.~\ref{fig:supp-pixel-lambda}
shows the error landscapes against $\lambda$ itself.  At each of the 54,492 grid
points we evaluated the deterministic equivalents using the eigenvalues of
the empirical population covariance and the disk teacher's coordinates in
that eigenbasis.  The prediction-optimal and control-optimal paths minimize,
respectively, the DE prediction error and the leading-DE accentuation error
over the finite penalty grid at each noise level.  All heatmaps and slices
are direct evaluations on this grid; no smoothing or interpolation was used.

\paragraph{Natural-image Monte Carlo.}
We ran 100 paired trials.  On trial $t$, using seed $20260918+t$, we sampled
$n=1{,}000$ patches without replacement from the 2,000-patch training pool,
centered every pixel using that sample, and drew a centered
$\epsilon\sim\mathcal N(0,I_n)$.  For every noise level we used the response
\begin{equation}
  \bm y_\sigma=X\bstar+\sigma\epsilon .
  \label{eq:app-vh-response}
\end{equation}
Thus the design and unit-noise direction were shared across the entire noise
axis within a trial.  This pairing reduces differences caused by resampling
and makes each trial a coherent path as $\sigma$ varies.

Because $n<d$, we diagonalized the $n\times n$ kernel matrix $XX^\top$ once
per trial.  For every penalty the fitted weight is exactly affine in the
noise scale,
\begin{equation}
 \widehat\beta_{\alpha,\sigma}
 =X^\top(XX^\top+\alpha I_n)^{-1}X\bstar
 +\sigma X^\top(XX^\top+\alpha I_n)^{-1}\epsilon
 =w_{0,\alpha}+\sigma w_{1,\alpha}.
 \label{eq:app-vh-affine-noise}
\end{equation}
We therefore cached the linear or quadratic coefficients in $\sigma$ of all
required quadratic forms and reconstructed the complete noise axis exactly.
This avoids refitting 54,492 models per trial and is not an interpolation.

Let $P\in\mathbb R^{20{,}000\times d}$ be the centered population-patch matrix,
$N=\bstar^\top\widehat\beta$, $D=\|\widehat\beta\|^2$,
$Q=\|P\widehat\beta\|^2/20{,}000$, and
$C=(P\bstar)^\top P\widehat\beta/20{,}000$.  We report
\begin{align}
 \frac{E_{gen}}S
 &=\frac{\|P(\widehat\beta-\bstar)\|^2}{20{,}000S},
 &R^2_{gen}&=1-\frac{E_{gen}}S,
 &\operatorname{slope}_{gen}&=\frac CQ,\\
 \frac{E_{acc}}S
 &=\left(1-\frac ND\right)^2,
 &R^2_{acc}&=1-\left(\frac DN-1\right)^2,
 &\operatorname{slope}_{acc}&=\frac ND.
 \label{eq:app-vh-metrics}
\end{align}
The fitted intercept is accounted for by sample centering and by the
cross-validation leverage below, but it is omitted from these population
weight-response metrics.

\paragraph{Empirical RidgeCV.}
For each trial and noise level we selected $\alpha$ by exact leave-one-out
cross-validation over the same 478-point grid.  If $XX^\top=U\operatorname{diag}(q_j)U^\top$,
the diagonal of the fitted-intercept ridge smoother is
\begin{equation}
 h_i(\alpha)=\sum_jU_{ij}^2\frac{q_j}{q_j+\alpha}+\frac1n,
\end{equation}
and the LOOCV loss is the mean of
$[(y_i-\widehat y_i)/(1-h_i)]^2$.  As in
Eq.~\ref{eq:app-vh-affine-noise}, this loss is quadratic in $\sigma$, so its
full landscape was reconstructed from three cached coefficients.  The green
path in Fig.~\ref{fig:pixel} is the median selected $\kappa$ across trials.
Metrics labeled empirical RidgeCV were instead evaluated at each trial's own
selected penalty before aggregation; they are not evaluations at the median
penalty.  We verified the selected penalties and minimum losses against
\texttt{sklearn.linear\_model.RidgeCV} at three noise levels.

\paragraph{Aggregation and checks.}
At every grid point we saved all 100 trial values and computed their
arithmetic mean, standard error, median, and 10th and 90th percentiles.  Bands
in Fig.~\ref{fig:pixel} show the 10--90\% trial range, not a confidence
interval; markers show the arithmetic mean.  We also checked the cached
noise-polynomial evaluation against an independent direct ridge solve for
all reported metrics.  Computation used float64 linear algebra on a GPU, and
plot-ready summaries were cached separately from the rendered figure.

% ---------------------------------------------------------------------------
\subsection{Linear feature maps and prediction-null rotations}
\label{sec:app-methods-feature}
% Used by: Fig.~\ref{fig:feature}B--D, App.~\ref{sec:app-ext-gauge}.
% Theory of the construction: App.~\ref{sec:app-gauge-fragility}
% (whitened coordinates, right rotations with a fixed point,
% Cor.~\ref{cor:mr-rotation}).
% Content: base map = top-p population-PC projector (p = 500 main, 100 alt.);
% n = 1000; rowwise Givens rotations from high-variance to tail PCs, tail
% loading t = sin^2 theta; random family: 300 randomized rowwise rotations and
% pairings; noise sigma^2/S in {0.01, 0.1, 1, 10}; DE-selected alpha vs.\
% empirical CV; MC trials; computation of T_F.
% Sources: notebooks/README_top_pc_rotation.md, top_pc_rotation_experiment.ipynb,
% tables/vanhateren_top500_*, tables/vanhateren_null_*.
All feature-map experiments used the population covariance and disk-teacher
alignment estimated in Section~\ref{sec:app-methods-images}.  The finite-sample
designs were Gaussian with these measured second moments: if
$\Sigma=U\operatorname{diag}(s_1,\ldots,s_d)U^\top$, with eigenvalues in
decreasing order, we sampled independent population-PC scores and generated
$y={\bstar}^\top x+\sigma\epsilon$.  Thus natural images determined the
spectrum and teacher alignment, whereas the Monte Carlo experiments tested
the Gaussian theory under controlled finite-sample sampling.  Unless stated
otherwise, $d=10{,}000$, $n=1000$, and
$\sigma^2/S\in\{0.01,0.1,1,10\}$, where
$S={\bstar}^\top\Sigma\bstar$.

\paragraph{Top-PC feature map and continuous null rotation.}
The reference map $F(0)$ returned the first $p$ population-PC coordinates,
with $p=500$ in the main experiment and $p=100$ in the companion experiment.
Its feature covariance and feature--teacher covariance were
\begin{align*}
 \Sigma_F&=F(0)\Sigma F(0)^\top
 =\operatorname{diag}(s_1,\ldots,s_p),\\
 F(0)\Sigma\bstar
 &=(s_1\beta_1^\star,\ldots,s_p\beta_p^\star)^\top .
\end{align*}
The unrepresented teacher power was treated as the independent residual
variance $S_\perp$.  We constructed prediction-equivalent maps in whitened
coordinates.
Writing $A=F\Sigma^{1/2}$,
$b=\Sigma^{1/2}\bstar$, and $c=\Sigma^{-1/2}\bstar$, we decomposed the
top-PC map as $A(0)=P+R$, where $P$ is its projection onto
$\operatorname{span}(b,c)$ and $R$ is orthogonal to both constraints.  We then
formed a row frame $V$ supported on the bottom $40\%$ of the image spectrum,
also orthogonal to $b$ and $c$, and normalized it so that
$VV^\top=RR^\top$ and all cross-Gram terms vanish.  The continuous path was
\begin{equation}
 A(t)=P+\sqrt{1-t}\,R+\sqrt{t}\,V,
 \qquad F(t)=A(t)\Sigma^{-1/2},
 \qquad t=\sin^2\theta\in[0,1].
 \label{eq:app-numerical-null-rotation}
\end{equation}
It preserves, to numerical precision,
\begin{equation}
 F(t)\Sigma F(t)^\top=\operatorname{diag}(s_1,\ldots,s_p),\quad
 F(t)\Sigma\bstar=F(0)\Sigma\bstar,\quad
 F(t)\bstar=F(0)\bstar,
 \label{eq:app-numerical-null-invariants}
\end{equation}
while changing $G(t)=F(t)F(t)^\top$.  The first two equalities fix the entire
Gaussian prediction problem; the third additionally fixes the control
numerator, isolating the effect of gradient geometry in the control
denominator.  We evaluated $t=0$ and 61 logarithmically spaced values from
$10^{-6}$ to $1$.  The tail frames and all Monte Carlo draws were generated
from fixed seeds.

\paragraph{Prediction-selected penalty and Monte Carlo.}
For each $(p,\sigma^2/S)$, we evaluated 281 unnormalized ridge penalties
$\alpha\in[10^{-4},10^5]$ on a logarithmic grid and selected the minimizer of
the deterministic-equivalent leave-one-out prediction risk.  The normalized
penalty is $\lambda=\alpha/n$, and $\kappa$ was obtained from the fixed-point
equation on the invariant feature spectrum.  This selection uses the
population spectrum and teacher alignment and is therefore a theoretical
prediction-optimal benchmark, not empirical cross-validation.  The selected
penalty was fixed across rotations and Monte Carlo trials.

Finite-$n$ ridge fits were sampled exactly from the Gaussian feature design.
Because Eq.~\ref{eq:app-numerical-null-invariants} makes the joint law of
$(F(t)x,y)$ identical for every $t$, a trial used one ridge estimate for all
rotations and evaluated it under each $G(t)$.  This pairing removes irrelevant
Monte Carlo variation when comparing control geometries.  We used 300 trials
for $p=500$ and 1000 trials for $p=100$.  Figure markers report trial means
except for $R^2_{acc}$, whose heavy lower tail motivated the trial median;
curves are leading deterministic equivalents.  Population metrics were
computed from the known Gaussian moments using the definitions in
Section~\ref{sec:setup}.

For every rotation and selected $\kappa$, we evaluated the control-variance
geometry directly as
\begin{equation}
 T_{F(t)}(\kappa)=\operatorname{Tr}\!\left[
 G(t)(\Sigma_F+\kappa I)^{-2}\Sigma_F\right].
 \label{eq:app-numerical-tf}
\end{equation}
Because $\Sigma_F$ is fixed along the path, changes in this trace arise only
from the pixel-gradient Gram $G(t)$.

\paragraph{Held-out empirical-CV robustness experiment.}
To verify that the result was not an artifact of DE-based penalty selection,
we repeated the $p=500$ experiment with an explicit validation set
(lines and shaded bands in Fig.~\ref{fig:feature}B--D; the markers there are
the Monte Carlo at the DE-selected penalty described above).  Each of
30 paired trials contained 1000 training and 500 validation examples.  The
underlying Gaussian inputs, teacher responses, response noise, and split were
shared across rotations, but applying $F(t)$ produced a different realized
feature matrix at every rotation.  We therefore selected $\alpha$ separately
for every trial, rotation, and noise level by minimizing held-out prediction
MSE over 71 logarithmically spaced values from $10^{-2}$ to $10^5$.  No
teacher coefficient, population risk, or control outcome entered this
selection.  Only afterward did we use the known population moments to evaluate
$E_{gen}$, $E_{acc}$, $R^2_{gen}$, and $R^2_{acc}$.  We report
trial medians and 10--90\% intervals.  The selected $\alpha$ values were also
mapped through the fixed-point equation to trial-specific $\kappa$ values for
Eq.~\ref{eq:app-numerical-tf}.  The paired design isolates the rotation effect,
while separate validation selection allows finite-sample Gram matrices and CV
choices to differ across otherwise prediction-equivalent maps.

\paragraph{Random maps.}
% [Polish] Previous version (row-wise 2-d rotations; superseded by the Haar-frame experiment of Fig. supp-null-random):
% The random-family experiment used a canonicalized $p=500$ problem with
% $\Sigma_F=I_p$ and the realizable teacher aligned to the first feature axis.
% Of the remaining 499 joint-null rows, 300 were rotated and 199 were fixed.
% Each rotatable high-variance row was a unit direction supported on three PCs
% drawn from ranks $0.002d$--$0.15d$ and orthogonal to both $b$ and $c$; its
% tail counterpart was constructed analogously from ranks $0.60d$--$d$.  Fixed
% rows drew one coordinate from each intermediate band $0.15d$--$0.30d$,
% $0.30d$--$0.45d$, and $0.45d$--$0.60d$.  For each of 300 random maps we
% sampled a global tail propensity $u\sim\operatorname{Unif}(0,1)$, independent
% row loadings $t_j\sim\operatorname{Beta}(1+12u,1+12(1-u))$, and a random
% high--tail pairing.  Every draw retained the same
% $(\Sigma_F,F\Sigma\bstar,F\bstar)$ but produced a different diagonal spectrum
% of $G$.  We evaluated the maps using 2000 shared exact Gaussian ridge trials
% at each of the four noise levels.
{The random-family experiment (Fig.~\ref{fig:supp-null-random})
used a canonicalized $p=500$ problem with $\Sigma_F=I_p$ and the realizable
teacher aligned to the first feature axis.  In whitened coordinates, the
remaining 499 rows were drawn as one random orthonormal frame: we sampled an
$m\times499$ standard Gaussian matrix on the leading $m$ PCs, projected its
columns off $b$ and $c$ restricted to those PCs, and orthonormalized it by QR,
which gives a Haar-distributed frame of the constrained subspace.  We used 12
log-spaced values of $m$ from 520 to $d=10^4$ with 25 draws each (300 maps);
at $m=d$ the frame is a Haar-random element of the whole prediction-null
family.  Every draw retained the same $(\Sigma_F,F\Sigma\bstar,F\bstar)$ but
produced a different $G=FF^\top$.  This matrix has the block form
$G=\begin{pmatrix}g_0&0\\0&G_\perp\end{pmatrix}$: $g_0=G_{11}$ is the
squared pixel norm of the teacher feature (first row of $F$), the same for all
maps; $G_\perp$ is the $499\times499$ block of the null features, dense and
different for every draw; and the off-diagonal entries vanish because the null
features are orthogonal to $\bstar$.  $G$ enters the control metrics only
through $D=\hat w^\top G\hat w=g_0\hat w_1^2+\hat w_\perp^\top
G_\perp\hat w_\perp$, where $\hat w_1$ and $\hat w_\perp$ are the
teacher and null components of the fitted readout.  Because $\Sigma_F=I_p$
and the teacher lies on the first axis, the distribution of $\hat w_\perp$
is invariant under rotations of the null features, so the distribution of $D$,
and with it both the DE and the exact finite-$n$ sampler, depends on $G_\perp$
only through its eigenvalues.  We therefore diagonalized $G_\perp$ for each
map and used its eigenvalues as diagonal weights.  We
evaluated the maps using 2000 shared exact Gaussian ridge trials at each of the
four noise levels.}

\paragraph{Single-row rotation.}
Fig.~\ref{fig:supp-null-givens} uses the smallest version of the
construction, $p=16$ with $\Sigma_F=I_p$.  The first row is the teacher axis
$b/\sqrt S$ in whitened coordinates.  The second row rotates in one plane,
$\cos\theta\,u_{\rm high}+\sin\theta\,u_{\rm low}$, where $u_{\rm high}$ and
$u_{\rm low}$ are unit directions orthogonal to $b$ and $c$, supported on the
PC-rank bands $0.2$--$3\%$ and $60$--$95\%$ of the spectrum, and chosen to
minimize and maximize the inverse-variance Rayleigh quotient within their
bands (dominant PC ranks 21 and 9500).  The remaining 14 rows are random
orthonormal directions in the band $3$--$15\%$, also orthogonal to $b$ and
$c$, and fixed along the path.  Every angle therefore satisfies
Eq.~\ref{eq:app-numerical-null-invariants}, and only the second row's
contribution to $G$ changes.  We used 41 angles in $[0,\pi/2]$, a penalty
selected on a 281-point grid $\alpha\in[10^{-6},10^{8}]$ by the DE
leave-one-out prediction risk, 500 shared exact ridge trials, and a
200,000-draw Gaussian distributional surrogate
(App.~\ref{sec:app-ratio-gaussian}) for the control ratios.

% ---------------------------------------------------------------------------
\subsection{Neuronal data}
\label{sec:app-methods-neural-data}
\paragraph{Recordings and stimulus sets.}
We reanalyzed the recordings and encoding-model outputs of \citetPW using the
authors' released preprocessing code (commit
\texttt{9b6fd95228d1b77146f8b279c7c228914ca34bb8}).  The analysis contains five
selected sites from each of five macaques ($25$ sites total): anterior IT in
Monkey Red, central IT in Monkey Paul, three V3 and two V4 sites in Monkey
Venus, and superior temporal sulcus sites in Monkeys Leap and Three0.  Red and
Paul were recorded with chronic 64-channel arrays; Venus, Leap, and Three0
were recorded with Neuropixels probes.  Site selection followed the reliability
screening of the original study.  Area and subject are consequently partly
confounded and we do not interpret area differences in the present analysis.

The encoding session contained 969 natural images: 649 images from the NSD
shared-image set, 259 segmented object and animal images, and 61 fLoc images.
A common fixed split assigned 774 images to model fitting and 195 to held-out
evaluation.  Control sessions were collected on 4--12 May 2025.  For every
site and encoding model, stimuli were synthesized from ten held-out NSD seed
images toward as many as 11 evenly spaced target responses.  Targets spanned
the measured encoding-response range, from the first percentile minus one
quarter bin width to the 99th percentile plus one half bin width.  Depending
on recording coverage, 36--110 accentuated images were available per
site--model pair (median 102).  The control sessions also repeated natural
images shared with the encoding session.  The held-out subset used below
contained 50 images for Red, Paul, and Venus, 24 for Leap, and 22 for Three0;
the complementary fitting-anchor counts were 50, 50, 50, 25, and 24.

\paragraph{Neural preprocessing.}
We used the response windows and exclusion rules of \citetPW.  Responses were
averaged over 100--400\,ms after image onset for Red and Paul and over
80--250\,ms for Venus, Leap, and Three0.  Within each control day, trials with
robust deviation $|y-\operatorname{median}(y)|/(1.4826\operatorname{MAD})>15$
were removed.  The remaining responses were standardized using that day's
natural-image anchors; a day with fewer than five anchor trials used all of
that day's trials.  Responses were then averaged over stimulus repetitions.
Near-duplicate Leap stimuli were merged using the released pixel-correlation
criterion ($r\geq0.90$).  At comparison time, predicted responses were lower
bounded by the fitted neuron's firing floor, defined by the original pipeline.

\paragraph{Cross-session response alignment.}
The preceding day-wise anchor standardization is part of the upstream
pipeline, but it does not place the encoding and control recordings on an
identical affine scale.  We therefore added one downstream map per site,
shared by all ten models.  On natural anchors belonging to the 774-image
fitting split, we fitted
\begin{equation}
 y^{\rm ctrl}_{is}=a_s+b_s y^{\rm enc}_{is}+\epsilon_{is}.
 \label{eq:app-cross-session-affine}
\end{equation}
The fitted $(a_s,b_s)$ was then frozen.  A model prediction $\hat y_{ism}$ was
mapped as
$\hat y^{\rm ctrl}_{ism}=a_s+b_s\max\{\hat y_{ism},f_s\}$, where $f_s$ is the
site's firing floor.  No accentuated response entered this fit, and the same
map was used for every model at a site.  Held-out natural-image MSE,
$E_{val}$, was evaluated on the disjoint control-session anchors listed
above.  The control MSE was the mean squared difference between mapped
predictions and measured accentuated responses, without outcome refitting.
Control slope was the ordinary-least-squares coefficient in the regression of
measured on mapped predicted responses, with an intercept, over all available
accentuated stimuli for that site--model pair.  We also retained Pearson
correlation and identity
$R^2=1-\sum_i(y_i-\hat y_i)^2/\sum_i(y_i-\bar y)^2$.
%{\color{red}Relative to leaving the predictions unmapped, the frozen map (gains
% $b_s=0.37$--$1.18$, median $0.75$) lowered the control MSE in 78\% of the 250
% site--model pairs (median ratio $0.68$), and left the within-site association
% between $V_\phi$ and control MSE essentially unchanged (Spearman $0.23$ with
% the map and $0.21$ without, for neighborhood $V_\phi$ at $16/255$ over the
% eight non-robust models).}

\paragraph{Stimulus synthesis.}
Accentuation used the released Fourier-parameterized feature-visualization
procedure \citep{hamblin2024feature}: a $1024$-pixel image parameterization
with inverse-frequency preconditioning, random crops and injected noise was
optimized with NAdam (learning rate 12) for at most 6000 steps.  The iterate whose post-hoc model prediction came closest to the requested
target was retained.  A prespecified ladder of augmentation-noise and Fourier-decay
settings was searched independently for each site--model axis, as described by
\citetPW.

% ---------------------------------------------------------------------------
\subsection{Encoding models}
\label{sec:app-methods-models}
% Content: Table~\ref{tab:app-models}.  Loaders:
% Closed-loop-visual-insilico/core/model_load_utils.py:load_model_transform.
% Preprocessing: resize 224 + ImageNet norm (RN50, robust RN50, DINO RN50,
% DINOv2, AlexNet); RADIO resize only; CLIP-RN50, CLIPAG, SigLIP2, RegNetY:
% library eval transforms (NB: resnet50_clip used ImageNet norm at synthesis
% but CLIP transform at fitting -- upstream inconsistency, footnote?).
% Fitting: flattened layer activations -> PCA 750 (fit on 774 train images,
% centered, not whitened) -> sklearn RidgeCV(alphas = 14 log-spaced in
% [1e-4, 1e9], efficient LOO, alpha per channel); layer chosen per channel by
% held-out (195-image) R^2 -- the same split later reports encoding r.
% Candidate layers: Bottleneck blocks (ResNets, RegNet), ReLU/Conv/MaxPool
% (AlexNet), transformer blocks (ViTs; + attention pool for SigLIP2).
For each backbone and candidate layer, we flattened the layer activation and
fitted a 750-component PCA transform on the 774 encoding-training images.  PCA
scores were centered but not whitened.  A separate linear readout was fitted
for every neural site using \texttt{RidgeCV} with an intercept and
$\alpha\in\{10^{-4},10^{-3},\ldots,10^9\}$.  The implementation used efficient
leave-one-out ridge cross-validation to select $\alpha$ independently for each
response channel.  Candidate layers were ResNet and RegNet bottleneck blocks,
AlexNet convolution/ReLU/max-pool stages, and transformer blocks (including
the SigLIP2 attention pool).  For each site and backbone, the layer with the
largest $R^2$ on the fixed 195-image split was exported.  Thus this split was
used both for layer selection and for the reported encoding accuracy; its MSE
is a post-selection validation measure rather than an untouched final test
set.

The ten backbones and the number of distinct selected layer--PCA geometries
are listed in Table~\ref{tab:app-models}.  Sites that selected the same model,
layer, PCA mean, and PCA axes shared one geometry calculation.  Hashing these
objects reduced 250 site--model readouts to 84 unique geometries, while all
readout-specific regularization and biological outcomes remained at the
250-row level.  Model loading, preprocessing, and layer names were taken from
the released experimental utilities and reproduced with the same checkpoints.

\begin{table}[ht]
\centering\small
\begin{tabular}{@{}p{0.2\linewidth}p{0.22\linewidth}p{0.36\linewidth}c@{}}
\toprule
Model & Architecture & Training & \# geometries \\
\midrule
AlexNet (untrained) & AlexNet (TF-slim variant) & released untrained-control checkpoint$^\dagger$ & 11\\
ResNet-50 & ResNet-50 & ImageNet supervised & 9\\
Robust ResNet-50 & ResNet-50 & ImageNet adversarial, $\ell_\infty$, $\epsilon=8/255$ & 6\\
CLIP RN50 & ResNet-50 & CLIP contrastive & 9\\
DINO RN50 & ResNet-50 & DINO self-supervised & 6\\
RegNetY-640 & RegNetY-640 & SEER self-supervised & 9\\
CLIPAG ViT-B/32 & ViT-B/32 & adversarially fine-tuned CLIP & 7\\
DINOv2 ViT-B/14-reg & ViT-B/14 + registers & DINOv2 self-supervised & 9\\
SigLIP2 ViT-B/16 & ViT-B/16 & SigLIP2 & 10\\
RADIO v2.5-B & ViT-B & RADIO distillation & 8\\
\bottomrule
\end{tabular}
\caption{\textbf{Encoding models.} The final column counts distinct selected
layer--PCA feature maps across the 25 sites (84 in total). $^\dagger$The
released analysis designates the Brain-Score checkpoint
\texttt{AlexNet\_training\_seed\_01} as the untrained control.  The robust
ResNet-50 used checkpoint \texttt{imagenet\_linf\_8\_pure.pt}; CLIPAG used
\texttt{CLIPAG\_ViTB32.pt}.  Exact checkpoint identifiers and preprocessing
are inherited from the released model-loading utilities.}
\label{tab:app-models}
\end{table}

% ---------------------------------------------------------------------------
\subsection{Computing the gradient-geometry diagnostic}
\label{sec:app-methods-nonlinear}
% Used by: Fig.~\ref{fig:nonlinear-biological-validation},
% App.~\ref{sec:app-ext-nonlinear}.  Formulas and estimator definitions:
% App.~\ref{sec:app-nonlinear-diagnostic} (Eqs.~\ref{eq:nonlinear-local-fragility},
% \ref{eq:nonlinear-neighborhood-estimators}, \ref{eq:nonlinear-stein-estimator}).
% Content: kappa from the CV alpha and the training PCA spectrum
% (kappa(1 - df_1/n) = alpha/n, n = 774); one VJP per PC (750, batched);
% 224x224 RGB grid in [0,1] units (d = 150,528); average over the 10 seeds;
% neighborhood scales tau in {0.5, 2, 8, 16}/255, R = 64 directions,
% L = 8 centers; debiased U-statistics; finite-difference check; antithetic
% Stein with R = 512; E_val; V_phi = E_val T / n.  Checks: 84 unique
% model--layer geometries, residual <= 6e-8; compute ~1.4 H100-hours.
For a model--layer geometry, let $s_k$ be the variance of PCA score $k$ on the
774 fitting images and let $\alpha_{sm}$ be the selected scikit-learn ridge
penalty for site $s$ and model $m$.  Because scikit-learn minimizes an
unnormalized residual sum of squares, we set $\lambda_{sm}=\alpha_{sm}/n$ with
$n=774$ and solved the positive fixed-point equation
\begin{equation}
 \kappa_{sm}\left[1-\frac{1}{n}\sum_{k=1}^{750}
 \frac{s_k}{s_k+\kappa_{sm}}\right]=\lambda_{sm}.
 \label{eq:app-alpha-to-kappa}
\end{equation}
The 750-dimensional training spectrum is used here as a plug-in approximation
to the population spectrum.  Across the 250 readouts, the median solved
$\kappa$ was 3.48 and the median
$\mathrm{df}_2=\sum_k[s_k/(s_k+\kappa)]^2$ was 231.5.

We defined the differentiable input at the $224\times224$ RGB grid, before
model-specific channel normalization, so $d=150{,}528$ and derivatives are in
RGB units on $[0,1]$.  The upstream resize from the synthesized image was not
differentiated.  For each of the ten fixed seed images and every PCA coordinate
$k$, reverse-mode automatic differentiation gave
\begin{equation}
 q_k(x)=\|J_\phi(x)^\top u_k\|_2^2,
 \qquad
 T_\phi(x,\kappa)=\sum_{k=1}^{750}
 q_k(x)\frac{s_k}{(s_k+\kappa)^2}.
 \label{eq:app-neural-trace-computation}
\end{equation}
The 750 vector--Jacobian products were evaluated in bounded blocks (up to 32
PCA directions per backward pass) and averaged over seeds.  The primary
theory-motivated proxy was
$V_{\phi,sm}=E_{val,sm}\,\mathbb E_x[T_\phi(x,\kappa_{sm})]/n$, using the
held-out control-session anchor MSE from
Eq.~\ref{eq:app-cross-session-affine}.

We additionally evaluated finite-neighborhood versions at per-channel Gaussian
noise scales $\tau\in\{0.5,2,8,16\}/255$.  Perturbed RGB values were not
clipped.  Each seed used $R=64$ Gaussian outer directions and $L=8$
independent neighborhood centers.  The smoothed-Jacobian estimator targeted
$\|\mathbb E_z J_\phi(x+\tau z)^\top u_k\|^2$ and removed finite-$L$ square
bias with the off-diagonal U-statistic of
Eq.~\ref{eq:nonlinear-neighborhood-estimators}.  The neighborhood estimator
targeted $\mathbb E_z\|J_\phi(x+\tau z)^\top u_k\|^2$.  We also retained the
centered response covariance, total finite response change, its odd/even
decomposition, and a local symmetric finite-difference check.  Monte Carlo
summaries were formed at the outer-direction level before summing over PCs, so
cross-PC covariance was retained.  As a separate forward-only validation, an
antithetic Stein estimator used $R=512$ common-prefix directions and replaced
$f(x+\tau z)-f(x)$ by
$[f(x+\tau z)-f(x-\tau z)]/2$ to cancel even-response variance.
{At $R=512$ the antithetic estimate was positive for all 250
site--model pairs and deviated from the smoothed-Jacobian trace by a median of
2--3\% at every $\tau$, whereas the one-sided estimate remained unreliable
(median deviation 15--190\%, with 17--67\% of the estimates negative).}

All spectral vectors were stored before $\kappa$ weighting, allowing traces to
be recomputed without rerunning a network.  The production run covered 84/84
unique geometries and 840 geometry--seed archives.  Exact PCA-cache
reproduction, serial-versus-batched VJPs, and the identities ``variance plus
drift equals total'' and ``odd plus even equals total'' were checked; the
largest relative decomposition residual was $5.96\times10^{-8}$.  Nine
CLIP-RN50 geometries had marginal finite-difference diagnostics, so their
step-dependent smooth and neighborhood estimates were retained as
sensitivities; exact VJPs and finite-response covariance do not depend on that
step size.  Total production compute was approximately two H100 GPU-hours.

% ---------------------------------------------------------------------------
\subsection{Neuronal peer-review analysis}
\label{sec:app-methods-peer}
% Used by: Sec.~\ref{sec:phenomena}, peer paragraph of Sec.~\ref{sec:pixel},
% Fig.~\ref{fig:supp-neural-peer-matrix}, Fig.~\ref{fig:supp-neural-self-vs-peer}.
% Content: 25 sites x 10 generators x 10 reviewers; reviewer prediction on
% the generator's stimuli through the same frozen affine map; MSE, r,
% identity R^2, slope; equal-weight site means; self (diagonal) vs.\ peer
% tests: reviewer-label permutation, Wilcoxon over generators, subject
% sign-flip, subject bootstrap.
For every site $s$ and generator model $g$, we selected the personalized
accentuated stimuli generated for that site's recorded unit.  Each of the ten
reviewer models $r$ predicted the identical stimulus set.  Reviewer predictions
were firing-floor clamped and transformed using the same frozen site-level
map $(a_s,b_s)$ as the self prediction.  This yielded
$25\times10\times10=2500$ site--generator--reviewer cells; rows of the displayed
matrices are generators, columns are reviewers, and diagonal cells are
self-evaluations.  Within each cell we computed MSE, Pearson $r$, identity
$R^2$, and the OLS slope of measured on reviewer-predicted responses.  Metrics
were first computed within site and then averaged with equal weight over the
25 sites; stimuli were never pooled across sites.  Available stimulus counts,
total trials, and mean repeats were retained for every cell.

For the self-versus-peer comparison, the 10 diagonal and 90 off-diagonal cells
of the 25-site-averaged matrix were summarized by medians and interquartile
ranges.  These cell counts are descriptive because rows and columns share
models.
% [Polish] Previous version (listed a Wilcoxon test and bootstrap intervals that are not reported):
% Dependence-aware inference used three complementary contrasts.  First,
% within each generator row we compared its diagonal value with the mean of its
% nine peer reviewers and applied a paired Wilcoxon test over ten generators.
% Second, we permuted the global reviewer labels 200,000 times while preserving
% the complete matrix rows and columns, testing whether the named self diagonal
% was unusually separated from a randomly matched diagonal.  Third, we formed a
% peer-minus-self contrast within each site, averaged the five sites within each
% subject, and used 100,000 equal-subject bootstrap resamples for confidence
% intervals.  With only five subjects, we also report the exact two-sided
% subject sign-flip test, whose minimum attainable $p$ value when all subjects
% agree is 0.0625.
{We tested the self--peer difference in two ways
(Fig.~\ref{fig:supp-neural-self-vs-peer}).  (i)~Label permutation: the
reviewer labels were shuffled 200,000 times, so that a random reviewer plays
the role of ``self'' for each generator; no shuffle produced a self--peer gap
as large as the observed one ($p<5\times10^{-6}$).  (ii)~Across animals: the
peer-minus-self difference was computed for each site (panels B,\ D) and
averaged within each monkey; it has the same sign in all five monkeys, which
gives the smallest $p$ value that an exact sign-flip test can reach with five
subjects, $p=0.0625$.}  For slope, signed deviation from one and
$|\mathrm{slope}-1|$ were kept separate: a change from slope below one to above
one is not by itself improved calibration.

% ---------------------------------------------------------------------------
\subsection{Statistical analysis}
\label{sec:app-methods-stats}
% Content: log predictors; within-site centering of predictor and outcome;
% Pearson / Spearman / site-clustered OLS; model subsets 10/9/8/7;
% Benjamini--Hochberg within endpoint x subset; image bootstrap;
% leave-one-monkey-out / leave-one-model-out; repeated-measures caveat.
The biological synopsis contains one row per site and model ($25\times10=250$).
Positive geometry and error predictors were analyzed on a base-10 logarithmic
scale.  For Fig.~\ref{fig:nonlinear-biological-validation}, the biological
control slope was centered within site using the mean of all ten models,
\begin{equation}
 y^{\circ}_{sm}=y_{sm}-\frac{1}{10}\sum_{m'=1}^{10}y_{sm'},
 \label{eq:app-site-centered-control}
\end{equation}
whereas the displayed predictors remained at their raw log scale.  Subset
comparisons used all ten models; the nine trained models; eight models after
removing RN50-Robust and CLIPAG; and seven models after additionally removing
the untrained AlexNet.  The site means in
Eq.~\ref{eq:app-site-centered-control} were estimated once from all ten models
and held fixed before subset filtering.  Direction-aligned correlations were
reported as $-r$ for control slope, because the theory predicts that larger
control-error proxies accompany smaller slopes.

The figure reports ordinary two-sided Pearson correlations and marks raw
$p<0.05$ as exploratory.  The 250 site--model rows are repeated measurements,
so these pointwise $p$ values are not treated as independent-sample
confirmatory tests.
% [Polish] Previous version: Companion tables report Spearman correlations and linear
% regressions with site-clustered standard errors.  A sensitivity analysis also
% removed each site's mean from the log predictor; another recomputed site means
% within each 10/9/8/7-model subset.
{Spearman correlations are shown in
Fig.~\ref{fig:supp-nonlinear-robustness-spearman}.  A sensitivity analysis
also removed each site's mean from the log predictor
(Fig.~\ref{fig:supp-nonlinear-robustness-resid}); another recomputed the
correlations within each 10/9/8/7-model subset (markers in
Figs.~\ref{fig:supp-nonlinear-benchmark}
and~\ref{fig:supp-nonlinear-robustness}).}
% [Polish] Removed (no FDR view is reported): For the complete 28-predictor benchmark,
% Benjamini--Hochberg correction was applied within each biological endpoint and
% model subset; the paper-facing seven-predictor panel displays the unadjusted
% threshold and the full FDR view is reported separately.

Finite-image uncertainty in $E_{val}$ was assessed with 2000 bootstrap
resamples.  Held-out image identities were resampled jointly for every
site--model row within a monkey, preserving the shared-stimulus dependence;
this procedure quantifies image-set uncertainty but not uncertainty across
animals, neural trials, or Jacobian probes.  As an out-of-sample sensitivity,
fixed log-linear predictors of control slope were evaluated by leave-one-model-
out and leave-one-subject-out prediction.  Predictor standardization and all
regression coefficients were fitted within each training fold, with no
hyperparameter search on held-out outcomes.  Throughout, we emphasize effect
sizes, model-subset sensitivity, and held-out comparisons because only five
subjects contribute independent animal-level replication.

% ---------------------------------------------------------------------------
\subsection{Software and compute}
\label{sec:app-methods-compute}
Experiments were implemented in Python~3.10 using PyTorch~2.4,
NumPy~2.0, SciPy~1.14, pandas~2.2, scikit-learn~1.6, and
statsmodels~0.14; figures and progress monitoring used Matplotlib~3.8 and
\texttt{tqdm}.  Linear-feature and null-rotation simulations used the measured
$d=10{,}000$ natural-image spectrum, $n=1{,}000$ samples, and feature dimension
up to $p=500$.  These simulations ran
on CPU and required less than five CPU-minutes in aggregate; the
full-dimensional PCA/whitening check required less than one minute on a single
NVIDIA H100 80-GB GPU.

The largest pixel-space landscape comprised 100 paired natural-image
trials, 114 noise levels, and 478 ridge values.  Exact reuse of ridge-path
coefficients across noise levels reduced this to one factorization per trial;
including Gaussian-surrogate evaluation, the landscape required approximately
one H100 GPU-minute.  The nonlinear gradient-geometry analysis evaluated 10
pretrained encoders at 84 unique layer geometries (250 site--model pairs),
using 750 feature PCs and 10 seed images.  Batched vector--Jacobian products
and finite-neighborhood diagnostics required approximately two recorded H100
GPU-hours, or a few GPU-hours including validation and reruns.  Intermediate
arrays and summaries were cached separately so that figures could
be regenerated without recomputing model gradients; the principal cached
outputs occupied approximately 6~GB, excluding source datasets and pretrained
model weights.

\clearpage
\section{Theory results roadmap}
\label{sec:app-theory-roadmap}

The theory part of the appendix is organized in two levels.
Section~\ref{sec:app-main-results}
states every theoretical result of the paper once, in the order in which it is
derived, so that it can be read as a self-contained summary.  The sections
that follow contain the proofs, arranged by topic; each begins with a short
motivation, restates the result it proves, gives the proof in numbered steps,
and closes with remarks on interpretation.  
Readers who want the statements only can stop at Section~\ref{sec:app-main-results}; 
readers who want a specific derivation can jump to it by the pointers given there. 
% Unless stated otherwise, every result concerns the linear teacher--student model with Gaussian inputs; 
% the nonlinear diagnostic of Section~\ref{sec:app-nonlinear-diagnostic} is the only exception, and it is a diagnostic rather than a theorem.

\begin{enumerate}
\item \textbf{Evaluation geometry} (Section~\ref{sec:app-evaluation-geometry}).
Generalization, self-accentuation and peer review are evaluations of one
fitted weight under three input covariances.  Their equal-error sets are
covariance ellipsoids, Euclidean spheres and peer-normal hyperplanes.
\item \textbf{Pixel-space ridge} (Section~\ref{sec:app-pixel-ridge}).
Deterministic equivalents for the generalization risk, for the two forms $N={\bhat}^\top\bstar$ and $D={\bhat}^\top\bhat$ relevant to accentuation and control error, and for
the per-eigenmode weight error. 
The Euclidean estimation-noise term in $D$ is what prediction does not see.
The same equivalents give peer review between independent fits, where
this noise term drops out.
\item \textbf{Prediction- versus control-optimal tuning}
(Section~\ref{sec:app-optimal-regularization}).  The two optima equate the
noisy prediction risk to different teacher-weighted spectral averages;
prediction-optimal cross-validation leaves a computable residual control
error.
\item \textbf{Feature-space regression} (Section~\ref{sec:app-feature-regression}).
Ridge on a fixed linear feature map inherits the pixel-space prediction
theory with effective noise $\sigma^2+S_\perp$, while pixel-space control
additionally depends on $FF^\top$ and $F\bstar$.  It closes with an
informal discussion of peer review between models with different feature
maps fitted to the same data.
\item \textbf{Gauge invariance and gradient fragility}
(Section~\ref{sec:app-gauge-fragility}).  Transformations preserving
$F\Sigma F^\top$ and $F\Sigma\bstar$ preserve prediction and its
cross-validated optimum but not control; the fragility factor $T_F$ is a
ridge-weighted ratio of Euclidean to natural gradient energy.
\item \textbf{Ratios of random quadratic forms}
(Section~\ref{sec:app-ratio-corrections}).  Second-order and
distributional refinements of the ratio-of-DE approximation.
% [Reviewer fix] Previous roadmap entry (peer review moved to the pixel and
% feature sections):
% \item \textbf{Ratios of random quadratic forms and peer review}
% (Section~\ref{sec:app-ratio-corrections}).  Second-order and distributional
% refinements of the ratio-of-DE approximation, the deterministic equivalent
% of peer review between independent fits, and {an informal discussion of
% what changes when the fits are not independent, i.e.\ when models with
% different feature maps are fitted to the same data.}
% [Reviewer fix] Previous wording: and the exact conditional form of
% peer review between models fitted to the same data through different
% feature maps.
\item \textbf{Nonlinear diagnostic} (Section~\ref{sec:app-nonlinear-diagnostic}).
Replacing $F$ by a local Jacobian, with its estimators and its empirical
association with neuronal control.
\item \textbf{Random-matrix toolkit} (Section~\ref{sec:app-rmt-toolkit}).
The fixed-point equation, the one- and two-resolvent deterministic
equivalents, and the identities for the spectral sums $B_{p,q}$ and
$\mathrm{df}_{p,q}$ used throughout.
\end{enumerate}

% Full statements of every result, in derivation order (separate file so
% that concurrent edits to the proofs below do not conflict).
% ---------------------------------------------------------------------------
% Main theory results, stated in derivation order.
%
% This section is \input{} from theory_appendix.tex right after the roadmap.
% It is the "slow, complete" counterpart of the narrative main text: every
% statement that the paper relies on is written out once, in the order in
% which it is derived, with a pointer to the section that proves it.  The
% narrative main text promotes only a subset and rewrites them for the story.
%
% Labels in this file are prefixed mr- (main results) to avoid collisions.
% ---------------------------------------------------------------------------
\section{Main theory results in derivation order}
\label{sec:app-main-results}

This section collects every theoretical statement used in the paper, in the
order in which it is derived, so that a reader who prefers a linear
exposition can read it as a self-contained summary before the proofs.  Each
statement names the section that proves it.  All results concern the linear
teacher--student model of Section~\ref{sec:mr-setting}; only
Section~\ref{sec:mr-nonlinear} concerns nonlinear feature maps, and it is a
diagnostic rather than a theorem.

\subsection{Setting, estimator and evaluation distributions}
\label{sec:mr-setting}

\paragraph{Data and teacher.}
Inputs are $\x\sim\mathcal N(0,\Sigma)$ with $\Sigma\succeq0$ diagonalized as
$\Sigma=\sum_{k=1}^{d}s_k\uvec_k\uvec_k^\top$.  The teacher is linear with
weight $\bstar=\sum_k b_k\uvec_k$ and the observed response is
\begin{equation}
y=\x^\top\bstar+\sigma\epsilon,\qquad \epsilon\sim\mathcal N(0,1),
\qquad S:={\bstar}^\top\Sigma\bstar=\sum_k s_kb_k^2 .
\label{eq:mr-teacher}
\end{equation}
Given $n$ samples stacked as $X\in\R^{n\times d}$, $\mathbf y=X\bstar+\sigma\eta$,
write $\hat\Sigma=X^\top X/n$ and $\gamma=d/n$.

\paragraph{Students.}
A pixel-space student is $f(\x)=\x^\top\bhat$.  A feature-space student uses a
fixed linear map $F\in\R^{p\times d}$ and reads out $f(\x)=\hat w^\top F\x$;
its effective pixel weight is $\bhat:=F^\top\hat w$, which is also the input
gradient $\nabla_\x f$.  Ridge regression with penalty $\lambda$ gives
\begin{equation}
\bhat=(\hat\Sigma+\lambda I)^{-1}\hat\Sigma\bstar
+\sigma(\hat\Sigma+\lambda I)^{-1}\tfrac1nX^\top\eta
\quad\text{(pixel)},\qquad
\hat w=(\hat\Sigma_F+\lambda I)^{-1}\tfrac1n(FX^\top)\mathbf y
\quad\text{(feature)},
\label{eq:mr-ridge}
\end{equation}
with $\hat\Sigma_F=FX^\top XF^\top/n$.  Software that minimizes
$\|\mathbf y-X\beta\|^2+\alpha\|\beta\|^2$ uses $\alpha=n\lambda$.

\paragraph{Three evaluation distributions.}
The same fitted weight is evaluated on three input distributions.
\begin{enumerate}
\item \emph{Generalization}: $\x\sim\mathcal N(0,\Sigma)$.
\item \emph{Self-accentuation}: $\x=\x_0+\alpha\bhat$, $\alpha\sim p(\alpha)$,
the idealized gradient-ascent path of the student.  The main text takes
$\x_0=0$, $\E[\alpha]=0$, and the variance-matched range
$\Var[\alpha]\,({\bhat}^\top\bhat)^2=S$, so that the student-predicted
response variance along the path equals the natural response variance.
\item \emph{Peer review}: $\x=\x_0+\alpha\bprime$ for a path generated by
another student $\bprime$, with the analogous variance matching.
\end{enumerate}
Nonzero and multiple seed cases are briefly discussed in
Section~\ref{sec:app-evaluation-distributions}.

\subsection{Metrics on an arbitrary evaluation distribution}

\begin{lem}[Metrics of a linear predictor against a noiseless linear teacher]
\label{lem:mr-metrics}
Let the evaluation inputs have mean $\mu_p$ and covariance $\Sigma_p$, and let
$\Delta:=\bhat-\bstar$.  Then
\begin{align}
\mathrm{MSE}&=\Delta^\top(\mu_p\mu_p^\top+\Sigma_p)\Delta, &
R^2&=1-\frac{\Delta^\top(\mu_p\mu_p^\top+\Sigma_p)\Delta}{{\bstar}^\top\Sigma_p\bstar},\\
\mathrm{slope}&=\frac{{\bhat}^\top\Sigma_p\bstar}{{\bhat}^\top\Sigma_p\bhat}, &
r&=\frac{{\bhat}^\top\Sigma_p\bstar}
{\sqrt{({\bhat}^\top\Sigma_p\bhat)({\bstar}^\top\Sigma_p\bstar)}},
\end{align}
where slope is the regression coefficient of the true response on the
predicted response and $R^2$ is the direct (uncalibrated) coefficient of
determination.  Proof: Lemmas~\ref{lem:pred_error}--\ref{lem:linear_slope}.
\end{lem}

\begin{cor}[The three evaluations]
\label{cor:mr-three-evaluations}
Substituting the three covariances $\Sigma$, $\Var[\alpha]\bhat{\bhat}^\top$,
and $\Var[\alpha]\bprime{\bprime}^\top$ into Lemma~\ref{lem:mr-metrics} gives
Table~\ref{tab:theory-Evaluation-metrics}.  In particular, with
$N:={\bhat}^\top\bstar$, $D:={\bhat}^\top\bhat$ and variance matching,
\begin{equation}
\frac{E_{gen}}{S}=\frac{\Delta^\top\Sigma\Delta}{S},\qquad
\frac{E_{acc}}{S}=\Big(1-\frac ND\Big)^2,\qquad
R^2_{acc}=1-\Big(\frac DN-1\Big)^2,\qquad
\mathrm{slope}_{acc}=\frac ND .
\label{eq:mr-acc-metrics}
\end{equation}
Pearson $r$ is identically $\pm1$ (or undefined) on a noiseless rank-one path and
is therefore not informative for accentuation.  All accentuation metrics are
functions of the single scalar $z_{acc}:=D/N-1$.
Proof: Section~\ref{sec:app-evaluation-distributions}.
\end{cor}

\begin{prop}[Geometry of equal-error sets]
\label{prop:mr-iso-geometry}
Fix $\bstar$ and $\Sigma\succ0$.  In the space of student weights $\bhat$:
\begin{enumerate}
\item the equal-$E_{gen}$ sets are ellipsoids
$\Delta^\top\Sigma\Delta=c$ centered at $\bstar$, with semiaxis
$\sqrt{c/s_k}$ along $\uvec_k$;
\item the equal-$z_{acc}$ sets (hence equal $E_{acc}$, $R^2_{acc}$, slope)
are Euclidean spheres with diameter from $0$ to $(1+z)\bstar$:
$\|\bhat-\tfrac{1+z}{2}\bstar\|^2=\tfrac{(1+z)^2}{4}\|\bstar\|^2$;
\item for a fixed peer $\bprime$, the equal-peer-error sets are hyperplanes
normal to $\bprime$ through $a\bstar$ with $a={\bprime}^\top\bhat/{\bprime}^\top\bstar$.
\end{enumerate}
Proof: Section~\ref{sec:app-iso-error-geometry}.
\end{prop}

\begin{example}[Manual construction of exact dissociation]
\label{ex:mr-dissociation}
Let $\Sigma=\operatorname{diag}(1,\varepsilon)$, $\bstar=\bhat_1=(1,0)^\top$
and $\bhat_2=(1,\varepsilon^{-q})^\top$ with $0<q<1/2$.  As
$\varepsilon\to0$, $E_{gen}(\bhat_2)=\varepsilon^{1-2q}\to0$ while
$\mathrm{slope}_{acc}(\bhat_2)\to0$ and $R^2_{acc}(\bhat_2)\to-\infty$; both
peer-review scores $R^2_{peer}(\bhat_2\leftarrow\bhat_1)$ and
$R^2_{peer}(\bhat_1\leftarrow\bhat_2)$ equal $1$.  
Thus indistinguishable prediction, arbitrarily poor control, and perfect mutual peer review coexist.
\end{example}

\subsection{Deterministic-equivalent toolkit}
\label{sec:mr-toolkit}

\paragraph{Effective regularization and spectral sums.}
For a population spectrum $\{s_k\}$ and aspect ratio $\gamma=d/n$, let
$\kappa=\kappa(\lambda)$ be the unique positive solution of
\begin{equation}
\kappa-\lambda=\frac{\kappa}{n}\operatorname{Tr}\!\big[\Sigma(\Sigma+\kappa I)^{-1}\big]
=\frac{\kappa}{n}\,\mathrm{df}_1(\kappa),
\label{eq:mr-kappa}
\end{equation}
and define, for $p,q\ge0$,
\begin{equation}
B_{p,q}(\kappa)=\sum_k\frac{s_k^p}{(s_k+\kappa)^q}b_k^2,\qquad
\mathrm{df}_{p,q}(\kappa)=\sum_k\frac{s_k^p}{(s_k+\kappa)^q},\qquad
\mathrm{df}_1:=\mathrm{df}_{1,1},\ \mathrm{df}_2:=\mathrm{df}_{2,2}.
\label{eq:mr-spectral-sums}
\end{equation}
The relation $n\lambda=\kappa\,(n-\mathrm{df}_1)$ and the derivative
$d\kappa/d\lambda=n/(n-\mathrm{df}_2)$ follow from Eq.~\ref{eq:mr-kappa}.
\paragraph{Deterministic equivalence.}
The estimator $\hat\beta$ depends on the random design $X$ and
noise $\eta$, so every quantity we study (the risks, $N$, $D$, the per-mode
errors) is random.  In high dimension these quantities concentrate: up to
fluctuations that vanish as $n$ and $d$ grow together, each equals a
deterministic expression that depends only on the spectrum $\{s_k\}$ of
$\Sigma$, the teacher coefficients $b_k$, the noise level $\sigma$, the penalty
$\lambda$ and $n$, through $\kappa$ and the spectral sums above.  We write $a\asymp b$ to denote this \textit{deterministic equivalence} relationship (DE), with $a$ the random quantity and $b$ its deterministic
equivalent.  
For matrices, $A\asymp B$ means that the two agree when tested against fixed objects: $\tfrac1d\operatorname{Tr}[M(A-B)]\to0$ for any fixed matrix $M$ of bounded operator norm, and $u^\top(A-B)v\to0$ for any fixed unit vectors $u,v$; 
for example $\hat\Sigma(\hat\Sigma+\lambda I)^{-1}\asymp\Sigma(\Sigma+\kappa I)^{-1}$. 
This does not make $A-B$ small in operator norm.
Section~\ref{sec:app-de-definition} gives the precise technical definition, as a limit along a sequence of growing problems, together with the assumptions under which it holds.

\emph{How the equivalents are used.}   
In practice, we do not construct a sequence of covariances as demanded by the precise definition (Sec.~\ref{sec:app-de-definition}). Each experiment concerns a single finite problem: one covariance, estimated from natural images, one teacher and one sample size.
At the dimensions of our experiments, since $d,n$ are already large, the deterministic expressions agree closely with Monte Carlo:
for $\kappa\ge10^{-2}$ the DE and the Monte Carlo mean differ by a median of 2\% for $E_{gen}$ (Fig.~\ref{fig:supp-pixel-de-mc}).
Note, since no limiting spectral density is available, we evaluate the deterministic expressions ($\kappa$, $B_{p,q}$, $\mathrm{df}_{p,q}$ etc.) on the finite spectrum of $\Sigma$, itself estimated from a large pool of natural-image patches, and treat it as the population spectrum.
% and 10\% for $E_{acc}$, with larger deviations confined to the near-ridgeless floor and the narrow $E_{acc}$ valley (Fig.~\ref{fig:supp-pixel-de-mc}).}

The one- and two-resolvent deterministic equivalents we use are listed in Sec.~\ref{sec:app-de-toolkit}.
% [Reviewer fix] (red draft v2: the technical definition, standing assumptions and
% scalar conventions were moved verbatim, with two corrections, to
% Section~\ref{sec:app-de-definition} in theory_appendix_polished.tex; this
% paragraph now gives only the intuitive meaning.)
% [Reviewer fix] (red draft v1 of this paragraph was reordered: sequence setup and
% definition first, then standing assumptions, then how the equivalents are used.)
% [Reviewer fix] Previous definition (A-B->0 a.s., not meaningful for matrices
% or unnormalized traces):
% The notation $A\asymp B$ means that $A-B\to0$ almost surely in the
% proportional limit $n,d\to\infty$, $d/n\to\gamma$; the one- and two-resolvent
% deterministic equivalents used throughout are listed in
% Section~\ref{sec:app-de-toolkit}.

\subsection{Pixel-space ridge regression}

\begin{prop}[Per-eigenmode weight error]
\label{prop:mr-per-pc}
For pixel ridge under Gaussian design,
\begin{equation}
\E\big[(\uvec_k^\top(\bhat-\bstar))^2\big]\asymp
\underbrace{\frac{\kappa^2}{(s_k+\kappa)^2}b_k^2}_{\text{shrinkage bias}}
+\underbrace{\frac{s_k}{(s_k+\kappa)^2}\,
\frac{\kappa^2B_{1,2}(\kappa)+\sigma^2}{n-\mathrm{df}_2(\kappa)}}_{\text{finite-sample signal and noise variance}} .
\label{eq:mr-per-pc}
\end{equation}
Ridge keeps a fraction $s_k/(s_k+\kappa)$ of each teacher coefficient, so
low-variance modes are essentially not learned; the variance term peaks at
$s_k\approx\kappa$, where the estimate is most uncertain.
% [Reviewer fix] Previous wording:
% The variance term is largest for modes with $s_k\approx\kappa$ and, relative
% to the mode's own variance $s_k$, is largest for low-variance modes.
Proof: Section~\ref{sec:app-pixel-ridge}.
\end{prop}

\begin{prop}[Pixel-ridge deterministic equivalents for prediction and control]
\label{prop:mr-pixel-de}
With $\kappa$ from Eq.~\ref{eq:mr-kappa} on the spectrum of $\Sigma$,
\begin{align}
E_{gen}&\asymp E_{gen,DE}:=\frac{n\big(\kappa^2B_{1,2}+\sigma^2\big)}{n-\mathrm{df}_2}-\sigma^2,
\label{eq:mr-pixel-egen}\\
N&\asymp\mu_N:=B_{1,1},
\label{eq:mr-pixel-N}\\
D&\asymp\mu_D:=B_{2,2}+\underbrace{\frac{\mathrm{df}_{1,2}}{n}\big(E_{gen,DE}+\sigma^2\big)}_{V_{\rm pix}(\kappa)}
=\|\bar\beta_\kappa\|^2+V_{\rm pix}(\kappa),\qquad \bar\beta_\kappa:=\Sigma(\Sigma+\kappa I)^{-1}\bstar .
\label{eq:mr-pixel-D}
\end{align}
Equation~\ref{eq:mr-pixel-egen} is the sum of Eq.~\ref{eq:mr-per-pc}
weighted by $s_k$; Eq.~\ref{eq:mr-pixel-D} is its unweighted sum plus the
squared mean.  The leading (ratio-of-DE) accentuation metrics follow from
Eq.~\ref{eq:mr-acc-metrics} with $N/D\approx\mu_N/\mu_D$, i.e.
\begin{equation}
z^{(0)}_{acc}=\frac{\mu_D}{\mu_N}-1
=\frac{B_{2,2}-B_{1,1}}{B_{1,1}}
+\frac{\mathrm{df}_{1,2}\,(E_{gen,DE}+\sigma^2)}{n\,B_{1,1}} .
\label{eq:mr-pixel-z}
\end{equation}
The first term is a shrinkage bias ($B_{2,2}\le B_{1,1}$, so it is negative:
ridge shrinkage makes the student under-shoot along its own path); the
second term is Euclidean estimation variance, which prediction weights by
$s_k$ but control weights equally.
Proof: Section~\ref{sec:app-pixel-ridge}.
\end{prop}

\begin{prop}[Prediction-optimal and control-optimal regularization]
\label{prop:mr-pixel-tuning}
\leavevmode
\begin{enumerate}
\item If $E_{gen,DE}(\kappa)$ has an interior differentiable minimizer
$\kappa^\star_{gen}$ on the admissible $\lambda\ge0$ path, then
\begin{equation}
E_{gen,DE}+\sigma^2=n\kappa\frac{B_{2,3}}{\mathrm{df}_{2,3}}
\quad\text{at }\kappa=\kappa^\star_{gen}.
\label{eq:mr-pred-optimal}
\end{equation}
\item At a point with $\mu_N>0$, the leading accentuation error vanishes
($\mu_D=\mu_N$, i.e. $z^{(0)}_{acc}=0$, $R^{2,(0)}_{acc}=1$,
$\mathrm{slope}^{(0)}_{acc}=1$) if and only if
\begin{equation}
E_{gen,DE}+\sigma^2=n\kappa\frac{B_{1,2}}{\mathrm{df}_{1,2}}
\qquad\Longleftrightarrow\qquad
\sigma^2=n\lambda\frac{B_{1,2}}{\mathrm{df}_{1,2}} .
\label{eq:mr-control-optimal}
\end{equation}
At such a root $\kappa^\star_{acc}$ the prediction risk is
$E_{gen,DE}(\kappa^\star_{acc})=\sigma^2\,\mathrm{df}_1/(n-\mathrm{df}_1)$.
\item At an interior prediction optimum the residual leading control error is
\begin{equation}
z^{(0)}_{acc,CV}
=\frac{\kappa\,\mathrm{df}_{1,2}}{B_{1,1}}
\left(\frac{B_{2,3}}{\mathrm{df}_{2,3}}-\frac{B_{1,2}}{\mathrm{df}_{1,2}}\right)_{\kappa=\kappa^\star_{gen}},
\label{eq:mr-zacc-cv}
\end{equation}
which is zero only when the two teacher-weighted spectral averages coincide,
e.g. for isotropic $\Sigma$, but not in general for anisotropic spectra.
\end{enumerate}
The zero-error statement concerns the leading ratio-of-DE approximation; the
finite-sample expectation retains $\Var(N/D)$.  Existence, uniqueness, and
boundary optima are discussed in Section~\ref{sec:app-optimal-regularization}.
Proof: Section~\ref{sec:app-optimal-regularization}.
\end{prop}

\begin{prop}[Peer review between independent ridge fits]
\label{prop:mr-peer}
Let $\bhat$ and $\bprime$ be ridge fits from independent samples with the
same $\kappa$.  Then $D_{peer}:={\bhat}^\top\bprime\asymp B_{2,2}$ and
$N_{peer}:={\bstar}^\top\bprime\asymp B_{1,1}$, so the leading peer gain ratio and score are
\begin{equation}
\frac{D_{peer}}{N_{peer}}=\frac{{\bhat}^\top\bprime}{{\bstar}^\top\bprime}\asymp\frac{B_{2,2}}{B_{1,1}},
\qquad
R^{2,(0)}_{peer}=1-\Big(1-\frac{B_{2,2}}{B_{1,1}}\Big)^2 .
\label{eq:mr-peer}
\end{equation}
Equivalently, with $z_{peer}:={\bhat}^\top\bprime/{\bstar}^\top\bprime-1\asymp B_{2,2}/B_{1,1}-1\in(-1,0]$, the self-review (control) error of Proposition~\ref{prop:mr-pixel-de} decomposes as $z^{(0)}_{acc}=z_{peer}+V_{\rm pix}/B_{1,1}$: self-review is peer review plus the norm inflation.
The peer path removes the Euclidean variance term of
Eq.~\ref{eq:mr-pixel-D} because independent noise realizations are
uncorrelated; peer review therefore measures shared shrinkage bias only.
Proof: Section~\ref{sec:app-peer-review}.
% [Reviewer fix] Previous: Proof: Section~\ref{sec:app-ratio-corrections}, peer-review subsection.
\end{prop}

\subsection{Beyond ratio of means}

\begin{prop}[Second-order ratio correction]
\label{prop:mr-ratio-delta}
Write $N=\mu_N+\delta_N$, $D=\mu_D+\delta_D$.  To second order,
\begin{equation}
\E\Big[\frac ND\Big]\approx\frac{\mu_N}{\mu_D}
\Big(1-\frac{\Cov(N,D)}{\mu_N\mu_D}+\frac{\Var(D)}{\mu_D^2}\Big),\qquad
\E\Big[\Big(1-\frac ND\Big)^2\Big]
=\Big(1-\E\Big[\frac ND\Big]\Big)^2+\Var\Big(\frac ND\Big).
\end{equation}
% [Polish] Previous version (response-noise variance formula; its proof in
% theory_appendix_polished.tex is disabled by \iffalse, so the formula is no longer stated):
% % [Reviewer fix] notation: signal/noise split of the ridge weight renamed to m+xi (was g+h / g+varepsilon).
% With $\bhat=m+\xi$ ($m$ the shrunken signal, $\xi$ the noise part), the
% response-noise contribution is
% \begin{equation}
% \Var\Big(\frac ND\Big)\approx\frac{1}{\mu_D^2}
% \Big[\frac{\sigma^2}{n}\sum_k\frac{s_kb_k^2}{(s_k+\kappa)^2}
% \Big(1-\frac{2\mu_N}{\mu_D}\frac{s_k}{s_k+\kappa}\Big)^2
% +\frac{2\mu_N^2\sigma^4}{\mu_D^2n^2}\sum_k\frac{s_k^2}{(s_k+\kappa)^4}\Big],
% \end{equation}
% which omits random-design fluctuations and therefore under-estimates the
% variance near ridgeless operating points.  The variance term dominates
% $E_{acc}$ precisely when the leading accentuation (control) error is small
% (e.g. near $\kappa^\star_{acc}$, $\mu_N\approx \mu_D$), which is why leading DEs predict the
% location of the control optimum but not the value of $E_{acc}$ there.
{The variance term $\Var(N/D)$ dominates $E_{acc}$ precisely when the leading
accentuation (control) error is small (e.g. near $\kappa^\star_{acc}$,
$\mu_N\approx\mu_D$), which is why leading DEs predict the location of the
control optimum but not the value of $E_{acc}$ there.}
Proof: Section~\ref{sec:app-ratio-delta}.
\end{prop}

\begin{remark}[Gaussian distributional surrogate]
\label{rem:mr-gaussian-surrogate}
Approximating $\bhat$ by a Gaussian with the DE mean
$\Sigma(\Sigma+\kappa I)^{-1}\bstar$ and diagonal per-mode variance from
Eq.~\ref{eq:mr-per-pc}, and pushing it through $N$ and $D$, yields
medians, quantiles and the probability of sign changes of $N$.  It is a
surrogate, not a proved distributional deterministic equivalent: it inherits
the missing random-design covariance.  Section~\ref{sec:app-ratio-gaussian}.
% [Reviewer fix] Previous version (removed the ridgeless/minimum-norm N=D clause,
% which silently required noiseless responses):
% surrogate, not a proved distributional deterministic equivalent: it does not
% enforce the exact ridgeless identity $N=D$, and it inherits the missing
% random-design covariance.  Section~\ref{sec:app-ratio-gaussian}.
\end{remark}

\subsection{Linear feature-space ridge regression}

\begin{lem}[Two population-optimal feature weights]
\label{lem:mr-feature-weights}
Let $\Sigma_F:=F\Sigma F^\top$ and $\GramDef$.  The feature weight
minimizing population prediction error and its irreducible error are
\begin{equation}
w^\star=\Sigma_F^\dagger F\Sigma\bstar,\qquad
S_\perp:=\E_\x\big[(\x^\top\bstar-\x^\top F^\top w^\star)^2\big]
=S-{w^\star}^\top \Sigma_F w^\star ,
\end{equation}
whereas the feature weight whose pixel image best reconstructs the teacher is
\begin{equation}
w^P=G^\dagger F\bstar.
\end{equation}
They coincide when $\Sigma\propto I$ on the row
space of $F$ and differ otherwise.  Proof: Section~\ref{sec:app-feature-regression}.
\end{lem}

\begin{prop}[Feature-ridge deterministic equivalents]
\label{prop:mr-feature-de}
Let $\kappa$ solve Eq.~\ref{eq:mr-kappa} on the spectrum of $\Sigma_F$ with
aspect ratio $p/n$, and define the feature-space spectral sums
\begin{equation}
B^F_{a,b}(\kappa):={w^\star}^\top \Sigma_F^a(\Sigma_F+\kappa I)^{-b}w^\star,\qquad
\mathrm{df}^F_{a,b}(\kappa):=\operatorname{Tr}\!\big[\Sigma_F^a(\Sigma_F+\kappa I)^{-b}\big].
\label{eq:feature-spectral-shorthand}
\end{equation}
Then
\begin{align}
E_{gen,DE}&=\frac{n}{n-\mathrm{df}^F_2}\big(\kappa^2B^F_{1,2}+S_\perp+\sigma^2\big)-\sigma^2,
\label{eq:mr-feature-egen}\\
N_{DE}&={\bstar}^\top\bar\beta_{F,\kappa},\qquad
\bar\beta_{F,\kappa}:=F^\top(\Sigma_F+\kappa I)^{-1}F\Sigma\bstar
=F^\top \Sigma_F(\Sigma_F+\kappa I)^{-1}w^\star,
\label{eq:mr-feature-N}\\
D_{DE}&=\|\bar\beta_{F,\kappa}\|^2+\underbrace{\frac{E_{gen,DE}+\sigma^2}{n}\,T_F(\kappa)}_{V_F(\kappa)},
\qquad
T_F(\kappa):=\operatorname{Tr}\!\big[\Gram(\Sigma_F+\kappa I)^{-2}\Sigma_F\big].
\label{eq:mr-feature-D}
\end{align}
Setting $F=I$ recovers Proposition~\ref{prop:mr-pixel-de}.  The effective
training noise for learning $w^\star$ is $\sigma^2+S_\perp$.
Proof: Section~\ref{sec:app-feature-regression}.
\end{prop}

\begin{cor}[Distinct summary statistics for prediction and control]
\label{cor:mr-summary-statistics}
At leading order, $E_{gen,DE}(\kappa)$ for every $\kappa$, hence the
DE-predicted CV choice $\kappa^\star_{gen}$ and $R^2_{gen}$, are functions of
\begin{equation}
\mathcal P:=\big(\Sigma_F,\ F\Sigma\bstar,\ S,\ \sigma^2,\ n\big)
\end{equation}
only. In contrast, $N_{DE}$, $D_{DE}$ and every accentuation metric additionally
depend on the Euclidean geometry $\GramDef$ (through $T_F$ and
$\|\bar\beta_{F,\kappa}\|^2$) and on the teacher image $F\bstar$ (through
$N_{DE}$).  Fixing $\mathcal P$ fixes prediction; it does not fix control
(Figure~\ref{fig:summary_stats_dep_graph}).
\end{cor}

\begin{prop}[Prediction- and control-optimal feature ridge]
\label{prop:mr-feature-tuning}
An interior minimizer of Eq.~\ref{eq:mr-feature-egen} satisfies
\begin{equation}
    E_{gen,DE}+\sigma^2=n\kappa B^F_{2,3}/\mathrm{df}^F_{2,3},
\end{equation}
the same form as
Eq.~\ref{eq:mr-pred-optimal} with $\sigma^2\mapsto\sigma^2+S_\perp$ inside
$E_{gen,DE}$.  The leading accentuation error vanishes exactly when
\begin{equation}
E_{gen,DE}+\sigma^2
=n\,\frac{{\bstar}^\top\bar\beta_{F,\kappa}-\|\bar\beta_{F,\kappa}\|^2}{T_F(\kappa)}
=n\,\frac{(w^P-w^\star)^\top \Gram\bar w_\kappa+\kappa\,{w^\star}^\top(\Sigma_F+\kappa I)^{-1}\Gram\bar w_\kappa}{T_F(\kappa)},
\label{eq:feature-control-optimal}
\end{equation}
with $\bar w_\kappa:=\Sigma_F(\Sigma_F+\kappa I)^{-1}w^\star$.  The first condition
depends on the prediction summary statistics $\mathcal P$ alone; the second depends on $\Gram$ and $F\bstar$.  An
admissible root is not guaranteed for an arbitrary $F$; in particular, when
$w^P\ne w^\star$ the numerator can be negative for all $\kappa$, in which
case no ridge level calibrates control.
Proof: Section~\ref{app:regularization-derivations}.
\end{prop}

\begin{prop}[Prediction-preserving gauge family]
\label{prop:mr-gauge}
Assume $\Sigma\succ0$ and let
$\mathcal G_b:=\{Q\in O(d):Q\Sigma^{1/2}\bstar=\Sigma^{1/2}\bstar\}$.  For
$Q\in\mathcal G_b$ the map $F\mapsto F_Q:=F\Sigma^{1/2}Q\Sigma^{-1/2}$
preserves $\Sigma_F$ and $F\Sigma\bstar$, hence every element of $\mathcal P$, the
Gaussian training law of $(F\x,y)$, the full curve $E_{gen,DE}(\kappa)$ and
the DE-based CV choice; it changes $\Gram$ and $F\bstar$ in general, and
therefore changes $N_{DE}$, $D_{DE}$ and all accentuation metrics.  The
subgroup $\mathcal G_{b,c}:=\{Q\in\mathcal G_b:Q\Sigma^{-1/2}\bstar=\Sigma^{-1/2}\bstar\}$
additionally fixes $F\bstar$, isolating $\Gram$ as the only control-relevant
statistic that varies.  When $\Sigma=I$ the family acts trivially on both
prediction and control.  Members of the family need not give identical CV
choices for the same finite realization of $X$.
Proof: Section~\ref{sec:app-gauge-fragility}.
\end{prop}

\begin{cor}[Rotating feature energy from high- to low-variance modes]
\label{cor:mr-rotation}
{Let $\Sigma=\sum_ks_ku_ku_k^\top\succ0$ and write the feature map in
whitened input coordinates as $A:=F\Sigma^{1/2}$.  Its column $a_k:=Au_k\in
\mathbb R^p$ records how all $p$ features use input mode $u_k$.
Choose disjoint pairs $(h,\ell(h))$ satisfying
\[
s_{\ell(h)}<s_h,\qquad
u_h^\top\bstar=u_{\ell(h)}^\top\bstar=0,\qquad a_{\ell(h)}=0,
\]
namely, each pair consists of a high-variance mode and an unused low-variance
mode, both orthogonal to teacher weights.  
We construct a family of feature maps $F(t)$ by rotating the feature loading between these two modes by $\theta\in[0,\pi/2]$:
\begin{equation}
A(t)u_h=\sqrt{1-t}\,a_h,\qquad
A(t)u_{\ell(h)}=\sqrt t\,a_h,\qquad t:=\sin^2\theta,
\label{eq:mr-rotation-pair}
\end{equation}
leaving every other column unchanged, and set $F(t):=A(t)\Sigma^{-1/2}$.
% At $t=0$ the loading is entirely on $u_h$; at $t=1$ it is entirely on $u_{\ell(h)}$.  
Here $t$ is the fraction of squared whitened loading transferred to the low-variance mode, starting from $u_h$ at $t=0$ to $u_{\ell(h)}$ at $t=1$.
The family belongs to the gauge family
$\mathcal G_{b,c}$ of Proposition~\ref{prop:mr-gauge}.

\textbf{(i) Prediction and alignment stay fixed.}
Each pair contributes the same $a_ha_h^\top$ to $A(t)A(t)^\top$, and neither
mode contributes to $A(t)\Sigma^{\pm1/2}\bstar$.  Hence $\Sigma_F$,
$F(t)\Sigma\bstar$ and $F(t)\bstar$ are unchanged,  so the entire DE prediction curve, its CV choice, and $N_{DE}$ are independent of $t$.

\textbf{(ii) Pixel-gradient energy increases.}
Writing $\Gram$ for the Gram matrix at $t=0$, we have
\begin{equation}
\Gramt=\Gram+t\sum_{h\in H}\Big(\frac{1}{s_{\ell(h)}}-\frac{1}{s_h}\Big)a_ha_h^\top,
\label{eq:mr-rotation-gram}
\end{equation}
where $H$ indexes the high-variance members of the pairs.
Consequently $\operatorname{Tr}\Gramt$ and $T_{F(t)}(\kappa)$ increase monotonically and linearly in $t$ for every fixed $\kappa>0$, provided some
$a_h\ne0$.  
$z_{acc}(t)=D_{DE}(t)/N_{DE}-1$ increases strictly and linearly as well, if also $N_{DE}>0$ and $E_{gen,DE}+\sigma^2>0$. 
At $t=1$ each rotated pair's contribution to $\operatorname{Tr}\Gram$ is
multiplied by the eigenvalue ratio $s_h/s_{\ell(h)}$.}
Proof: Section~\ref{sec:app-gauge-fragility}, construction subsection.
\end{cor}

% {The mechanism is visible directly in pixel coordinates:
% \[
% F(t)u_h=\frac{\sqrt{1-t}}{\sqrt{s_h}}a_h,\qquad
% F(t)u_{\ell(h)}=\frac{\sqrt t}{\sqrt{s_{\ell(h)}}}a_h.
% \]
% Preserving feature variance while reading a lower-variance input requires a
% larger pixel weight.  Prediction sees the same feature statistics, whereas
% backpropagation exposes this larger weight.  If the starting point is
% calibrated ($z_{acc}(0)=0$), then $R^2_{acc}(t)=1-z_{acc}(t)^2$ decreases
% and becomes negative once $z_{acc}(t)>1$.  From an arbitrary starting point,
% increasing $z_{acc}$ can first improve calibration if $z_{acc}(0)<0$;
% monotonic growth of $z_{acc}$ alone does not imply monotonic worsening of
% every control metric.}

\begin{remark}[How large can the increase be?]
{The amplification factor $s_h/s_{\ell(h)}$ is at most the condition
number $\lambda_{\max}(\Sigma)/\lambda_{\min}(\Sigma)$, so for a fixed
$\Sigma$ the increase is finite.  
% It is, however, not limited by anything
% prediction can see: the prediction summaries depend on $A$ only through
% $AA^\top$ and $Ab$ (with $b=\Sigma^{1/2}\bstar$); this construction additionally
% preserves $Ac$, where $c=\Sigma^{-1/2}\bstar$, to keep $N_{DE}$ fixed.
% Because the unused tail modes carry no teacher signal, lowering their
% variances while rescaling $F$ to keep $A$ fixed leaves these quantities
% unchanged.  
For natural images the covariance spectrum spans many orders of magnitude, so the factor
is very large in practice.  It becomes unbounded along a sequence of
covariances with $\lambda_{\min}\to0$, e.g.\ a power law $s_k\propto k^{-\alpha}$
as $d\to\infty$, where $s_1/s_d\sim d^{\alpha}$.
The paired-eigenmode construction with orthogonality to $\bstar$ gives the clean affine Gram update in Eq.~\ref{eq:mr-rotation-gram}. 
For a generic teacher, the teacher weight may interact with all input modes, making this construction infeasible; 
rotations within $\operatorname{span}(b,c)^\perp$ still preserve prediction and
$N_{DE}$ exactly (Prop.~\ref{prop:mr-gauge}).  However, those directions need not be covariance eigenvectors, so $\Gramt$ generally contains
additional cross terms and need not obey Eq.~\ref{eq:mr-rotation-gram} or
its affine-monotonicity conclusions.  Figure~\ref{fig:app-null-rotation}
illustrates the resulting amplification for a generic teacher.}
\end{remark}
% [Reviewer fix] Previous statement ("grow without bound" at fixed finite-dimensional Sigma):
% Write $A:=F\Sigma^{1/2}$ and let $P$ be the part of $A$ needed to fix
% $A\Sigma^{1/2}\bstar$ (and optionally $A\Sigma^{-1/2}\bstar$).  For any two
% row frames $R,V$ in the orthogonal complement with $RR^\top=VV^\top$ and
% $RV^\top=0$, the path $A(t)=P+\sqrt{1-t}\,R+\sqrt t\,V$, $F(t)=A(t)\Sigma^{-1/2}$,
% $t\in[0,1]$, lies in the gauge family.  Choosing $R$ in high-variance and $V$
% in low-variance pixel directions moves feature energy continuously from the
% spectral head to the tail: $E_{gen}$, $R^2_{gen}$ and $\kappa_{CV}$ are
% constant in $t$ while $\operatorname{Tr}(F(t)F(t)^\top)$, $T_F$ and
% $z_{acc}$ grow without bound.
% Proof: Section~\ref{sec:app-gauge-fragility}, construction subsection.

\begin{prop}[Spectral form of the fragility factor]
\label{prop:mr-fragility}
Let $\Sigma_F=\sum_ks_kv_kv_k^\top$ and $g_k:=F^\top v_k$ be the pixel gradient of
feature PC $k$.  Then
\begin{equation}
T_F(\kappa)=\sum_{k:s_k>0}\Big(\frac{s_k}{s_k+\kappa}\Big)^2
\frac{\|g_k\|^2}{g_k^\top\Sigma g_k},
\qquad s_k=g_k^\top\Sigma g_k .
\label{eq:mr-fragility}
\end{equation}
$T_F$ is a ridge-weighted average, over feature PCs that survive shrinkage,
of the ratio between the Euclidean and the natural-covariance energy of the
backpropagated gradient.  It is response-independent and large when feature
PCs backpropagate into low-variance (high spatial frequency) input
directions.  Proof: Section~\ref{sec:app-feature-fragility}.
\end{prop}

\begin{remark}[When is control fragile although prediction is fine]
\label{rem:mr-when}
Combining Propositions~\ref{prop:mr-feature-de}, \ref{prop:mr-feature-tuning}
and \ref{prop:mr-fragility}, the leading control error at fixed prediction
error grows with three separable factors:
(i) the estimation-noise level $(E_{gen,DE}+\sigma^2)/n$;
(ii) the spectral mismatch of Eq.~\ref{eq:mr-zacc-cv}, i.e. how far the
CV-selected $\kappa$ sits from the control-calibrated $\kappa$, which
vanishes for isotropic data and grows with anisotropy and with teacher
energy in low-variance modes;
(iii) the gradient-geometry factor $T_F$, which is small only if surviving
feature gradients live in high-variance input directions.
Only factor (i) is visible from held-out prediction.
\end{remark}
% {\color{red}\paragraph{The paired rotation viewed through feature PCs.}
% Corollary~\ref{cor:mr-rotation} rotates \emph{input} eigenmodes; the same
% construction can be read in the \emph{feature} frame of
% Proposition~\ref{prop:mr-fragility}.  Since $\Sigma_F$ is unchanged, choose
% a fixed eigenbasis $\Sigma_Fv_j=\rho_jv_j$ and write
% $g_j(t):=F(t)^\top v_j$.  For each $\rho_j>0$,
% \begin{align}
% g_j(t)^\top\Sigma g_j(t)&=\rho_j,\qquad
% \|g_j(t)\|^2=\|g_j(0)\|^2+t\sum_{h\in H}\delta_h(v_j^\top a_h)^2,
% \label{eq:mr-rotation-feature-gradients}\\
% T_{F(t)}(\kappa)-T_{F(0)}(\kappa)
% &=t\sum_{j:\rho_j>0}\frac{\rho_j}{(\rho_j+\kappa)^2}
% \sum_{h\in H}\delta_h(v_j^\top a_h)^2\ge0,
% \label{eq:mr-rotation-feature-trace}
% \end{align}
% where $\delta_h:=s_{\ell(h)}^{-1}-s_h^{-1}>0$.
% Thus the rotation preserves each feature PC's natural-image variance and
% ridge shrinkage, while increasing its pixel-gradient energy whenever that
% PC uses a rotated loading ($v_j^\top a_h\ne0$).  Equation~\ref{eq:mr-fragility}
% then converts this increase directly into a larger fragility factor.}

{\paragraph{Peer review without independent data (informal).}
In pixel space, our theory of peer review (Prop.~\ref{prop:mr-peer}) assumes that the reviewer $\bhat$ and the generator $\bprime$ models are fitted to independent noisy data. 
For students with feature maps $F$ and $F'$, on independent data, the same argument holds. At leading order,
\[
\frac{D_{peer}}{N_{peer}}=\frac{{\bhat}^\top\bprime}{{\bstar}^\top\bprime}
\approx\frac{\bar\beta_{F,\kappa}^\top\bar\beta_{F',\kappa'}}{{\bstar}^\top\bar\beta_{F',\kappa'}},
\]
so peer review sees only the shrinkage bias the two fits share, whereas self-review adds the student's own fluctuation energy,
$D/N\asymp(\|\bar\beta_{F,\kappa}\|^2+V_F)/N_{DE}$
(Eq.~\ref{eq:mr-feature-D}).  
In the neuronal experiments, however, all models are fitted to the same recordings, and the numerator becomes, informally,
\[
{\bhat}^\top\bprime\approx\bar\beta_{F,\kappa}^\top\bar\beta_{F',\kappa'}
+(\text{shared noise}),\qquad
|\text{shared noise}|\le\sqrt{V_F\,V_{F'}} .
\]
The shared-noise term is the inner product of the two fits' noise-driven weights: it vanishes for independent data, equals $V_F$ for identical students, and in between is large when $F$ and $F'$ send estimation noise
into the same pixel directions.  Since the denominator ${\bstar}^\top\bprime$
belongs to the generator, peer review on shared data is also asymmetric.  We
do not derive a deterministic equivalent for the shared-noise term;
Section~\ref{sec:app-peer-shared} gives its exact form conditional on the
data.}

\subsection{Nonlinear feature maps: a heuristic diagnostic}
\label{sec:mr-nonlinear}

\paragraph{Local diagnostic.}
For a differentiable feature map $\phi:\R^d\to\R^p$ with Jacobian
$J_\phi(x)$ and feature covariance $\Sigma_\phi=\sum_ks_kv_kv_k^\top$ on
natural inputs, define
\begin{equation}
T_\phi(x,\kappa):=\sum_k\frac{s_k}{(s_k+\kappa)^2}\|J_\phi(x)^\top v_k\|^2,
\qquad
V_\phi:=\frac{E_{val}}{n}\,\E_x[T_\phi(x,\kappa)],
\label{eq:mr-nonlinear-T}
\end{equation}
where $E_{val}$ is the held-out prediction error and $\kappa$ is computed
from the empirical feature spectrum and the CV-selected penalty.  For
$\phi(x)=Fx$ this equals $T_F$ and the variance term of
Eq.~\ref{eq:mr-feature-D}.  For nonlinear $\phi$ the identity
$s_k=g_k^\top\Sigma g_k$ fails, so Eq.~\ref{eq:mr-nonlinear-T} is a
diagnostic motivated by the linear theory; it is evaluated in exact-local,
finite-difference, smoothed-Jacobian, neighborhood and finite-step versions
(Section~\ref{sec:app-nonlinear-diagnostic}).

\paragraph{Empirical claim.}
On the neuronal control data (25 sites, 10 encoding models), with each
site's mean control outcome removed, $V_\phi$ and $T_\phi$ are associated with
control slope and with direct control error across the nine trained models,
whereas held-out prediction error is not; the association is weaker but
same-signed among the seven conventionally trained models.  These are
descriptive correlations with repeated models within sites, not
independent-sample tests (Sec.~\ref{sec:nonlinear},
Fig.~\ref{fig:nonlinear-biological-validation}).

\section{Evaluation geometry: setting, metrics and equal-error sets}
\label{sec:app-evaluation-geometry}

This section fixes the model, derives the closed forms of the evaluation
metrics on an arbitrary input distribution, specializes them to the three
distributions that matter for prediction and control, and proves the
geometric description of their equal-error sets.  Nothing here involves
random-matrix theory: all statements are exact for a fixed fitted weight
$\bhat$.

\subsection{Setting}

\paragraph{Teacher, data and student.}
Inputs are drawn from a centered Gaussian with a structured covariance,
$\x\sim\mathcal N(0,\Sigma)$, and responses come from a noisy linear
teacher, the idealization of a neuron with ground-truth weight $\bstar$,
\begin{equation}
y={\bstar}^\top\x+\sigma\epsilon,\qquad\epsilon\sim\mathcal N(0,1).
\end{equation}
The student, the idealization of a neuron predictive model, is the bias-free
linear predictor $\hat y={\bhat}^\top\x$.  The $n$ training inputs are
stacked as rows of $X\in\R^{n\times d}$ and the realized unit-variance noise as
$\eta\in\R^n$, so that $\mathbf y=X\bstar+\sigma\eta$ and
$\hat\Sigma=X^\top X/n$.  Data are centered and biases are ignored
throughout; we study the effect of the sample size $n$ and the noise level
$\sigma$.

\begin{lem}[Ridge estimator as shrunken signal plus noise]
\label{lem:app-ridge-decomposition}
The ridge estimator with penalty $\lambda$,
$\bhat=\arg\min_\beta\frac1n\|X\beta-\mathbf y\|^2+\lambda\|\beta\|^2$, equals
\begin{equation}
\begin{aligned}
\bhat&=\underbrace{(\hat\Sigma+\lambda I_d)^{-1}\hat\Sigma\bstar}_{\text{signal}}
+\underbrace{\sigma(\hat\Sigma+\lambda I_d)^{-1}\tfrac1nX^\top\eta}_{\text{noise}},\\
\bhat-\bstar&=-\lambda(\hat\Sigma+\lambda I_d)^{-1}\bstar
+\sigma(\hat\Sigma+\lambda I_d)^{-1}\tfrac1nX^\top\eta .
\end{aligned}
\label{eq:app-ridge-decomposition}
\end{equation}
\end{lem}
\begin{proof}
The normal equations give $\bhat=(X^\top X+n\lambda I_d)^{-1}X^\top\mathbf y$.
Substituting $\mathbf y=X\bstar+\sigma\eta$ and dividing numerator and
denominator by $n$ gives the first identity.  The second follows from
$(\hat\Sigma+\lambda I)^{-1}\hat\Sigma-I=-\lambda(\hat\Sigma+\lambda I)^{-1}$.
\end{proof}

\paragraph{Idealized feature accentuation.}
Feature accentuation moves a seed image $\x_0$ along the input gradient of
the predictive model until the prediction reaches a target level $y^\star$.
For a linear student the gradient is constant, $\nabla_\x f=\bhat$, so the
iteration $\x\gets\x+\alpha\nabla_\x f$ stays on a line and the target is
reached at
\begin{equation}
\x^\star=\x_0+\frac{y^\star-{\bhat}^\top\x_0}{\|\bhat\|^2}\,\bhat ,
\label{eq:app-accentuation-closed-form}
\end{equation}
the minimum-norm change of $\x_0$ that attains $f(\x^\star)=y^\star$.
We therefore express accentuated inputs as $\x^\star=\x_0+\alpha\bhat$, where
the distribution of the step $\alpha$ encodes the experimenter's choice of
target levels.  Two features of this idealization are used repeatedly:
the path direction is the \emph{estimated} weight, not the true one; and for
a null seed, $\x_0=0$, the path is the one-dimensional ray $\alpha\bhat$.

\subsection{Metrics on an arbitrary evaluation distribution}

Prediction and control differ in \emph{where} the same predictor is
evaluated, and some of the evaluation distributions are generated by the
predictor itself.  It is therefore convenient to have the metrics for an
arbitrary evaluation distribution $p$ with mean $\mu_p$ and covariance
$\Sigma_p$, against the noiseless teacher response $y^\star={\bstar}^\top\x$.

\begin{lem}[Mean squared error]
\label{lem:pred_error}
\[
\mathrm{MSE}[p]=\E_{\x\sim p}\big[(\hat y-y^\star)^2\big]
=(\bhat-\bstar)^\top(\mu_p\mu_p^\top+\Sigma_p)(\bhat-\bstar).
\]
\end{lem}
\begin{lem}[Direct $R^2$]
\label{lem:R2_pred_obs}
\[
R^2[p]=1-\frac{\E[(\hat y-y^\star)^2]}{\Var[y^\star]}
=1-\frac{(\bhat-\bstar)^\top(\mu_p\mu_p^\top+\Sigma_p)(\bhat-\bstar)}{{\bstar}^\top\Sigma_p\bstar}
=1-\frac{\mathrm{MSE}[p]}{{\bstar}^\top\Sigma_p\bstar}.
\]
\end{lem}
\begin{lem}[Pearson correlation]
\label{lem:Pearson-r_pred_obs}
\[
r[p]=\frac{\Cov[\hat y,y^\star]}{\sqrt{\Var[\hat y]\Var[y^\star]}}
=\frac{{\bhat}^\top\Sigma_p\bstar}
{\sqrt{({\bhat}^\top\Sigma_p\bhat)({\bstar}^\top\Sigma_p\bstar)}}.
\]
\end{lem}
\begin{lem}[Slope of true on predicted]
\label{lem:linear_slope}
The slope of the least-squares line (with intercept) of $y^\star$ on
$\hat y$ is
\[
\mathrm{slope}_{y^\star\gets\hat y}[p]=\frac{\Cov[\hat y,y^\star]}{\Var[\hat y]}
=\frac{{\bhat}^\top\Sigma_p\bstar}{{\bhat}^\top\Sigma_p\bhat}.
\]
\end{lem}
\begin{proof}
All four follow from $\hat y-y^\star=(\bhat-\bstar)^\top\x$, from
$\E_p[\x\x^\top]=\mu_p\mu_p^\top+\Sigma_p$, and from
$\Cov[a^\top\x,b^\top\x]=a^\top\Sigma_pb$ for fixed vectors $a,b$.
\end{proof}

\begin{remark}[Effect of data mean on the metrics, and the rank-one degeneracy of Pearson $r$]
\label{rem:app-metrics}
MSE and direct $R^2$ depend on the center $\mu_p$ of the evaluation
distribution; Pearson $r$ and the slope do not.  When $\Sigma_p$ has rank
one, $\Sigma_p=\mathbf v\mathbf v^\top$, the Pearson correlation equals
$\pm1$, whenever ${\bhat}^\top\mathbf v\ne0$ and ${\bstar}^\top\mathbf v\ne0$,
and it is undefined otherwise.  
On a single noiseless accentuation path the correlation therefore carries no calibration information; 
it becomes informative only with \textit{observation noise} or with \textit{multiple seed images}, so $\Sigma_p$ is no longer rank-1.
\end{remark}

\subsection{Generalization, accentuation and peer review}
\label{sec:app-evaluation-distributions}

Three evaluation distributions are of interest.  The key difference is who
chooses the inputs: nature, the model itself, or another model.
\begin{enumerate}
\item \emph{Generalization}: fresh samples from the natural distribution, in the population limit, 
$\mu_p=0$, $\Sigma_p=\Sigma$, giving the classical population risk
\[
E_{gen}=(\bhat-\bstar)^\top\Sigma(\bhat-\bstar).
\]
\item \emph{Self-accentuation}: inputs $\x_0+\alpha\bhat$ with $\E[\alpha]=0$,
so $\mu_p=\x_0$ and $\Sigma_p=\Var[\alpha]\,\bhat{\bhat}^\top$, giving
\[
E_{acc}=(\bhat-\bstar)^\top(\x_0\x_0^\top+\Var[\alpha]\bhat{\bhat}^\top)(\bhat-\bstar).
\]
\item \emph{Peer review}: inputs $\x_0+\alpha'\bprime$ generated by another
model $\bprime$, giving
\[
E_{peer}=(\bhat-\bstar)^\top(\x_0\x_0^\top+\Var[\alpha']\bprime{\bprime}^\top)(\bhat-\bstar).
\]
\end{enumerate}

\paragraph{Null seed.}
In the main text, we assume the seed is zero, $\x_0=0$, corresponding to a gray image
initialization.  
The three errors then read
\begin{equation}
\begin{gathered}
E_{gen}=(\bhat-\bstar)^\top\Sigma(\bhat-\bstar),\qquad
E_{acc}=\Var[\alpha]\big({\bhat}^\top(\bhat-\bstar)\big)^2,\\
E_{peer}=\Var[\alpha']\big({\bprime}^\top(\bhat-\bstar)\big)^2 .
\end{gathered}
\label{eq:app-three-errors}
\end{equation}
For a natural seed $\x_0\ne0$ the MSE and $R^2$ acquire the additional
rank-one term $(\x_0^\top(\bhat-\bstar))^2$, which is the prediction error at
the seed itself, while the slope and Pearson $r$ are unchanged
(Remark~\ref{rem:app-metrics}); averaging over natural seeds
$\x_0\sim\mathcal N(0,\Sigma)$ adds $E_{gen}$ to the path error.  Multiple
seeds also make the Pearson correlation informative.  
These extensions are likely helpful to consider to match the exact details of experiments \citep{prince2026parametric}; we leave them to future work. 

\paragraph{Variance-matched control range.}
The accentuation MSE depends on how far the target is driven, through
$\Var[\alpha]$, whereas $R^2$, slope and $r$ do not.  To make errors
comparable across models we fix the target levels so that the
\emph{predicted} response variance along the path equals the natural
response variance of the teacher:
\begin{equation}
\Var_{\x=\x_0+\alpha\bhat}[{\bhat}^\top\x]=\Var_{\x\sim\mathcal N(0,\Sigma)}[{\bstar}^\top\x]
\quad\Longleftrightarrow\quad
\Var[\alpha]\,({\bhat}^\top\bhat)^2=S:={\bstar}^\top\Sigma\bstar ,
\label{eq:app-variance-matching}
\end{equation}
and analogously $\Var[\alpha']({\bprime}^\top\bprime)^2=S$ for the peer student.

\begin{table}[t]
\centering\small
\begin{tabular}{@{}lccccc@{}}
\toprule
 & $\mu_p$ & $\Sigma_p$ & MSE & $R^2$ & Slope \\
\midrule
General & $\mu_p$ & $\Sigma_p$
 & $\Delta^\top(\mu_p\mu_p^\top+\Sigma_p)\Delta$
 & $1-\dfrac{\Delta^\top(\mu_p\mu_p^\top+\Sigma_p)\Delta}{{\bstar}^\top\Sigma_p\bstar}$
 & $\dfrac{{\bhat}^\top\Sigma_p\bstar}{{\bhat}^\top\Sigma_p\bhat}$ \\[1.2ex]
Generalization & $0$ & $\Sigma$
 & $\Delta^\top\Sigma\Delta$
 & $1-\dfrac{\Delta^\top\Sigma\Delta}{S}$
 & $\dfrac{{\bhat}^\top\Sigma\bstar}{{\bhat}^\top\Sigma\bhat}$ \\[1.2ex]
Accentuation & $0$ & $\Var[\alpha]\bhat{\bhat}^\top$
 & $\Var[\alpha]\big({\bhat}^\top\Delta\big)^2$
 & $1-\Big(\dfrac{{\bhat}^\top\bhat}{{\bhat}^\top\bstar}-1\Big)^2$
 & $\dfrac{{\bhat}^\top\bstar}{{\bhat}^\top\bhat}$ \\[1.2ex]
Peer review & $0$ & $\Var[\alpha']\bprime{\bprime}^\top$
 & $\Var[\alpha']\big({\bprime}^\top\Delta\big)^2$
 & $1-\Big(\dfrac{{\bprime}^\top\bhat}{{\bprime}^\top\bstar}-1\Big)^2$
 & $\dfrac{{\bprime}^\top\bstar}{{\bprime}^\top\bhat}$ \\
\bottomrule
\end{tabular}
\caption{\textbf{Evaluation metrics for generalization, accentuation and
peer review} with null seed $\x_0=0$ and $\Delta:=\bhat-\bstar$.  The Pearson
correlation is omitted: on the rank-one accentuation and peer paths it equals
$\pm1$ (undefined when ${\bhat}^\top\bstar=0$, respectively
${\bhat}^\top\bprime=0$ or ${\bprime}^\top\bstar=0$).}
\label{tab:theory-Evaluation-metrics}
\end{table}

\begin{cor}[Accentuation and peer-review metrics; restatement of
Corollary~\ref{cor:mr-three-evaluations}]
\label{cor:app-three-evaluations}
With the null seed and variance matching assumptions, and $N:={\bhat}^\top\bstar$,
$D:={\bhat}^\top\bhat$, the metrics of Table~\ref{tab:theory-Evaluation-metrics}
reduce to
\begin{equation}
\frac{E_{acc}}{S}=\Big(1-\frac ND\Big)^2,\qquad
R^2_{acc}=1-\Big(\frac DN-1\Big)^2,\qquad
\mathrm{slope}_{acc}=\frac ND,
\label{eq:app-acc-metrics-ND}
\end{equation}
and, for a peer path,
\begin{equation}
\frac{E_{peer}}{S}=\Big(\frac{{\bprime}^\top\bhat}{{\bprime}^\top\bprime}-\frac{{\bprime}^\top\bstar}{{\bprime}^\top\bprime}\Big)^2,\qquad
R^2_{peer}=1-\Big(1-\frac{{\bprime}^\top\bhat}{{\bprime}^\top\bstar}\Big)^2,\qquad
\mathrm{slope}_{peer}=\frac{{\bprime}^\top\bstar}{{\bprime}^\top\bhat}.
\label{eq:app-peer-metrics}
\end{equation}
In particular every accentuation metric is a function of the single scalar
$z_{acc}:=D/N-1$:
\begin{equation}
R^2_{acc}=1-z_{acc}^2,\qquad
\mathrm{slope}_{acc}=\frac1{1+z_{acc}},\qquad
\frac{E_{acc}}{S}=\Big(\frac{z_{acc}}{1+z_{acc}}\Big)^2 .
\label{eq:app-acc-metrics-z}
\end{equation}
\end{cor}
\begin{proof}
\emph{Accentuation.}  Substituting Eq.~\ref{eq:app-variance-matching} into
Eq.~\ref{eq:app-three-errors},
\[
E_{acc}=\frac{S}{({\bhat}^\top\bhat)^2}\big({\bhat}^\top(\bhat-\bstar)\big)^2
=S\Big(1-\frac{{\bhat}^\top\bstar}{{\bhat}^\top\bhat}\Big)^2 .
\]
The true response variance along the path is
$\Var[{\bstar}^\top(\alpha\bhat)]=({\bstar}^\top\bhat)^2\Var[\alpha]$, so
\[
R^2_{acc}=1-\frac{\Var[\alpha]({\bhat}^\top(\bhat-\bstar))^2}{\Var[\alpha]({\bstar}^\top\bhat)^2}
=1-\Big(\frac{{\bhat}^\top\bhat}{{\bstar}^\top\bhat}-1\Big)^2 ,
\]
and the slope of ${\bstar}^\top(\alpha\bhat)$ on ${\bhat}^\top(\alpha\bhat)$ is
${\bstar}^\top\bhat/{\bhat}^\top\bhat$ because both are proportional to
$\alpha$.
\emph{Peer review.}  The same three steps with $\bhat$ replaced by $\bprime$
in the path and $\Var[\alpha']=S/({\bprime}^\top\bprime)^2$ give
Eq.~\ref{eq:app-peer-metrics}.
\emph{Reduction to $z$.}  Write $N/D=1/(1+z)$ and $D/N=1+z$ in
Eq.~\ref{eq:app-acc-metrics-ND}.
\end{proof}

\begin{remark}[The two singularities of accentuation metrics]
The normalized error $E_{acc}/S$ diverges only as $D\to0$, i.e. when the student weight norm goes to zero. Instead, the score $R^2_{acc}$ becomes very negative when the \emph{true} gain $N\to0$ while $D$ stays finite, i.e. the student is orthogonal to the teacher and fails to modulate it at all. 
Thus, a very negative accentuation $R^2$ need not mean unbounded raw error: as
$N\to0$, $R^2_{acc}\to-\infty$ while $E_{acc}/S\to1$. 
Instead, it should be interpreted as the student predicting a much larger modulation than the teacher actually produces ($z_{acc}>1$, $\mathrm{slope}_{acc}<0.5$).  
This is why $R^2$ is the more sensitive diagnostic of control failure.
\end{remark}

\subsection{Geometry of equal-error sets}
\label{sec:app-iso-error-geometry}

The three evaluations induce different geometries in the space of student weights.  
Fixing the level of each metric and finding the level set in the student weight space $\bhat$ gives the following picture.

\begin{prop}[Restatement of Proposition~\ref{prop:mr-iso-geometry}]
Let $\Sigma\succ0$ and fix $\bstar$.
\begin{enumerate}
\item The equal-$E_{gen}$ sets are the ellipsoids
\begin{equation}
(\bhat-\bstar)^\top\Sigma(\bhat-\bstar)=c ,
\label{eq:iso-generalization-ellipsoid}
\end{equation}
centered at $\bstar$ with semiaxis $\sqrt{c/s_k}$ along the population
eigenvector $\uvec_k$.
\item The equal-$z_{acc}$ sets are the spheres
\begin{equation}
\Big\|\bhat-\frac{a}{2}\bstar\Big\|^2=\frac{a^2}{4}\|\bstar\|^2,
\qquad a:=1+z_{acc},
\label{eq:iso-accentuation-sphere}
\end{equation}
whose diameter joins $0$ and $a\bstar$; in particular perfect calibration
$z_{acc}=0$ is the sphere with diameter $[0,\bstar]$, not the point $\bstar$.
\item For a fixed peer $\bprime$, the equal-peer-error sets are the
hyperplanes
\begin{equation}
{\bprime}^\top(\bhat-a_{peer}\bstar)=0,\qquad
a_{peer}:=\frac{{\bprime}^\top\bhat}{{\bprime}^\top\bstar},
\label{eq:iso-peer-hyperplane}
\end{equation}
normal to $\bprime$.
\end{enumerate}
\end{prop}
\begin{proof}
(i) is the definition of $E_{gen}$ in the eigenbasis of $\Sigma$.

(ii) For a finite level $z$ with ${\bhat}^\top\bstar\ne0$, the condition
$D/N=a$ reads ${\bhat}^\top\bhat=a\,{\bhat}^\top\bstar$; completing the
square gives Eq.~\ref{eq:iso-accentuation-sphere}.  Since $R^2_{acc}$,
$\mathrm{slope}_{acc}$ and $E_{acc}/S$ are functions of $z_{acc}$ alone
(Eq.~\ref{eq:app-acc-metrics-z}), their level sets are \textit{unions} of such
spheres.  

(iii) Each peer metric in Eq.~\ref{eq:app-peer-metrics} is a
function of ${\bprime}^\top\bhat/{\bprime}^\top\bstar$, which is constant
on affine hyperplanes normal to $\bprime$.
\end{proof}

\begin{remark}[Why prediction hides what control exposes]
The ellipsoid tolerates Euclidean weight errors of size $\sqrt{c/s_k}$ along
the $k$th eigendirection, so errors along low-variance directions are almost
free for prediction.  The sphere and the hyperplane are Euclidean objects and
weight all directions equally.  Consequently a student may sit deep inside a
small prediction ellipsoid, far from the calibration sphere, while lying
exactly on the peer hyperplane of a good generator.  No scalar prediction
score determines the other two geometries.
\end{remark}

\begin{proof}[Proof of Example~\ref{ex:mr-dissociation}]
With $\Sigma=\operatorname{diag}(1,\varepsilon)$, $\bstar=\bhat_1=(1,0)^\top$
and $\bhat_2=(1,a_\varepsilon)^\top$, $a_\varepsilon=\varepsilon^{-q}$,
$0<q<\tfrac12$: $E_{gen}(\bhat_2)=\varepsilon a_\varepsilon^2=\varepsilon^{1-2q}\to0$
and $R^2_{gen}(\bhat_2)\to1$.  On its own path $N_2=1$ and
$D_2=1+a_\varepsilon^2$, so $\mathrm{slope}_{acc}(\bhat_2)=(1+a_\varepsilon^2)^{-1}\to0$
and $R^2_{acc}(\bhat_2)=1-a_\varepsilon^4\to-\infty$.  For peer review,
${\bhat_1}^\top\bhat_2/{\bhat_1}^\top\bstar=1$ and
${\bhat_2}^\top\bhat_1/{\bhat_2}^\top\bstar=1$, so both peer scores equal $1$.
\end{proof}

\section{Pixel-space ridge: proofs}
\label{sec:app-pixel-ridge}

The previous section shows that good prediction and control correspond to different geometries in the student weight space. 
This section computes where ridge regression on
noisy data actually puts the weight and how it interacts with these level sets of error.  
We work in the proportional limit $n,d\to\infty$, $d/n\to\gamma$, with Gaussian design, and use the
deterministic equivalents (DEs) collected in Section~\ref{sec:app-rmt-toolkit}:
the effective penalty $\kappa(\lambda)$ of Eq.~\ref{eq:app-kappa-fixed-point},
the one-point equivalent Eq.~\ref{eq:app-one-point-de}, the two-point
equivalent Eq.~\ref{eq:app-two-point-de}, and the derivative
$d\kappa/d\lambda=n/(n-\mathrm{df}_2)$ of Eq.~\ref{eq:app-dkappa-dlambda}.
Throughout, $\Sigma=\sum_ks_k\uvec_k\uvec_k^\top$, $\bstar=\sum_kb_k\uvec_k$,
and $B_{p,q}$, $\mathrm{df}_{p,q}$ are the spectral sums of
Eq.~\ref{eq:mr-spectral-sums}.

\begin{prop}[Restatement of Propositions~\ref{prop:mr-per-pc} and \ref{prop:mr-pixel-de}]
\label{prop:app-pixel-ridge-de}
For pixel ridge under Gaussian design,
\begin{align}
E_{gen}&\asymp E_{gen,DE}:=\frac{n\big(\kappa^2B_{1,2}+\sigma^2\big)}{n-\mathrm{df}_2}-\sigma^2,
\label{eq:app-pixel-egen-summary}\\
\mu_N&:=\E[N]\asymp B_{1,1}=\bstar^\top\bar\beta_\kappa,
\label{eq:app-pixel-N-summary}\\
\mu_D&:=\E[D]\asymp B_{2,2}+\underbrace{\frac{\mathrm{df}_{1,2}}{n}\big(E_{gen,DE}+\sigma^2\big)}_{V_{\rm pix}(\kappa)}
\notag\\
&\phantom{:}=\|\bar\beta_\kappa\|^2+V_{\rm pix}(\kappa),\qquad \bar\beta_\kappa:=\Sigma(\Sigma+\kappa I)^{-1}\bstar,
\label{eq:app-pixel-D-summary}\\
\E\big[(\uvec_k^\top(\bhat-\bstar))^2\big]&\asymp
\frac{\kappa^2}{(s_k+\kappa)^2}b_k^2
+\frac{s_k}{(s_k+\kappa)^2}\,\frac{\kappa^2B_{1,2}+\sigma^2}{n-\mathrm{df}_2}.
\label{eq:app-per-pc}
\end{align}
\end{prop}

\begin{remark}[Interpretation of the three quantities]
\leavevmode
\begin{enumerate}
\item $\mu_N=\bstar^\top\bar\beta_\kappa=\sum_k\frac{s_k}{s_k+\kappa}b_k^2\ge0$ is the teacher power in
the modes that ridge resolves, i.e. those with $s_k\gtrsim\kappa$; it
vanishes only if $\Sigma\bstar=0$.
\item $\mu_D$ is the squared norm of the mean weight $B_{2,2}=\|\bar\beta_\kappa\|^2$ with effective shrinkage $\kappa$, plus
the \emph{Euclidean} energy of weight fluctuation $V_{\rm pix}$: 
$(E_{gen,DE}+\sigma^2)/n$, multiplied by $\mathrm{df}_{1,2}=\sum_ks_k/(s_k+\kappa)^2$,
a count of modes in a bell-shaped band around $s_k\approx\kappa$ (the weight
$4\kappa s_k/(s_k+\kappa)^2$ peaks at $1$ for $s_k=\kappa$ with constant
width on a logarithmic axis, see Fig.~\ref{fig:app-tuning-kernels}).  
Prediction weights this same noise by $s_k$; control does not.
\item {\emph{Which weight modes are wrong, and how.}  Eq.~\ref{eq:app-per-pc}
splits the error in mode $k$ into a systematic and a random part.  The
systematic part is shrinkage: $\E[\uvec_k^\top\bhat]\asymp
\frac{s_k}{s_k+\kappa}b_k$, so a fraction $\kappa/(s_k+\kappa)$ of the
teacher coefficient is lost whatever the teacher, and modes with
$s_k\ll\kappa$ are essentially not learned.  The random part is
$s_k/(s_k+\kappa)^2$ times a mode-independent factor; it is largest at
$s_k=\kappa$ and small at both ends, because the data pin down modes with
$s_k\gg\kappa$ and shrinkage pins modes with $s_k\ll\kappa$ near zero.
High-variance modes are thus learned accurately, modes near $\kappa$ are the
most uncertain, and low-variance modes are stably wrong.  Prediction weights
all of these errors by data variance $s_k$ and barely sees those in modes with
$s_k\lesssim\kappa$; control weights them equally.}
% [Reviewer fix] Previous wording (the claim covered only the variance term,
% and "relative to s_k" had no clear meaning):
% The per-mode error Eq.~\ref{eq:app-per-pc} is largest, relative to the
% mode's own variance $s_k$, for low-variance modes: the variance term divided
% by $s_k$ is $(s_k+\kappa)^{-2}$ times a mode-independent factor.
% Overleaf wording of the previous version (overleaf-2026-11-16-0216):
% \item Relative to the
% mode's own variance $s_k$, the per-mode weight error Eq.~\ref{eq:app-per-pc} is largest, for low-variance modes: the variance term divided
% by $s_k$ is $(s_k+\kappa)^{-2}$ times a mode-independent factor.
\end{enumerate}
\end{remark}

\subsection{Generalization risk}

\begin{proof}[Proof of Eq.~\ref{eq:app-pixel-egen-summary}]
\emph{Step 1: conditional expectation over the noise.}  Insert the error
decomposition Eq.~\ref{eq:app-ridge-decomposition} into
$E_{gen}=(\bhat-\bstar)^\top\Sigma(\bhat-\bstar)$.  The cross term is linear
in $\eta$ and averages to zero; the quadratic term uses
$\E_\eta[\eta\eta^\top]=I_n$:
\begin{equation}
\E_\eta[E_{gen}]
=\lambda^2{\bstar}^\top(\hat\Sigma+\lambda I)^{-1}\Sigma(\hat\Sigma+\lambda I)^{-1}\bstar
+\frac{\sigma^2}{n}\operatorname{Tr}\big[(\hat\Sigma+\lambda I)^{-1}\hat\Sigma(\hat\Sigma+\lambda I)^{-1}\Sigma\big].
\label{eq:app-egen-conditional}
\end{equation}

\emph{Step 2: noise term.}  Writing the trace as a $\lambda$-derivative and
using the one-point DE,
\begin{align*}
\operatorname{Tr}\big[\Sigma(\hat\Sigma+\lambda I)^{-2}\hat\Sigma\big]
&=-\frac{d}{d\lambda}\operatorname{Tr}\big[\Sigma(\hat\Sigma+\lambda I)^{-1}\hat\Sigma\big]
\asymp-\frac{d}{d\lambda}\operatorname{Tr}\big[\Sigma(\Sigma+\kappa(\lambda)I)^{-1}\Sigma\big]
=\frac{d\kappa}{d\lambda}\,\mathrm{df}_2(\kappa),
\end{align*}
so that with Eq.~\ref{eq:app-dkappa-dlambda} the noise term equals
$\sigma^2\mathrm{df}_2/(n-\mathrm{df}_2)$.

\emph{Step 3: bias term.}  Apply the two-point DE
Eq.~\ref{eq:app-two-point-de} with $A=\bstar{\bstar}^\top$ and $B=\Sigma$:
\begin{align*}
\lambda^2\operatorname{Tr}\big[\bstar{\bstar}^\top(\hat\Sigma+\lambda I)^{-1}\Sigma(\hat\Sigma+\lambda I)^{-1}\big]
&\asymp\kappa^2{\bstar}^\top(\Sigma+\kappa I)^{-1}\Sigma(\Sigma+\kappa I)^{-1}\bstar
\\&\quad+\kappa^2\,\frac{{\bstar}^\top(\Sigma+\kappa I)^{-2}\Sigma\bstar\;\operatorname{Tr}[\Sigma(\Sigma+\kappa I)^{-2}\Sigma]}{n-\mathrm{df}_2}\\
&=\frac{n}{n-\mathrm{df}_2}\,\kappa^2B_{1,2}(\kappa).
\end{align*}

\emph{Step 4: assemble.}  Adding the two terms,
\begin{equation}
\E_\eta[E_{gen}]\asymp\frac{n}{n-\mathrm{df}_2}\kappa^2B_{1,2}+\sigma^2\frac{\mathrm{df}_2}{n-\mathrm{df}_2}
=\frac{n(\kappa^2B_{1,2}+\sigma^2)}{n-\mathrm{df}_2}-\sigma^2 ,
\label{eq:generalization_error_classic}
\end{equation}
which is Eq.~\ref{eq:app-pixel-egen-summary} and agrees with the classical
anisotropic ridge risk \citep{dobriban2018high,hastie2022surprises}.
\end{proof}

\subsection{The accentuation forms $N$ and $D$}

\begin{proof}[Proof of Eqs.~\ref{eq:app-pixel-N-summary} and \ref{eq:app-pixel-D-summary}]
\emph{Numerator.}  From Eq.~\ref{eq:app-ridge-decomposition},
$N={\bstar}^\top(\hat\Sigma+\lambda I)^{-1}\hat\Sigma\bstar
+\sigma{\bstar}^\top(\hat\Sigma+\lambda I)^{-1}\frac1nX^\top\eta$.  The noise
part has zero mean, and the one-point DE gives
\begin{equation}
\mu_N=\E_{X,\eta}[N]\asymp{\bstar}^\top(\Sigma+\kappa I)^{-1}\Sigma\bstar=B_{1,1}(\kappa).
\label{eq:mean_numerator_dotprod}
\end{equation}

\emph{Denominator.}  Expanding $D={\bhat}^\top\bhat$ and averaging over
$\eta$ kills the cross term:
\[
\E_\eta[D]={\bstar}^\top\hat\Sigma^2(\hat\Sigma+\lambda I)^{-2}\bstar
+\frac{\sigma^2}{n}\operatorname{Tr}\big[(\hat\Sigma+\lambda I)^{-2}\hat\Sigma\big].
\]
The noise trace is handled as in Step 2 above,
$\operatorname{Tr}[(\hat\Sigma+\lambda I)^{-2}\hat\Sigma]\asymp
\frac{d\kappa}{d\lambda}\operatorname{Tr}[\Sigma(\Sigma+\kappa I)^{-2}]
=\frac{n}{n-\mathrm{df}_2}\mathrm{df}_{1,2}$.  The signal term is the
two-point DE with $A=\bstar{\bstar}^\top$, $B=I$:
\[
{\bstar}^\top\hat\Sigma^2(\hat\Sigma+\lambda I)^{-2}\bstar
\asymp{\bstar}^\top(\Sigma+\kappa I)^{-2}\Sigma^2\bstar
+\frac{\kappa^2\,\mathrm{df}_{1,2}}{n-\mathrm{df}_2}\,{\bstar}^\top(\Sigma+\kappa I)^{-2}\Sigma\bstar .
\]
Collecting,
\begin{equation}
\mu_D\asymp B_{2,2}+\frac{\mathrm{df}_{1,2}}{n-\mathrm{df}_2}\big(\sigma^2+\kappa^2B_{1,2}\big)
=B_{2,2}+\frac{\mathrm{df}_{1,2}}{n}\big(E_{gen,DE}+\sigma^2\big),
\label{eq:mean_denom_sqnorm}
\end{equation}
where the last equality uses Eq.~\ref{eq:app-pixel-egen-summary}.
\end{proof}

\subsection{Per-mode weight error}
\begin{proof}[Proof of Eq.~\ref{eq:app-per-pc}]
Project Eq.~\ref{eq:app-ridge-decomposition} onto $\uvec_k$ and average
over $\eta$:
\[
\begin{aligned}
\E_\eta\big[(\uvec_k^\top(\bhat-\bstar))^2\big]
&=\lambda^2\operatorname{Tr}\big[\uvec_k\uvec_k^\top(\hat\Sigma+\lambda I)^{-1}\bstar{\bstar}^\top(\hat\Sigma+\lambda I)^{-1}\big]\\
&\quad+\frac{\sigma^2}{n}\operatorname{Tr}\big[\uvec_k\uvec_k^\top(\hat\Sigma+\lambda I)^{-1}\hat\Sigma(\hat\Sigma+\lambda I)^{-1}\big].
\end{aligned}
\]
The two-point DE with $A=\uvec_k\uvec_k^\top$, $B=\bstar{\bstar}^\top$ gives
for the first term
\[
\kappa^2\big[b_k^2/(s_k+\kappa)^2+\frac{s_k}{(s_k+\kappa)^2}\frac{B_{1,2}}{n-\mathrm{df}_2}\big],
\]
and the derivative argument of Step 2 gives for the second
\[
\frac{\sigma^2}{n}\frac{n}{n-\mathrm{df}_2}\frac{s_k}{(s_k+\kappa)^2}.
\]

Summing yields Eq.~\ref{eq:app-per-pc}.  Weighting by $s_k$ and summing
over $k$ recovers Eq.~\ref{eq:app-pixel-egen-summary}; summing without
weights and adding the squared mean $\sum_k(s_kb_k/(s_k+\kappa))^2=B_{2,2}$
recovers Eq.~\ref{eq:app-pixel-D-summary}.
\end{proof}

\subsection{The leading control error $z_{acc}$}

Substituting $N\approx\mu_N$, $D\approx\mu_D$ into Eq.~\ref{eq:app-acc-metrics-z}
gives the leading (ratio-of-DE) accentuation metrics.  The central quantity
admits a compact form.

\begin{lem}[Leading $z_{acc}$ in closed form]
\label{lem:app-z-closed-form}
\begin{equation}
z^{(0)}_{acc}:=\frac{\mu_D}{\mu_N}-1
=\frac{\sigma^2\,\mathrm{df}_{1,2}(\kappa)-n\lambda\,B_{1,2}(\kappa)}{(n-\mathrm{df}_2(\kappa))\,B_{1,1}(\kappa)}
=\frac{B_{2,2}-B_{1,1}}{B_{1,1}}+\frac{\mathrm{df}_{1,2}(E_{gen,DE}+\sigma^2)}{n\,B_{1,1}} .
\label{eq:z_simplify_identity}
\end{equation}
\end{lem}
\begin{proof}
From Eqs.~\ref{eq:mean_numerator_dotprod} and \ref{eq:mean_denom_sqnorm},
\[
\mu_D-\mu_N=B_{2,2}-B_{1,1}+\frac{\mathrm{df}_{1,2}}{n-\mathrm{df}_2}(\sigma^2+\kappa^2B_{1,2})
=-\kappa B_{1,2}+\frac{\mathrm{df}_{1,2}}{n-\mathrm{df}_2}(\sigma^2+\kappa^2B_{1,2}),
\]
using the recursion $B_{1,1}-B_{2,2}=\kappa B_{1,2}$ of
Eq.~\ref{eq:app-spectral-recursion}.  The coefficient of $B_{1,2}$ is
\[
\frac{\kappa^2\mathrm{df}_{1,2}}{n-\mathrm{df}_2}-\kappa
=\frac{\kappa\,(\kappa\mathrm{df}_{1,2}+\mathrm{df}_2-n)}{n-\mathrm{df}_2}
=\frac{\kappa\,(\mathrm{df}_1-n)}{n-\mathrm{df}_2}
=-\frac{n\lambda}{n-\mathrm{df}_2},
\]
by $\mathrm{df}_1=\mathrm{df}_2+\kappa\mathrm{df}_{1,2}$ and the fixed-point
relation $n\lambda=\kappa(n-\mathrm{df}_1)$.  Dividing by $\mu_N=B_{1,1}$
gives the first form; the second is
Eq.~\ref{eq:app-pixel-D-summary} divided by $B_{1,1}$.
\end{proof}

\begin{remark}[{Calibration as a balance between $\mu_N$ and $\mu_D$, and when $R^2_{acc}$ turns negative}]
\label{rem:app-calibration-balance}
{Along its own gradient path the student predicts a response
change proportional to $D=\|\bhat\|^2$, while the true change is
proportional to $N={\bstar}^\top\bhat$ (Eq.~\ref{eq:app-acc-metrics-z}).
Control is calibrated when the two agree, and since
$\|\bar\beta_\kappa\|^2=B_{2,2}=B_{1,1}-\kappa B_{1,2}$,
Eq.~\ref{eq:app-pixel-D-summary} shows what drives them apart:
\[
\mu_D-\mu_N=\underbrace{V_{\rm pix}(\kappa)}_{\text{noise inflates the norm}}
-\underbrace{\kappa B_{1,2}}_{\text{shrinkage deflates it}} .
\]
\begin{itemize}
\item $\mu_D=\mu_N$ (calibrated): the noise energy exactly compensates the
norm lost to shrinkage; slope $=1$ and $R^2_{acc}=1$.
\item $\mu_D<\mu_N$ (under-prediction): shrinkage dominates, and the student
predicts less change than it achieves; slope $>1$, and since $\mu_D>0$,
$R^2_{acc}>0$ always.
\item $\mu_D>\mu_N$ (over-prediction): noise dominates, and the student
``hallucinates'' response change along noise directions that the teacher
does not respond to; slope $<1$, and $R^2_{acc}<0$ once $\mu_D>2\mu_N$.
\end{itemize}
In terms of $z^{(0)}_{acc}=\mu_D/\mu_N-1$
(Lemma~\ref{lem:app-z-closed-form}) these are $z=0$, $-1<z<0$ and $z>0$, with
$R^2_{acc}=1-z^2$ and slope $=1/(1+z)$.  By the lemma, the negative-$R^2$
condition $\mu_D\ge2\mu_N$ reads
\[
\sigma^2\,\mathrm{df}_{1,2}\;\ge\;n\lambda\,B_{1,2}+(n-\mathrm{df}_2)\,B_{1,1}.
\]
At fixed $\lambda$ (hence fixed $\kappa$) the right-hand side is bounded,
since $B_{1,1}\le\|\bstar\|^2$, while the left-hand side grows without bound
in $\sigma^2$: for any fixed regularization, enough response noise drives
$R^2_{acc}$ to any negative value.  Whether tuning $\lambda$ with the noise
can prevent this is the subject of the next section.}
\end{remark}
% [Reviewer fix] Previous version of this remark:
% \begin{remark}[Two competing terms, and when $R^2_{acc}$ turns negative]
% The two forms of Eq.~\ref{eq:z_simplify_identity} expose the competition.
% The ridge term $-n\lambda B_{1,2}$ (equivalently $B_{2,2}-B_{1,1}<0$) is
% shrinkage: the student under-shoots along its own path, $z<0$, slope $>1$.
% The noise term $\sigma^2\mathrm{df}_{1,2}$ is Euclidean noise energy: the
% student over-shoots, $z>0$, slope $<1$.  Since $\mu_N,\mu_D>0$, always
% $z>-1$, and $R^2_{acc}=1-z^2$ crosses zero at $z=1$.  Writing the condition
% $z\ge1$ as
% \[
% \sigma^2\,\mathrm{df}_{1,2}\;\ge\;n\lambda\,B_{1,2}+(n-\mathrm{df}_2)\,B_{1,1},
% \]
% one sees that at fixed $\lambda$ (hence fixed $\kappa$) the right-hand side is
% bounded, $B_{1,1}\le\|\bstar\|^2$, while the left-hand side grows without
% bound in $\sigma^2$: for any fixed regularization, enough response noise
% drives $R^2_{acc}$ to any negative value.  Whether tuning $\lambda$ with the
% noise can prevent this is the subject of the next section.
% \end{remark}

\subsection{Peer review between independent fits}
% [Reviewer fix] notation: signal/noise split of the ridge weight renamed to m+xi (was g+h / g+varepsilon).
\label{sec:app-peer-review}

Peer review evaluates $\bhat$ on the path generated by another model
$\bprime$.  Its metrics (Eq.~\ref{eq:app-peer-metrics}) involve the two
cross products ${\bhat}^\top\bprime$ and ${\bstar}^\top\bprime$.  When the
two models are independent ridge fits, both have simple leading
equivalents.

\begin{prop}[Restatement of Proposition~\ref{prop:mr-peer}]
\label{prop:app-peer}
Let $\bhat$ and $\bprime$ be ridge fits from independent samples with
effective penalties $\kappa$ and $\kappa'$.  Then
\begin{equation}
{\bhat}^\top\bprime\asymp\sum_k\frac{s_k^2\,b_k^2}{(s_k+\kappa)(s_k+\kappa')},\qquad
{\bstar}^\top\bprime\asymp B_{1,1}(\kappa'),
\end{equation}
so that for equal penalties
\begin{equation}
\begin{gathered}
\frac{D_{peer}}{N_{peer}}=\frac{{\bhat}^\top\bprime}{{\bstar}^\top\bprime}\asymp\frac{B_{2,2}}{B_{1,1}}\in(0,1],\\
R^{2,(0)}_{peer}=1-\Big(1-\frac{B_{2,2}}{B_{1,1}}\Big)^2\in(0,1],
\qquad
\mathrm{slope}^{(0)}_{peer}=\frac{B_{1,1}}{B_{2,2}}\ge1 .
\end{gathered}
\label{eq:app-peer-de}
\end{equation}
Equivalently, with $z_{peer}:={\bhat}^\top\bprime/{\bstar}^\top\bprime-1\asymp B_{2,2}/B_{1,1}-1\in(-1,0]$, the self-review error of Proposition~\ref{prop:mr-pixel-de} decomposes as $z^{(0)}_{acc}=z_{peer}+V_{\rm pix}/B_{1,1}$: self-review is peer review plus the norm inflation.
\end{prop}
\begin{proof}
Write $\bhat=m+\xi$ and $\bprime=m'+\xi'$ for the signal and noise parts of
Eq.~\ref{eq:app-ridge-decomposition}.
% [Reviewer fix] Previous: as in the previous subsection.
By
independence of the two samples and $\E[\xi\,|\,X]=\E[\xi'\,|\,X']=0$, the cross
products $m^\top \xi'$, $\xi^\top m'$, $\xi^\top \xi'$ have zero mean, and their
fluctuations are of lower order, so ${\bhat}^\top\bprime\asymp m^\top m'$.
By the one-point DE, $m\asymp\Sigma(\Sigma+\kappa I)^{-1}\bstar$ in the sense
of quadratic forms, giving
$m^\top m'\asymp{\bstar}^\top\Sigma(\Sigma+\kappa I)^{-1}\Sigma(\Sigma+\kappa'I)^{-1}\bstar$,
which is the stated sum; similarly ${\bstar}^\top\bprime\asymp{\bstar}^\top\Sigma(\Sigma+\kappa'I)^{-1}\bstar=B_{1,1}(\kappa')$.
For $\kappa=\kappa'$ the first is $m^\top m'\asymp B_{2,2}$, and $0<B_{2,2}\le B_{1,1}$ since
$s_k/(s_k+\kappa)\le1$.
\end{proof}

\begin{remark}[Why peer review is benign and self-review is not]
The Euclidean noise energy $\xi^\top \xi$ that inflates the self-denominator
$D$ is absent from ${\bhat}^\top\bprime$ because independent noise
realizations are uncorrelated.  Peer review therefore measures only the shared shrinkage bias: 
at leading order $D_{peer}\leq N_{peer}$, $\mathrm{slope}\geq1$, the students under-predict the teacher on their peer's path, and $R^2_{peer}$ is never negative and
degrades gracefully with noise (through $\kappa$). 
In contrast, self-review contains the estimator's own fluctuation energy and $D \gg N$ could happen, and $R^2_{acc}=1-z_{acc}^2$ is unbounded below.  
This is the linear form of ``recognition without generation''.  
The symmetry requires the two fits to share the feature map and
penalty: for different maps or different penalties, $D_{peer}/N_{peer}\approx
\bar\beta_1^\top\bar\beta_2/{\bstar}^\top\bar\beta_2$ has the generator's own gain in the denominator, so the two directions of review differ (Section~\ref{sec:app-peer-shared}).
% [Reviewer fix] Previous sentence (noise energies do not enter peer review
% for independent fits, and the weak-generator claim holds for peer r but not R^2):
% With observation noise on the measured responses, a path that barely modulates the true response (small ${\bstar}^\top\bprime$) yields poor empirical scores for every evaluator, which is why the peer scores of a weak generator's images are also low in the data; and two models with different feature maps have different noise
% energies, which breaks the symmetry.
\end{remark}

% [Reviewer fix] Removed remark (not cited anywhere; its 0.005 figure was the
% post-correction gap, not the size of the correction; see REPORT.md):
% \begin{remark}[Perfect peer, and second-order corrections]
% If the generator is the teacher itself, $\bprime=\bstar$, then
% $E_{peer}=\Var[\alpha]({\bstar}^\top(\bhat-\bstar))^2$,
% $R^2_{peer}=1-({\bstar}^\top\bhat/\|\bstar\|^2-1)^2$ and
% $\mathrm{slope}_{peer}=\|\bstar\|^2/{\bstar}^\top\bhat$, to be compared with
% the self-review slope ${\bhat}^\top\bstar/{\bhat}^\top\bhat$: the generation
% side divides by the student's own norm, the evaluation side by the teacher's.
% The peer slope is again an expectation of a random ratio and is handled by
% Proposition~\ref{prop:app-ratio-delta}.  For two independent fits, writing
% $m_k=s_kb_k/(s_k+\kappa)$ and $v_k$ for the per-mode fluctuation variance of
% Eq.~\ref{eq:app-per-pc}, the delta method with $U={\bhat}^\top\bprime$,
% $V={\bstar}^\top\bprime$ uses $\Var(U)=2\sum_km_k^2v_k+\sum_kv_k^2$,
% $\Var(V)=\sum_kb_k^2v_k$, $\Cov(U,V)=\sum_km_kb_kv_k$; the resulting
% corrections to $R^2_{peer}$ are small (maximum gap below $0.005$ in the
% validation experiments), consistent with the benign character of the peer
% ratio.
% \end{remark}

\section{Cross-validation versus control-optimal regularization: proofs}
\label{sec:app-optimal-regularization}

Along the ridge path the fitted weight moves from the least-squares or
minimum-norm solution ($\lambda\to0$) to the origin ($\lambda\to\infty$).
Cross-validation selects the point of the path that minimizes generalization error; geometrically, this is the tangent point to the smallest reachable prediction ellipsoid. 
Control calibration asks where the control slope is $1$; at leading order this means $D=N$, i.e. the point where the path crosses the control-optimal sphere. 
This section shows that the two selections obey different spectral conditions and computes the control error left over
by prediction-optimal tuning.  
Since $d\kappa/d\lambda>0$
(Eq.~\ref{eq:app-dkappa-dlambda}), selecting $\lambda$ is equivalent to selecting $\kappa$, and all conditions are written in $\kappa$.

\begin{prop}[Restatement of Proposition~\ref{prop:mr-pixel-tuning}]
\label{prop:app-prediction-control-optima}
\leavevmode
\begin{enumerate}
\item If $E_{gen,DE}(\kappa)$ has an interior differentiable minimum at
$\kappa^\star_{gen}$ on the admissible path $\lambda\ge0$, then there
\begin{equation}
E_{gen,DE}+\sigma^2=n\kappa\frac{B_{2,3}}{\mathrm{df}_{2,3}} .
\label{eq:appendix-pixel-prediction-stationary}
\end{equation}
\item At a point with $\mu_N>0$, the leading control error vanishes,
$z^{(0)}_{acc}=0$, if and only if
\begin{equation}
E_{gen,DE}+\sigma^2=n\kappa\frac{B_{1,2}}{\mathrm{df}_{1,2}}
\quad\Longleftrightarrow\quad
\sigma^2=n\lambda\frac{B_{1,2}}{\mathrm{df}_{1,2}},
\label{eq:appendix-pixel-control-noise}
\end{equation}
and at such a root $E_{gen,DE}=\sigma^2\,\mathrm{df}_1/(n-\mathrm{df}_1)$.
\item At an interior prediction optimum,
\begin{equation}
z^{(0)}_{acc,CV}=\frac{\kappa\,\mathrm{df}_{1,2}}{B_{1,1}}
\left(\frac{B_{2,3}}{\mathrm{df}_{2,3}}-\frac{B_{1,2}}{\mathrm{df}_{1,2}}\right)_{\kappa=\kappa^\star_{gen}} .
\label{eq:app-zacc-cv-summary}
\end{equation}
\end{enumerate}
\end{prop}

\subsection{Prediction-optimal stationarity}

\begin{proof}[Proof of Eq.~\ref{eq:appendix-pixel-prediction-stationary}]
Write the noisy prediction risk of Eq.~\ref{eq:app-pixel-egen-summary} as
\[
E_{gen,DE}+\sigma^2=n\,\frac{H(\kappa)}{q(\kappa)},\qquad
H(\kappa):=\kappa^2B_{1,2}(\kappa)+\sigma^2,\qquad
q(\kappa):=n-\mathrm{df}_2(\kappa).
\]
By the derivative identities of Eq.~\ref{eq:app-spectral-derivative},
\[
H'(\kappa)=\frac{d}{d\kappa}\sum_k\frac{\kappa^2s_k}{(s_k+\kappa)^2}b_k^2
=2\sum_k\frac{\kappa s_k^2}{(s_k+\kappa)^3}b_k^2=2\kappa B_{2,3},
\qquad
q'(\kappa)=-\frac{d}{d\kappa}\mathrm{df}_2=2\,\mathrm{df}_{2,3}.
\]
At an interior stationary point, the derivative of $E_{gen}$, and hence of $H/q$, vanishes, which entails $qH'=Hq'$, i.e.
\begin{equation}
(n-\mathrm{df}_2)\,\kappa\,B_{2,3}=\mathrm{df}_{2,3}\big(\kappa^2B_{1,2}+\sigma^2\big),
\label{eq:optimal_CV_E_gen_condition_abbrev}
\end{equation}
which is Eq.~\ref{eq:appendix-pixel-prediction-stationary} after
multiplying by $n/(q\,\mathrm{df}_{2,3})$.  The condition is necessary; a
stationary point need not be the global minimum, and the minimum may sit at
the boundary $\lambda=0$ (see Remark~\ref{rem:app-tuning-remarks}).
\end{proof}

\subsection{Control-optimal condition and the risk at the control optimum}

\begin{proof}[Proof of Eq.~\ref{eq:appendix-pixel-control-noise}]
Using Prop.~\ref{prop:app-pixel-ridge-de} and the recursion relation for $B_{p,q}$ (Eq.~\ref{eq:app-spectral-recursion}), we have 
\begin{equation}
\mu_D-\mu_N=-\kappa B_{1,2}+\frac{\mathrm{df}_{1,2}}{n}\big(E_{gen,DE}+\sigma^2\big).
\label{eq:appendix-pixel-d-minus-n}
\end{equation}
With $\mu_N>0$, $z^{(0)}_{acc}=0$ if and only if $\mu_D=\mu_N$, which gives the first form of Eq.~\ref{eq:appendix-pixel-control-noise}. 
\[
\kappa B_{1,2}=\frac{\mathrm{df}_{1,2}}{n}\big(E_{gen,DE}+\sigma^2\big).
\]
Substituting $E_{gen,DE}+\sigma^2=nH/q$ and clearing denominators,
\[
\begin{aligned}
&\mathrm{df}_{1,2}(\kappa^2B_{1,2}+\sigma^2)=(n-\mathrm{df}_2)\kappa B_{1,2}\\
\Longleftrightarrow\quad
&\sigma^2\mathrm{df}_{1,2}=\kappa\big(n-\mathrm{df}_2-\kappa\mathrm{df}_{1,2}\big)B_{1,2}
=\kappa(n-\mathrm{df}_1)B_{1,2}=n\lambda B_{1,2},
\end{aligned}
\]
using $\mathrm{df}_1=\mathrm{df}_2+\kappa\mathrm{df}_{1,2}$ and the fixed
point $n\lambda=\kappa(n-\mathrm{df}_1)$. This gives the second form of the control calibration condition. 
At a root with $\lambda,\sigma^2>0$ the two forms divide to
\[
(E_{gen,DE}+\sigma^2)/\sigma^2=\kappa/\lambda\Longleftrightarrow(E_{gen,DE}+\sigma^2)/\sigma^2=n/(n-\mathrm{df}_1),
\]
hence the risk can be expressed through $\mathrm{df}_1$ at this calibration point
\begin{equation}
E_{gen,DE}(\kappa^\star_{acc})=\sigma^2\frac{\mathrm{df}_1(\kappa^\star_{acc})}{n-\mathrm{df}_1(\kappa^\star_{acc})} .
\label{eq:appendix-pixel-risk-at-control}
\end{equation}
The teacher enters only through the location of the root, so this is not a
teacher-independent value of the risk.
\end{proof}

\subsection{Residual control error at the prediction optimum}

\begin{proof}[Proof of Eq.~\ref{eq:app-zacc-cv-summary}]
Insert Eq.~\ref{eq:appendix-pixel-prediction-stationary} into
Eq.~\ref{eq:appendix-pixel-d-minus-n}:
\[
\mu_D-\mu_N=-\kappa B_{1,2}+\kappa\,\mathrm{df}_{1,2}\frac{B_{2,3}}{\mathrm{df}_{2,3}}
=\kappa\,\mathrm{df}_{1,2}\Big(\frac{B_{2,3}}{\mathrm{df}_{2,3}}-\frac{B_{1,2}}{\mathrm{df}_{1,2}}\Big),
\]
and divide by $\mu_N=B_{1,1}$.
\end{proof}

\begin{figure}[t]
\centering
\vspace{-10pt}
\includegraphics[width=0.7\linewidth]{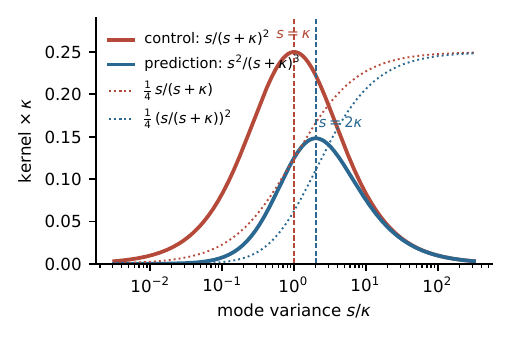}
\vspace{-15pt}
\caption{\textbf{The two spectral kernels of Proposition~\ref{prop:app-prediction-control-optima}.}
Solid: the control kernel $s/(s+\kappa)^2$ (peak at $s=\kappa$, symmetric on the log axis) and the prediction kernel $s^2/(s+\kappa)^3$ (peak at $s=2\kappa$), both scaled by $\kappa$.  Dotted: the linear and squared shrinkage factors whose $\kappa$-derivatives they are.  The residual control error at the prediction optimum, Eq.~\ref{eq:app-zacc-cv-summary}, is the difference between the teacher power averaged over the blue band and over the red band.}
\label{fig:app-tuning-kernels}
\end{figure}

\begin{remark}[Interpretation of the prediction and control optimal penalty]
\label{rem:app-tuning-remarks}
\leavevmode
\begin{enumerate}
\item \emph{Two spectral averages.}  Define the probability weights over
modes $w^{(1)}_k:=s_k^2(s_k+\kappa)^{-3}/\mathrm{df}_{2,3}$ and
$w^{(2)}_k:=s_k(s_k+\kappa)^{-2}/\mathrm{df}_{1,2}$.  Then
$B_{2,3}/\mathrm{df}_{2,3}-B_{1,2}/\mathrm{df}_{1,2}=\sum_k(w^{(1)}_k-w^{(2)}_k)b_k^2$,
and $w^{(1)}_k/w^{(2)}_k\propto s_k/(s_k+\kappa)$ is increasing in $s_k$.  On a logarithmic axis in $s$, $w^{(2)}$ is a symmetric bump centered at $s=\kappa$ (half-maximum between $0.17\kappa$ and $5.8\kappa$), while $w^{(1)}$ peaks at $s=2\kappa$ with its low-variance side suppressed by the extra factor (Figure~\ref{fig:app-tuning-kernels}); the two kernels are the $\kappa$-derivatives of the linear and of the squared shrinkage factor, $s/(s+\kappa)^2=-\partial_\kappa[s/(s+\kappa)]$ and $s^2/(s+\kappa)^3=-\tfrac12\partial_\kappa[s/(s+\kappa)]^2$.
The residual is therefore positive (over-shoot, slope below one) when the
teacher's power $b_k^2$ sits preferentially on higher-variance modes than the
noise-counting weight $w^{(2)}$ does, which is the typical situation for
natural signals, and negative in the opposite case.
\item \emph{Isotropic data.}  If $s_k\equiv s$, both averages equal
$\|\bstar\|^2/d$ and the residual vanishes: prediction-optimal tuning
calibrates control.  As we see again, the prediction-control dissociation is a consequence of data anisotropy.
\item \emph{Magnitude.}  The prefactor $\kappa\,\mathrm{df}_{1,2}$ counts the
modes in the band $s_k\approx\kappa$ (Section~\ref{sec:app-pixel-ridge}); for
a power-law spectrum this count grows as $\kappa$ moves into the bulk, so the
residual is amplified precisely in the noisy regime where cross-validation
selects a larger penalty.
\item \emph{Optima at the ridgeless limit.}  At low noise the DE prediction risk can be
minimized at the boundary $\lambda\to0$ of the admissible path, where the
stationarity formula does not apply.  For $d>n$ this boundary is
$\kappa\to\kappa_0>0$, and the leading control error follows in four steps:
\begin{align*}
\mathrm{df}_1(\kappa_0)&=n
&&\text{fixed point Eq.~\ref{eq:app-kappa-fixed-point} at }\lambda\to0,\\
n-\mathrm{df}_2&=\mathrm{df}_1-\mathrm{df}_2=\kappa_0\,\mathrm{df}_{1,2}
&&\text{recursion Eq.~\ref{eq:app-spectral-recursion},}\\
V_{\rm pix}&=\frac{\mathrm{df}_{1,2}\,(\kappa_0^2B_{1,2}+\sigma^2)}{n-\mathrm{df}_2}
&&\text{$V_{\rm pix}$ with $E_{gen,DE}$ of Eq.~\ref{eq:app-pixel-egen-summary},}\\
&=\kappa_0B_{1,2}+\frac{\sigma^2}{\kappa_0}
&&\text{by the second line,}\\
\mu_D-\mu_N&=-\kappa_0B_{1,2}+V_{\rm pix}=\frac{\sigma^2}{\kappa_0}
&&\text{shrinkage $B_{2,2}-B_{1,1}=-\kappa_0B_{1,2}$.}
\end{align*}
In the language of Remark~\ref{rem:app-calibration-balance}, noise inflates
the norm by $\kappa_0B_{1,2}+\sigma^2/\kappa_0$, of which $\kappa_0B_{1,2}$
exactly makes up for the shrinkage, leaving a surplus $\sigma^2/\kappa_0$ and
$z^{(0)}_{acc}=\sigma^2/(\kappa_0B_{1,1})>0$.
(For $d\le n$ the boundary is least squares, $\kappa_0=0$: the shrinkage term
vanishes, $n-\mathrm{df}_2=n-d$, and
$\mu_D-\mu_N=V_{\rm pix}=\sigma^2\,\mathrm{df}_{1,2}(0)/(n-d)>0$, with
$\mathrm{df}_{1,2}(0)=\operatorname{Tr}\Sigma^{-1}$.)  The ridgeless student
therefore over-shoots by a noise-driven amount of order $\sigma^2$, which
vanishes only in the noiseless limit; prediction-optimal tuning at the
boundary still does not calibrate control.  A small positive penalty adds
the shrinkage that cancels this over-shoot, which is why the control optimum
$\lambda^\star_{acc}$ shrinks with the noise while $\lambda^\star_{gen}$ stays
at the grid floor (Fig.~\ref{fig:supp-pixel-lambda}).  In the van Hateren
experiment the interior optimum appears above a noise threshold, and
Eq.~\ref{eq:app-zacc-cv-summary} was checked against the leading DE
evaluated at the numerically selected optimum and against empirical RidgeCV.
% [Reviewer fix] Previous compact derivation of the ridgeless boundary (expanded above):
% For $d>n$ this boundary is
% $\kappa\to\kappa_0$ with $\mathrm{df}_1(\kappa_0)=n$, so that
% $n-\mathrm{df}_2=\kappa_0\,\mathrm{df}_{1,2}$ and
% $V_{\rm pix}=\kappa_0B_{1,2}+\sigma^2/\kappa_0$.  The signal part of the
% variance cancels the shrinkage term $B_{2,2}-B_{1,1}=-\kappa_0B_{1,2}$ exactly,
% and Eq.~\ref{eq:mr-pixel-z} reduces to
% \[
% \mu_D-\mu_N=\frac{\sigma^2}{\kappa_0},\qquad
% z^{(0)}_{acc}=\frac{\sigma^2}{\kappa_0B_{1,1}}>0 .
% \]
% (For $d\le n$ the boundary is least squares, $\kappa_0=0$, and
% $\mu_D-\mu_N=\sigma^2\mathrm{df}_{1,2}(0)/(n-d)>0$.)
% [Reviewer fix] Previous version (used N=D at lambda->0, which holds only for sigma=0):
% \item \emph{Boundary optima.}  At low noise the DE prediction risk can be
% minimized at the boundary $\lambda\to0$ of the admissible path; there the
% stationarity formula does not apply and the ridgeless identity $N=D$ makes
% the leading control error vanish.  In the van Hateren experiment the interior
% optimum appears above a noise threshold, and
% Eq.~\ref{eq:app-zacc-cv-summary} was checked against the leading DE
% evaluated at the numerically selected optimum and against empirical RidgeCV.
\item \emph{Existence of a control root.}  {For pixel ridge, Eq.~\ref{eq:appendix-pixel-control-noise} always has a solution with $\lambda>0$ when $\sigma^2>0$ and $\Sigma\bstar\ne0$.  To see this, follow $z^{(0)}_{acc}=\mu_D/\mu_N-1$ along the ridge path.
\begin{itemize}
\item \emph{Ridgeless end, $\lambda\to0$.}  We can see 
$z^{(0)}_{acc}>0$: it equals $\sigma^2/(\kappa_0B_{1,1})$ for $d>n$ and $\sigma^2\mathrm{df}_{1,2}(0)/((n-d)B_{1,1})$ for
$d\le n$ (see above, optima at the ridgeless limit).
\item \emph{Heavy-penalty end, $\lambda\to\infty$.}  Then $\kappa\approx\lambda$,
the weight shrinks to zero, and $E_{gen,DE}\to S$.  Keeping the leading power
of $1/\kappa$ in each spectral sum,
\[
\mu_N=B_{1,1}\approx\frac{S}{\kappa},\qquad
\mu_D=B_{2,2}+V_{\rm pix}\approx\frac1{\kappa^2}
\Big(\sum_ks_k^2b_k^2+\frac{\operatorname{Tr}\Sigma\,(S+\sigma^2)}{n}\Big),
\]
so $\mu_D/\mu_N=O(1/\kappa)\to0$ and $z^{(0)}_{acc}\to-1$.  
Intuitively, the reason is that $N$ is linear in the shrinking weight while $D$ is quadratic, so $D$ vanishes first.
\item \emph{In between}, $z^{(0)}_{acc}$ is continuous in $\lambda$, so it
crosses zero at some $\lambda>0$.
\end{itemize}
Geometrically, $z_{acc}=0$ is the sphere with diameter $[0,\bstar]$
(Eq.~\ref{eq:iso-accentuation-sphere}), with $D<N$ inside and $D>N$ outside. 
In high dimensions and for fixed $\sigma>0$, concentration makes the fitted ridge path start outside the sphere with probability tending to one, at the noise-inflated ridgeless solution; 
it ends at the origin, which lies on the sphere and is approached from inside ($D/N\to0$); on the way it must cross the sphere (Fig.~\ref{fig:geometry}).  
The root need not be unique in general, although for the van Hateren spectrum and teacher $z^{(0)}_{acc}$ crosses zero exactly once at every noise level.
For $\sigma=0$, $z^{(0)}_{acc}<0$ for all $\lambda>0$ and the only zero is the boundary $\lambda=0$.  In feature space a root need not exist
(Proposition~\ref{prop:mr-feature-tuning}).  Where a root exists, the
leading metrics are perfectly calibrated ($z^{(0)}_{acc}=0$), but the
finite-sample expectation retains the fluctuation term $\Var(N/D)$, see
Section~\ref{sec:app-ratio-corrections}.}
\end{enumerate}
\end{remark}

\section{Feature-space regression: proofs}
\label{sec:app-feature-regression}

Pixel regression explains why a single student fails.  To explain why
equally predictive backbones fail differently, we let the student read out
from a fixed linear feature map and accentuate through it.  The structure of
the results is that prediction only sees the feature map through
$\Sigma_F=F\Sigma F^\top$ and $F\Sigma\bstar$, while control also sees $\GramDef$
and $F\bstar$.

\subsection{Setting and estimator}

The teacher is unchanged, $y={\bstar}^\top\x+\sigma\epsilon$.  The student
reads out linearly from features $F\x$, $F\in\R^{p\times d}$ fixed:
$f(\x)=w^\top F\x$, so its effective pixel weight is $\bhat=F^\top\hat w$ and
must lie in the row space of $F$.  
We condition on (fixed) $F$ throughout; it is a structured feature map, not a random sketch.  
The accentuation path $\x_0+\alpha\bhat=\x_0+\alpha F^\top\hat w$ also lies in the row space of $F$.

\begin{lem}[Feature ridge estimator]
\label{lem:app-feature-estimator}
With $Z:=XF^\top\in\R^{n\times p}$ and $\hat\Sigma_F:=Z^\top Z/n=F\hat\Sigma F^\top$,
\begin{equation}
\hat w=(\hat\Sigma_F+\lambda I_p)^{-1}F\hat\Sigma\bstar
+\frac{\sigma}{n}(\hat\Sigma_F+\lambda I_p)^{-1}FX^\top\eta,
\qquad
\bhat=F^\top\hat w .
\label{eq:app-feature-estimator}
\end{equation}
\end{lem}
\begin{proof}
Apply Lemma~\ref{lem:app-ridge-decomposition} to the design $Z$ and note
$Z^\top\mathbf y=FX^\top(X\bstar+\sigma\eta)$.
\end{proof}

\subsection{Realizable decomposition}

In the cases we tackle (e.g. DNN feature space), often $p<d$ and the teacher weight is generally not representable in the feature space.  
Two notions of ``\textit{best representable weight}'' arise, and the difference between them is the first sign of the dissociation.

\begin{lem}[Restatement of Lemma~\ref{lem:mr-feature-weights}]
The population prediction risk $\E_\x[({\bstar}^\top\x-w^\top F\x)^2]$ is
minimized by
\begin{equation}
w^\star=(F\Sigma F^\top)^\dagger F\Sigma\bstar=\Sigma_F^\dagger F\Sigma\bstar,
\label{eq:feat_regr_optim_weight}
\end{equation}
characterized by the orthogonality condition
\begin{equation}
F\Sigma(\bstar-F^\top w^\star)=0 .
\label{eq:feat_regr_optim_weight_condition}
\end{equation}
The Euclidean reconstruction error $\|\bstar-F^\top w\|^2$ is instead
minimized by the projection 
\begin{equation}w^P=(FF^\top)^\dagger F\bstar,\end{equation} and
$F^\top w^P$ is the orthogonal projection of $\bstar$ onto the row space of
$F$.  The two coincide when $\Sigma$ acts as a multiple of the identity on
the row space of $F$, in particular for white data, and differ otherwise.
\end{lem}
\begin{proof}
Expanding, the risk equals $S-2w^\top F\Sigma\bstar+w^\top \Sigma_F w$, whose
gradient vanishes at $\Sigma_F w=F\Sigma\bstar$; the minimum-norm solution is
Eq.~\ref{eq:feat_regr_optim_weight}, and $\Sigma_F w^\star=F\Sigma\bstar$ is
Eq.~\ref{eq:feat_regr_optim_weight_condition} since $F\Sigma\bstar$ lies in
the range of $\Sigma_F$.  The reconstruction problem is the same computation with
$\Sigma$ replaced by $I$.
\end{proof}

\begin{lem}[The unrealizable signal acts as noise]
\label{lem:app-residual-as-noise}
Let $r:=X(\bstar-F^\top w^\star)\in\R^n$ be the per-sample residual of the
realizable teacher.  Then
\begin{equation}
\hat w=\underbrace{(\hat\Sigma_F+\lambda I_p)^{-1}\hat\Sigma_F w^\star}_{\text{shrinkage of the realizable weight}}
+\underbrace{\frac1n(\hat\Sigma_F+\lambda I_p)^{-1}Z^\top(r+\sigma\eta)}_{\text{noise and unrealizable residual}},
\label{eq:feat-regr-non-repr-as-noise-decomp}
\end{equation}
and under Gaussian inputs the residuals $r_i$ are independent of the
features $Z$, mutually uncorrelated, with variance
\begin{equation}
S_\perp:=\Var[r_i]=(\bstar-F^\top w^\star)^\top\Sigma(\bstar-F^\top w^\star)
=S-{w^\star}^\top \Sigma_F w^\star
=\Sigma_{yy}-\Sigma_{Fy}^\top \Sigma_F^\dagger\Sigma_{Fy},
\label{eq:non_reducible_var_def}
\end{equation}
where $\Sigma_{Fy}=F\Sigma\bstar=\Cov(F\x,{\bstar}^\top\x)$ and
$\Sigma_{yy}=S$.
\end{lem}
\begin{proof}
Writing $X\bstar=Zw^\star+r$ gives $F\hat\Sigma\bstar=\hat\Sigma_F w^\star+\frac1nZ^\top r$,
and substituting into Eq.~\ref{eq:app-feature-estimator} gives
Eq.~\ref{eq:feat-regr-non-repr-as-noise-decomp}.  For a single sample,
$\mathbf z_i=F\x_i$ and $r_i=\x_i^\top(\bstar-F^\top w^\star)$ are jointly
Gaussian with $\E[\mathbf z_ir_i]=F\Sigma(\bstar-F^\top w^\star)=0$ by
Eq.~\ref{eq:feat_regr_optim_weight_condition}, hence the linear feature and the non-representable residual are independent; different
samples are independent by construction.  
The variance follows by expanding the quadratic form and using the orthogonality condition once more to drop the cross term.
\end{proof}

The decomposition Eq.~\ref{eq:feat-regr-non-repr-as-noise-decomp} is the
key structural fact of feature-space regression: the fit of $w^\star$ from
the design $Z$ sees the unrealizable part of the teacher exactly as an
additional response noise of variance $S_\perp$.  Note that $S_\perp$ is a
fixed geometric quantity of $(F,\Sigma,\bstar)$, not a random variable and
not a function of $\sigma$, $\lambda$ or $n$.

\subsection{Generalization risk and accentuation forms}

\begin{prop}[Restatement of Proposition~\ref{prop:mr-feature-de}]
\label{prop:app-feature-de}
Let $\kappa$ solve the fixed-point equation on the spectrum of $\Sigma_F$ with
aspect ratio $p/n$, and let $B^F_{a,b}$, $\mathrm{df}^F_{a,b}$ be the spectral
sums built from $(\Sigma_F,w^\star)$.  Then
\begin{align}
E_{gen}&\asymp E_{gen,DE}=\frac{n}{n-\mathrm{df}^F_2}\Big(\kappa^2B^F_{1,2}+S_\perp+\sigma^2\Big)-\sigma^2,
\label{eq:app-feature-egen-summary}\\
\mu_N&\asymp{\bstar}^\top\bar\beta_{F,\kappa},\\
\bar\beta_{F,\kappa}&:=F^\top(\Sigma_F+\kappa I_p)^{-1}F\Sigma\bstar
=F^\top \Sigma_F(\Sigma_F+\kappa I_p)^{-1}w^\star
=(F^\top F\Sigma+\kappa I_d)^{-1}F^\top F\Sigma\bstar,
\label{eq:feat_regr_shrinkage_effective_weight}\\
\mu_D&\asymp\|\bar\beta_{F,\kappa}\|^2+\underbrace{\frac{E_{gen,DE}+\sigma^2}{n}\,T_F(\kappa)}_{V_F(\kappa)},
\qquad T_F(\kappa):=\operatorname{Tr}\big[\Gram(\Sigma_F+\kappa I_p)^{-2}\Sigma_F\big].
\label{eq:app-feature-D-summary}
\end{align}
\end{prop}

\begin{proof}[Proof of Eq.~\ref{eq:app-feature-egen-summary}]
\emph{Step 1: split off the unrealizable error.}  With
$\Delta_w:=\hat w-w^\star$,
\[
E_{gen}=(F^\top\hat w-\bstar)^\top\Sigma(F^\top\hat w-\bstar)
=\Delta_w^\top \Sigma_F\Delta_w+S_\perp+2\Delta_w^\top F\Sigma(F^\top w^\star-\bstar)
=\Delta_w^\top \Sigma_F\Delta_w+S_\perp ,
\]
the cross term vanishing by Eq.~\ref{eq:feat_regr_optim_weight_condition}.

\emph{Step 2: reduce to the pixel computation.}  By
Lemma~\ref{lem:app-residual-as-noise},
$\Delta_w=-\lambda(\hat\Sigma_F+\lambda I)^{-1}w^\star+\frac1n(\hat\Sigma_F+\lambda I)^{-1}Z^\top(r+\sigma\eta)$,
where conditionally on $Z$ the vector $r+\sigma\eta$ has mean zero and
covariance $(S_\perp+\sigma^2)I_n$.  This is Eq.~\ref{eq:app-ridge-decomposition}
with $(X,\Sigma,\bstar,\sigma^2)$ replaced by $(Z,\Sigma_F,w^\star,S_\perp+\sigma^2)$,
so the proof of Eq.~\ref{eq:app-pixel-egen-summary} applies verbatim:
\[
\E\big[\Delta_w^\top \Sigma_F\Delta_w\big]
\asymp\frac{n}{n-\mathrm{df}^F_2}\kappa^2B^F_{1,2}+(S_\perp+\sigma^2)\frac{\mathrm{df}^F_2}{n-\mathrm{df}^F_2}.
\]
Adding $S_\perp$ and rearranging gives Eq.~\ref{eq:app-feature-egen-summary}.
\end{proof}

\begin{proof}[Proof of Eqs.~\ref{eq:feat_regr_shrinkage_effective_weight} and \ref{eq:app-feature-D-summary}]
\emph{Numerator.}  $N={\bstar}^\top F^\top\hat w$.  The noise part of
Eq.~\ref{eq:feat-regr-non-repr-as-noise-decomp} has zero conditional mean
given $Z$ (since $\E[r\,|\,Z]=0$ and $\E[\eta]=0$), and the one-point DE
$(\hat\Sigma_F+\lambda I)^{-1}\hat\Sigma_F\asymp(\Sigma_F+\kappa I)^{-1}\Sigma_F$ gives
\begin{equation}
\mu_N\asymp{\bstar}^\top F^\top(\Sigma_F+\kappa I)^{-1}\Sigma_Fw^\star
={\bstar}^\top F^\top(\Sigma_F+\kappa I)^{-1}F\Sigma\bstar
={\bstar}^\top\bar\beta_{F,\kappa} ,
\label{eq:feat_space_acc_N_expectation_DE}
\end{equation}
where $\Sigma_F w^\star=\Sigma_F\Sigma_F^\dagger F\Sigma\bstar=F\Sigma\bstar$ because $F\Sigma\bstar$
lies in the range of $\Sigma_F$.  The third form of $\bar\beta_{F,\kappa}$ is the
push-through identity $F^\top(FMF^\top+\kappa I)^{-1}F=(F^\top FM+\kappa I)^{-1}F^\top F$
with $M=\Sigma$.

\emph{Denominator.}  $D=\hat w^\top \Gram\hat w$.  Averaging over $(r,\eta)$
kills the cross term and leaves
\[
\E_{r,\eta}[D]={w^\star}^\top\hat\Sigma_F(\hat\Sigma_F+\lambda I)^{-1}\Gram(\hat\Sigma_F+\lambda I)^{-1}\hat\Sigma_F w^\star
+(S_\perp+\sigma^2)\frac1n\operatorname{Tr}\big[\hat\Sigma_F(\hat\Sigma_F+\lambda I)^{-2}G\big].
\]
The noise trace is the derivative argument of Section~\ref{sec:app-pixel-ridge}
on the design $Z$:
$\frac1n\operatorname{Tr}[\hat\Sigma_F(\hat\Sigma_F+\lambda I)^{-2}\Gram]\asymp T_F(\kappa)/(n-\mathrm{df}^F_2)$.
The signal term is the two-point DE Eq.~\ref{eq:app-two-point-de} on $Z$
with $A=w^\star{w^\star}^\top$ and $B=\Gram$:
\[
{w^\star}^\top \Sigma_F(\Sigma_F+\kappa I)^{-1}\Gram(\Sigma_F+\kappa I)^{-1}\Sigma_Fw^\star
+\frac{\kappa^2\,T_F(\kappa)}{n-\mathrm{df}^F_2}\,{w^\star}^\top(\Sigma_F+\kappa I)^{-2}\Sigma_Fw^\star .
\]
The first piece is $\|F^\top(\Sigma_F+\kappa I)^{-1}\Sigma_Fw^\star\|^2=\|\bar\beta_{F,\kappa}\|^2$,
and the second combines with the noise trace into
\begin{equation}
\mu_D\asymp\|\bar\beta_{F,\kappa}\|^2+\frac{T_F(\kappa)}{n-\mathrm{df}^F_2}\Big(\kappa^2B^F_{1,2}+S_\perp+\sigma^2\Big)
=\|\bar\beta_{F,\kappa}\|^2+\frac{E_{gen,DE}+\sigma^2}{n}\,T_F(\kappa),
\label{eq:feat_space_acc_D_expectation_DE}
\end{equation}
by Eq.~\ref{eq:app-feature-egen-summary}.
\end{proof}

\begin{remark}[Interpretation of the feature-space forms]
\leavevmode
\begin{enumerate}
\item $\bar\beta_{F,\kappa}$ is the mean effective weight, i.e. the realizable weight $w^\star$ shrunk by the usual ridge factor $\Sigma_F(\Sigma_F+\kappa I)^{-1}$ in feature space, and then mapped back to pixels by $F^\top$.  Setting $F=I_d$ gives $\Sigma_F=\Sigma$, $w^\star=\bstar$,
$S_\perp=0$, $\Gram=I$, $T_F=\mathrm{df}_{1,2}$, and
Proposition~\ref{prop:app-feature-de} reduces to
Proposition~\ref{prop:app-pixel-ridge-de}.
\item Prediction and control read the teacher through two different vectors:
$h:=F\Sigma\bstar=\Cov(F\x,{\bstar}^\top\x)$ enters $w^\star$, $S_\perp$ and
$E_{gen}$, and measures how the teacher covaries with the features on the
natural distribution; $q:=F\bstar$ enters $N=\hat w^\top q$ and measures how
the teacher responds when inputs move along the back-propagated gradient
$F^\top\hat w$.  Likewise $\Sigma_F$ is the feature covariance the fit sees, while $\Gram$ is the
Euclidean length that back-propagation assigns to feature directions.  This
is the origin of Corollary~\ref{cor:mr-summary-statistics}.
\item Holding $E_{gen}$ fixed, the leading control error
$z_{acc}=\mu_D/\mu_N-1$ can still change through $\sigma^2$ (at fixed
$E_{gen}$, i.e. through $n$), through $\|\bar\beta_{F,\kappa}\|^2$ and
${\bstar}^\top\bar\beta_{F,\kappa}$, and through $T_F$.
\end{enumerate}
\end{remark}

\subsection{Ridge penalty tuning conditions in feature space}
\label{app:regularization-derivations}

\begin{proof}[Proof of Proposition~\ref{prop:mr-feature-tuning}]
\emph{Prediction optimum.}  Eq.~\ref{eq:app-feature-egen-summary} has the
form $E_{gen,DE}+\sigma^2=nH_F/q_F$ with $H_F=\kappa^2B^F_{1,2}+\tau^2$,
$\tau^2:=S_\perp+\sigma^2$, and $q_F=n-\mathrm{df}^F_2$.  The computation of
Section~\ref{sec:app-optimal-regularization} applies with the spectrum of
$\Sigma_F$ and the teacher $w^\star$, giving at an interior optimum
\begin{equation}
q_F\,\kappa\,B^F_{2,3}=H_F\,\mathrm{df}^F_{2,3}
\quad\Longleftrightarrow\quad
E_{gen,DE}+\sigma^2=n\kappa\frac{B^F_{2,3}}{\mathrm{df}^F_{2,3}} .
\label{eq:appendix-feature-prediction-stationary}
\end{equation}
$S_\perp$ enters the location of the optimum through $H_F$ even though it is
absorbed into $E_{gen,DE}+\sigma^2$ on the right.

\emph{Control optimum.}  From Proposition~\ref{prop:app-feature-de},
\begin{equation}
\mu_D-\mu_N=\|\bar\beta_{F,\kappa}\|^2-{\bstar}^\top\bar\beta_{F,\kappa}
+\frac{E_{gen,DE}+\sigma^2}{n}\,T_F(\kappa),
\label{eq:appendix-feature-d-minus-n}
\end{equation}
which vanishes iff
$E_{gen,DE}+\sigma^2=n\,({\bstar}^\top\bar\beta_{F,\kappa}-\|\bar\beta_{F,\kappa}\|^2)/T_F$
when $T_F>0$.  To expose the geometry of the numerator, write
$\bar w_\kappa:=\Sigma_F(\Sigma_F+\kappa I)^{-1}w^\star=w^\star-\kappa(\Sigma_F+\kappa I)^{-1}w^\star$
so that $\bar\beta_{F,\kappa}=F^\top\bar w_\kappa$, and use
$F\bstar=\Gram w^P$ (as $F\bstar$ lies in the range of $\Gram$):
\begin{align*}
{\bstar}^\top\bar\beta_{F,\kappa}-\|\bar\beta_{F,\kappa}\|^2
&=(\bstar-F^\top\bar w_\kappa)^\top F^\top\bar w_\kappa
=(F\bstar-\Gram\bar w_\kappa)^\top\bar w_\kappa\\
&=\big(\Gram w^P-\Gram w^\star+\kappa \Gram(\Sigma_F+\kappa I)^{-1}w^\star\big)^\top\bar w_\kappa\\
&=(w^P-w^\star)^\top \Gram\bar w_\kappa+\kappa\,{w^\star}^\top(\Sigma_F+\kappa I)^{-1}\Gram\bar w_\kappa .
\end{align*}
For $F=I_d$ the first term vanishes ($w^P=w^\star=\bstar$) and the second is
$\kappa B_{1,2}$, recovering Eq.~\ref{eq:appendix-pixel-control-noise}.
In general the first term has no definite sign: when the prediction-optimal
and reconstruction-optimal weights differ, the numerator can be negative for
every $\kappa$, in which case no ridge level calibrates control at leading
order.
\end{proof}

\subsection{Peer review on shared data across feature maps}
% [Reviewer fix] notation: signal/noise split of the ridge weight renamed to m+xi (was g+h / g+varepsilon).
% [Reviewer fix] Previous title: Peer review on shared data across feature maps
\label{sec:app-peer-shared}

In the neuronal experiment all encoding models are fitted to the \emph{same}
recordings, and the models differ in their feature maps.  Peer review then
involves two fits that share the design $X$ and the noise realization
$\eta$, and the independence used in Proposition~\ref{prop:app-peer} is
lost: the evaluator can recognize its own estimation noise in the
generator's path. {The computation below is exact conditionally on the design $X$ and isolates the term that carries this effect; we do not derive deterministic equivalents for it, so the discussion is informal.}
% [Reviewer fix] Previous sentence: The following statement is exact
% conditionally on the design and isolates the term that carries this effect.

Let two students $i\in\{1,2\}$ read out from fixed maps
$F_i\in\R^{p_i\times d}$ with penalties $\lambda_i$, both trained on
$(X,\eta)$.  Define the pixel-space ridge operator of student $i$,
\begin{equation}
M_i:=F_i^\top\big(F_i\hat\Sigma F_i^\top+\lambda_iI_{p_i}\big)^{-1}F_i\in\R^{d\times d},
\qquad
\bhat_i=\underbrace{M_i\hat\Sigma\bstar}_{m_i}+\underbrace{\tfrac{\sigma}{n}M_iX^\top\eta}_{\xi_i},
\label{eq:app-shared-smoother}
\end{equation}
which is Eq.~\ref{eq:app-feature-estimator} written in pixel space, and let
student~1 evaluate the path generated by student~2, so that by
Eq.~\ref{eq:app-peer-metrics} the peer gain is
$G_{1\leftarrow2}:=D_{peer}/N_{peer}={\bhat_2}^\top\bhat_1/{\bhat_2}^\top\bstar$,
$R^2_{1\leftarrow2}=1-(G_{1\leftarrow2}-1)^2$ and
$\mathrm{slope}_{1\leftarrow2}=1/G_{1\leftarrow2}$.

{Conditional on the design $X$, expanding
${\bhat_1}^\top\bhat_2=(m_1+\xi_1)^\top(m_2+\xi_2)$, the
cross terms are linear in $\eta$ and average out, so
\begin{align}
\E_\eta\big[{\bhat_1}^\top\bhat_2\big]&=m_1^\top m_2+\Omega_{12},
\qquad
\Omega_{12}:=\E_\eta\big[\xi_1^\top\xi_2\big]=\frac{\sigma^2}{n}\operatorname{Tr}\big[M_1\hat\Sigma M_2\big],
\\
\E_\eta\big[{\bstar}^\top\bhat_2\big]&={\bstar}^\top m_2 ,
\label{eq:app-shared-cross}
\end{align}
where the trace uses $\E[\eta\eta^\top]=I_n$ and $M_i=M_i^\top$.  The
overlap $\Omega_{12}$ would be removed given independent noise.  
By Cauchy--Schwarz, $|\Omega_{12}|\le\sqrt{\Omega_{11}\Omega_{22}}$, where
$\Omega_{ii}=\frac{\sigma^2}{n}\operatorname{Tr}[M_i\hat\Sigma M_i]$ is the
Euclidean noise energy of student~$i$, so we may write
$\Omega_{12}=\rho_{12}\sqrt{\Omega_{11}\Omega_{22}}$ with
$\rho_{12}\in[-1,1]$.  Heuristically, at the level of ratios of conditional
means,
\begin{equation}
G_{1\leftarrow2}\approx\frac{m_1^\top m_2+\rho_{12}\sqrt{\Omega_{11}\Omega_{22}}}{{\bstar}^\top m_2},
\qquad\text{versus}\qquad
G_{2\leftarrow2}=\frac{D_2}{N_2}\approx\frac{\|m_2\|^2+\Omega_{22}}{{\bstar}^\top m_2}.
\label{eq:app-shared-gain}
\end{equation}
The two ends of this range are the cases treated before.  For identical
students ($F_1=F_2$, $\lambda_1=\lambda_2$) the overlap is the full noise
energy, $\Omega_{12}=\Omega_{22}$, and $\E_\eta[{\bhat_1}^\top\bhat_2]$ is
the self-accentuation denominator $\E_\eta[D_2]=\|m_2\|^2+\Omega_{22}$ of
Proposition~\ref{prop:app-feature-de}.  For fits on independent data the
overlap is absent and, at leading order,
$G_{1\leftarrow2}\asymp\bar\beta_1^\top\bar\beta_2/{\bstar}^\top\bar\beta_2$
with $\bar\beta_i=F_i^\top(\Sigma_{F_i}+\kappa_iI)^{-1}F_i\Sigma\bstar$
(by the one-point equivalent, Eq.~\ref{eq:feat_space_acc_N_expectation_DE}),
which extends Proposition~\ref{prop:app-peer} to different feature maps.
Between the two ends we have no deterministic equivalent: how large
$\rho_{12}$ is for two given maps is left as a qualitative question, discussed
next.}

\begin{remark}[Recognition, agreement and the overlap of noise directions]
\leavevmode
\begin{enumerate}
\item \emph{What replaces independence.}  On shared data the numerator of
the peer gain contains the overlap $\Omega_{12}$ of the two models'
noise-driven pixel weights.  $\xi_i$ is the response noise
back-propagated through map $i$, so $\Omega_{12}$ measures whether the two
maps route the same noise into the same pixel directions.  Two models with
similar gradient geometry ($\rho_{12}\approx1$) share their noise and agree
on inflated paths: each over-predicts on the other's stimuli almost as much
as on its own.  Two models with dissimilar gradient geometry, e.g. one whose
gradients live in high-spatial-frequency directions and one whose gradients
are natural-image-like, have small $\rho_{12}$ and evaluate each other with
little noise-induced inflation, so each can recognize what the other's path
does to the teacher.  Peer review across dissimilar models therefore \textit{behaves
like the independent-fit case} even though the data are shared.
\item \emph{Asymmetry.}  The numerator of Eq.~\ref{eq:app-shared-gain} is
symmetric in the two students; the asymmetry between $G_{1\leftarrow2}$ and
$G_{2\leftarrow1}$ comes from the denominators, the true gains
${\bstar}^\top m_i$ of the two generators, and, once measured responses carry
trial noise, from the different signal levels along the two paths.  In the
noiseless linear model the only source of asymmetry is the generator's true
gain.
\item \emph{What is computable without random-matrix theory.}  All terms of
Eq.~\ref{eq:app-shared-cross} are explicit functions of the empirical
$\hat\Sigma$ and of the two maps, and can be evaluated on a given dataset
for any number of models without simulation: the conditional-on-design
expectation is the relevant average when, as in the experiment, the same
recordings are used for every model.  Replacing $m_i$ by $\bar\beta_i$ and
the noise traces by population quantities requires deterministic
equivalents for products of resolvents of two \emph{different} sample
covariances $F_1\hat\Sigma F_1^\top$ and $F_2\hat\Sigma F_2^\top$ built from
the same design; these are not derived here. % The naive replacement of each resolvent by its own one-point equivalent misses the coupling between the two: in the identical-map limit it gives $\Omega_{ii}\approx\sigma^2(\kappa/\lambda)T_F$ instead of the correct $\sigma^2\,nT_F/(n-\mathrm{df}_2)$, so it should be used only as a qualitative guide to the overlap.
\end{enumerate}
\end{remark}

\section{Gauge invariance and gradient fragility: proofs}
\label{sec:app-gauge-fragility}

\subsection{Distinct summary statistics for prediction and control}

\begin{figure}[!ht]
\centering
\includegraphics[width=1\textwidth]{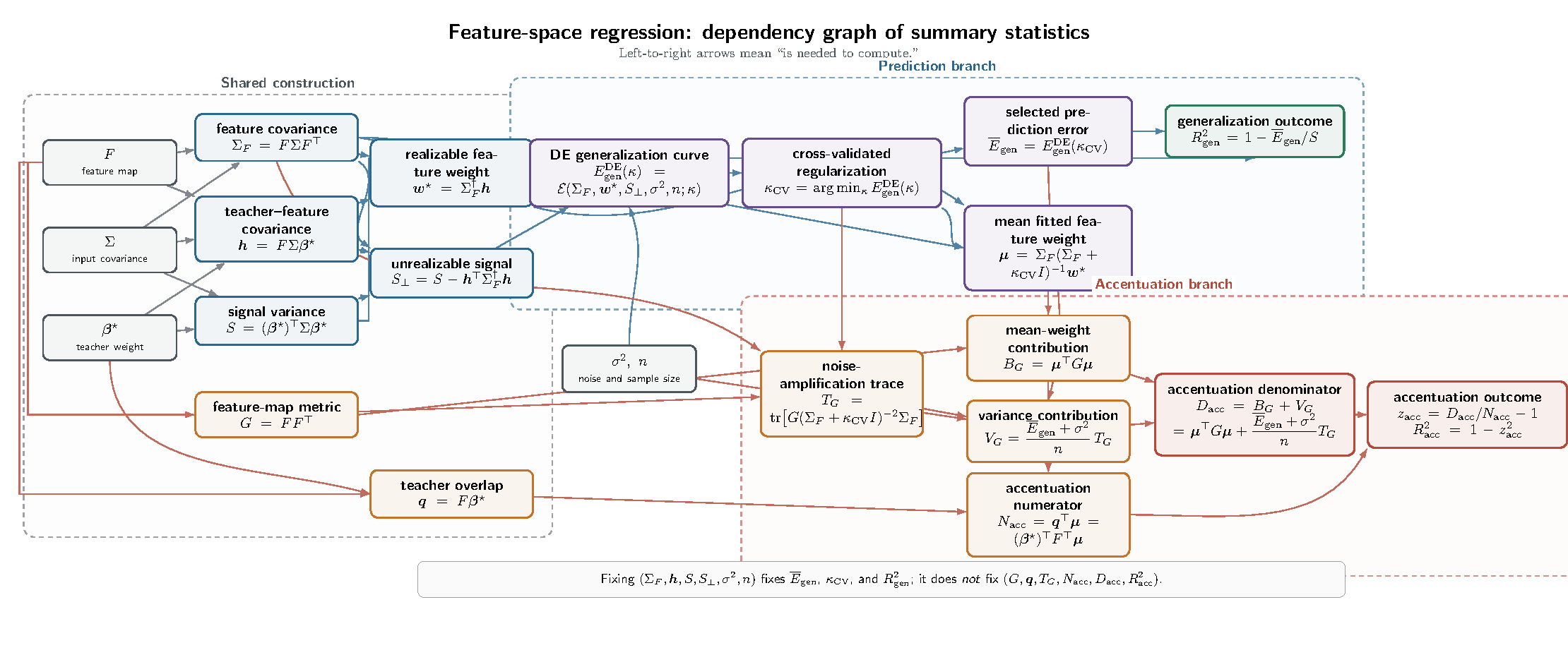}
\vspace{-15pt}
\caption{Dependency graph of the summary statistics of feature-space
regression.  Fixing $(\Sigma_F,h,S,S_\perp,\sigma^2,n)$ fixes the prediction
branch; the accentuation branch additionally needs $\GramDef$ and
$q=F\bstar$.  }%{(TikZ source: \texttt{figures/feature\_summary\_statistics\_flow\_SigmaF.tex}, also in the validation repository.)}}
\label{fig:summary_stats_dep_graph}
\end{figure}

\begin{proof}[Proof of Corollary~\ref{cor:mr-summary-statistics}]
By inspection of Proposition~\ref{prop:app-feature-de}.  The curve
$E_{gen,DE}(\kappa)$ is built from $\kappa(\lambda)$, which depends on the
spectrum of $\Sigma_F$ and on $p/n$; from $\mathrm{df}^F_2$, a function of the
spectrum of $\Sigma_F$; from $B^F_{1,2}={w^\star}^\top \Sigma_F(\Sigma_F+\kappa I)^{-2}w^\star
=h^\top \Sigma_F^\dagger \Sigma_F(\Sigma_F+\kappa I)^{-2}\Sigma_F^\dagger h$ with $h=F\Sigma\bstar$; and
from $S_\perp=S-h^\top \Sigma_F^\dagger h$.  Hence it is a function of
$\mathcal P=(\Sigma_F,h,S,\sigma^2,n)$ only, and so are its minimizer $\kappa^\star_{gen}$
and $R^2_{gen}=1-E_{gen,DE}/S$.  By contrast
$\mu_N=q^\top(\Sigma_F+\kappa I)^{-1}h$ with $q=F\bstar$, and
$\|\bar\beta_{F,\kappa}\|^2=h^\top(\Sigma_F+\kappa I)^{-1}\Gram(\Sigma_F+\kappa I)^{-1}h$ and
$T_F=\operatorname{Tr}[\Gram(\Sigma_F+\kappa I)^{-2}\Sigma_F]$ involve $\Gram$.
Figure~\ref{fig:summary_stats_dep_graph} displays these dependencies.
\end{proof}

\subsection{The prediction-preserving gauge family}

Since prediction depends on $F$ only through $(\Sigma_F,h)$, any transformation of
$F$ that fixes these two objects leaves prediction, and hence its
cross-validated optimum, unchanged.  We characterize such transformations and
show that they generically change control.

\begin{prop}[Restatement of Proposition~\ref{prop:mr-gauge}]
\label{prop:app-feature-gauge}
Assume $\Sigma\succ0$.  For $Q\in O(d)$ with $Q\Sigma^{1/2}\bstar=\Sigma^{1/2}\bstar$,
the map $F_Q:=F\Sigma^{1/2}Q\Sigma^{-1/2}$ satisfies $F_Q\Sigma F_Q^\top=\Sigma_F$ and
$F_Q\Sigma\bstar=h$.  Consequently the joint Gaussian law of the training
pairs $(F_Q\x,y)$, the full curve $E_{gen,DE}(\kappa)$, and the DE-based
cross-validated penalty are the same for all $F_Q$ in the family, whereas
$\Gramsub{Q}=F_QF_Q^\top$ and $q_Q=F_Q\bstar$, and with them $\mu_N$, $\mu_D$ and all
accentuation metrics, vary in general.  If in addition
$Q\Sigma^{-1/2}\bstar=\Sigma^{-1/2}\bstar$, then $q_Q=q$ and only $\Gramsub{Q}$ varies.
For $\Sigma=I$ the family acts trivially on both prediction and control.
\end{prop}
\begin{proof}
Direct computation: 
\begin{align*}
    F_Q\Sigma F_Q^\top=F\Sigma^{1/2}QQ^\top\Sigma^{1/2}F^\top=\Sigma_F\\
F_Q\Sigma\bstar=F\Sigma^{1/2}Q\Sigma^{1/2}\bstar=F\Sigma^{1/2}\Sigma^{1/2}\bstar=h
\end{align*}
The pairs $(F_Q\x,y)$ are jointly Gaussian with covariance blocks
$\Cov(F_Q\x)=\Sigma_F$, $\Cov(F_Q\x,y)=h$, $\Var(y)=S+\sigma^2$, all invariant; hence
every functional of the training data, including the fitted $\hat w$, any
$K$-fold or leave-one-out cross-validation score, and the population risk
$E_{gen}=(\hat w-w^\star)^\top \Sigma_F(\hat w-w^\star)+S_\perp$, has the same law across the family.  
(Two members need not give the same CV choice on the same realization of $X$, only the same distribution of choices.)  On the
other hand 
\begin{align*}
    \Gramsub{Q}=F\Sigma^{1/2}Q\Sigma^{-1}Q^\top\Sigma^{1/2}F^\top\\
    q_Q=F\Sigma^{1/2}Q\Sigma^{-1/2}\bstar
\end{align*} 
{depend on $Q$ through $\Sigma^{-1}$ and $\Sigma^{-1/2}\bstar$, which the
family constraint does not fix, so they vary in general
(Corollary~\ref{cor:mr-rotation} gives an explicit example).  If
$Q\Sigma^{-1/2}\bstar=\Sigma^{-1/2}\bstar$, then
$q_Q=F\Sigma^{1/2}\Sigma^{-1/2}\bstar=q$.  For $\Sigma=I$, $F_Q=FQ$, so
$\Gramsub{Q}=FQQ^\top F^\top=\Gram$ and $q_Q=FQ\bstar=F\bstar=q$.  When the
family leaves control unchanged is discussed in
Remark~\ref{rem:app-gauge-control-invariant}.}
% [Reviewer fix] Previous ending of the proof (moved to the remark below):
% are not invariant, unless $Q$ commutes with $\Sigma$ on the relevant subspace, respectively fixes
% $\Sigma^{-1/2}\bstar$.  For $\Sigma=I$, $F_Q=FQ$ with $Q\bstar=\bstar$, so $\Gramsub{Q}=\Gram$ and $q_Q=q$, i.e. this gauge family leaves both prediction and control invariant. 
\end{proof}

\begin{remark}[{When a gauge transformation also leaves control unchanged}]
\label{rem:app-gauge-control-invariant}
{Control depends on $F$ only through $\Gram$ and $q=F\bstar$
(Corollary~\ref{cor:mr-summary-statistics}).  Within the family of
Proposition~\ref{prop:app-feature-gauge}, two nested sufficient conditions
say when these are preserved.
\begin{itemize}
\item If $Q$ fixes $\Sigma^{-1/2}\bstar$, then $q_Q=q$, but $\Gramsub{Q}$ may
still change, so control can change through the Gram matrix alone.  The
rotation of Corollary~\ref{cor:mr-rotation} is of this kind.
\item If $Q$ commutes with $\Sigma$, then $Q\Sigma^{-1}Q^\top=\Sigma^{-1}$, so
$\Gramsub{Q}=\Gram$.  Combined with the family constraint
$Q\Sigma^{1/2}\bstar=\Sigma^{1/2}\bstar$, it also fixes $\Sigma^{-1/2}\bstar$,
since $Q\Sigma^{-1/2}\bstar=\Sigma^{-1}Q\Sigma^{1/2}\bstar=\Sigma^{-1/2}\bstar$,
so $q_Q=q$ as well: such a $Q$ changes neither prediction nor control.
\end{itemize}
The members that change control are therefore those that do not commute
with $\Sigma$.  Both conditions are sufficient but not necessary, because $Q$
enters only through $A:=F\Sigma^{1/2}$: exactly, $\Gramsub{Q}=\Gram$ iff
$A(Q\Sigma^{-1}Q^\top-\Sigma^{-1})A^\top=0$, and $q_Q=q$ iff
$A(Q-I)\Sigma^{-1/2}\bstar=0$.  For isotropic inputs, $\Sigma=I$, every $Q$
commutes with $\Sigma$, so the whole gauge family leaves both prediction and
control unchanged: the dissociation between the two requires anisotropic
inputs.}
\end{remark}

\subsection{Constructing the family}

We first describe the rotations that preserve prediction for a general
teacher, then specialize to the paired input-eigenmode rotation of
Corollary~\ref{cor:mr-rotation} which gives an explicit Gram update. 
% viewing that update through feature PCs connects the construction to
% Proposition~\ref{prop:mr-fragility}.}

\paragraph{Whitened coordinates.}
The constraints are transparent in whitened coordinates.  Let
$A:=F\Sigma^{1/2}$, $b:=\Sigma^{1/2}\bstar$ and $c:=\Sigma^{-1/2}\bstar$, so
that $\Sigma_F=AA^\top$, $h=Ab$, $q=Ac$ and $\Gram=A\Sigma^{-1}A^\top$.  Two maps
$F,F'$ are prediction-equivalent iff $A'b=Ab$ and $A'A'^\top=AA^\top$; the
first says that the rows of $A-A'$ are orthogonal to the whitened teacher
$b$.  A left rotation $F\mapsto O_pF$, $O_p\in O(p)$, is a change of feature
coordinates that is undone by $w\mapsto O_pw$ and produces no new control
behavior; the nontrivial freedom is on the right.

{Concretely, let $\mathcal S=\operatorname{span}(b,c)$ with
orthogonal projector $\Pi$.  Every $Q\in\mathcal G_{b,c}$
(Proposition~\ref{prop:mr-gauge}) fixes $\mathcal S$ pointwise and therefore
has the form $Q=\Pi+WRW^\top$, where $W$ has orthonormal columns spanning
$\mathcal S^\perp$ and $R$ is orthogonal: it keeps the teacher-constrained
component $A\Pi$ and rotates the rest of $A$ within $\mathcal S^\perp$.  For
$\mathcal G_b$, replace $\mathcal S$ by $\operatorname{span}(b)$.}
% [Reviewer fix] Previous paragraph (merged into the sentence above; it
% restated the gauge family of Proposition~\ref{prop:mr-gauge}):
% \paragraph{Right rotations with a fixed point.}
% {\color{red}Let $\mathcal S=\operatorname{span}(b,c)$, let $\Pi$ be its
% orthogonal projector, and let $W\in\mathbb R^{d\times m}$ have orthonormal
% columns spanning $\mathcal S^\perp$, where $m=d-\dim\mathcal S$.
% For any $R\in O(m)$,
% \begin{equation}
% Q:=\Pi+WRW^\top\in O(d),\qquad Qb=b,\qquad Qc=c.
% \end{equation}
% Thus $A_Q:=AQ$ preserves $AA^\top$, $Ab$ and $Ac$; setting
% $F_Q:=A_Q\Sigma^{-1/2}$ preserves prediction and $N_{DE}$ while allowing
% the pixel Gram matrix to vary.  Geometrically, the component $A\Pi$ is
% held fixed and the remaining component $A(I-\Pi)$ is rotated within
% $\mathcal S^\perp$.  If only prediction is to be fixed, use
% $\mathcal S=\operatorname{span}(b)$ instead; fixing $c$ is the additional
% constraint that keeps teacher--student alignment unchanged.}

\begin{example}[Two-dimensional rotation]
{Choose orthonormal input directions $r_1,r_2\in\mathcal S^\perp$
and a feature-loading vector $a\in\mathbb R^p$.  If
$\tilde A r_1=\tilde A r_2=0$, then
\[
A(\theta)=\tilde A+a(\cos\theta\,r_1+\sin\theta\,r_2)^\top
\]
has $A(\theta)A(\theta)^\top=\tilde A\tilde A^\top+aa^\top$,
$A(\theta)b=\tilde Ab$ and $A(\theta)c=\tilde Ac$.
Taking $r_1=u_h$, $r_2=u_{\ell(h)}$ and $a=a_h$ gives a single pair in
Corollary~\ref{cor:mr-rotation}, with $t=\sin^2\theta$.
Arbitrary $r_1,r_2\in\mathcal S^\perp$ preserve the same statistics, but
need not be eigenvectors of $\Sigma$; their Gram update can therefore
contain $\sin\theta\cos\theta$ cross terms.  This rotation is the
building block of the families in the numerical experiments:
Fig.~\ref{fig:supp-null-givens} rotates a single feature row, and
Fig.~\ref{fig:supp-null-random} draws Haar-random frames from the family.}
\end{example}

% [Reviewer fix] Example removed (no figure uses this construction; the
% random family of Fig. supp-null-random is built from 2D rotations):
% \begin{example}[Resampling the null part]
% {\color{red}Using the same projector, write
% $A=A\Pi+KQ_0$, where $KQ_0$ is a thin SVD factorization of
% $A(I-\Pi)$ with the singular values absorbed into $K\in\mathbb R^{p\times r}$,
% and $Q_0\in\mathbb R^{r\times d}$ has orthonormal rows in
% $\mathcal S^\perp$.  Replace $Q_0$ by any other such row frame $Q_\phi$.
% Then $A_\phi:=A\Pi+KQ_\phi$ satisfies
% \[
% A_\phi A_\phi^\top=A\Pi A^\top+KK^\top=AA^\top,\qquad
% A_\phi b=Ab,\qquad A_\phi c=Ac.
% \]
% The recipe is therefore to keep the teacher-constrained component $A\Pi$
% and the residual singular values and left singular vectors, while
% resampling the residual right singular vectors within $\mathcal S^\perp$.
% It produces the family of equally predictive maps illustrated in
% Fig.~\ref{fig:supp-null-random}, without changing $N_{DE}$.}
% \end{example}

\begin{proof}[Proof of Corollary~\ref{cor:mr-rotation}]
\emph{Step 1: rotate a pair without changing its feature covariance.}
For a single pair, Eq.~\ref{eq:mr-rotation-pair} replaces the two whitened
columns $(a_h,0)$ by $(\sqrt{1-t}\,a_h,\sqrt t\,a_h)$.  Their contribution
to the feature covariance is therefore
\[
(1-t)a_ha_h^\top+t a_ha_h^\top=a_ha_h^\top.
\]
The same identity holds for all disjoint pairs, so
$A(t)A(t)^\top=AA^\top$.  Moreover, both modes in each pair are orthogonal
to $b=\Sigma^{1/2}\bstar$ and $c=\Sigma^{-1/2}\bstar$, because they are
eigenvectors orthogonal to $\bstar$.  Thus $A(t)b=Ab$ and $A(t)c=Ac$.
Equivalently, let $Q_t$ rotate each plane
$\operatorname{span}(u_h,u_{\ell(h)})$ by $\theta=\arcsin\sqrt t$ and act as the
identity on the orthogonal complement of these mutually orthogonal planes.
Choose its orientation so that
$u_h^\top Q_t=\sqrt{1-t}\,u_h^\top+\sqrt t\,u_{\ell(h)}^\top$.
Then $Q_t\in\mathcal G_{b,c}$; since $a_{\ell(h)}=0$ for all $h\in H$, we also have
$AQ_t=A(t)$, i.e.\ $F(t)=F_{Q_t}$.
Proposition~\ref{prop:app-feature-gauge} then fixes $\mathcal P$,
$E_{gen,DE}$, $R^2_{gen}$ and $\kappa^\star_{gen}$, and
$N_{DE}=(Ac)^\top(AA^\top+\kappa I)^{-1}Ab$ is constant because $A(t)$ has the
same $AA^\top$, $Ab$ and $Ac$.

\emph{Step 2: convert the same loading back to pixel coordinates.}
Since $\Sigma^{-1/2}u_k=u_k/\sqrt{s_k}$, the pair contributes to the
pixel Gram matrix
\[
\left(\frac{1-t}{s_h}+\frac{t}{s_{\ell(h)}}\right)a_ha_h^\top
=\frac{a_ha_h^\top}{s_h}
+t\left(\frac{1}{s_{\ell(h)}}-\frac{1}{s_h}\right)a_ha_h^\top.
\]
Summing over pairs gives Eq.~\ref{eq:mr-rotation-gram}; all other columns
are unchanged.  The trace contribution increases from $\|a_h\|^2/s_h$
to $\|a_h\|^2/s_{\ell(h)}$, giving the variance-ratio factor.

\emph{Step 3: the fragility factor increases.}
{Write $M_\kappa:=(\Sigma_F+\kappa I)^{-2}\Sigma_F$, which Step~1
keeps fixed.  Since $T_F=\operatorname{Tr}[\Gram M_\kappa]$, Step~2 gives
\[
T_{F(t)}-T_{F(0)}=t\sum_{h\in H}\delta_h\,a_h^\top M_\kappa a_h,
\qquad \delta_h:=s_{\ell(h)}^{-1}-s_h^{-1}>0 .
\]
Each nonzero $a_h$ is a column of $A$ and so lies in
$\operatorname{range}(AA^\top)=\operatorname{range}(\Sigma_F)$, on which
$M_\kappa$ is positive definite; the increase is therefore strictly positive
for $t>0$ if any $a_h\ne0$.  In the feature-PC frame of
Proposition~\ref{prop:mr-fragility}, every feature PC keeps its
natural-image variance and ridge factor, and only its pixel-gradient energy
$\|F(t)^\top v_j\|^2$ grows.}
% [Reviewer fix] Previous Step 3 (cited equations that are now commented out in D.6):
% \emph{Step 3: read the increase in the feature-PC frame.}
% Choose fixed eigenpairs $\Sigma_Fv_j=\rho_jv_j$ and set
% $g_j(t):=F(t)^\top v_j$, as in Proposition~\ref{prop:mr-fragility}.
% Step~1 gives
% $g_j(t)^\top\Sigma g_j(t)=v_j^\top\Sigma_Fv_j=\rho_j$:
% each feature PC has the same natural-image variance throughout the rotation.
% Step~2 instead gives
% \[
% \|g_j(t)\|^2=v_j^\top\Gramt v_j
% =\|g_j(0)\|^2+t\sum_{h\in H}\delta_h(v_j^\top a_h)^2,
% \qquad \delta_h:=s_{\ell(h)}^{-1}-s_h^{-1}>0.
% \]
% This proves Eq.~\ref{eq:mr-rotation-feature-gradients}.  Substitution into
% the spectral formula of Proposition~\ref{prop:mr-fragility} yields
% Eq.~\ref{eq:mr-rotation-feature-trace}.  Thus the increase comes from
% larger pixel-gradient energy, with feature variances and ridge factors
% held fixed.  It is strictly positive for $t>0$ if any $a_h\ne0$:
% each nonzero $a_h$ lies in $\operatorname{range}(\Sigma_F)$ and therefore
% has a nonzero projection onto at least one $v_j$ with $\rho_j>0$.

\emph{Step 4: propagate the gradient increase to control.}
With
$\bar u:=(\Sigma_F+\kappa I)^{-1}F\Sigma\bstar$ fixed,
$\|\bar\beta_{F,\kappa}\|^2=\bar u^\top\Gramt\bar u$ is nondecreasing, so
$D_{DE}=\|\bar\beta_{F,\kappa}\|^2+(E_{gen,DE}+\sigma^2)T_F/n$ is affine in
$t$ and increases strictly when $E_{gen,DE}+\sigma^2>0$.
More explicitly,
\[
z_{acc}(t)=z_{acc}(0)+\frac{t}{N_{DE}}
\sum_{h\in H}\delta_h\left[
(a_h^\top\bar u)^2+
\frac{E_{gen,DE}+\sigma^2}{n}\,a_h^\top M_\kappa a_h\right].
\]
Every summand is nonnegative and at least one is positive under the stated
conditions.  The same formula applies at the DE-based CV choice, since
$\kappa^\star_{gen}$ is constant along the rotation.
\end{proof}
% [Reviewer fix] Previous proof (claimed unbounded growth at fixed Sigma, and omitted
% the Sigma^{-1} cross terms):
% \begin{proof}[Proof of Corollary~\ref{cor:mr-rotation}]
% Let $P$ carry the components of $A$ that fix $Ab$ (and optionally $Ac$), and
% let $R,V$ be row frames with $PR^\top=PV^\top=0$, $RV^\top=0$, $RR^\top=VV^\top$,
% and $Rb=Vb=0$.  For $A(t)=P+\sqrt{1-t}\,R+\sqrt t\,V$ all cross terms vanish
% and
% \[
% A(t)A(t)^\top=PP^\top+(1-t)RR^\top+tVV^\top=PP^\top+RR^\top,\qquad A(t)b=Pb,
% \]
% so $F(t)=A(t)\Sigma^{-1/2}$ lies in the family for every $t\in[0,1]$.
% Choosing $R$ supported on high-variance and $V$ on low-variance eigendirections
% of $\Sigma$ makes $\Gramt=A(t)\Sigma^{-1}A(t)^\top$ acquire the factor
% $s_k^{-1}$ of the tail directions as $t\to1$, so $\operatorname{Tr}\Gramt$ and
% $T_F$ grow without bound while every prediction summary is constant.
% \end{proof}

\begin{example}[Aligned features, discrete version]
In the eigenbasis of $\Sigma=\operatorname{diag}(\lambda_1,\lambda_H,\lambda_L)$
with $\bstar=(1,0,0)^\top$, the two maps
\[
F_1=\begin{pmatrix}1&0&0\\0&\lambda_H^{-1/2}&0\end{pmatrix},\qquad
F_2=\begin{pmatrix}1&0&0\\0&0&\lambda_L^{-1/2}\end{pmatrix}
\]
have the same $\Sigma_F=\operatorname{diag}(\lambda_1,1)$ and the same $h$, hence the
same generalization error and cross-validated penalty, but
$\Gramsub{1}=\operatorname{diag}(1,\lambda_H^{-1})$ versus
$\Gramsub{2}=\operatorname{diag}(1,\lambda_L^{-1})$: the second feature of $F_2$ reads
a low-variance direction and back-propagates estimation noise into it with
gain $\lambda_L^{-1}\gg\lambda_H^{-1}$.
\end{example}

% Null-rotation figure moved to App.~\ref{sec:app-ext-gauge} (extended_results.tex).
Figure~\ref{fig:app-null-rotation} (App.~\ref{sec:app-ext-gauge}) realizes this
continuous rotation on van Hateren images, and Fig.~\ref{fig:supp-null-random}
shows random draws from the family; the numerical construction is given in
App.~\ref{sec:app-methods-feature}.

\subsection{A spectral diagnostic for fragile feature maps}
\label{sec:app-feature-fragility}

The variance contribution to the accentuation denominator carries the
response-independent factor
\begin{equation}
T_F(\kappa):=\operatorname{Tr}\big[FF^\top(\Sigma_F+\kappa I)^{-2}\Sigma_F\big],
\label{eq:feature-fragility-trace}
\end{equation}
which makes precise when estimation error that is modest in prediction
geometry becomes large after back-propagation to pixels.

\begin{prop}[Restatement of Proposition~\ref{prop:mr-fragility}]
\label{prop:feature-fragility-spectrum}
Let $\Sigma_F=\sum_ks_kv_kv_k^\top$ and $g_k:=F^\top v_k$ be the pixel
gradient of feature PC $k$.  Then
\begin{equation}
T_F(\kappa)=\sum_{k:s_k>0}\frac{s_k}{(s_k+\kappa)^2}\|g_k\|^2
=\sum_{k:s_k>0}\Big(\frac{s_k}{s_k+\kappa}\Big)^2\frac{\|g_k\|^2}{g_k^\top\Sigma g_k}.
\label{eq:feature-fragility-spectrum}
\end{equation}
\end{prop}
\begin{proof}
Cyclic invariance of the trace and the eigendecomposition of $\Sigma_F$ give
the first equality; $s_k=v_k^\top F\Sigma F^\top v_k=g_k^\top\Sigma g_k$
gives the second.
\end{proof}

\begin{remark}[Prediction-protected but control-fragile directions]
The ratio $\|g_k\|^2/g_k^\top\Sigma g_k$ compares the Euclidean energy of the
back-propagated PC gradient with its energy under the natural-image
covariance; it is large when $g_k$ concentrates on low-variance, typically
high-spatial-frequency, input directions.  The ridge factor
$(s_k/(s_k+\kappa))^2$ weights feature PCs that survive regularization.
Control is therefore fragile when even the well-resolved feature PCs
back-propagate into low-variance input directions.  $T_F$ can vary while
every prediction summary and $E_{gen,DE}$ remain fixed, and it can be
computed from the map and the image statistics alone.  In the nonlinear
diagnostic of Section~\ref{sec:app-nonlinear-diagnostic} the per-PC gradient
energies $\|g_k\|^2$ are replaced by local Jacobian energies.
\end{remark}

\section{Ratios of random quadratic forms}
% [Reviewer fix] Previous title: Ratios of random quadratic forms, and peer review
\label{sec:app-ratio-approximations}
\label{sec:app-ratio-corrections}

Random-matrix theory controls $N$ and $D$ separately more cleanly than it
controls their ratio, and every accentuation metric is a nonlinear function
of $N/D$.  The main text uses the leading approximation
% [Polish] Previous version: This section quantifies its error, gives the
% response-noise contribution to the variance of the ratio, and describes a
% distributional surrogate.
$\E[N/D]\approx\mu_N/\mu_D$.  {This section quantifies its error and
describes a distributional surrogate.}  Peer review, whose metrics are also ratios, is
treated with the pixel-space and feature-space proofs
(Sections~\ref{sec:app-peer-review} and~\ref{sec:app-peer-shared}).
% [Reviewer fix] Previous ending: distributional surrogate, and then uses the
% same tools for peer review, where the ratio involves two independent fits.

\subsection{Second-order expansion of a ratio}
\label{sec:app-ratio-delta}

\begin{prop}[Restatement of Proposition~\ref{prop:mr-ratio-delta}]
\label{prop:app-ratio-delta}
Let $N=\mu_N+\delta_N$, $D=\mu_D+\delta_D$ with $\mu_N,\mu_D\ne0$ and
zero-mean fluctuations small enough for a second-order expansion.  Then
\begin{align}
\E\Big[\frac ND\Big]&\approx\frac{\mu_N}{\mu_D}
\Big(1-\frac{\Cov(N,D)}{\mu_N\mu_D}+\frac{\Var(D)}{\mu_D^2}\Big),
\label{eq:app-ratio-mean}\\
\E\Big[\Big(\frac ND\Big)^2\Big]&\approx\frac{\mu_N^2}{\mu_D^2}
\Big(1+\frac{\Var(N)}{\mu_N^2}-4\frac{\Cov(N,D)}{\mu_N\mu_D}+3\frac{\Var(D)}{\mu_D^2}\Big).
\label{eq:app-ratio-second-moment}
\end{align}
\end{prop}
\begin{proof}
Expand $(\mu_D+\delta_D)^{-1}=\mu_D^{-1}(1-\delta_D/\mu_D+\delta_D^2/\mu_D^2-\dots)$.
For the ratio,
\[
\frac ND=\frac{\mu_N}{\mu_D}+\frac{\delta_N}{\mu_D}-\frac{\mu_N\delta_D}{\mu_D^2}
-\frac{\delta_N\delta_D}{\mu_D^2}+\frac{\mu_N\delta_D^2}{\mu_D^3}+O(\delta^3),
\]
and taking expectations, the first-order terms vanish and the second-order
terms give Eq.~\ref{eq:app-ratio-mean}.  For the square,
\[
\Big(\frac ND\Big)^2=\frac{\mu_N^2+2\mu_N\delta_N+\delta_N^2}{\mu_D^2}
\Big(1-2\frac{\delta_D}{\mu_D}+3\frac{\delta_D^2}{\mu_D^2}+O(\delta^3)\Big),
\]
whose expectation retains
\[
\mu_N^2/\mu_D^2+3\mu_N^2\Var(D)/\mu_D^4-4\mu_N\Cov(N,D)/\mu_D^3+\Var(N)/\mu_D^2,
\]
which is Eq.~\ref{eq:app-ratio-second-moment}.
\end{proof}

The leading term needs $\mu_N,\mu_D$ only; the correction needs
$\Var(N)$, $\Var(D)$ and $\Cov(N,D)$ relative to the means.  The expansion
fails when the distribution of $N$ puts appreciable mass near zero, in which
case moments of $D/N$ may not exist and medians and quantiles should be
compared instead.

\subsection{Gaussian distributional surrogate}
\label{sec:app-ratio-gaussian}

A third approximation treats the fitted weight itself as Gaussian,
$\bhat\,\dot\sim\,\mathcal N(m_{DE},V_{DE})$, with the DE mean
$m_{DE}=\Sigma(\Sigma+\kappa I)^{-1}\bstar$ and a covariance that is diagonal in
the eigenbasis of $\Sigma$ with the per-mode variances of
Eq.~\ref{eq:app-per-pc} (signal and noise fluctuation terms), and evaluates
any metric by Monte Carlo over this surrogate:
$\E_{\bhat\sim\mathcal N(m_{DE},V_{DE})}[\,{\bhat}^\top\bstar/{\bhat}^\top\bhat\,]$
and likewise for $R^2_{acc}$ and the slope.  It yields medians, quantiles
and the probability of sign changes of $N$, which the moment expansions cannot. 
{It is a surrogate rather than a proved distributional deterministic equivalent: matching per-coordinate second moments does not match the joint fluctuations of quadratic forms, and it omits off-diagonal, design-induced covariance.  In practice it agrees with the leading DE where the latter is accurate and inherits its failures near $\lambda\to0$.}
% [Reviewer fix] Previous version (removed the ridgeless/minimum-norm N=D clause, which silently required noiseless responses):
% {It is a surrogate rather than a proved distributional deterministic equivalent: matching per-coordinate second moments does not match the joint fluctuations of quadratic forms; it omits off-diagonal, design-induced covariance; and it does not enforce the exact ridgeless identity $N=D$ that holds for the minimum-norm interpolator ($\bhat=P_X\bstar$ with $P_X$ a projector, so $N=D$ for every design).  In practice it agrees with the leading DE where the latter is accurate and inherits its failures near $\lambda\to0$.}

% [Reviewer fix] The two peer-review subsections that stood here were moved:
% independent fits -> end of Section~\ref{sec:app-pixel-ridge},
% shared data -> end of Section~\ref{sec:app-feature-regression}.

\section{Nonlinear gradient diagnostic}
\label{sec:app-nonlinear-diagnostic}
\label{sec:app-nonlinear-feature-diagnostic}

The linear-feature theory does not become a theorem for a nonlinear map
$\phi:\R^d\to\R^p$, but its variance term suggests a local diagnostic.  Let
\begin{equation}
J_\phi(x):=\frac{\partial\phi(x)}{\partial x}\in\R^{p\times d},\qquad
\Sigma_\phi:=\Cov_{x\sim P_x}[\phi(x)]=\sum_ks_kv_kv_k^\top .
\end{equation}
Replacing the constant Jacobian $F$ by $J_\phi(x)$ in
Eq.~\ref{eq:feature-fragility-spectrum} gives
\begin{equation}
T_\phi(x,\kappa):=\sum_k\frac{s_k}{(s_k+\kappa)^2}\|J_\phi(x)^\top v_k\|^2,
\qquad
V_\phi:=\frac{E_{val}}{n}\,\E_x[T_\phi(x,\kappa)],
\label{eq:nonlinear-local-fragility}
\end{equation}
where $J_\phi(x)^\top v_k=\nabla_x[v_k^\top\phi(x)]$ is the input gradient of
feature PC $k$ and $E_{val}$ is the held-out prediction error.  Two remarks
fix its status.  First, for any differentiable $\phi$ and any evaluation
distribution $Q$ over inputs, the trace identity
$\operatorname{Tr}[\Gramsub{Q}(\Sigma_\phi+\kappa I)^{-2}\Sigma_\phi]=\sum_kq_k\,s_k/(s_k+\kappa)^2$
with $\Gramsub{Q}:=\E_Q[J_\phi J_\phi^\top]$ and $q_k:=\E_Q\|\nabla_x(v_k^\top\phi)\|^2$
is exact, so $\E_Q[T_\phi]$ can be computed from one backward pass per PC
without materializing the Jacobian, averaging \emph{squared} gradients.
Second, unlike the linear case, $s_k\ne\nabla_x[v_k^\top\phi]^\top\Sigma\nabla_x[v_k^\top\phi]$
in general, so Eq.~\ref{eq:nonlinear-local-fragility} is a diagnostic
motivated by the theory, not a deterministic equivalent for nonlinear
regression: it compares a local gradient energy with a global response
variance.

\paragraph{Finite-neighborhood versions.}
An exact Jacobian at the seed may be too local for an accentuation path
that travels far from it.  For $z\sim\mathcal N(0,I_d)$ and a neighborhood
scale $\tau$, natural PC-wise energies are
\begin{align}
M_{smooth,k}&:=\big\|\E_z[J_\phi(x_0+\tau z)^\top v_k]\big\|^2,&
M_{neighbor,k}&:=\E_z\big[\|J_\phi(x_0+\tau z)^\top v_k\|^2\big],\notag\\
M_{var,k}&:=\tau^{-2}\Var_z[v_k^\top\phi(x_0+\tau z)],&
M_{step,k}&:=\tau^{-2}\E_z\big[(v_k^\top\phi(x_0+\tau z)-v_k^\top\phi(x_0))^2\big].
\label{eq:nonlinear-neighborhood-estimators}
\end{align}
They coincide in the locally linear, small-$\tau$ limit and otherwise
answer different questions: squared mean gradient (the gradient of the
Gaussian-smoothed function), mean squared gradient, response variance, and
finite-step sensitivity, the last of which also contains the mean drift of
the response.

\paragraph{Stein estimator.}
Stein's identity gives, for differentiable $\phi$ with suitable
integrability,
\begin{equation}
\E_z[J_\phi(x_0+\tau z)^\top v_k]=\frac1\tau\E_z\big[(v_k^\top\phi(x_0+\tau z))\,z\big],
\label{eq:nonlinear-stein-estimator}
\end{equation}
a forward-only estimator of the smoothed gradient.  Centering by $\phi(x_0)$
is a control variate and antithetic pairs $x_0\pm\tau z$ replace the response
by $v_k^\top[\phi(x_0+\tau z)-\phi(x_0-\tau z)]/2$; both preserve the
population identity and reduce Monte Carlo variance.  The one-sided form is
unstable in $10^5$ input dimensions (its finite-sample off-diagonal
U-statistic is often negative), whereas the antithetic form with several
hundred directions is positive on every site--model pair and agrees with the
smoothed-Jacobian energy to within a few percent.  Empirical use should
report the neighborhood scale, the number of probes and the estimator
variance rather than treat a noisy Jacobian estimate as exact.

\subsection{Empirical validation against neuronal control}
\label{sec:app-nonlinear-biological-validation}

The empirical test of this diagnostic on the 250 site--model pairs of the neuronal experiment is reported in Sec.~\ref{sec:nonlinear} and Fig.~\ref{fig:nonlinear-biological-validation}, with data, models and computation in Apps.~\ref{sec:app-methods-neural-data}--\ref{sec:app-methods-nonlinear} and the full comparison of estimators in App.~\ref{sec:app-ext-nonlinear}.

\section{Random-matrix toolkit}
\label{sec:app-rmt-toolkit}
\label{sec:app-de-toolkit}

This section records the deterministic equivalents and the spectral-sum
identities used in the proofs.  The design is $X\in\R^{n\times d}$ with
i.i.d. rows $\x_i\sim\mathcal N(0,\Sigma)$, $\hat\Sigma=X^\top X/n$, and
$\gamma=d/n$; all statements hold in the proportional limit, and $\asymp$
denotes deterministic equivalence, defined precisely in
Section~\ref{sec:app-de-definition} below. 
% [Reviewer fix] Red draft v1 of this sentence (definition now lives in
% Section~\ref{sec:app-de-definition}):
% and $\asymp$
% denotes deterministic equivalence as defined in
% Section~\ref{sec:mr-toolkit}: convergence of $\operatorname{Tr}[C_n(A_n-B_n)]$
% to zero almost surely for every deterministic $C_n$ whose trace norm is bounded
% independently of $n$, which covers both normalized traces against bounded matrices (as in
% Eq.~\ref{eq:app-one-point-de}) and bilinear forms in deterministic vectors;
% unnormalized traces are compared to leading order, i.e.\ their ratio tends to
% one.
% [Reviewer fix] Previous wording:
% $\gamma=d/n$; all statements hold in the proportional limit and $\asymp$
% denotes almost-sure asymptotic equivalence of the two sides.  For
For feature-space regression the same statements apply to the design $Z=XF^\top$
with $(\Sigma,d)$ replaced by $(\Sigma_F,p)$.

\subsection{Definition of deterministic equivalence}
\label{sec:app-de-definition}

{Section~\ref{sec:mr-toolkit} describes deterministic equivalence
informally; here is the precise statement.  Deterministic equivalents are
statements about a sequence of problems, in our case, indexed by the sample size $n$: a dimension $d=d_n$, a covariance $\Sigma=\Sigma_n\in\R^{d\times d}$, a teacher $\bstar=\beta^{\star}_n\in\R^d$ and a design $X=X_n\in\R^{n\times d}$ with i.i.d.\ rows $\x_i\sim\mathcal N(0,\Sigma_n)$, with $n,d\to\infty$ and $d/n\to\gamma\in(0,\infty)$.  
We suppress the index $n$ everywhere else.  For a random matrix $A_n$ and a deterministic matrix $B_n$ we write
$A_n\asymp B_n$ if
\[
\operatorname{Tr}\big[C_n(A_n-B_n)\big]\to0\qquad\text{almost surely}
\]
for every sequence of deterministic matrices $C_n$ (fixed in advance, i.e.\
not depending on $X$ or $\eta$) whose trace (nuclear) norm is bounded by a
constant independent of $n$.  By conditioning, the same then holds for $C_n$
random but independent of $(X,\eta)$, as used for independent fits in
Section~\ref{sec:app-peer-review}.  The definition contains both normalized
traces, $\tfrac1d\operatorname{Tr}[M_n(A_n-B_n)]\to0$ whenever
$\sup_n\|M_n\|_{op}<\infty$ (take $C_n=M_n/d$; this is the form of
Eq.~\ref{eq:app-one-point-de}), and bilinear forms,
$u_n^\top(A_n-B_n)v_n\to0$ for unit vectors $u_n,v_n$ (take
$C_n=v_nu_n^\top$), which is how the quadratic forms in $\bstar$ are used.
It does not imply $\|A_n-B_n\|_{op}\to0$.

For scalars, $a_n\asymp b_n$ means $a_n-b_n\to0$ almost surely when both are
of order one (risks, $N$, $D$, quadratic forms in $\bstar$), and
$a_n/b_n\to1$ for scalars that scale with $n$, such as unnormalized traces
$\operatorname{Tr}[\cdot]$, or with $1/n$, such as per-mode variances.  When
$a_n$ is an expectation over both $X$ and $\eta$ (e.g.\ $\mu_N=\E[N]$), both
sides are deterministic, ``almost surely'' is vacuous, and $a_n\asymp b_n$
states that two deterministic sequences become asymptotically equal,
$a_n-b_n\to0$ (or $a_n/b_n\to1$); neither needs to converge on its own.  This
expectation form follows from the almost-sure one because, for fixed
$\lambda>0$, $N$, $D$ and the risks have uniformly bounded moments.  An
expectation over $\eta$ alone, such as $\E_\eta[E_{gen}]$, is still random in
$X$ and is covered by the almost-sure statement.

\emph{Standing assumptions.}  The covariance and the teacher are bounded by a
constant independent of $n$, $\sup_n\|\Sigma_n\|_{op}<\infty$ and
$\sup_n\|\beta^{\star}_n\|<\infty$, so that the signal power $S$, the risks,
$N$ and $D$ are of order one; the noise level $\sigma$ and the penalty
$\lambda>0$ are fixed.  The ridgeless boundary $\lambda\to0$ with $\gamma>1$
is understood as the limit of these statements, which stays well defined
because $\kappa\to\kappa_0>0$.  The same conventions apply in feature space
with $(\Sigma,d,\bstar)$ replaced by $(\Sigma_F,p,w^\star)$.  In practice the
deterministic expressions are evaluated on a single finite spectrum and used
as approximations at that size (Section~\ref{sec:mr-toolkit}).}
% [Reviewer fix] Moved here from Section~\ref{sec:mr-toolkit} (red draft v2).
% Corrections relative to the moved text: (i) the conditioning sentence for
% C_n independent of (X,eta); (ii) the old clause "when $b_n$ is itself an
% expectation over $X$ and $\eta$, both sides are deterministic and the
% statement is a limit of numbers" was replaced by the expectation paragraph above.

\subsection{Fixed point and deterministic equivalents}
\label{sec:app-de-identities}

\paragraph{Effective penalty.}
For $\lambda>0$ let $\kappa=\kappa(\lambda)$ be the unique positive solution
of
\begin{equation}
\kappa-\lambda=\gamma\,\kappa\,\operatorname{tr}\big[\Sigma(\Sigma+\kappa I)^{-1}\big]
=\frac{\kappa}{n}\,\mathrm{df}_1(\kappa)
\quad\Longleftrightarrow\quad
n\lambda=\kappa\big(n-\mathrm{df}_1(\kappa)\big),
\label{eq:app-kappa-fixed-point}
\end{equation}
where $\operatorname{tr}=\operatorname{Tr}/d$ is the normalized trace.  This
is the Silverstein equation in the parametrization
$\kappa(z)=1/\varphi(-z)$ with $\varphi(z)=\operatorname{tr}[(XX^\top-nzI)^{-1}]$;
in terms of the spectral measure $\mu$ of $\Sigma$,
\begin{equation}
\kappa(\lambda)-\lambda=\gamma\,\kappa(\lambda)\int_0^\infty\frac{s\,d\mu(s)}{\kappa(\lambda)+s}.
\label{eq:silverstein_self_consistent}
\end{equation}
$\kappa$ is increasing in $\lambda$, $\kappa\ge\lambda$, and $\kappa\to\kappa_0>0$
as $\lambda\to0$ when $\gamma>1$ (or when $\Sigma$ has rank exceeding $n$),
which is the ridgeless limit.

\paragraph{One-point equivalent.}
For deterministic $A$ of bounded norm,
\begin{equation}
\begin{aligned}
&\operatorname{tr}\big[A(\hat\Sigma+\lambda I)^{-1}\big]\asymp\frac{\kappa}{\lambda}\operatorname{tr}\big[A(\Sigma+\kappa I)^{-1}\big],\\
\text{equivalently}\quad
&\operatorname{tr}\big[A\hat\Sigma(\hat\Sigma+\lambda I)^{-1}\big]\asymp\operatorname{tr}\big[A\Sigma(\Sigma+\kappa I)^{-1}\big].
\end{aligned}
\label{eq:app-one-point-de}
\end{equation}
The two forms are equivalent by $\hat\Sigma(\hat\Sigma+\lambda I)^{-1}=I-\lambda(\hat\Sigma+\lambda I)^{-1}$
and $I-\kappa(\Sigma+\kappa I)^{-1}=\Sigma(\Sigma+\kappa I)^{-1}$.  We use
them also for rank-one $A=\bstar{\bstar}^\top$ (quadratic forms), for which
the same equivalence holds without normalization.

\paragraph{Two-point equivalent.}
For deterministic $A,B$,
\begin{align}
\operatorname{Tr}\big[A(\hat\Sigma+\lambda I)^{-1}B(\hat\Sigma+\lambda I)^{-1}\big]
&\asymp\frac{\kappa^2}{\lambda^2}\Big\{
\operatorname{Tr}\big[A(\Sigma+\kappa I)^{-1}B(\Sigma+\kappa I)^{-1}\big]\notag\\
&\quad+\frac{\operatorname{Tr}\big[A(\Sigma+\kappa I)^{-2}\Sigma\big]\operatorname{Tr}\big[B(\Sigma+\kappa I)^{-2}\Sigma\big]}{n-\mathrm{df}_2(\kappa)}
\Big\},
\label{eq:app-two-point-de}\\
\operatorname{Tr}\big[A\hat\Sigma(\hat\Sigma+\lambda I)^{-1}B\hat\Sigma(\hat\Sigma+\lambda I)^{-1}\big]
&\asymp\operatorname{Tr}\big[A\Sigma(\Sigma+\kappa I)^{-1}B\Sigma(\Sigma+\kappa I)^{-1}\big]\notag\\
&\quad+\frac{\kappa^2\operatorname{Tr}\big[A(\Sigma+\kappa I)^{-2}\Sigma\big]\operatorname{Tr}\big[B(\Sigma+\kappa I)^{-2}\Sigma\big]}{n-\mathrm{df}_2(\kappa)} .
\label{eq:app-two-point-de-weighted}
\end{align}
The second term is the finite-sample correction that couples the two
resolvents; it is what produces the $n/(n-\mathrm{df}_2)$ factors and the
finite-sample signal-variance terms in the proofs.  For two different
penalties $\lambda,\lambda'$ the same form holds with
$T_\Sigma=\Sigma(\Sigma+\kappa I)^{-1}$, $T'_\Sigma=\Sigma(\Sigma+\kappa'I)^{-1}$,
$G_\Sigma=(\Sigma+\kappa I)^{-1}$, $G'_\Sigma=(\Sigma+\kappa'I)^{-1}$:
\begin{align}
\operatorname{Tr}\big[A\hat\Sigma(\hat\Sigma+\lambda I)^{-1}B\hat\Sigma(\hat\Sigma+\lambda'I)^{-1}\big]
&\asymp\operatorname{Tr}[AT_\Sigma BT'_\Sigma]\notag\\
&\quad+\frac{\kappa\kappa'}{n-\mathrm{df}_2(\kappa,\kappa')}\operatorname{Tr}[AG_\Sigma\Sigma G'_\Sigma]\operatorname{Tr}[G'_\Sigma\Sigma G_\Sigma B],\\
\qquad
\mathrm{df}_2(\kappa,\kappa')&:=\operatorname{Tr}[\Sigma^2G_\Sigma G'_\Sigma].
\end{align}
These are the standard anisotropic ridge equivalents
\citep{dobriban2018high,hastie2022surprises}; the two-point form in the
normalization used here follows the deterministic-equivalent calculus for
products of resolvents \citep{atanasov2026scaling,atanasov2026twopoint}.

\paragraph{Derivative of the effective penalty.}
Differentiating Eq.~\ref{eq:app-kappa-fixed-point} in the form
$\lambda=\kappa-\gamma\kappa\operatorname{tr}[\Sigma(\Sigma+\kappa I)^{-1}]$,
\begin{align*}
\frac{d\lambda}{d\kappa}&=1-\gamma\operatorname{tr}\big[\Sigma(\Sigma+\kappa I)^{-1}\big]+\gamma\kappa\operatorname{tr}\big[\Sigma(\Sigma+\kappa I)^{-2}\big]
\\
&=1-\gamma\operatorname{tr}\big[\Sigma^2(\Sigma+\kappa I)^{-2}\big]\\
&=1-\frac{\mathrm{df}_2(\kappa)}{n},
\end{align*}
so that
\begin{equation}
\frac{d\kappa}{d\lambda}=\frac{n}{n-\mathrm{df}_2(\kappa)}>0 .
\label{eq:app-dkappa-dlambda}
\end{equation}
Combined with the one-point equivalent this gives the trace identities used
for the noise terms:
$\operatorname{Tr}[\Sigma(\hat\Sigma+\lambda I)^{-2}\hat\Sigma]\asymp\frac{n}{n-\mathrm{df}_2}\mathrm{df}_2$
and
$\operatorname{Tr}[(\hat\Sigma+\lambda I)^{-2}\hat\Sigma]\asymp\frac{n}{n-\mathrm{df}_2}\mathrm{df}_{1,2}$,
both obtained by writing the left side as $-\frac{d}{d\lambda}$ of a
one-point trace.

\subsection{Spectral sums}

\paragraph{Definitions and interpretation.}
With $\Sigma=\sum_ks_k\uvec_k\uvec_k^\top$ and $b_k=\uvec_k^\top\bstar$,
\begin{equation}
\begin{aligned}
B_{p,q}(\kappa)&:=\sum_{k=1}^d\frac{s_k^p}{(s_k+\kappa)^q}b_k^2
={\bstar}^\top\Sigma^p(\Sigma+\kappa I)^{-q}\bstar,\\
\mathrm{df}_{p,q}(\kappa)&:=\sum_{k=1}^d\frac{s_k^p}{(s_k+\kappa)^q}
=\operatorname{Tr}\big[\Sigma^p(\Sigma+\kappa I)^{-q}\big],
\end{aligned}
\end{equation}
with the classical shorthands $\mathrm{df}_1=\mathrm{df}_{1,1}$,
$\mathrm{df}_2=\mathrm{df}_{2,2}$, and the endpoints $\mathrm{df}_{0,0}=d$,
$B_{0,0}=\|\bstar\|^2$.  For $p=q$ the weight $(s_k/(s_k+\kappa))^p\in(0,1)$
and $\mathrm{df}_{p,p}$ is a soft count of the modes above the resolution
$\kappa$; $B_{p,p}$ is the teacher power in those modes.  The off-diagonal
sums are band-limited counts: $s_k/(s_k+\kappa)^2$ peaks at $s_k=\kappa$ and
$s_k^2/(s_k+\kappa)^3$ at $s_k=2\kappa$, each with constant width on a
logarithmic axis.

\paragraph{Inequalities.}
Since $s_k/(s_k+\kappa)<1$,
\begin{equation}
B_{p,q}\ge B_{p+1,q+1},\qquad \mathrm{df}_{p,q}\ge\mathrm{df}_{p+1,q+1},\qquad\text{in particular}\quad \|\bstar\|^2=B_{0,0}\ge B_{1,1}\ge B_{2,2},
\label{eq:app-spectral-inequalities}
\end{equation}
which contains $d\ge\mathrm{df}_1\ge\mathrm{df}_2$ and
$\mathrm{df}_{0,1}\ge\mathrm{df}_{1,2}\ge\mathrm{df}_{2,3}$ as special cases;
also $\min(n,d)>\mathrm{df}_2$.

\paragraph{Recursion.}
From $s_k=(s_k+\kappa)-\kappa$,
\begin{equation}
\mathrm{df}_{p,q}=\mathrm{df}_{p+1,q+1}+\kappa\,\mathrm{df}_{p,q+1},\qquad
B_{p,q}=B_{p+1,q+1}+\kappa\,B_{p,q+1},
\label{eq:app-spectral-recursion}
\end{equation}
in particular $\mathrm{df}_1-\mathrm{df}_2=\kappa\,\mathrm{df}_{1,2}$ and
$B_{1,1}-B_{2,2}=\kappa\,B_{1,2}$.

\paragraph{Derivatives.}
\begin{equation}
\partial_\kappa\mathrm{df}_{p,q}=-q\,\mathrm{df}_{p,q+1},\qquad
\partial_\kappa\big(\kappa^r\mathrm{df}_{p,q}\big)
=r\kappa^{r-1}\mathrm{df}_{p+1,q+1}+(r-q)\kappa^r\mathrm{df}_{p,q+1},
\label{eq:app-spectral-derivative}
\end{equation}
and identically for $B_{p,q}$.  The second identity follows from the first
and the recursion.  The cases used in the tuning proofs are
$\partial_\kappa(\kappa^2B_{1,2})=2\kappa B_{2,3}$ and
$\partial_\kappa\mathrm{df}_2=-2\,\mathrm{df}_{2,3}$.

\end{document}